\documentclass[11pt,a4paper]{article}
\usepackage[T1]{fontenc}
\ifdefined\XeTeXversion\else\usepackage[utf8]{inputenc}\fi
\usepackage[margin=24mm,headheight=14pt,headsep=8mm,footskip=12mm]{geometry}

\usepackage{amsmath,amssymb,amsthm,mathtools}
\usepackage{lmodern}
\usepackage[protrusion=true,expansion=false]{microtype}
\usepackage{etoolbox,needspace}
\usepackage{graphicx}
\usepackage{booktabs,tabularx,array,multirow,enumitem}
\usepackage{xcolor}
\usepackage{caption}

\ifdefined\XeTeXversion\XeTeXdefaultencoding "ISO-8859-1"\fi
\usepackage[ruled,vlined,linesnumbered]{algorithm2e}
\ifdefined\XeTeXversion\XeTeXdefaultencoding "UTF-8"\fi
\DontPrintSemicolon
\SetAlFnt{\small}
\SetAlCapFnt{\small}
\SetAlCapNameFnt{\small}
\SetAlgoNlRelativeSize{-1}

\SetKwInput{KwIn}{Input}
\SetKwInput{KwOut}{Output}

\definecolor{Ink}{HTML}{111C34}
\usepackage{titlesec}
\usepackage[hidelinks,bookmarksnumbered=true,bookmarksopen=false]{hyperref}

\usepackage{bookmark}
\hypersetup{
  pdftitle={Universal Exact Unitary Synthesis with Programmable Multi-Qubit Gates},
  pdfauthor={Taiqi Zhou, Chen Huang, Zhiding Liang},
  pdfsubject={Coplanar-ZZ decomposition, eight-layer exact synthesis, deterministic compilation, multi-qubit recursive synthesis},
  pdfkeywords={quantum circuit compilation, quantum circuit synthesis, programmable multi-qubit gates, parallel ZZ coupling, coplanar-ZZ decomposition, deterministic compilation},
  pdflang={en-US}
}

\usepackage{fancyhdr}
\fancypagestyle{plain}{\fancyhf{}\fancyfoot[C]{\footnotesize\thepage}}

\titleformat{\section}{\normalfont\Large\bfseries}{\thesection}{.65em}{}
\titleformat{\subsection}{\normalfont\large\bfseries}{\thesubsection}{.6em}{}
\titleformat{\subsubsection}{\normalfont\normalsize\bfseries}{\thesubsubsection}{.5em}{}
\titlespacing*{\section}{0pt}{2.5ex plus .5ex minus .3ex}{1.0ex plus .2ex}
\titlespacing*{\subsection}{0pt}{2.0ex plus .4ex minus .2ex}{.75ex plus .2ex}
\titlespacing*{\subsubsection}{0pt}{1.65ex plus .3ex minus .15ex}{.55ex plus .15ex}

\setlist{topsep=.35em,itemsep=.2em,parsep=0pt,leftmargin=2.0em}
\renewcommand{\arraystretch}{1.18}
\AtBeginEnvironment{table}{\linespread{1.00}\small\renewcommand{\arraystretch}{1.16}}
\allowdisplaybreaks[2]
\numberwithin{equation}{section}

\newtheorem{theorem}{Theorem}
\BeforeBeginEnvironment{theorem}{\Needspace{6\baselineskip}}
\AtBeginEnvironment{theorem}{\samepage}
\AfterEndEnvironment{algorithm}{\par\addvspace{.50\baselineskip}}
\newtheorem{lemma}{Lemma}[section]
\newtheorem{proposition}[lemma]{Proposition}
\newtheorem{corollary}[lemma]{Corollary}
\newtheorem{fact}[lemma]{Fact}
\theoremstyle{definition}
\newtheorem{definition}[lemma]{Definition}

\theoremstyle{remark}

\makeatletter
\renewcommand{\@maketitle}{%
  \begingroup
  \centering
  \linespread{1.00}\selectfont
  \let\footnote\thanks
  {\fontsize{18pt}{21.5pt}\selectfont\bfseries\@title\par}
  \vskip 12pt
  {\small\renewcommand{\arraystretch}{1.00}%
    \begin{tabular}[t]{@{}c@{}}\@author\end{tabular}\par}
  \ifx\@empty\@date\else
    \vskip 7pt
    {\small\@date\par}%
  \fi
  \endgroup
  \vskip 14pt}
\makeatother
\renewenvironment{abstract}{%
  \par{\centering\normalsize\bfseries\abstractname\par}\nobreak
  \vskip 5pt\nobreak
  \small\hyphenpenalty=10000\exhyphenpenalty=10000\binoppenalty=10000
  \list{}{\leftmargin=1.5em \rightmargin=\leftmargin
    \listparindent=1.5em \itemindent=0pt
    \topsep=0pt \partopsep=0pt \itemsep=0pt \parsep=0pt}%
  \item\relax
}{\endlist\par\addvspace{4pt}}

\title{Universal Exact Unitary Synthesis\texorpdfstring{\\}{ }with Programmable Multi-Qubit Gates}
\author{%
  \large Taiqi Zhou\textsuperscript{1,}\thanks{Email: \href{mailto:taiqizhou1999@link.cuhk.edu.hk}{\texttt{taiqizhou1999@link.cuhk.edu.hk}}},\quad
  Chen Huang\textsuperscript{2,}\thanks{Email: \href{mailto:huangc@cse.cuhk.edu.hk}{\texttt{huangc@cse.cuhk.edu.hk}}},\quad
  Zhiding Liang\textsuperscript{2,3,}\thanks{Corresponding author. Email: \href{mailto:zliang@cse.cuhk.edu.hk}{\texttt{zliang@cse.cuhk.edu.hk}}}\\[7pt]
  \small \textsuperscript{1}Department of Information Engineering, The Chinese University of Hong Kong,\\
  \small Shatin, N.T., Hong Kong SAR, China\\[3pt]
  \small \textsuperscript{2}Department of Computer Science and Engineering, The Chinese University of Hong Kong,\\
  \small Shatin, N.T., Hong Kong SAR, China\\[3pt]
  \small \textsuperscript{3}State Key Laboratory of Quantum Information Technologies and Materials (CUHK),\\
  \small Hong Kong SAR, China%
}
\date{December 28, 2026}

\begin{document}
\maketitle

\begin{abstract}
\noindent With single-qubit gates and two-qubit controlled gates, exact three-qubit synthesis without ancillas requires at least 11 entangling steps in the worst case. We show that eight entangling steps suffice when the three pairwise $ZZ$ couplings can act simultaneously with independently tunable angles.

Our Coplanar-$ZZ$ Decomposition (CZZD) realizes every $U\in\mathrm{SU}(8)$ exactly without ancillas. By choosing suitable bases and coplanar rotation axes, we fold one two-qubit rotation from each outer block of the cosine--sine decomposition into the middle block. The fixed circuit uses 63 real parameters, matching the dimension of $\mathrm{SU}(8)$.

Given a sufficiently accurate $O(p)$-bit input, our deterministic compiler attains an operator-norm error below $2^{-p}$ in $\widetilde O(p)$ bit operations without numerical optimization. The encoding uses $63p+O(\log(p+1))$ bits, with an optimal leading term. For $n\ge3$, recursive synthesis uses at most $4^{n-1}-2^n$ calls to a three-qubit parallel-$ZZ$ layer.

We simulated Haar-random three-qubit targets at a reference two-qubit error rate of $0.5\%$. Compared with serial Block-ZXZ, CZZD reduced the median average gate infidelity by $41.32\%$ for trapped ions and $20.26\%$ for neutral atoms.
\end{abstract}

\section{Introduction}
\label{sec:intro}
\subsection{Background}
\label{sec:bg}
Compiling multi-qubit unitary transformations into the native operations of hardware is fundamental to executing quantum algorithms and realizing quantum control. For two qubits, the Cartan decomposition
allows us to compute the parameters directly from the target matrix using standard linear algebra~\cite{Khaneja2001,Kraus2001}.
Based on this decomposition, any two-qubit unitary can be implemented exactly, up to a global phase, using single-qubit gates and at most three CNOT~gates~\cite{Vidal2004,Vatan2004}.

On all-to-all trapped-ion processors~\cite{Grzesiak2020,Monroe2021,Ransford2026}, neutral-atom arrays~\cite{Evered2023}, and tunable-coupler superconducting processors~\cite{Krantz2019,Zhan2026}, the control system can entangle several pairs of qubits at once. Here a $ZZ$ coupling between qubits $j$ and $k$ applies the two-qubit rotation $\exp(i\theta_{jk} Z_j Z_k)$, where $Z_j$ is the Pauli $Z$ operator on qubit $j$. Trapped-ion processors support $ZZ$ rotations through arbitrary angles~\cite{Ransford2026}. Evered \textit{et al.} implemented tunable $ZZ$ rotations in parallel on a neutral-atom array~\cite{Evered2025}. In a three-qubit system, the operators $Z_1 Z_2$, $Z_1 Z_3$, and $Z_2 Z_3$ commute with one another. We assume that the hardware can apply all three couplings in one step with independent angles $\theta = (\theta_{12}, \theta_{13}, \theta_{23}) \in \mathbb{R}^3$, giving the three-qubit operation
\begin{equation}
  \mathcal{A}(\theta) = \exp\bigl[i(\theta_{12} Z_1 Z_2 + \theta_{13} Z_1 Z_3 + \theta_{23} Z_2 Z_3)\bigr].
  \label{eq:ising_layer}
\end{equation}
We call $\mathcal{A}(\theta)$ a parallel-$ZZ$ layer and $\theta$ its coupling angles. Alternating $d$ such layers with layers of single-qubit rotations $K_j \in \mathrm{SU}(2)^{\otimes 3}$ forms a circuit without ancilla qubits,
\begin{equation}
  \Phi = K_d \mathcal{A}_d K_{d-1} \cdots K_1 \mathcal{A}_1 K_0.
  \label{eq:native_circuit}
\end{equation}

Yet standard analytical decompositions use a serial sequence of two-qubit gates. As shown in panel (a) below, any two qubit pairs in a three-qubit system share a common qubit. In the usual circuit model, CNOT or controlled-$Z$ (CZ) gates acting on different pairs cannot execute in parallel. Even if the angle of each two-qubit $ZZ$ rotation can be chosen freely, at least 11 such rotations are needed in the worst case without ancillas (Appendix~\ref{czapp:C1}). Among existing universal analytical decompositions, optimized Quantum Shannon Decomposition (QSD) uses up to 20 CNOT gates~\cite{Shende2006}, and the Block-ZXZ decomposition uses up to 19 CNOT gates~\cite{Krol2024}.

\begin{center}
  \begin{minipage}{\linewidth}
  \centering
  \includegraphics[width=0.92\textwidth]{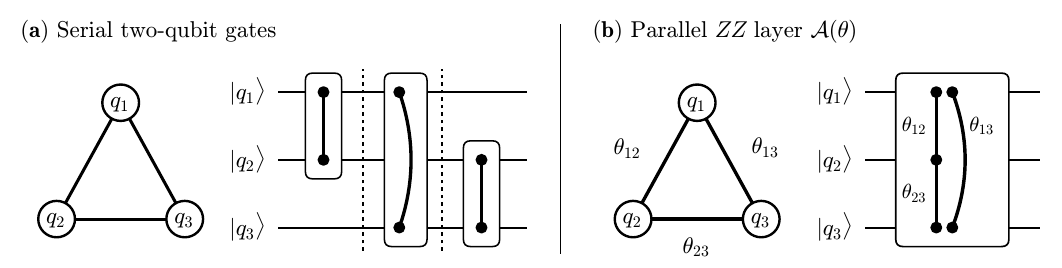}
  \captionof*{figure}{(a) Each serial two-qubit gate occupies a separate time slot. (b) The three $ZZ$ couplings share one slot and have independent angles.}
  \end{minipage}
\end{center}

Analytical constructions use parallel $ZZ$ couplings for Clifford circuits, diagonal gates and Toffoli gates~\cite{Bravyi2022,Bassler2023,Bassler2024}. For diagonal unitaries, Huang \textit{et al.}~\cite{HuangMobius2026} use M\"obius inversion to identify three- and four-qubit controlled phases for native execution on neutral-atom processors. For general circuits, Nemirovsky \textit{et al.}~\cite{Nemirovsky2025} merge $ZZ$ rotations at the boundaries between gates. The resulting depth depends on the input circuit.

In a fixed sequence of parallel $ZZ$ layers, rotating one qubit changes the axes of both couplings that meet there. This links the choices of angles across layers. A numerical search for these angles can stall at a local minimum~\cite{Wunder2026,Martinez2016} and gives no worst-case time bound for reaching a prescribed accuracy.

Martinez \textit{et al.}~\cite{Martinez2016} numerically approximated random three-qubit targets with eight collective M{\o}lmer--S{\o}rensen gates. Each gate uses the same angle on all three pairs, as in the three-ion experiment of Lu \textit{et al.}~\cite{Lu2019}. For the independent angles in Eq.~\eqref{eq:native_circuit}, it remained open whether eight layers cover every target exactly and whether one can compute the angles deterministically.

Coplanar-$ZZ$ Decomposition (CZZD) solves both problems. CZZD synthesizes every $U \in \mathrm{SU}(8)$ exactly in 8 parallel-$ZZ$ layers and computes the parameters deterministically without numerical optimization. Table~\ref{tab:comparison_3q} compares CZZD with existing three-qubit synthesis methods.

\subsection{Main results}
\label{sec:contributions}
Set $d=8$ in Eq.~\eqref{eq:native_circuit}. The circuit starts with $K_0$. Each $K_j$ applies a single-qubit gate to each qubit, and each $\mathcal A_j$ specifies one angle for each pair as in Eq.~\eqref{eq:ising_layer}. A zero angle turns off that coupling. All active couplings run simultaneously. For every target, Fig.~\ref{fig:arch} turns off $(1,3)$ in layer 3 and $(1,2)$ in layer 7 and fixes the angle on $(1,2)$ in layer 6 at $\pi/4$. The locations and allowed axes of the single-qubit gates also stay fixed.

\begin{theorem}[Universal Exact Synthesis]
\label{thm:surjectivity}
For every $U\in\mathrm{SU}(8)$, the gates in Fig.~\ref{fig:arch} can be~chosen~so~that
\[
 U=K_8\mathcal A_8 K_7\mathcal A_7 K_6\mathcal A_6 K_5\mathcal A_5
     K_4\mathcal A_4 K_3\mathcal A_3 K_2\mathcal A_2 K_1\mathcal A_1 K_0 .
\]
The circuit uses no ancillas. It attains the dimension lower bound of 63 real parameters for a smooth parametrization of $\mathrm{SU}(8)$.
\end{theorem}
\pagebreak[0]

Section~\ref{sec:surjectivity} shows how to fit a target into these eight layers. A compiler receives the matrix only to finite precision. It must compute the gate parameters from this input and certify the distance to the target. We use $\|\cdot\|$ for the operator norm.

\begin{theorem}[Deterministic Compilation]
\label{thm:compiler}
Let $U\in\mathrm{SU}(8)$, $0<\varepsilon<1$, and $p=\lceil\log_2(1/\varepsilon)\rceil$. Suppose the input matrix $R_0$ has rational real and imaginary parts and satisfies $\|R_0-U\|\le 2^{-p-g}$, where the extra $g$ bits leave room for the errors in basis selection and rounding. The value of $g$ is independent of the target and precision and is given in Eq.~\eqref{czapp:eq:e1input}. A deterministic compiler returns encoded parameters for an eight-layer circuit $W\in\mathrm{SU}(8)$ and a verifiable error bound~$b$~such~that
\begin{equation}
  \|W-U\|\le b < 2^{-p}\le\varepsilon .
  \label{eq:thm2_err}
\end{equation}
For an input of $L$ bits, the worst-case cost is $\widetilde O(L+p)$ bit operations, or $\widetilde O(p)$ when $L=O(p)$. The encoding uses $63p+O(\log(p+1))$ bits, attaining the information-theoretic lower bound in the leading term.
\end{theorem}

The eight-layer circuit also gives a stopping point for recursive synthesis. We use Block-ZXZ~\cite{Krol2024} to split an $n$-qubit gate into four $(n-1)$-qubit gates connected by controlled rotations and single-qubit gates. We repeat the split until each subproblem acts on three qubits. Each application of $\mathcal A$ to a chosen triple counts as one call.

\begin{theorem}[Exact $n$-Qubit Synthesis]
\label{thm:multiqubit}
For $n\ge3$, every $U\in\mathrm{SU}(2^n)$ can be synthesized exactly without ancillas using single-qubit gates and $L_n$ calls to a three-qubit parallel-$ZZ$ layer, where
\begin{equation}
  L_n \le 4^{n-1} - 2^n.
  \label{eq:Ln_bound}
\end{equation}
The construction attains equality for $n=3$ and $n=4$, using 8 and 48 calls, respectively.
\end{theorem}

We use parallel couplings both for the three-qubit gates and for the rotations that connect them. The asymptotic number of entangling calls falls by $21.27\%$ relative to standard Gray-code synthesis and $46.32\%$ relative to serial Block-ZXZ (Table~\ref{tab:multiqubit_table}).

A parallel layer may take longer or incur more error than a serial two-qubit gate. Section~\ref{sec:hardware} gives sufficient conditions for the eight-layer circuit to run faster and to attain higher worst-case state fidelity. For instance, consider a circuit using 19 or 20 CNOTs. Under the small-error assumptions of that section, the eight-layer circuit has higher worst-case fidelity even if each parallel layer incurs twice the error of one serial gate, with both errors measured on the full three-qubit register. Recent experiments have shown that entangling gates can retain high fidelity when operated in parallel~\cite{Ransford2026,Evered2023,Berezkin2026}.
\begin{table}[!htbp]
  \centering\small
  \caption{Comparison of ancilla-free three-qubit unitary synthesis schemes.}
  \label{tab:comparison_3q}
  \setlength{\tabcolsep}{4pt}
  \begin{tabular*}{\linewidth}{@{\extracolsep{\fill}}llccc@{}}
    \toprule
    Synthesis method & Entangling gate & Depth & Targets & Compilation method \\
    \midrule
    Optimized QSD~\cite{Shende2006} & Serial CNOT & $20$ & All & Analytical construction \\
    Block-ZXZ decomposition~\cite{Krol2024} & Serial CNOT & $19$ & All & Analytical construction \\
    Martinez \textit{et al.}~\cite{Martinez2016} & Equal-angle parallel-$ZZ$ & $8$ & Sampled & Numerical optimization \\
    Coplanar-$ZZ$ decomposition & Parallel-$ZZ$ layer & $8$ & All & Analytical construction \\
    \bottomrule
  \end{tabular*}
\end{table}
\section{CZZD circuit model}
\label{sec:arch}
\label{sec:arch_63}
\begin{figure}[!htbp]
  \centering
  \includegraphics[width=\textwidth]{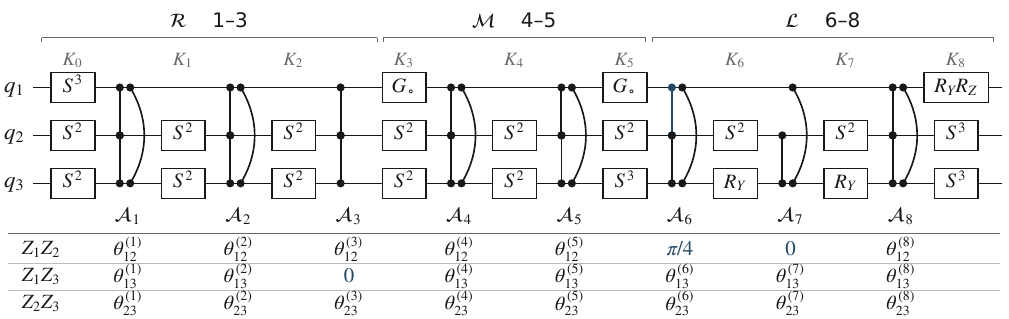}
  \caption{The eight-layer CZZD circuit runs from left to right, starting with $K_0$. The three groups $\mathcal R,\mathcal M,\mathcal L$ are the input, middle and output blocks. Each column of links denotes one parallel layer $\mathcal A_j$. Its three angles appear below. Blank segments denote identity gates. $G_\circ = (I - iX - iY + iZ)/2$ is fixed, and $K_8$ on $q_1$ applies $R_Z(\beta)$ followed by $R_Y(\alpha)$.}
  \label{fig:arch}
\end{figure}

Every target uses the circuit in Fig.~\ref{fig:arch}. Only the parameters change. A three-qubit unitary has 63 degrees of freedom up to global phase. We show how to leave exactly 63 adjustable parameters in eight layers.

The eight layers alternate with nine sets of single-qubit gates, $K_0$ to $K_8$. Any $\mathrm{SU}(2)$ gate factors into a rotation about an axis in the $XY$ plane followed by a $Z$ rotation. The first rotation needs two parameters, one for the axis and one for the angle. The $Z$ rotation commutes with every $ZZ$ coupling in the next layer, so we can move it through that layer and combine it with the next gate on the same wire. Only the last gate on each wire needs all three parameters. This leaves $8\times 2+3=19$ parameters per wire and $8\times3=24$ coupling angles, or 81 in all.

The count above puts all movable $Z$ rotations at the end of each wire. To obtain the circuit in Fig.~\ref{fig:arch}, we impose 18 further restrictions. On $q_1$ only the first and last gates vary, with three parameters at $K_0$ and two at $K_8$. This removes 14 parameters. We keep all 19 on $q_2$. On $q_3$, $K_5$ is a general gate and $K_6,K_7$ are $Y$ rotations. These three gates take five parameters in all, saving one more. Including the three coupling angles fixed in Section~\ref{sec:contributions} gives a total reduction of $14+1+3=18$~parameters.

The labels $S^2$ and $S^3$ in the figure specify which single-qubit rotations we allow. Here $S^r$ denotes the unit sphere in $\mathbb R^{r+1}$. The four real coefficients of a single-qubit gate form a~unit~vector,
\begin{equation}
  K = u_0 I + i(u_1 X + u_2 Y + u_3 Z), \qquad u_0^2 + u_1^2 + u_2^2 + u_3^2 = 1.
  \label{eq:quat_su2}
\end{equation}
A general gate thus corresponds to a point on $S^3$. An axis in the $XY$ plane sets $u_3=0$, leaving a point on $S^2$. For a fixed Pauli axis $P$, the rotation $R_P(\theta)=e^{i\theta P}$ is specified by a point $(\cos\theta,\sin\theta)$ on the unit circle $S^1$. The same representation works for each $ZZ$ coupling angle.

The figure has four $S^3$ gates and thirteen $S^2$ gates. The 21 adjustable couplings and four single-qubit rotations about fixed axes give 25 more angles. Together they give the parameter~space
\begin{equation}
  \mathcal{X} = (S^3)^4 \times (S^2)^{13} \times (S^1)^{25}, \qquad \dim \mathcal{X} = 63.
  \label{eq:param_manifold}
\end{equation}
The parameter count matches the dimension of $\mathrm{SU}(8)$. To show that every target is attained, we now construct the gates.

\section{Exact synthesis}
\label{sec:surjectivity}
We construct the circuit in Fig.~\ref{fig:arch} for a given target $U$. On the wire for $q_1$, the two fixed gates $G_\circ$ divide the circuit into three layers, two layers and three layers. We first factor $U$ into three corresponding operations. We then show how to fit each operation into its allotted layers.

\subsection{From the target matrix to three circuit blocks}
\label{sec:discriminant}
\label{sec:topological_axes}
Consider layers 1 to 3. Between $K_0$ and the first $G_\circ$, no single-qubit gate changes $q_1$, and the $ZZ$ couplings only add phases to computational basis states. The circuit can therefore apply different gates to $q_2,q_3$ for $q_1=0$ and $q_1=1$ without mixing the two branches. The same holds for layers 6 to 8.

Group the rows of $U$ by the output value of $q_1$ and the columns by its input value. Within each group the four indices correspond to $q_2q_3=00,01,10,11$. The cosine--sine decomposition (CSD)~\cite{Mottonen2004,Shende2006} gives
\begin{equation}
  U=\operatorname{diag}(A_0,A_1)\,
    \begin{pmatrix}C&-S\\ S&C\end{pmatrix}
    \operatorname{diag}(B_0,B_1).
  \label{eq:csd_main}
\end{equation}
Read the product from right to left. The two $4\times4$ unitaries $B_0,B_1$ on the right are the two-qubit gates selected by $q_1$. Write $\mathcal C$ for the controlled rotation in the middle. Its blocks $C,S$ are diagonal, with entries $\cos\theta_k,\sin\theta_k$, where $0\le\theta_1\le\cdots\le\theta_4\le\pi/2$.

For example, when $q_2q_3=01$, $\mathcal C$ mixes only the amplitudes of $|001\rangle$ and $|101\rangle$. The second diagonal entries of $C$ and $S$ give the gate $R_Y(-\theta_2)$ on $q_1$. In this way the four values of $q_2q_3$ select four rotation angles. After the rotation, the two branches of $q_1$ apply $A_0$ and $A_1$ to $q_2,q_3$.

Can the first three layers implement $B_0$ and $B_1$ as given? A prescribed pair of two-qubit gates has $2(4^2-1)=30$ degrees of freedom after removing the two scalar phases. With $q_1$ as the control, the count in Section~\ref{sec:arch} gives $3\times2+3=9$ single-qubit parameters on each of $q_2,q_3$. Even allowing all nine coupling angles to vary gives only 27 parameters. The same constraint holds at the output. We therefore look for operations that the two outer blocks can transfer to the middle.

\subsection{Four rotation angles in the middle two layers}
\label{sec:cubic_align}
\label{sec:pingpong}
\label{sec:center_closure}
In the middle, $q_2$ and $q_3$ control the rotation angle on $q_1$. If the $(1,2)$ and $(1,3)$ couplings can supply all four angles, layers 4 and 5 each have a $(2,3)$ coupling available for the outer blocks.

Start with a common rotation on $q_1$ and let each of $q_2$ and $q_3$ change its angle. All three rotations are about $Y$, so their angles add. After a change of basis taking $Z$ to $Y$ on $q_1$, the $(1,3)$ coupling has the form $e^{-i\beta Y_1 Z_3}$. The eigenvalues of $Z_3$ on $|0\rangle$ and $|1\rangle$ are $+1$ and $-1$. This coupling thus adds $\beta$ or $-\beta$, respectively, to $\theta$ in $R_Y(-\theta)$.

\begin{figure}[!htbp]
  \centering
  \includegraphics[width=\linewidth]{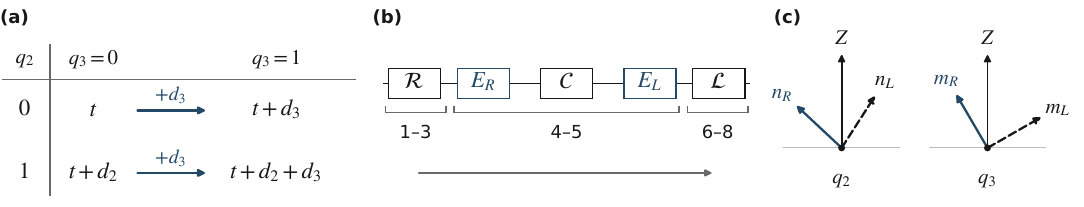}
  \caption{(a) Set $t=\theta_1$, $d_2=\theta_3-\theta_1$ and $d_3=\theta_2-\theta_1$. Changing $q_3$ adds $d_3$ in either row. (b) The circuit runs from left to right. The input and output blocks $\mathcal R,\mathcal L$ remain after moving the two rotations. The numbers give the layers used by each block. (c) On $q_2$, the axes $n_R,n_L$ lie in a plane through $Z$. On $q_3$, the axes $m_R,m_L$ may lie in a different plane through $Z$.}
  \label{fig:pingpong}
\end{figure}

Changing $q_3$ from 0 to 1 leaves the $(1,2)$ contribution unchanged and shifts the $(1,3)$ contribution by $-2\beta$. The latter gate does not act on $q_2$, so the shift is $d_3=-2\beta$ in both rows of Fig.~\ref{fig:pingpong}(a). Similarly, changing $q_2$ adds the same $d_2$ in either column. Going from $00$ to $11$ adds $d_2+d_3$. For example, if the first row goes from $15^\circ$ to $30^\circ$, a second row starting at $60^\circ$ must end at $75^\circ$. The first three angles determine the fourth,
\begin{equation}
  \theta_1+\theta_4=\theta_2+\theta_3.
  \label{eq:center_pauli}
\end{equation}
Conversely, when the two diagonal sums agree, a single-qubit gate supplies the mean of the four angles. The two couplings add or subtract $d_2/2$ and $d_3/2$ to produce all four entries. Choosing the mean $\pi/4$ lets us combine the common rotation and the basis changes into the two fixed gates $G_\circ$ in Fig.~\ref{fig:arch}. The remaining $Z$ rotations move to the ends of $q_1$. The two diagonal sums must then both be $\pi/2$.

We can now use the two $(2,3)$ couplings. We seek a common final rotation $E_R$ for both input branches and a common initial rotation $E_L$ for both output branches. The subscripts $R,L$ refer to the right and left ends of the matrix product. If each rotation is a $ZZ$ coupling in suitable single-qubit bases, we can try to assign them to layers 4 and 5. We therefore write
\[
 B_j=E_R B'_j,\qquad A_j=A'_j E_L\qquad (j=0,1).
\]
For any $E_R$ we can set $B'_j=E_R^\dagger B_j$, and likewise for $E_L$. Substitution in Eq.~\eqref{eq:csd_main} gives $E_L\mathcal C E_R$ in the middle. The challenge is to choose the rotations so that the remaining gates fit into three layers at each end and all three middle operations fit into two layers.

Consider the middle first. A change of basis on a qubit changes the axes of both couplings incident on it. In layer 4, for example, the $(1,2)$ and $(2,3)$ couplings must use the same axis on $q_2$. The same applies in layer 5, but the axis can change between layers.

Let $n_R,n_L$ be the axes of $E_R,E_L$ on $q_2$, and $m_R,m_L$ their axes on $q_3$. On $q_2$, suppose $n_R,n_L$ lie in a plane through $Z$. A single rotation about $Z$ brings both axes into the $XZ$ plane. Each axis can then be reached by tilting $Z$ about $Y$. Between the two couplings the common rotation cancels, leaving $R_Y(-\ell)R_Z(\pm\alpha)R_Y(r)$ on $q_2$. Here $r,\ell$ are the tilts, $\alpha$ is the $(1,2)$ angle and $q_1$ selects its sign. The $Y$ rotations are real. Reversing $\alpha$ therefore conjugates the entire product. Write the first branch as successive rotations about $Z,Y,Z$. Conjugating the entries reverses just the two $Z$ angles. The two $ZZ$ layers supply these angles and share the $Y$ rotation between them. We can choose the plane on $q_3$ independently.

\begingroup
\begin{lemma}[The two middle layers]\label{main:middle}
Suppose $\theta_1+\theta_4=\theta_2+\theta_3=\pi/2$. If $n_R,n_L,Z$ are coplanar and $m_R,m_L,Z$ are coplanar, two parallel-$ZZ$ layers and single-qubit gates implement $E_L\mathcal C E_R$. Their $(2,3)$ coupling angles are those of $E_R$ and $E_L$, in that order.
\end{lemma}
\endgroup
This coplanarity condition gives the decomposition its name. Lemma~\ref{czapp:lem:d1center} gives the gates explicitly. It remains to choose the four angles and the two rotations so that the lemma applies.

\subsection{Choosing the input and output bases together}\label{main:sectbases}
The angles obtained by decomposing $U$ directly need not satisfy Lemma~\ref{main:middle}. By Eq.~\eqref{eq:csd_main}, the upper left block of $U$ is $A_0CB_0$, whose singular values are the four $\cos\theta_k$. Changing the input basis of $q_1$ mixes the two groups of columns. Changing its output basis mixes the two groups of rows. We can thus adjust this block by choosing single-qubit gates $S_x,S_y$ and applying the~CSD~to
\[
 \widetilde U=(S_y^\dagger\otimes I_4)\,U\,(S_x\otimes I_4).
\]
Applying $S_x^\dagger$ at the input and $S_y$ at the output recovers $U$. From now on all angles and branch gates come from the same CSD of $\widetilde U$.

The choice of bases must also account for the output block. Look at the last layer of Fig.~\ref{fig:arch}. Qubit $q_3$ couples to $q_1$ and $q_2$, so the four values of $q_1q_2$ again give an angle table of the form in Fig.~\ref{fig:pingpong}(a). Let $N$ be the gate on $q_3$ at $00$. Write $P$ for the change when $q_2$ becomes 1 and $Q$ for the change when $q_1$ becomes 1. Both are rotations about the same axis. Up to scalar phases, the four gates must therefore have the form
\[
 \begin{array}{c|cc}
        & q_2=0 & q_2=1\\ \hline
 q_1=0 & N & NP\\
 q_1=1 & NQ & NQP
 \end{array}
 \qquad PQ=QP .
\]
Moving right in either row multiplies the gate by $P$ on the right. Since $PQ=QP$, moving down in either column multiplies it by $Q$ on the right.

To leave these four gates for layer 8, we first arrange the two output branches in conjugate pairs. After the change of basis for layer 6, the first row has gates $U_0,U_1$ and the second has $\overline U_1,\overline U_0$, up to phases. One angle in layer 7 makes the change from left to right the same in both rows. A second angle makes this change commute with the change from top to bottom.

We can recognize conjugate branches from $A_1A_0^\dagger$. Any common first gate cancels. For branches $A,\bar A$, the product $\bar A A^\dagger=\bar A(\bar A)^T$ equals its transpose. The final gates on $q_2,q_3$ and an extra $Y$ rotation on $q_2$ in the second branch change this product. Removing two single-qubit factors $G_2,G_3$ restores the symmetry. If both branches end with $L_3$ on $q_3$, then $G_3=L_3L_3^T$ is itself symmetric.

\begingroup
\begin{lemma}[Choice of bases]\label{main:bases}
For every $U\in\mathrm{SU}(8)$, there are bases $S_x,S_y$ and a CSD of $\widetilde U$ for which
$\theta_1+\theta_4=\theta_2+\theta_3=\pi/2$ and there exist single-qubit gates $G_2,G_3\in\mathrm{SU}(2)$ such that
\[
 G_3 \qquad\mbox{\normalfont and}\qquad (G_2\otimes G_3)^\dagger A_1 A_0^\dagger
\]
both equal their transposes. The output basis change $S_y$ can be a rotation about $Y$.
\end{lemma}
\endgroup
We call the symmetry of these two matrices \emph{output symmetry}. Lemma~\ref{lem:compatible_axes} proves that the same bases meet the angle and symmetry conditions. We can now hold the four angles fixed while arranging the outer blocks.

\subsection{Three layers at each end}
Completing the input block first would fix both axes of $E_R$. The output block would then have to accommodate two prescribed planes. Instead, we let the input block choose the plane on $q_3$ and the output block choose the plane on $q_2$.

To let the output block accommodate the plane chosen at the input, we can transfer a diagonal gate between the two blocks. Let $V=e^{i\nu Z_2Z_3}$. The phase of $V$ is $e^{i\nu}$ when $q_2$ and $q_3$ agree and $e^{-i\nu}$ when they differ. The gate $\mathcal C$ preserves both bit values. Hence $V\mathcal C V^\dagger=\mathcal C$. Replacing $B_j$ by $V^\dagger B_j$ and $A_j$ by $A_jV$ changes the outer blocks while preserving the target.

\begingroup
\begin{lemma}[Three layers at each end]\label{main:ends}
Take a decomposition satisfying Lemma~\ref{main:bases}. After absorbing the scalar branch phases into single-qubit gates on $q_1$, we can choose $V,E_R,E_L$ so that the axes satisfy the coplanarity conditions of Lemma~\ref{main:middle}. Removing $E_R$ from the adjusted input block and $E_L$ from the adjusted output block leaves blocks $\mathcal R,\mathcal L$ that fit into layers 1 to 3 and 6 to 8 of Fig.~\ref{fig:arch}, respectively.
\end{lemma}
\endgroup

Appendix~\ref{czapp:A2} gives the construction. First use output symmetry to choose $V$. Layers 1 and 2 then determine the axis $m_R$ on $q_3$. We choose a plane through $m_R$ and $Z$ and leave layer 3 open. The output block can now choose $E_L$ with its axis $m_L$ in this plane (Lemma~\ref{czapp:lem:d2boundary}). This fixes the axis $n_L$ on $q_2$ as well. Layers 6 and 7 put the four gates on $q_3$ in the form of Section~\ref{main:sectbases}, so the two couplings to $q_3$ in layer 8 supply the rotations $P$ and $Q$.

We can now finish the input block. We choose $n_R$ in a plane through $n_L$ and $Z$ and adjust the angle of $E_R$. The remaining $(1,2)$ and $(2,3)$ couplings share an axis on $q_2$ and fit together in layer 3. With both planes fixed, Lemma~\ref{main:middle} gives layers 4 and 5.

The first two layers use directions obtained by normalizing vectors. If a vector vanishes, we can vary one input branch slightly and take a limit. The parameter space~\eqref{eq:param_manifold} is compact and the circuit depends continuously on the parameters, so the limit gives an exact circuit for $U$ (Appendix~\ref{czapp:A2}).

\section{Deterministic compilation}
\label{sec:compiler}
To compute the gates, we need to find the bases in Lemma~\ref{main:bases} and handle a vanishing vector without taking a limit.

We round the input $R_0$ and keep the resulting matrix $\widehat R$ for the final error check. First we look for local bases in which $\widehat R$ nearly preserves each bit. If all three bits are preserved to the accuracy in Lemma~\ref{lem:diagonal}, the matrix is nearly diagonal. Its phases then give the gates directly.

Otherwise we choose a nearby unitary $U_*$ for which the required vectors are nonzero and the solutions for the bases are isolated. We find the gates using $U_*$ and check them against $\widehat R$, so the bound includes the effect of changing the target.

\subsection{Finding the two bases}
\label{sec:proxy}
\label{sec:univariate}
We need two bases on $q_1$ that give complementary angle pairs and output symmetry. Represent each by its $Z$ axis. The input direction $x$ ranges over the sphere. By Lemma~\ref{main:bases}, the output direction $y$ can stay in the $XZ$ plane.

We can test the angles directly from the matrix. For two complementary angles, the cosines of twice the angles are negatives of each other. Thus the four numbers $\cos(2\theta_k)$ must form two opposite pairs. For four real numbers this is equivalent to requiring that their sum and the sum of their cubes both vanish (Lemma~\ref{czapp:lem:balance}).

To compute these sums, assign signs $+1$ and $-1$ to the two input branches of $q_1$. In the chosen bases the sign operator is $Z\otimes I_4$. Write $\widetilde U_*$ for $U_*$ in these bases. Transform the sign operator to the output and take the upper left block, corresponding to $q_1=0$. This gives
\[
 H=\bigl[\widetilde U_*(Z\otimes I_4)\widetilde U_*^\dagger\bigr]_{00}
   = A_0(C^2-S^2)A_0^\dagger .
\]
Here $B_0$ and $B_1$ cancel against their respective inverses. The eigenvalues of $H$ are the four $\cos(2\theta_k)$, so the sums are $\operatorname{tr}H$ and $\operatorname{tr}(H^3)$. We can compute both without first computing a CSD.

For fixed $y$, the input sign operator $x_1X+x_2Y+x_3Z$ is linear in $x$, as is $H$. Our choice of $U_*$ makes $\operatorname{tr}H$ a nonzero linear function. Setting it to zero restricts $x$ to a plane. The second condition $\operatorname{tr}(H^3)=0$ gives a cubic in that plane.

The cubic is homogeneous, so its real solutions are lines through the origin. We specify each line by its slope, allowing infinity for a vertical line.

The same $x$ must satisfy output symmetry. The lower left block of the transformed sign operator is $K=A_1\operatorname{diag}(\sin 2\theta_k)A_0^\dagger$. For our choice of $U_*$, vanishing of both traces puts all four angles in $(0,\pi/2)$ (Lemma~\ref{czapp:lem:e1chart}). Thus $K^\dagger K$ is positive definite. Multiplying $K$ on the right by $(K^\dagger K)^{-1/2}$ cancels the four positive factors $\sin 2\theta_k$ and recovers $A_1A_0^\dagger$.

Write $T=A_1A_0^\dagger$. Proposition~\ref{czapp:prop:test} tests output symmetry by a single real equation $F(T)=0$. A scalar phase leaves $F$ unchanged and taking the adjoint reverses its sign~\eqref{czapp:eq:signF}. Reversing $x$ negates $T$, so we test each line once.

We track the product of the signs of $F$ over all real input lines. As the output axis turns, two real roots may merge and disappear. If $F\ne0$ where they meet, their signs agree just before they merge. Losing both leaves the product unchanged.

\begingroup
\begin{lemma}[Choosing an interval]\label{main:candidates}
For $U_*$ from Appendix~\ref{czapp:B1}, turn the output axis from $Z$ through $X$ to $-Z$. The sign products at the two ends are opposite. Suppose the cubic has distinct finite roots at two test positions and all real test values there are nonzero. If the products have opposite signs, some pair of bases between these positions satisfies both the angle conditions and output symmetry.
\end{lemma}
\par\endgroup

Reversing the output axis preserves the input lines and exchanges the two output branches. It replaces $T$ by $T^\dagger$ up to a phase, reversing each sign. There are one or three real lines at either end, so the product changes sign. Testing near the midpoint tells us which half to keep. Appendix~\ref{sec:cut} gives the test points and proves Lemma~\ref{main:candidates}.

Bisection gains about one bit per step. To take a larger step, we estimate where several nearby roots lie. Each solution gives a root of a polynomial in the output coordinate. At a sample point $t$ we can sum $1/(t-r)$ over its roots $r$ using just the cubic and the symmetry test (Appendix~\ref{sec:steps}). If $m$ roots are much closer to $r_0$ than $t$ is, their terms add up to about $m/(t-r_0)$. Two sample points let us estimate both $m$ and $r_0$.

We keep an interval around the estimate if the endpoint signs differ and the width falls by at least half. Otherwise we bisect. Once we isolate one solution we refine both directions by Newton's method, then construct the gates as in Section~\ref{sec:surjectivity}.

\subsection{Encoding the gates and checking the error}
\label{sec:czzd_spec}
\label{sec:cert_proof}
The gate parameters we have found may be irrational. We need a finite encoding that preserves unitarity exactly and lets us check the error with integers. We therefore arrange for the decoded matrix entries to have rational real and imaginary parts.

First consider the fixed gates. The $(1,2)$ coupling in layer 6 contains $1/\sqrt2$. Factoring out $R_Z(\pi/4)$ on $q_1$ leaves only $1,i,-i$ on the diagonal. This $Z$ rotation commutes with the next two coupling layers and encounters no other single-qubit gate on $q_1$. We can thus absorb it into the adjustable output gate before rounding.

\begin{figure}[!htbp]
  \centering
  \includegraphics[width=\linewidth]{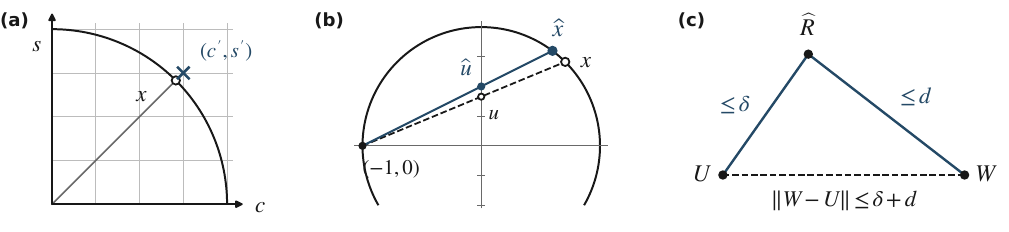}
  \caption{(a) Rounding both coordinates separately moves $x$ outside the circle in this example. (b) Both lines pass through $(-1,0)$. Changing the intercept from $u$ to $\widehat u$ gives a point $\widehat x$ on the circle. (c) The distances from the target $U$ to the saved input $\widehat R$ and from $\widehat R$ to the decoded circuit $W$ are bounded by $\delta$ and $d$, respectively.}
  \label{fig:pipeline}
\end{figure}

Consider a point $(c,s)=(\cos\theta,\sin\theta)$ on the unit circle. Rounding the two entries separately can violate $c^2+s^2=1$. If $c<0$, first reverse the point and record the sign. This ensures $1+c\ge1$. Draw a line from $(-1,0)$ to $(c,s)$ as in Fig.~\ref{fig:pipeline}. Round only its intercept $u=s/(1+c)$ on the vertical axis. With this intercept replaced by a rational $\widehat u$, the other intersection of the line with the circle is
\[
 (\widehat c,\widehat s)=
 \left(\frac{1-\widehat u^2}{1+\widehat u^2},
       \frac{2\widehat u}{1+\widehat u^2}\right).
\]
For instance, $\widehat u=1/2$ gives $(3/5,4/5)$. Both entries are rational and their squares still sum to one. The same projection records a point on $S^r$ using $r$ coordinates. Each gate in Section~\ref{sec:arch} is linear in its own sphere coordinates, so reversing their signs multiplies that gate by $-1$. Combining the signs of all gates leaves $4\times3+13\times2+25=63$ coordinates and a single sign for Fig.~\ref{fig:arch}.

To verify the result, reconstruct $W$ from the encoding. The bound $\delta$ on the distance from $\widehat R$ to $U$ includes both the input error and the rounding of $R_0$. Compute $\|W-\widehat R\|_F^2$ by summing the squared moduli of the entries. Round its square root upwards to obtain $d$. Clearing denominators reduces this step to comparing integer squares. The Frobenius norm bounds the operator norm from above, so
\begin{equation}
  \|W-U\|\le\|W-\widehat R\|+\|\widehat R-U\|\le d+\delta=b.
  \label{eq:total_budget}
\end{equation}
This comparison accounts for both the approximation of the target and the rounding of the gates. Appendix~\ref{czapp:B3} shows that at sufficient precision the decoded circuit passes the error check with $b<2^{-p}\le\varepsilon$.

\begin{algorithm}[H]
\SetAlgoLined

\caption{Deterministic compilation of a three-qubit unitary}\label{czapp:alg:compiler}
\KwIn{Precision $p$ and a rational approximation $R_0$ as in Theorem~\ref{thm:compiler}}
\KwOut{Encoded gate parameters, the decoded circuit $W$ and a bound $b$ with $\|W-U\|\le b<2^{-p}$}
Round $R_0$ to $\widehat R$. Save $\widehat R$ and its error bound $\delta$ for verification\;

Test how well $\widehat R$ preserves each bit in local bases (Lemma~\ref{lem:diagonal})\;
\eIf{all three tests pass}{
  Construct the layers from these bases and the diagonal phases\;
}{
  Choose $U_*$ as in Appendix~\ref{czapp:B1}. Start with the arc from $Z$ through $X$ to $-Z$\;
  Compute the sign product at $Z$. It has the opposite sign at $-Z$ (Lemma~\ref{main:candidates})\;
  \While{no solution has been isolated}{
    Try a shorter interval using derivatives. Accept it if the signs at its ends differ and the width falls by at least half\;
    Otherwise test near the midpoint and keep the part with opposite signs\;
    Test whether the map in Eq.~\eqref{eq:box} maps a rectangle of directions strictly inside itself and contracts distances\;
  }
  Refine by Newton steps. Resume bisection if too few bits are gained\;
  Compute the CSD of $U_*$ in these bases, separate the branch phases and choose $V$\;
  Construct layers 1 and 2 and choose the plane on $q_3$\;
  Choose $m_L$ in this plane, construct layers 6 to 8 and fix the plane on $q_2$\;
  Complete layer 3 and construct layers 4 and 5 by Lemma~\ref{main:middle}\;
}
Absorb the $Z$ rotation from layer 6 into the output gate. Round the 63 coordinates, encode them with the sign and decode the result to obtain $W$\;
Compute the distance bound $d$ from $W$ and $\widehat R$. Set $b=d+\delta$\;
Repeat at higher precision until $b$ falls below the acceptance threshold in Eq.~\eqref{eq:accept}\;
\end{algorithm}

Only the first step of Algorithm~\ref{czapp:alg:compiler} reads the full $L$-bit input. Each rounded coordinate uses $O(p)$ bits. At each test point we solve a cubic and evaluate the symmetry test on at most three real roots. For the larger steps we also evaluate derivatives at any nonreal roots. Appendix~\ref{czapp:B3} shows that the number of such evaluations grows at most as a power of $\log(p+2)$ and that $O(p)$ working bits suffice. With fast integer arithmetic the search, gate construction and final check together cost $\widetilde O(p)$ bit operations. Reading and rounding the input brings the total to $\widetilde O(L+p)$, or $\widetilde O(p)$ when $L=O(p)$. Each coordinate takes $p+O(1)$ bits. Including the precision and sign gives $63p+O(\log(p+1))$ bits.

\section[Recursive synthesis on n qubits]{Recursive synthesis on $n$ qubits}
\label{sec:multiqubit}
We split an $n$-qubit gate into smaller gates until each acts on three qubits. A parallel $ZZ$ layer on one triple counts as one call. Two disjoint triples can use two calls in one step. We illustrate the count for four qubits.

The Block-ZXZ decomposition~\cite{Krol2024} splits a four-qubit gate into three blocks controlled by the same qubit $t$, separated by Hadamard gates on $t$. In one block, $t$ selects a three-qubit gate $C_0$ or $C_1$. To share the gates between the two branches, diagonalize $C_0C_1^\dagger$. In this basis the branches differ only by phases. We can split each phase difference equally between them, so the same three-qubit gates surround a $Z$ rotation on $t$. The other three qubits select one of eight angles. We call this a multiplexed rotation~\cite{Bergholm2005}.

First split the outer blocks. On each side the inner three-qubit gate commutes with the Hadamard on $t$, so it can join the middle block. Splitting that block leaves four three-qubit gates and three multiplexed rotations in all. The four three-qubit gates take $4\times8=32$ calls~with~CZZD.

To see how to apply one of eight angles, write $A,B,C$ for the signs of the three control bits, with 0 giving $+1$ and 1 giving $-1$. Any table of eight angles can be written as a sum of eight terms with signs $1,A,B,C,AB,AC,BC,ABC$. For example, $AC$ adds its angle when the first and third bits agree and subtracts it when they differ.

A controlled flip of $t$ changes the sign of a subsequent $Z$ rotation because $XZX=-Z$. Starting at $1$, we switch to $C$, then $ABC$, then $AB$ and back to $1$. Each switch uses at most two controls and takes one call. Single-qubit rotations supply the four signs we visit. At $1$, the first two controls supply $A$ and $B$ in one call. At $ABC$, they supply $BC$ and $AC$ in another. The total is six calls (Lemma~\ref{lem:mux_cost}).

We can save one call in each outer multiplexed rotation. Run the two sequences in opposite directions so that the flips to be undone lie next to the Hadamard gates. Moving a controlled flip through a Hadamard on $t$ turns it into a controlled $Z$. We therefore need only change signs in the $t=1$ branch before decomposing the middle block. The three rotations cost $5+6+5=16$ calls and the whole circuit costs $32+16=48$.

For $n$ qubits, repeat the split on each of the four smaller gates. Call the last switch back to $1$ a return. We omit two returns at splits on four to six qubits. At larger splits we keep them to use the middle rotation from the CSD directly, saving one matrix diagonalization. Let $c_b$ count the calls for a rotation with $b$ controls, including its return. Before correcting the overall phase, the count $T_n$ satisfies
\begin{equation}
   T_3=8,\qquad T_{b+1}=4T_b+3c_b-s_b\qquad (b\ge3).
  \label{eq:Ln_recurrence}
\end{equation}

Here $s_b=2$ for $3\le b\le5$ and $s_b=0$ otherwise. For $n\le8$ we choose the phases of the four smaller gates to cancel at each split, giving $L_n=T_n$. For $n\ge9$ we collect the phases of the three-qubit gates and restore the overall phase once. Appendix~\ref{czapp:C2} proves the bound on $L_n$ and shows that the leading cost of the matrix decompositions at fixed precision matches that of QSD. Table~\ref{tab:multiqubit_table} compares the counts with standard Gray-code synthesis~\cite{Mottonen2004,Shende2006}.

\section{Execution time and fidelity}
\label{sec:hardware}
\label{sec:noisy_criterion}
A parallel layer can take longer and introduce more error than a single serial gate. We derive sufficient conditions on its duration and error rate for the eight-layer circuit to have a shorter worst-case execution time and a higher worst-case state fidelity than a given serial compiler.

To bound the worst-case execution time of the serial compiler from below, it suffices to find one target for which it uses at least $m$ two-qubit gates. On three qubits any two pairs share a qubit. If each of the selected gates takes at least $t_C$, they alone take at least $m t_C$.

For every target, CZZD reserves eight parallel layers of duration at most $t_A$ each and nine single-qubit layers of duration at most $t_K$ each. Its worst-case execution time is therefore~shorter~if
\begin{equation}
  8 t_A + 9 t_K < m t_C.
  \label{eq:time_dom}
\end{equation}

For a pure input, state fidelity is the probability that the noisy output passes a projection onto the ideal output. Let $F_-$ be the infimum of this probability over all targets and all pure inputs for CZZD. For the serial circuit on the chosen target, let $\bar F_m$ be the average over uniformly distributed pure inputs. This average is an upper bound on the worst serial fidelity. Thus $F_->\bar F_m$ guarantees higher worst-case fidelity for CZZD.

To compare a layer acting on three qubits with a gate acting on two, we measure both errors on the full register. We use average gate infidelity, one minus the state fidelity averaged over pure inputs. Let $r_A$ bound this error for each parallel layer. If each selected serial gate has infidelity $r_C$ on its pair, its infidelity is $\bar r_C=10r_C/9$ on the register when the idle qubit is ideal. Let $F_A=1-r_A$ and $F_C=1-\bar r_C$. For $r_C>0$, define the layer-to-gate error ratio
\begin{equation}
  \kappa = \frac{r_A}{\bar{r}_C} = \frac{1 - F_A}{1 - F_C}.
  \label{eq:kappa_ratio}
\end{equation}

We consider two noise models. In each, errors at successive operations are independent and the remaining serial operations preserve the maximally mixed state. With depolarization, the state is replaced by the maximally mixed state with some probability. We track the weight of the noiseless output after eight layers. With Pauli noise, a random Pauli operator acts after each operation. Errors on different qubits in the same layer may be correlated. Counting only runs with no Pauli error gives a lower bound on fidelity. The probability of a Pauli error in each parallel layer is at most $9r_A/8$.

Consider small positive $\bar r_C$ at fixed $m$ and $\kappa$. Assume that single-qubit infidelities and the squared operator norm of the compilation error vanish faster than $\bar r_C$. To first order, the upper bound on serial fidelity falls by $m\bar r_C$. The CZZD lower bound falls by $8r_A$ under depolarization. Counting only error-free runs under Pauli noise gives a first-order decrease of $8\times(9r_A/8)=9r_A$. Thus for sufficiently small errors we have $F_->\bar F_m$ if $\kappa<m/8$ under depolarization or $\kappa<m/9$ under Pauli noise. For 19 serial gates, both conditions allow each parallel layer twice the error of a serial gate.

Figure~\ref{fig:hardware}(a) uses the full bounds from Appendix~\ref{czapp:C1}. It assumes exact compilation ($h=1$) and includes errors per single-qubit layer for depolarization ($r_K$) or per single-qubit gate for Pauli noise ($r_1$). The $m=19$ curve compares against a Block-ZXZ circuit with 19 CNOTs. The $m=14$ curve uses the worst-case lower bound for exact ancilla-free CZ synthesis (Proposition~\ref{prop:serial_zz}). At the given $\bar r_C$, an $r_A$ strictly below that curve guarantees $F_->\bar F_m$. Panels (b) and (c) show the medians across targets of the simulated average gate fidelity and infidelity, respectively.

\section{Experiments}
\label{sec:experiments}
We first measure compilation time and check the error of each circuit. We compare circuit fidelities under trapped-ion and neutral-atom noise for 100 random targets and five operations specified by gates or Hamiltonians. Finally, we test four-qubit synthesis and measure how replacing three-qubit blocks changes interaction counts and circuit~depth.

\subsection{Compilation accuracy and time}
\label{sec:exp_compiler}
We timed Algorithm~\ref{czapp:alg:compiler} from the rational input to the verified circuit. We tested three uniformly random (Haar) targets at 27 precisions each and a target with repeated eigenvalues at six precisions. All 87 decoded matrices were exactly unitary with determinant one. Every verified error bound was below \(5.34\%\) of the tolerance \(2^{-p}\).

\begin{figure}[!htbp]
  \centering
  \includegraphics[width=\textwidth]{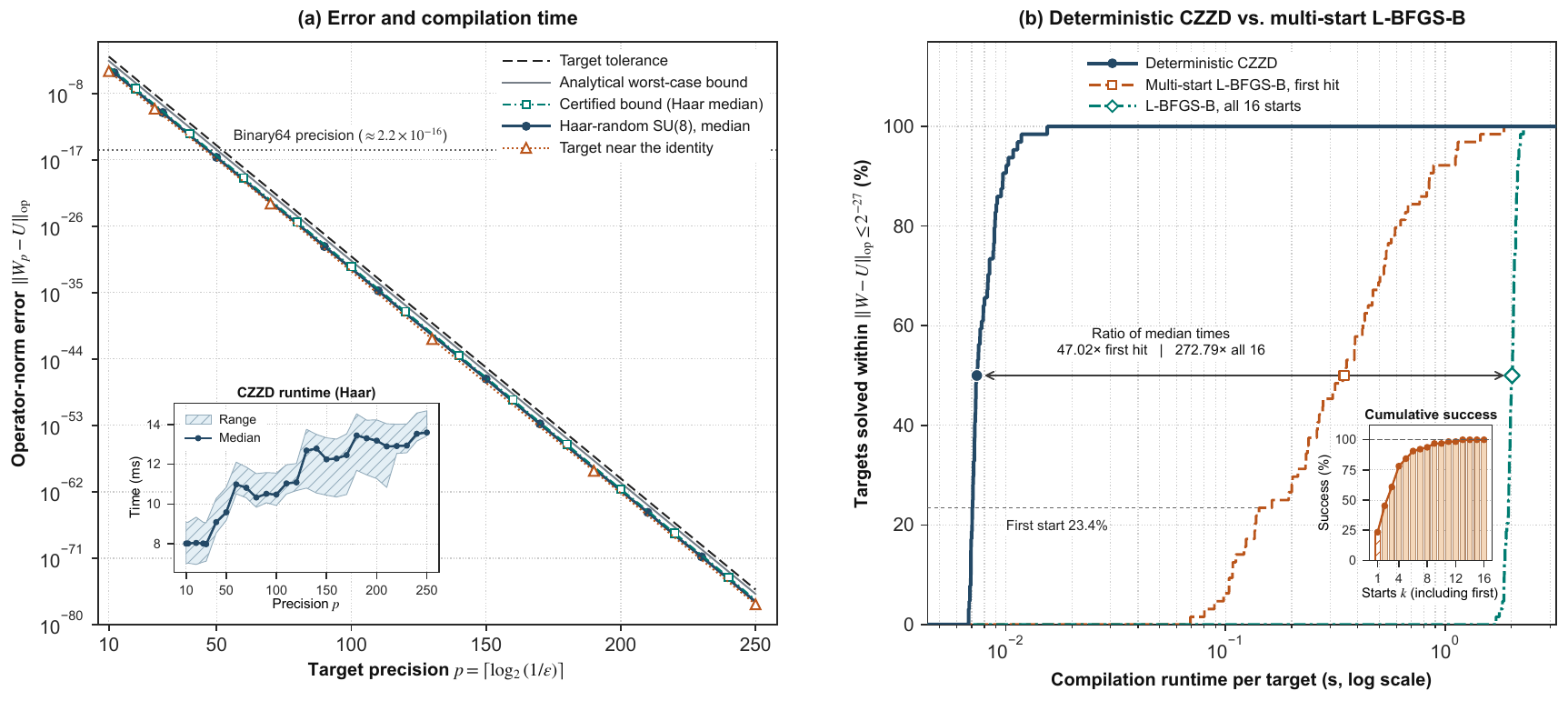}%
\caption{(a) The tolerance $2^{-p}$, analytical bound $0.263\,2^{-p}$, median integer certificate $b_p$ and median operator error for three fixed Haar targets, and the error for a target near the identity with repeated eigenvalues. The inset shows median compilation time and range for the Haar targets. (b) Empirical completion times at $p=27$ on 64 matched targets. The inset gives cumulative success by number of starts, including the first. The ratios compare median times with the CZZD median.}
  \label{fig:compiler_bench}
\end{figure}

At \(p=250\), the median operator norm error for the three Haar targets was \(1.17\times10^{-77}\) and the median compilation time was \(13.60\) ms (Fig.~\ref{fig:compiler_bench}(a)).

At \(p=27\), we compared CZZD with \texttt{L-BFGS-B}~\cite{Byrd1995} on the same 64 Haar targets using the circuit in Fig.~\ref{fig:arch}. Both methods met the tolerance on all 64 targets. The median time for CZZD was \(7.39\) ms per target, including encoding and verification. For \texttt{L-BFGS-B}, the median time through the first successful start was \(347.29\) ms, about 47 times as long. The corresponding 95th percentiles were \(10.74\) ms and \(1.12\) s (Fig.~\ref{fig:compiler_bench}(b)).

\subsection[Fidelity under trapped-ion and neutral-atom noise]{Fidelity under trapped-ion and neutral-atom noise}
\label{sec:exp_noisy}
We compiled each of 100 Haar targets with CZZD, Block-ZXZ and optimized QSD. We calibrated the trapped-ion and neutral-atom models to the same average infidelity \(p_2\) for an isolated two-qubit rotation through \(\pi/4\). Initially, single-qubit gates were ideal and only participating qubits were driven. Averaging state fidelity over pure inputs gives the average gate fidelity \(F_{\rm av}\).

\begin{figure}[!htbp]
  \centering
  \includegraphics[width=\textwidth]{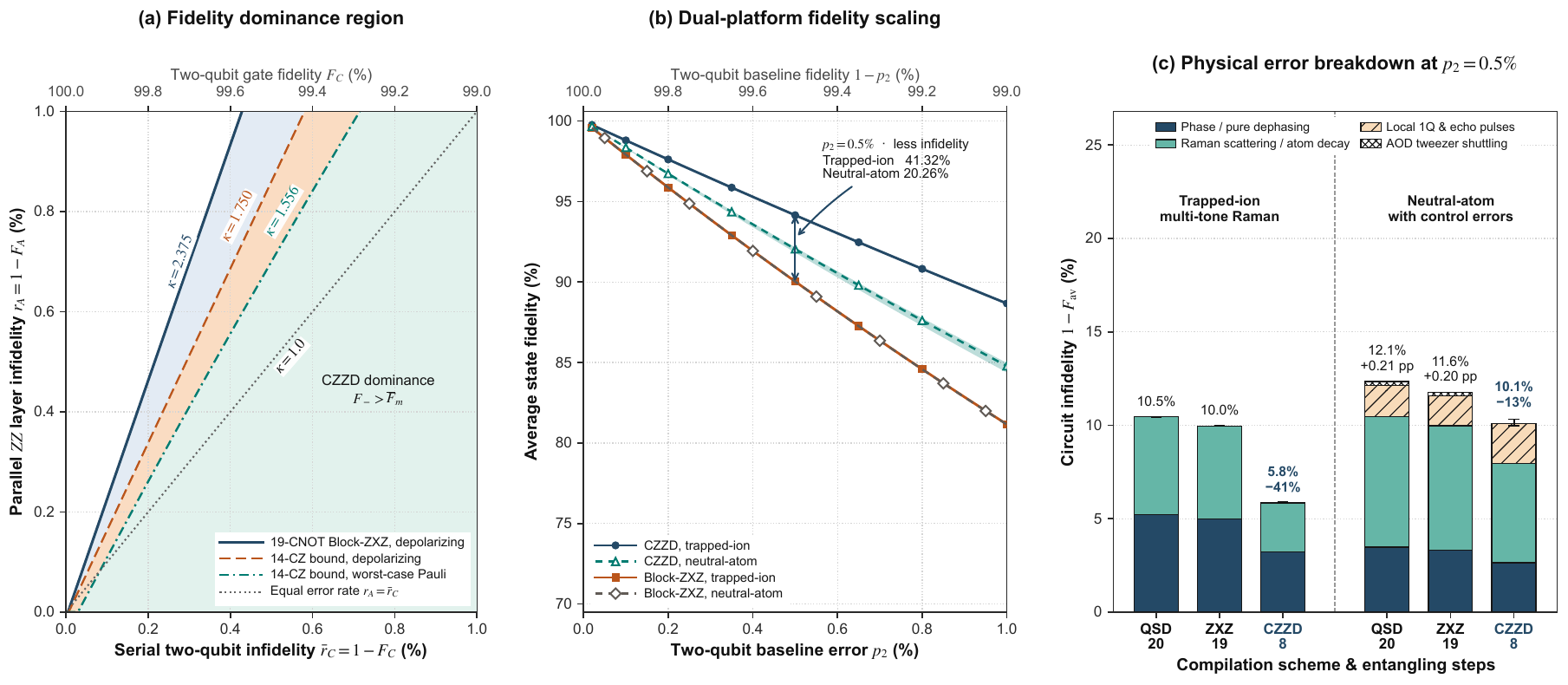}
\caption{(a) Sufficient thresholds for 19 CNOTs and the 14-CZ lower bound, with $h=1$ and $r_K=r_1=10^{-4}$ in Eq.~\eqref{czapp:eq:gthresholds}. Negative thresholds are shown at zero. When entangling gate errors are small and single-qubit errors are negligible, the thresholds for \(\kappa\) approach the values marked on the curves. (b) Median $F_{\rm av}$ over 100 targets. (c) Median infidelity at $p_2=0.5\%$. The dark blue and teal segments add up to the infidelity for the noise model in (b). Diagonal hatching adds local control errors. Cross-hatching adds transport errors. Bar labels, reductions relative to Block-ZXZ and paired 95\% intervals exclude transport. The extra cost of transport is given in percentage points.}
  \label{fig:hardware}
\end{figure}

CZZD gave higher average fidelity than both serial circuits for all 100 random targets in both models at all 22 rates from \(0.02\%\) to \(1.00\%\). At \(p_2=0.5\%\), it reduced the median of \(1-F_{\rm av}\) relative to Block-ZXZ by \(41.32\%\) for ions and \(20.26\%\) for atoms (Fig.~\ref{fig:hardware}(b)).

For each of the 100 targets we also computed a numerical lower bound on the minimum state fidelity of CZZD over pure inputs. At $p_2=0.5\%$ this bound exceeded the average fidelity of Block-ZXZ for the same target in 100 of 100 cases for ions and 84 of 100 for atoms (Appendix~\ref{czapp:C3}).

Each atom accumulates noise while driven. CZZD cut the median echo duration from \(19.00\) to \(9.97\) reference periods. Parallel layers often drive three atoms at once, so the median time summed over atoms fell from \(38.00\) to \(29.92\) atom-periods (about \(21\%\)). Including single-qubit errors at \(p_2=0.5\%\), CZZD reduced median infidelity by \(12.91\%\) when serial gates drove one pair (Fig.~\ref{fig:hardware}(c)) and \(41.58\%\) when they drove all three atoms. In the latter case the echo cancelled unwanted couplings while the third atom still accumulated noise (Table~\ref{tab:exposure}).

We also tested five operations with known circuit structure. We set the angles in Fig.~\ref{fig:arch} directly for the Fourier transform, one Trotter step on a three-spin Heisenberg chain, Toffoli and Fredkin. The Trotter step applies the two interactions in turn. For simultaneous evolution we used Algorithm~\ref{czapp:alg:compiler} with the middle spin as $q_1$.

For each operation, Qiskit received the corresponding gates or Hamiltonian. With ideal single-qubit gates and idle qubits at \(p_2=0.5\%\), CZZD increased \(F_{\rm av}\) over Qiskit by \(0.568\) to \(4.852\) percentage points (Table~\ref{tab:noisy_benchmark}). Proposition~\ref{prop:five_fidelity} extends this advantage to the entire range \(0.02\%\le p_2\le1\%\) for any ordering of the same number of serial CNOTs, with arbitrary single-qubit gates.

\subsection[Applications to larger circuits]{Applications to larger circuits}
\label{sec:exp_multiqubit}
\label{sec:exp_pass}
In the four-qubit recursion of Section~\ref{sec:multiqubit}, the four three-qubit gates take 32 calls. The rotations between them take 24 more with Gray code and 16 with parallel couplings, giving totals of 56 and 48. For both designs we tried all three choices of \(q_1\) in each of the two middle gates. We chose the circuit that minimized the total time the atoms spent under drive and used it in both noise models.

Of the five designs in Table~\ref{czapp:tab:su16}, the 48-call circuit gave the highest \(F_{\rm av}\) on all 12 four-qubit Haar targets in both models at \(p_2=0.08\%\) and \(0.5\%\). At \(0.5\%\), it reduced median infidelity relative to the 95-gate Block-ZXZ circuit by \(27.92\%\) for ions and \(14.93\%\) for atoms. We then compared 48 and 56 calls on 256 independent Haar targets under neutral-atom noise. The 48-call circuit gave higher fidelity on every target at both rates. At \(0.5\%\), median \(F_{\rm av}\) rose from \(61.943\%\) to \(64.202\%\).

To recompile part of an existing circuit, one can compute the unitary of that block and synthesize a new circuit for it~\cite{Cheng2025EPOC}. For the six schedules in Table~\ref{tab:pass_benchmark} we reserve eight calls for each three-qubit block that originally used at least eight entangling steps. With the input precision in Appendix~\ref{czapp:C4} and all block phases retained, the replacements change the full unitary by less than \(2.45\times10^{-9}\) in operator norm.

\begin{table}[!htbp]
\centering\small
\caption{Each entry gives the number of entangling operations followed by the depth in time steps. Disjoint operations can run in parallel. The CZZD count includes all eight slots per replacement.}
\label{tab:pass_benchmark}
\setlength{\tabcolsep}{7pt}
\begin{tabular}{@{}lrrrr@{}}
\toprule
Circuit & Qubits & Qiskit & BQSKit & CZZD \\
\midrule
Grover search & 6 & 127/94 & 86/65 & 64/48 \\
Phase estimation & 7 & 92/82 & 56/48 & 56/50 \\
Fredkin routing & 7 & 140/106 & 101/77 & 80/64 \\
Ripple-carry adder & 8 & 96/76 & 64/47 & 65/52 \\
Triangular-lattice spin simulation & 9 & 222/74 & 149/51 & 96/32 \\
Quantum volume & 15 & 285/57 & 210/42 & 120/24 \\
\bottomrule
\end{tabular}
\end{table}

Across the six circuits, Qiskit at optimization level 3 and BQSKit~\cite{Younis2021,Smith2023} used 962 and 666 two-qubit gates, respectively. The CZZD schedules use 481 entangling operations, counting each parallel $ZZ$ layer or retained two-qubit gate once. All six schedules used fewer operations and fewer time steps than Qiskit, and four of the six improved on BQSKit in both measures. In the 15-qubit quantum volume circuit, 120 calls took~24~steps.

\section{Conclusion}
\label{sec:conclusion}

With independent control of the three pairwise $ZZ$
couplings, CZZD realizes every $U\in\mathrm{SU}(8)$
exactly in eight parallel coupling steps without ancillas. Applying the $ZZ$ rotations one at a time requires at least 11 steps in the worst case, even with freely adjustable angles.
We move one two-qubit rotation from each outer
block into the two middle layers.
By choosing the rotation axes on each of $q_2$ and $q_3$
to be coplanar with $Z$, we can perform both rotations
alongside the controlled rotation on $q_1$.
This leaves three layers at each end.

The fixed circuit uses 63 real parameters, the minimum
for a smooth parametrization of $\mathrm{SU}(8)$.
Given a sufficiently accurate $O(p)$-bit input, the
deterministic compiler achieves an operator-norm error
below $2^{-p}$ in $\widetilde O(p)$ bit operations
without numerical optimization.
The parameter encoding is asymptotically optimal.

For four qubits, the four three-qubit gates take 32 calls and the rotations between them take 16. Repeating the split gives the bound $4^{n-1}-2^n$ for $n\ge3$.

Counting interaction time alone, eight layers finish sooner than 19 serial CNOTs if each layer takes less than $19/8$ times the duration of one CNOT. In the small-error regime of Section~\ref{sec:hardware}, CZZD also gives higher worst-case fidelity when each layer incurs twice the error of one CNOT, with both errors measured on the full register.

\section*{Acknowledgements}
We acknowledge ChatGPT for assistance in refining proof ideas, writing the Lean code and polishing the language. The authors are solely responsible for the proofs and the results.

\section*{Data availability}
The compiler, code for the experiments and the Lean formalization of the
mathematical proofs can be found at:  \url{https://github.com/banishedKnight1999/CZZD}.

\begingroup
\linespread{1.00}\selectfont

\endgroup

\par\medskip
\clearpage
\pdfbookmark[1]{Appendix contents}{appendixcontents}
\begingroup
\parindent=0pt
\parskip=0pt
\linespread{1.04}\selectfont
{\LARGE\bfseries Appendix contents\par}
\vspace{.85em}
\newcommand{\AppLine}[3]{%
  \par\noindent\hspace*{#1}\makebox[#2][l]{\ref{#3}}%
  \nameref{#3}\nobreak\hspace{.6em}%
  {\normalfont\footnotesize\leaders\hbox to .62em{\hss.\hss}\hfill}%
  \nobreak\makebox[2.15em][r]{\pageref{#3}}\par}
\newcommand{\AppPart}[1]{\addvspace{.84em}{\large\bfseries\AppLine{0pt}{2em}{#1}}\nobreak\smallskip}
\newcommand{\AppSub}[1]{\addvspace{.32em}{\normalsize\AppLine{1.65em}{2.95em}{#1}}}
\newcommand{\AppDetail}[1]{\addvspace{.19em}{\small\AppLine{4.5em}{3.8em}{#1}}}
\AppPart{app:pre}
\AppSub{app:axes}
\AppSub{app:csd}
\AppSub{app:readout}
\AppPart{czapp:A}
\AppSub{czapp:A1}
\AppDetail{czapp:sec:sectors}
\AppDetail{czapp:sec:whyF}
\AppSub{czapp:A2}
\AppDetail{czapp:sec:magic}
\AppDetail{czapp:sec:d1center}
\AppDetail{czapp:sec:d1two}
\AppPart{czapp:B}
\AppSub{czapp:B1}

\AppDetail{sec:diagtest}
\AppDetail{sec:proxc}
\AppSub{czapp:B2}
\AppDetail{czapp:sec:e1balanced}
\AppDetail{sec:cut}
\AppDetail{czapp:sec:e2multiplicity}
\AppDetail{sec:steps}
\AppDetail{sec:getgates}
\AppSub{czapp:B3}
\AppDetail{czapp:sec:fencode}
\AppDetail{czapp:sec:fcomplexity}
\AppPart{czapp:C}
\AppSub{czapp:C1}
\AppSub{czapp:C2}
\AppSub{czapp:C3}
\AppSub{czapp:C4}
\endgroup
\clearpage

\appendix
\setcounter{secnumdepth}{3}
\makeatletter
\@addtoreset{figure}{section}
\@addtoreset{table}{section}
\makeatother
\renewcommand{\thefigure}{\Alph{section}.\arabic{figure}}
\providecommand{\theHfigure}{}
\renewcommand{\theHfigure}{czapp.\Alph{section}.\arabic{figure}}
\renewcommand{\thetable}{\Alph{section}.\arabic{table}}
\providecommand{\theHtable}{}
\renewcommand{\theHtable}{czapp.\Alph{section}.\arabic{table}}
\allowdisplaybreaks[1]

\section{Preliminaries}\label{app:pre}
The construction in Section~\ref{sec:surjectivity} requires bases in which the four angles add to \(\pi/2\) in pairs and the two output gates satisfy the symmetry condition. We show how to test these requirements using just two blocks of the target matrix, without computing all the gates in the decomposition.

\subsection{Single-qubit rotations and bases}\label{app:axes}

A measurement axis specifies a pair of orthogonal single-qubit states up to phase. Write \((\sigma_1,\sigma_2,\sigma_3)=(X,Y,Z)\) and \([x]=\sum_{j=1}^3 x_j\sigma_j\) for \(x\in\mathbb R^3\). From \(X^2=Y^2=Z^2=I\) and \(XY=iZ\) and its cyclic permutations, we obtain
\begin{equation}\label{czapp:eq:pauli}
 [x][y]=(x\cdot y)I+i[x\times y].
\end{equation}

If \(x\) is a unit vector, then \([x]^2=I\) and \(\operatorname{tr}[x]=0\). Its eigenvalues are \(+1,-1\), with projectors \(P_\pm(x)=(I\pm[x])/2\). Take the corresponding normalized eigenvectors in this order as the columns of \(S_x\), choosing their phases so that \(\det S_x=1\). Then
\[
 S_xZS_x^\dagger=[x],\qquad
 S_x|0\rangle\langle0|S_x^\dagger=P_+(x).
\]
We call \(S_x\) a frame for \(x\). For a fixed axis, the two columns can still be multiplied by \(e^{i\phi}\) and \(e^{-i\phi}\), respectively. This replaces \(S_x\) by \(S_xe^{i\phi Z}\).

The same change of basis takes a rotation about \(Z\) to a rotation about \(x\). For any \(P=P^\dagger\) with \(P^2=I\), write \(R_P(t)=e^{itP}=\cos t\,I+i\sin t\,P\). Then
\[
 S_xR_Z(t)S_x^\dagger=R_{[x]}(t),\qquad
 (S_x\otimes S_y)e^{itZ\otimes Z}(S_x\otimes S_y)^\dagger
       =e^{it[x]\otimes[y]}.
\]
Within a layer, both couplings incident on a qubit undergo the same change of basis and therefore share an axis on that qubit.

This also gives a parameter count when all three pairs share one angle per layer. Move the single-qubit gates to the end of the circuit, conjugating each layer they cross. Each of its three axes contributes two parameters. Together with the common angle this gives at most \(3\times2+1=7\) parameters per layer. Including the three final single-qubit gates, seven layers have at most \(7\times7+9=58\) parameters. The map to \(\mathrm{SU}(8)\) is smooth and the group has dimension 63. By the theorem of Sard its image has measure zero, so seven such layers cannot realize every target.

\subsection{The cosine--sine decomposition}\label{app:csd}

Order the computational basis as \(000,001,\ldots,111\) and let \(\mathcal H=\mathbb C^2\otimes\mathbb C^2\) be the space of the last two qubits. On the first qubit take the columns of \(S_x\) and \(S_y\) as the input and output bases. In these bases \(U\) takes the form
\begin{equation}\label{czapp:eq:rotated}
 \widetilde U=(S_y^\dagger\otimes I_4)U(S_x\otimes I_4)
   =\begin{pmatrix}T_{00}&T_{01}\\ T_{10}&T_{11}\end{pmatrix}.
\end{equation}

The block \(T_{ij}\) maps input branch \(j\) to the component in output branch \(i\). For instance, on input \(|0\rangle|\psi\rangle\) the two output components are \(T_{00}|\psi\rangle\) and \(T_{10}|\psi\rangle\). Unitarity gives
\[
 T_{00}^\dagger T_{00}+T_{10}^\dagger T_{10}=I_4 .
\]
Both matrices on the left are positive semidefinite. Each is the identity minus the other, so they share an eigenbasis and their corresponding eigenvalues sum to one. We can therefore write the eigenvalues as \(\cos^2\theta_j\) and \(\sin^2\theta_j\). The cosine--sine decomposition shows that the same angles also describe the other input branch.

\begingroup
\begin{fact}[Cosine--sine decomposition~\cite{Shende2006}]\label{czapp:prop:csd}
For every \(\widetilde U\in\mathrm{SU}(8)\), there exist \(A_0,A_1,B_0,B_1\in\mathrm{U}(4)\) and \(\Theta=\operatorname{diag}(\theta_1,\ldots,\theta_4)\) with \(0\le\theta_1\le\cdots\le\theta_4\le\pi/2\) such that
\begin{equation}\label{czapp:eq:csd}
 \widetilde U=\operatorname{diag}(A_0,A_1)\,
 \mathcal C\,\operatorname{diag}(B_0,B_1),\qquad
 \mathcal C=\begin{pmatrix}\cos\Theta&-\sin\Theta\\ \sin\Theta&\cos\Theta\end{pmatrix}
            =e^{-iY\otimes\Theta}.
\end{equation}
\end{fact}
\endgroup

The gates \(A_j,B_j\) act on \(\mathcal H\). Products act from right to left, and we keep all scalar phases. With our rotation convention, \(\mathcal C\) applies \(R_Y(-\theta_j)\) to the first qubit when the last two qubits occupy the \(j\)th computational basis state.

\subsection{Recovering the angles and the relative output matrix}\label{app:readout}

Write \(M^T,\bar M,M^\dagger\) for the transpose, entrywise conjugate and adjoint of \(M\). The relative matrix \(X_L=A_1A_0^\dagger\) takes \(A_0|\psi\rangle\) to \(A_1|\psi\rangle\) for every \(|\psi\rangle\). To find \(X_L\) and the four angles, we can eliminate the two input gates. Since \(\operatorname{diag}(B_0,B_1)\) commutes with \(Z\otimes I_4\), these gates cancel in the product
\[
 O=\widetilde U(Z\otimes I_4)\widetilde U^\dagger
    =\begin{pmatrix}H&K^\dagger\\ K&J\end{pmatrix}.
\]
We can compute all three blocks from the first block column of Eq.~\eqref{czapp:eq:rotated}.

\begingroup
\begin{proposition}[Angles and relative output matrix]\label{app:prop:blocks}
For any decomposition in Eq.~\eqref{czapp:eq:csd},
\begin{equation}\label{czapp:eq:blocks}
 \begin{aligned}
 H&=2T_{00}T_{00}^\dagger-I_4=A_0\cos(2\Theta)A_0^\dagger,\qquad
 K=2T_{10}T_{00}^\dagger=A_1\sin(2\Theta)A_0^\dagger,\\
 J&=2T_{10}T_{10}^\dagger-I_4=-A_1\cos(2\Theta)A_1^\dagger.
 \end{aligned}
\end{equation}
The eigenvalues of \(H\) in nonincreasing order are \(\cos(2\theta_j)\). If all four angles lie in \((0,\pi/2)\), then
\begin{equation}\label{app:eq:relative}
 X_L=K(I_4-H^2)^{-1/2}.
\end{equation}
\end{proposition}

\begin{proof}
Substituting \(Z=2|0\rangle\langle0|-I\) gives
\[
 O=2\begin{pmatrix}T_{00}\\T_{10}\end{pmatrix}
        \begin{pmatrix}T_{00}^\dagger&T_{10}^\dagger\end{pmatrix}-I_8 .
\]
This proves the first equality in each row of Eq.~\eqref{czapp:eq:blocks}. Substituting \(T_{00}=A_0\cos\Theta\,B_0\) and \(T_{10}=A_1\sin\Theta\,B_0\) cancels \(B_0B_0^\dagger\). The double-angle identities give the second equality.

Since \(\sin(2\theta_j)\ge 0\), the positive semidefinite square root of \(I_4-H^2\) is \(A_0\sin(2\Theta)A_0^\dagger\). Hence \(K=X_L\sqrt{I_4-H^2}\). If all four angles lie in the open interval, this square root is invertible and Eq.~\eqref{app:eq:relative} follows.
\end{proof}
\endgroup

We now let the two axes vary. Using \(S_xZS_x^\dagger=[x]\) and taking the component along state \(0\) of the output basis gives
\begin{equation}\label{czapp:eq:partial}
 H=\operatorname{tr}_1\!\left[(P_+(y)\otimes I_4)U([x]\otimes I_4)U^\dagger\right].
\end{equation}
Here \(\operatorname{tr}_1\) is the partial trace over the first qubit. For fixed \(y\), the block \(H\) is linear in \(x\) and independent of the phases of the two frames. This allows us to work directly with the traces of \(H\) and \(H^3\) in Section~\ref{sec:proxy}. Even if an angle is \(0\) or \(\pi/2\), \(H\) still determines all four angles. Lemma~\ref{czapp:lem:fiber} describes all the relative matrices \(X_L\) compatible with \(H,K,J\) in this case.

\section{Proof of exact synthesis in eight layers}\label{czapp:A}

To prove Theorem~\ref{thm:surjectivity}, we first choose the input and output bases of the first qubit. We then extract one rotation from each end and combine them with the middle two layers. Finally we check the gates against Fig.~\ref{fig:arch}.

\subsection{Choosing the input and output bases}\label{czapp:A1}

Proposition~\ref{app:prop:blocks} gives the blocks \(H,K,J\) for any pair of bases. We now show that every \(U\) admits bases and a decomposition satisfying the angle and output conditions simultaneously.

\subsubsection{Conditions on the angles and output gates}\label{czapp:sec:sectors}

To express output symmetry in the original bases, let $L=L_2\otimes L_3$ be the final local gates shared by the branches and let $D=R_Y(\delta)\otimes I$ be the extra rotation in the second branch. For a pair $A,\bar A$, the relative matrix is $X_L=A_1A_0^\dagger=L D\bar A A^\dagger L^\dagger$ up to a scalar phase. Removing the factor $LDL^T$ on the left leaves the symmetric matrix $\bar L\bar A A^\dagger L^\dagger$ up to the same phase. The two factors of $LDL^T$ are $L_2R_Y(\delta)L_2^T$ and $L_3L_3^T$. The latter is itself symmetric. This gives the two transposition conditions below.

\begin{lemma}[Choice of bases, Lemma~\ref{main:bases}]
\label{lem:compatible_axes}
For every $U\in\mathrm{SU}(8)$ we can choose $S_x\in\mathrm{SU}(2)$, $S_y=R_Y(\alpha)$ and a CSD of $\widetilde U$ such that $\theta_1+\theta_4=\theta_2+\theta_3=\pi/2$. At the same time there are single-qubit gates $G_2,G_3\in\mathrm{SU}(2)$ for which both $G_3$ and $(G_2\otimes G_3)^\dagger A_1 A_0^\dagger$ are symmetric.
\end{lemma}

We first express the angle conditions as two equations in \(H\). We then use \(K,J\) to determine the possible values of \(X_L\). In Appendix~\ref{czapp:sec:whyF} we show that a common choice of bases always~exists.

In our construction each control contributes its own increment to the angle. These contributions are independent when the coefficient of \(Z_2Z_3\) in \(\Theta\) vanishes. The diagonal matrix \(\Theta=c_0 I+c_1 Z_2+c_2 Z_3+c_3 Z_2Z_3\) has coefficients
\[
 4c_0=\theta_1+\theta_2+\theta_3+\theta_4,\quad
 4c_1=\theta_1+\theta_2-\theta_3-\theta_4,\quad
 4c_2=\theta_1-\theta_2+\theta_3-\theta_4,\quad
 4c_3=\theta_1-\theta_2-\theta_3+\theta_4.
\]
We choose \(c_3=0\) to remove the three-qubit term and \(c_0=\pi/4\) to fix the rotation on \(q_1\). For \(f=R_X(\pi/4)\) we have \(f Z f^\dagger=Y\). Hence \(\mathcal C=(R_{Y_1}(-\pi/4)f_1)\mathcal A(-c_1,-c_2,0)f_1^\dagger\). The zero in the third slot leaves the desired coupling free. The fixed gate on \(q_1\) in Fig.~\ref{fig:arch} has two useful expressions,
\[
 G_\circ=f^\dagger R_Z(\pi/4)=R_Z(\pi/2)R_Y(-\pi/4)f=\tfrac12(I-iX-iY+iZ).
\]
We call axes with \(c_3=0\) and \(c_0=\pi/4\) \emph{balanced}. We can test for balance without computing the~angles.

\begin{lemma}[Trace test for balance]\label{czapp:lem:balance}
For ordered angles \(0\le\theta_1\le\cdots\le\theta_4\le\pi/2\), the following four conditions are equivalent.
\begin{enumerate}[label=(\roman*),nosep]
 \item \(c_3=0\) and \(c_0=\pi/4\).
 \item \(\theta_1+\theta_4=\theta_2+\theta_3=\pi/2\).
 \item The eigenvalues of \(H\) occur in opposite pairs with equal multiplicity.
 \item \(\mu_1=\operatorname{tr}H=0\) and \(\mu_3=\operatorname{tr}(H^3)=0\).
\end{enumerate}
\end{lemma}

\begin{proof}
Adding and subtracting \(4c_0\) and \(4c_3\) gives twice the two angle sums in (ii). This proves (i)\(\Leftrightarrow\)(ii). Since \(\cos(2\theta)\) decreases strictly on \([0,\pi/2]\) and \(\cos(2(\pi/2-\theta))=-\cos(2\theta)\), the largest eigenvalue of \(H\) pairs with the smallest and the other two pair with each other exactly when (ii) holds. This proves (ii)\(\Leftrightarrow\)(iii).

Opposite pairs cancel in both odd traces. To recover the pairs from the traces, set \(p_k=\operatorname{tr}(H^k)\) and let \(e_k\) denote the elementary symmetric polynomials in the four eigenvalues. Newton's identities give \(e_1=p_1\) and \(3e_3=p_3-e_1p_2+e_2p_1\). Under (iv) the odd coefficients vanish. The characteristic polynomial \(\lambda^4+e_2\lambda^2+e_4\) is even, so each root and its negative have equal multiplicity and a zero root has even multiplicity.
\end{proof}

For axes satisfying the two trace conditions, Eq.~\eqref{app:eq:relative} gives \(X_L\) whenever all four angles lie in the open interval. At an endpoint \(I_4-H^2\) is singular. We will describe all possible \(X_L\) in this case and show that any two can be joined by a continuous path. This lets us apply the intermediate value theorem when testing output symmetry. Write \(D\succeq0\) when \(D\) is positive semidefinite.

\begin{lemma}[All possible output matrices \(A_1A_0^\dagger\)]\label{czapp:lem:fiber}
At fixed axes and frames, the set of all possible \(A_1A_0^\dagger\) across decompositions \eqref{czapp:eq:csd} is
\begin{equation}\label{czapp:eq:fiber}
 \mathcal F=\{R\in\mathrm{U}(4): R^\dagger K\succeq 0,\ JR=-RH\}.
\end{equation}
Moreover, \(\mathcal F\) is homeomorphic to \(\mathrm{U}(k_+)\times\mathrm{U}(k_-)\) with \(k_\pm=\dim\ker(H\mp I_4)\), hence compact and path connected.
\end{lemma}

\begin{proof}
We first check that the conditions describe exactly the allowed matrices. Substituting \(R=A_1A_0^\dagger\) in \eqref{czapp:eq:blocks} gives \(R^\dagger K=A_0\sin(2\Theta)A_0^\dagger\succeq0\) and \(JR=-RH\).

Conversely, take \(R\in\mathcal F\). To build a CSD with this \(R\), we recover its output gates from \(H\). Since \(R^\dagger K\) is Hermitian and \(O^2=I_8\),
\[
 (R^\dagger K)^2=(R^\dagger K)^\dagger(R^\dagger K)=K^\dagger K=I_4-H^2.
\]
Diagonalize \(H=A_0\cos(2\Theta)A_0^\dagger\) in decreasing eigenvalue order and set \(A_1=RA_0\). The positive semidefinite square root is unique, so \(R^\dagger K=A_0\sin(2\Theta)A_0^\dagger\). This recovers \(K\). The other condition gives \(J=-RHR^\dagger\).

All blocks of \(O\) now agree. Thus \(M=\operatorname{diag}(A_0,A_1)\mathcal C\) and \(\widetilde U\) send \(Z\otimes I_4\) to the same matrix by conjugation. It follows that \(M^\dagger\widetilde U\) preserves both eigenspaces of \(Z\otimes I_4\). Its two diagonal blocks are the required unitaries \(B_0,B_1\).

It remains to describe the freedom in \(R\). Let \(\Pi_\lambda\) project onto the \(\lambda\)-eigenspace of \(H\). For \(|\lambda|<1\), \(R\Pi_\lambda=K\Pi_\lambda/\sqrt{1-\lambda^2}\) is fixed. It maps this space onto the \(-\lambda\)-eigenspace of \(J\) because \(JR=-RH\) and the dimensions agree by \eqref{czapp:eq:blocks}.

At \(\lambda=\pm1\), \(K\Pi_\lambda=0\). We may choose any isometry onto the matching eigenspace of \(J\). Fix one such map \(J_\pm:\operatorname{ran}\Pi_{\pm1}\to\ker(J\pm I_4)\) at each endpoint. Then
\[
 R=\sum_{|\lambda|<1}\frac{K\Pi_\lambda}{\sqrt{1-\lambda^2}}+J_+W_+\Pi_1+J_-W_-\Pi_{-1},\qquad W_\pm\in\mathrm{U}(k_\pm).
\]
These maps are isometries on orthogonal summands with orthogonal images. Their sum is unitary and satisfies \eqref{czapp:eq:fiber}. Its restrictions recover \(W_\pm\). This continuous bijection from the compact product of unitary groups onto \(\mathcal F\) is a homeomorphism. Let the eigenphases of \(W_+\) and \(W_-\) tend continuously to zero in their respective eigenbases. Both factors reach the identity on their own subspaces. Thus every \(R\) can be joined to the same \(R_0\), obtained by setting \(W_\pm=I\). An absent endpoint contributes just one choice.
\end{proof}

\subsubsection{Output symmetry with the angle sums fixed}\label{czapp:sec:whyF}

For fixed balanced axes, Lemma~\ref{czapp:lem:fiber} gives all possible relative matrices. We now vary the axes while keeping them balanced. We seek a pair for which at least one relative matrix satisfies the symmetry condition of Lemma~\ref{lem:compatible_axes}. We first state the condition for a general matrix \(T\).

\begin{definition}[Output symmetry]\label{czapp:def:sym}
A unitary \(T\in\mathrm{U}(4)\) on \(q_2,q_3\) admits output symmetry if there exist \(G_a,G_b\in\mathrm{SU}(2)\) such that \(G_b^T=G_b\) and \((G_a\otimes G_b)^\dagger T\) is symmetric.
\end{definition}

We want to test \(T\) without first finding \(G_a,G_b\). We will use a matrix \(N(T)\) that removes the action of \(G_a\) on \(q_2\) and turns the action of \(G_b\) on \(q_3\) into an ordinary rotation.

Put \(\mathcal J=Y\otimes Y\). For \(j=1,2,3\) let \(E_j=i\mathcal J(I\otimes\sigma_j)\) and \(E_j'=i\mathcal J(\sigma_j\otimes I)\). These six matrices are skew-symmetric. The Pauli trace identities make them orthonormal for \(\langle A,B\rangle=\tfrac14\operatorname{tr}(A^\dagger B)\), so they span the six-dimensional space of skew-symmetric matrices of order four. Expand \(T^T E_i T\) in this basis and retain the three coefficients along the \(E_j\),
\begin{equation}\label{czapp:eq:N}
 N(T)_{ij}=\tfrac14\operatorname{tr}(E_j^\dagger T^T E_i T).
\end{equation}
For \(W\in\mathrm{SU}(2)\), let \(O_W\in\mathrm{SO}(3)\) satisfy \(W[v]W^\dagger=[O_Wv]\). Since \(W^TYW=Y\), the first factor of \(G=G_a\otimes G_b\) cancels in \(G^T E_i G=\sum_j(O_{G_b})_{ij}E_j\). The same calculation for \(E_i^\prime\) involves only \(G_a\). Thus the two triples do not mix. Applying this rule on both sides, with \(P=P_a\otimes P_b\), gives
\begin{equation}\label{czapp:eq:cov}
 N(GTP)=O_{G_b}N(T)O_{P_b}.
\end{equation}
Transposition reverses the sign of \(Y\) and preserves \(X,Z\). With \(D_y=\operatorname{diag}(1,-1,1)\), we have \(E_j^\dagger=(D_y)_{jj}E_j\). Cycling the factors under the trace gives
\begin{equation}\label{czapp:eq:Nrules}
 N(T^T)=D_y N(T)^T D_y,\qquad N(T^\dagger)=N(T)^\dagger.
\end{equation}
Taking the adjoint interchanges \(NN^\dagger\) and \(N^\dagger N\). To obtain a real quantity that changes sign when the output branches are exchanged, take
\begin{equation}\label{czapp:eq:F}
 F(T)=\det\operatorname{Re}\!\big(N(T)N(T)^\dagger-N(T)^\dagger N(T)\big),
\end{equation}
where the real part is taken entry by entry. By \eqref{czapp:eq:N}, each entry of \(N\) is quadratic in \(T\), so \(F\) is a homogeneous real polynomial of degree 12 in the real and imaginary parts of \(T\). An overall phase cancels in both products. Negating their difference negates the determinant in dimension three. Thus
\begin{equation}\label{czapp:eq:signF}
 F(e^{i\phi}T)=F(T),\qquad F(T^\dagger)=-F(T).
\end{equation}

If exchanging the branches acts by similarity on the real matrix in \eqref{czapp:eq:F}, its determinant must stay the same. Together with the sign change, this gives a necessary condition for output~symmetry.

\begin{lemma}[Necessity of \(F(T)=0\)]\label{czapp:lem:necessary}
If \(T\in\mathrm{U}(4)\) admits output symmetry, then \(F(T)=0\).
\end{lemma}

\begin{proof}
We show that a change of basis takes the matrix inside the determinant to its negative. Write \(T=GS\), with \(S^T=S\) and \(G_b^T=G_b\). By \eqref{czapp:eq:cov}, \(N(T)=AB\) for \(A=O_{G_b}D_y\) and \(B=D_yN(S)\).

Equation~\eqref{czapp:eq:Nrules} gives \(B^T=B\). Transposing \(W^\dagger[v]W=[O_W^Tv]\) gives \(O_{W^T}=D_yO_W^TD_y\). Applied to \(G_b\), this says \(A^T=A\). Since \(A\) is orthogonal, \(A^2=I_3\).

Now \(BB^\dagger\) and \(B^\dagger B\) are complex conjugates. Write \(M\) for their common real part. Then \(D=\operatorname{Re}(NN^\dagger-N^\dagger N)=AMA-M\), so \(ADA^{-1}=-D\). Taking determinants gives \(F(T)=\det D=-\det D=0\).
\end{proof}

We seek a common zero of \(F\) and the two traces, but the same axes may give several values of \(F\). If \(F\) never vanishes on \(\mathcal F\), all these values have the same sign by the path connectedness in Lemma~\ref{czapp:lem:fiber}. We will use this sign and the two traces to construct continuous functions with the following symmetries.

\begin{fact}[Equivariant zero on \(S^2\times S^1\)~{\cite[Remark~2.7]{Chan2020}}]\label{czapp:lem:bu}
Let \(f:S^2\times S^1\to\mathbb R^2\) and \(g:S^2\times S^1\to\mathbb R\) be continuous. Suppose
\[
 \begin{aligned}
 f(-x,y)&=-f(x,y),& f(x,-y)&= f(x,y),\\
 g(-x,y)&= g(x,y),& g(x,-y)&=-g(x,y).
 \end{aligned}
\]
Then \(f\) and \(g\) have a common zero.
\end{fact}

We allow the output axis to run around any great circle \(C\subset S^2\). For each \(U\in\mathrm{SU}(8)\) we seek axes \(x\in S^2\), \(y\in C\) and a CSD of \(\widetilde U\) as in \eqref{czapp:eq:csd} such that
\begin{equation}\label{eq:balanced_traces}
 \operatorname{tr}H=\operatorname{tr}(H^3)=0,\qquad F(X_L)=0,\qquad X_L=A_1A_0^\dagger .
\end{equation}
We call such axes \emph{compatible}. Lemma~\ref{czapp:lem:balance} handles the angles. Proposition~\ref{czapp:prop:test}, proved independently in Appendix~\ref{czapp:A2}, supplies the converse of Lemma~\ref{czapp:lem:necessary}. Thus the third equation gives exactly the output symmetry we need.

\begin{proof}[Proof of Lemma~\ref{lem:compatible_axes}]
We first impose the trace conditions. Fix \(C\simeq S^1\) and put
\[
 \mathcal B=\{(x,y)\in S^2\times C:\mu_1(x,y)=\mu_3(x,y)=0\}.
\]
Equation~\eqref{czapp:eq:partial} makes \(\mathcal B\) compact. For any fixed \(y\), \(\mu_1\) is linear in \(x\), so its zeros on \(S^2\) contain a great circle. This holds also when \(\mu_1\) vanishes identically. On that circle \(\mu_3\) is continuous and takes opposite values at opposite points. It must vanish somewhere. Hence \(\mathcal B\) is nonempty.

The third quantity can have several values at the same point of \(\mathcal B\). We only need its sign. Suppose, for a contradiction, that \(F(R)\ne0\) for every admissible \(R\) at every balanced pair. For a fixed pair and fixed frames, Lemma~\ref{czapp:lem:fiber} joins any two choices of \(R\) by a path. Along it \(F\) cannot change sign.

Changing the input frame leaves \(O\) fixed. Replacing \(S_y\) by \(S_y e^{i\phi Z}\) leaves \(H,J\) fixed and multiplies \(K\) and each admissible \(R\) by \(e^{2i\phi}\). By \eqref{czapp:eq:signF} this preserves \(F\). We can therefore divide \(\mathcal B\) into two sets \(\mathcal B_+\) and \(\mathcal B_-\) according to the sign.

How do these signs change when we reverse an axis? Reversing \(x\) negates \(O\). We can replace \(R\) by \(-R\), which preserves \(F\). For the other reversal take \(S_{-y}=S_y(-iY)\). Then
\[
 (H,K,J)\longmapsto(J,-K^\dagger,H),\qquad R\longmapsto-R^\dagger.
\]
This second replacement satisfies \eqref{czapp:eq:fiber} because \(HR^\dagger=-R^\dagger J\) and \(RK^\dagger=R(R^\dagger K)R^\dagger\succeq0\). Both replacements are reversible. Either reversal negates both traces on all of \(S^2\times C\), since \(J\) and \(-H\) have the same eigenvalues. Thus both preserve \(\mathcal B\). By \eqref{czapp:eq:signF}, reversing \(x\) preserves each sign set, while reversing \(y\) interchanges them. In particular, both sets are nonempty.

Fact~\ref{czapp:lem:bu} requires a continuous function on all of \(S^2\times C\). To preserve the sign on \(\mathcal B\), we will compare distances to \(\mathcal B_+\) and \(\mathcal B_-\). First we show that both sets are closed. Keep \(S_y\) and \(R\) as variables in \(\mathcal B\times\mathrm{SU}(2)\times\mathrm U(4)\). The frame equation and \eqref{czapp:eq:fiber} are closed conditions. Under our assumption, \(\pm F(R)>0\) is equivalent there to \(\pm F(R)\ge0\). We thus obtain two compact sets. Projecting them onto \(\mathcal B\) gives the two disjoint compact sets \(\mathcal B_\pm\).

Let \(d\) denote Euclidean distance in the product space. Choose orthonormal coordinates in the plane of \(C\) and represent \(y\) by the unit complex number \(\zeta(y)\). Define
\[
 \begin{aligned}
 g(x,y)&=d((x,y),\mathcal B_-)-d((x,y),\mathcal B_+),\\
 f(x,y)&=\zeta(y)\big(\mu_1(x,y)+i\mu_3(x,y)\big)\in\mathbb C\simeq\mathbb R^2 .
 \end{aligned}
\]
Exactly one distance vanishes at each point of \(\mathcal B\), so \(g\ne0\) there. Axis reversals are isometries. They make \(g\) even in \(x\) and odd in \(y\). Multiplication by \(\zeta(y)\) cancels the sign change of the traces under reversal of \(y\). Thus \(f\) is odd in \(x\), even in \(y\), and still vanishes exactly on \(\mathcal B\).

Fact~\ref{czapp:lem:bu} gives a common zero. This contradicts \(g\ne0\) wherever \(f=0\). Hence some balanced pair admits an \(R\) with \(F(R)=0\). Lemma~\ref{czapp:lem:fiber} gives a CSD with \(X_L=R\).

For the circuit in Fig.~\ref{fig:arch}, choose \(C\) in the \(XZ\) plane. The identity \(R_Y(\alpha)ZR_Y(\alpha)^\dagger=Z\cos(2\alpha)-X\sin(2\alpha)\) lets us take \(S_y=R_Y(\alpha)\). We have already checked that the frame phase does not affect the test.
\end{proof}

\subsection{The two outer blocks and the proof of Theorem~\ref{thm:surjectivity}}\label{czapp:A2}

We have found bases and a CSD for which the angles are paired and \(F(X_L)=0\). We first prove the implication used in Appendix~\ref{czapp:A1}, namely that \(F(X_L)=0\) gives output symmetry. This also provides a diagonal gate that lets us coordinate the two ends. We then extract one rotation from each end so that both fit into the middle two layers and three layers suffice at each end.

Write \(K_{j,k}\) for the single-qubit gate on wire \(q_k\) in layer \(K_j\). The fixed couplings in Fig.~\ref{fig:arch} are \(\theta_{13}^{(3)}=\theta_{12}^{(7)}=0\) and \(\theta_{12}^{(6)}=\pi/4\).

Fix a CSD satisfying \eqref{eq:balanced_traces} with \(y\) in the \(XZ\) plane. First separate the phases on \(q_1\). Choose unit scalars \(u_0,u_1,v_0\) with \(u_i^4=\det A_i\) and \(v_0^4=\det B_0\). Set \(v_1=(u_0u_1v_0)^{-1}\). Since \(\det\mathcal C=\det\widetilde U=1\), we have \(v_1^4=\det B_1\). Write \(A_i=u_iQ_i\), \(B_i=v_iQ_{i+2}\) for \(i=0,1\), and put
\[
 \mathcal D_L=\operatorname{diag}(Q_0,Q_1),\qquad
 \mathcal D_R=\operatorname{diag}(Q_2,Q_3),\qquad Q_j\in\mathrm{SU}(4).
\]
Choose \(\mu^2=u_0u_1\) and set \(e^{i\alpha_L}=u_0/\mu\), \(e^{i\alpha_R}=\mu v_0\). Then \(\operatorname{diag}(u_0,u_1)=\mu R_Z(\alpha_L)\) and \(\operatorname{diag}(v_0,v_1)=\mu^{-1}R_Z(\alpha_R)\). The two scalar factors cancel.

We can still transfer a diagonal gate from one side to the other. On \(q_2,q_3\) take \(V=e^{i\nu Z\otimes Z}\). Both \(V\) and \(\Theta\) are diagonal, so \(V\) commutes with \(\mathcal C\). Inserting \(V\) and \(V^\dagger\) on opposite sides of the center leaves the product unchanged.

The rotations to be moved are \(E_j=e^{i\lambda_j[n_j]\otimes[m_j]}\), with \(j=L,R\) and \(n_j,m_j\in S^2\). Omitting the identity on \(q_1\), we obtain
\begin{equation}\label{eq:3_2_3_split}
 \begin{gathered}
 \mathcal D_L\mathcal C\mathcal D_R=\mathcal L\mathcal M\mathcal R,\\
 \mathcal L=\mathcal D_L V E_L^\dagger,\qquad
 \mathcal M=E_L\mathcal C E_R,\qquad
 \mathcal R=E_R^\dagger V^\dagger\mathcal D_R .
 \end{gathered}
\end{equation}
In this identity any \(V,E_L,E_R\) of the stated form work. Lemma~\ref{czapp:lem:d1center} shows that two layers suffice for \(\mathcal M\) if \(n_L,n_R,\hat z\) are coplanar on \(q_2\) and \(m_L,m_R,\hat z\) are coplanar on \(q_3\). The same choices must let us implement \(\mathcal R\) and \(\mathcal L\) in three layers each.

\begin{lemma}[Three-layer decomposition of controlled blocks]
\label{lem:real_cubic}
Suppose the chosen CSD satisfies~\eqref{eq:balanced_traces} and let \(M_R=Q_2^\dagger Q_3\). If \(M_R\) satisfies the regularity conditions~\eqref{czapp:eq:d1regular}, we can choose \(V,E_L,E_R\) in~\eqref{eq:3_2_3_split} so that the axes are coplanar as in Fig.~\ref{fig:pingpong}(c) and the two outer blocks each fit in their three layers in Fig.~\ref{fig:arch}.
\end{lemma}

To prove Lemma~\ref{lem:real_cubic}, we let each end determine one plane. We will put the two constructions together in Appendix~\ref{czapp:sec:d1two}. After choosing \(V\) from the output symmetry, we build the first two input layers. They determine the plane on \(q_3\). In this plane we choose the axis of \(E_L\) on \(q_3\). Its other axis fixes the plane on \(q_2\), which lets us finish the third input layer. Regularity ensures that the vectors defining the first input axis and the associated rotation are nonzero in Lemma~\ref{czapp:lem:d1cubic}. For all other inputs we take a limit at the end of the proof of Theorem~\ref{thm:surjectivity}.

\subsubsection{Finding the shared diagonal gate}\label{czapp:sec:magic}

To choose \(V\), we first need to recover the single-qubit gates \(G_a,G_b\) from \(F(T)=0\). The Cartan decomposition separates the contributions of the coupling angles and the single-qubit gates to \(F\). We will also use its trace formulas to tell when a coupling reduces to local gates and a scalar~phase.

We identify the real span of \((e_0,e_1,e_2,e_3)=(I,iX,iY,iZ)\) with the quaternions. A unit quaternion is a single-qubit gate \(q(r)\in\mathrm{SU}(2)\). Write \(q(r)=r_0 I+i[\mathbf r]\), where \(r_0^2+\|\mathbf r\|^2=1\). By \eqref{czapp:eq:pauli}, it rotates vectors in \(\mathbb R^3\) by
\begin{equation}\label{czapp:eq:quaternion}
 O_{q(r)}=(r_0^2-\|\mathbf r\|^2)I_3+2\mathbf r\mathbf r^T-2r_0[\mathbf r]_\times,\qquad [\mathbf r]_\times v=\mathbf r\times v.
\end{equation}
For two qubits, use the basis in which products of single-qubit gates become real rotations. Write \(\operatorname{vec}(A)=\sum_{j,k}A_{jk}|j\rangle|k\rangle\). The unitary matrix \(M\) with columns \(\operatorname{vec}(e_j Y)/\sqrt 2\) for \(j=0,1,2,3\) is called the magic basis matrix. In this basis the spin transpose \(T^\natural=\mathcal J T^T\mathcal J\) becomes the ordinary transpose.

\begin{lemma}[Magic-basis Cartan decomposition~\cite{Khaneja2001,Kraus2001,Vatan2004}]\label{czapp:prop:cartan}
Conjugation \(T\mapsto M^\dagger T M\) maps \(\mathrm{SU}(2)\otimes\mathrm{SU}(2)\) onto \(\mathrm{SO}(4)\) and satisfies \(M^\dagger T^\natural M=(M^\dagger T M)^T\). Every \(T\in\mathrm{SU}(4)\) factors as \(T=L D_C P\) with \(L=L_a\otimes L_b\), \(P=P_a\otimes P_b\in\mathrm{SU}(2)^{\otimes 2}\), and \(D_C=\prod_{j=1}^3 e^{i\gamma_j S_j}\) where \(S_j=\sigma_j\otimes\sigma_j\). If \(T^\natural=T\), one may choose \(P=L^\dagger\), giving \(\operatorname{Re}\operatorname{tr}T=4\cos\gamma_1\cos\gamma_2\cos\gamma_3\). For \(W=L D_C P\) we have \(WW^\natural=L D_C^2 L^\dagger\) and
\begin{equation}\label{czapp:eq:d1trace}
 \tau(W):=\operatorname{Im}\operatorname{tr}(WW^\natural)=4\sin(2\gamma_1)\sin(2\gamma_2)\sin(2\gamma_3).
\end{equation}
\end{lemma}

\begin{proof}
Since \(YB^T=B^\dagger Y\), the local gate \(A\otimes B\) acts on quaternion coordinates by \(q\mapsto AqB^\dagger\). This map preserves length. Its determinant is \(+1\) because the group of local gates is connected and contains the identity.

Every real rotation of these four coordinates occurs this way. Left multiplication alone can send \(I\) to any unit quaternion. After matching that image, we need only a rotation fixing \(I\). Conjugation realizes all such rotations, since \eqref{czapp:eq:quaternion} gives all of \(\mathrm{SO}(3)\) on the remaining three coordinates. The transpose identity follows from \(\mathcal J\bar M=M\).

We next split \(W_0=M^\dagger T M\) into a diagonal gate between two real rotations. The symmetric unitary \(W_0^TW_0\) has commuting real and imaginary parts, both real symmetric. Diagonalize them together by \(O\in\mathrm{SO}(4)\). Choose the signs of the diagonal square roots in \(\Lambda^2=O^TW_0^TW_0O\) to make \(\det\Lambda=1\). This is possible since \(\det W_0=1\).

Now \(W_0O\Lambda^{-1}\) is both orthogonal and unitary, so it is real. Its determinant is one. The factorization \(W_0=(W_0O\Lambda^{-1})\Lambda O^T\) therefore has the required two local factors. When \(T^\natural=T\) we can diagonalize the symmetric matrix \(W_0\) itself by a real rotation, giving \(P=L^\dagger\).

It remains to realize the diagonal gate. In this basis \(S_j\) has diagonal entries \(-1\) at positions \(0,j\) and \(+1\) elsewhere. For the entries \(d_0,\ldots,d_3\) of \(\Lambda\) take \(e^{2i\gamma_j}=(d_0d_j)^{-1}\). Since \(\prod_jd_j=1\), the product of the three square roots can be chosen to equal \(d_0^{-1}\). This gives \(M^\dagger D_C M=\Lambda\). Expanding \(D_C\) and using \(S_1S_2S_3=-I_4\) gives
\[
 \operatorname{tr}D_C=4\left(\prod_j\cos\gamma_j+i\prod_j\sin\gamma_j\right).
\]
Spin transpose inverts local gates and fixes \(D_C\), so the same formula with doubled angles gives \eqref{czapp:eq:d1trace}.
\end{proof}

Applying \eqref{czapp:eq:cov} to the Cartan decomposition eliminates both gates on \(q_2\) from \(N(T)\). In the determinant \(F(T)\), the two gates on \(q_3\) enter only through their product \(P_bL_b\).

\begin{lemma}[Factorization of \(F(T)\)]\label{czapp:lem:factor}
For \(T=(L_a\otimes L_b)D_C(P_a\otimes P_b)\in\mathrm{SU}(4)\), set \(m_j=\cos^2(2\gamma_j)\) and \(P_bL_b=q(r)\). Then
\begin{equation}\label{czapp:eq:factored}
 F(T)=16r_0r_1r_2r_3(m_1-m_2)(m_1-m_3)(m_2-m_3).
\end{equation}
\end{lemma}

\begin{proof}
We compute \(N(T)\) first. The relations \(S_k E_j=-E_j S_k\) for \(k\ne j\) and \(S_j E_j=E_j'\) give \(D_C^T E_j D_C=\cos(2\gamma_j)E_j+i\sin(2\gamma_j)E_j'\). By \eqref{czapp:eq:cov}, \(N(T)=O_{L_b}\operatorname{diag}(\cos 2\gamma_j)O_{P_b}\).

To calculate \(F\), put \(D_m=\operatorname{diag}(m_1,m_2,m_3)\) and \(O=O_{P_b}O_{L_b}\in\mathrm{SO}(3)\). Multiplying \(\operatorname{Re}(NN^\dagger-N^\dagger N)\) on the left by \(O_{P_b}\) and on the right by \(O_{L_b}\) leaves the determinant unchanged. The new matrix \(OD_m-D_mO\) has entries \((m_j-m_i)O_{ij}\) at \((i,j)\). Its diagonal vanishes, so only two products survive in the \(3\times 3\) determinant. They give \((m_1-m_2)(m_1-m_3)(m_2-m_3)(O_{12}O_{23}O_{31}-O_{13}O_{32}O_{21})\).

The last factor depends on a single rotation. For cyclic \((i,j,k)\), \eqref{czapp:eq:quaternion} gives \(O_{ij}=2(a_k+b_k)\) and \(O_{ji}=2(a_k-b_k)\), where \(a_k=r_ir_j\) and \(b_k=r_0r_k\). Subtracting the products leaves the terms with one or three factors \(b_k\). Thus \(O_{12}O_{23}O_{31}-O_{13}O_{32}O_{21}=16r_0r_1r_2r_3(r_0^2+r_1^2+r_2^2+r_3^2)=16r_0r_1r_2r_3\).
\end{proof}

Equation~\eqref{czapp:eq:factored} gives two cases for recovering \(G_a,G_b\) from \(F(T)=0\). A zero quaternion coordinate lets us choose the gates directly. Otherwise two of the \(m_j\) must coincide, giving us the freedom to adjust the Cartan decomposition until one coordinate vanishes.

\begin{proposition}[Characterization of output symmetry]\label{czapp:prop:test}
A matrix \(T\in\mathrm{U}(4)\) satisfies \(F(T)=0\) if and only if \(T\) admits output symmetry.
\end{proposition}

\begin{proof}
Lemma~\ref{czapp:lem:necessary} proves necessity. Suppose \(F(T)=0\). Write \(T=\lambda L D_C P\) with \(|\lambda|=1\) and \(P_bL_b=q(r)\). We need a local gate \(G\) that makes \(G^\dagger T\) symmetric while keeping its own factor on \(q_3\) symmetric.

For \(j\in\{0,1,2,3\}\) try the four choices \(G=L(e_j\otimes e_j)\bar P\). All four make \(G^\dagger T=\lambda P^T(e_j\otimes e_j)^\dagger D_C P\) symmetric, because \(e_j\otimes e_j\) is symmetric and commutes with \(D_C\).

To test \(G_b=L_b e_j\bar P_b\) it suffices to find its component along the only skew-symmetric basis element \(e_2=iY\). Since \(\bar P_b e_2=e_2P_b\), the component is \(-\frac12\operatorname{tr}(L_b e_j\bar P_b e_2)=-\frac12\operatorname{tr}(P_bL_b e_j e_2)\). For \(j=(0,1,2,3)\) the four values are \((r_2,-r_3,r_0,r_1)\). Any zero coordinate \(r_k=0\) thus gives the desired \(G_b\).

If every \(r_k\) is nonzero, Lemma~\ref{czapp:lem:factor} forces \(m_i=m_j\) for some \(i\ne j\). This equality gives us freedom to change the decomposition while keeping \(T\) fixed. We use it to set one quaternion coordinate to zero.

Indeed, \(\gamma_i=s\gamma_j+k\pi/2\) with \(s\in\{\pm1\}\) and \(k\in\mathbb Z\). Absorb the scalar in \(e^{ik\pi S_i/2}=(-i)^k(e_i\otimes e_i)^k\) into the phase and the local factor into \(L'=L(e_i\otimes e_i)^k\). The angles at the two positions are now \(s\gamma_j,\gamma_j\). Let \(U_\theta,V_\theta\in\mathrm{SU}(2)\) induce rotations \(R(s\theta),R(\theta)\) in the oriented \(ij\)-plane. Since
\[
 R(s\theta)\operatorname{diag}(s,1)R(\theta)^T=\operatorname{diag}(s,1),
\]
the local gate \(K_\theta=U_\theta\otimes V_\theta\) preserves \(sS_i+S_j\) and the third generator under conjugation. Replacing \((L',P)\) by \((L'K_\theta^\dagger,K_\theta P)\) thus preserves \(T\).

The new product on \(q_3\) is \(V_\theta(P_bL_b e_i^k)V_\theta^\dagger\). Its \(i,j\) quaternion coordinates rotate through \(\theta\). Choose \(\theta\) to make one coordinate zero, taking \(\theta=0\) if both vanish. The first case applies.
\end{proof}

Applying Proposition~\ref{czapp:prop:test} to \(X_L\) gives the two single-qubit gates required in Lemma~\ref{lem:compatible_axes}. To choose the angle of \(V\) and several later rotations, we solve equations of the form \(A\cos t+B\sin t=0\). We take \((\cos t,\sin t)=(-B,A)/\sqrt{A^2+B^2}\) if \((A,B)\ne(0,0)\). Take \((1,0)\) if both coefficients~vanish.

We can now use \(G\) to compare the output branches. We choose \(V\) to make the real part of the trace below vanish. By Lemma~\ref{czapp:prop:cartan} this forces one Cartan angle to have zero cosine, the condition we need for \(E_L\).

\begin{corollary}[Shared diagonal gate]\label{czapp:cor:V}
There exist \(G=G_a\otimes G_b\in\mathrm{SU}(2)^{\otimes 2}\) with \(G_b^T=G_b\) and \(V=e^{i\nu Z\otimes Z}\) such that \(\Omega_*=V\mathcal J Q_0^T G^\dagger Q_1 V\) satisfies \(\Omega_*^\natural=\Omega_*\) and \(\operatorname{Re}\operatorname{tr}\Omega_*=0\).
\end{corollary}

\begin{proof}
By \eqref{czapp:eq:signF}, \(F(Q_1Q_0^\dagger)=F(X_L)=0\). Proposition~\ref{czapp:prop:test} supplies \(G\) with \(G_b^T=G_b\) and \(S=G^\dagger Q_1Q_0^\dagger\) symmetric. Thus \(Q_0^T G^\dagger Q_1=Q_0^T S Q_0\) is symmetric, so \(\Omega=\mathcal J Q_0^T G^\dagger Q_1\) satisfies \(\Omega^\natural=\Omega\).

Since \(V^T=V=V^\natural\) commutes with \(\mathcal J\), \(\Omega_*=V\Omega V\) retains the symmetry \(\Omega_*^\natural=\Omega_*\). Cycling one copy of \(V\) through the trace gives \(\operatorname{Re}\operatorname{tr}\Omega_*=\operatorname{Re}\operatorname{tr}(\Omega)\cos(2\nu)-\operatorname{Im}\operatorname{tr}((Z\otimes Z)\Omega)\sin(2\nu)\). The preceding rule supplies a unit pair \((\cos 2\nu,\sin 2\nu)\) making this expression zero.
\end{proof}

\subsubsection{The center layers and the cubic equation}\label{czapp:sec:d1center}

With \(V\) fixed, we still have to choose \(E_L,E_R\) in \eqref{eq:3_2_3_split}. Before building the outer blocks, we determine how the two middle layers constrain the axes of these rotations. On each of \(q_2,q_3\), the two rotations moved into the middle need only share a plane through the \(Z\) axis. They may have different axes in that plane.

For \(n,m\in S^2\), write \(R_n(t)=e^{it[n]}\), \(R_{nm}(t)=e^{it[n]\otimes[m]}\), and let \(T(n,m;\alpha,\beta,\gamma)\) denote the parallel-\(ZZ\) layer conjugated into local axes \(n,m\) on \(q_2,q_3\), with \(q_1\) control branches
\begin{equation}\label{czapp:eq:d1layer}
 T_\sigma(n,m;\alpha,\beta,\gamma)=R_{nm}(\gamma)\big(R_n(\sigma\alpha)\otimes R_m(\sigma\beta)\big),\qquad \sigma=\pm 1.
\end{equation}
For the parameter count in Section~\ref{sec:surjectivity}, we can move every local gate on $q_2,q_3$ to the end by conjugating the subsequent layers. In Eq.~\eqref{czapp:eq:d1layer}, each layer now has two unit axes and three angles, or seven parameters. Three layers and two final single-qubit gates give at most $3\times7+6=27$. After removing branch phases, an arbitrary pair lies in $\mathrm{SU}(4)^2$ of dimension 30. By the theorem of Sard the smooth map from these parameters cannot cover all such pairs.

For \(\xi\in\mathbb R\), put \(D(\xi,t)=R_Z(\xi)R_Y(t)\). The following formulas parametrize an axis in a plane \(\mathcal P(\xi)\) through \(\hat z\).
\begin{equation}\label{czapp:eq:d1plane}
 \begin{aligned}
 D(\xi,t)ZD(\xi,t)^\dagger&=\cos(2t)Z-\sin(2t)\big(\cos(2\xi)X-\sin(2\xi)Y\big),\\
 \mathcal P(\xi)&=\operatorname{span}\{\hat z,\cos(2\xi)\hat x-\sin(2\xi)\hat y\}.
 \end{aligned}
\end{equation}

\begin{lemma}[Two central layers]\label{czapp:lem:d1center}
Suppose the axes are balanced, so that \(c_3=0\) and \(c_0=\pi/4\). If \(E_L=R_{n_Lm_L}(\lambda_L)\) and \(E_R=R_{n_Rm_R}(\lambda_R)\) satisfy \(n_L,n_R\in\mathcal P(\xi)\) and \(m_L,m_R\in\mathcal P(\eta)\), then \(\mathcal M=E_L\mathcal C E_R\) is realized in two parallel-\(ZZ\) layers with \((2,3)\)-couplings \(\lambda_R\) and \(\lambda_L\).
\end{lemma}

The conditions $c_3=0$ and $c_0=\pi/4$ are exactly the two angle sums in Lemma~\ref{main:middle}.

\begin{proof}
We reserve both \((2,3)\) couplings for \(E_R\) and \(E_L\). The remaining task is to distribute the two couplings of \(\mathcal C\) across the same layers. Set \(p_0=-\pi/4\), \(p_1=\pi/4-(\theta_1+\theta_2)/2\) and \(p_2=(\theta_2-\theta_1)/2\). The angle sums in Lemma~\ref{lem:compatible_axes} give
\(\mathcal C=(R_Y(p_0)f\otimes I_4)\mathcal A(p_1,p_2,0)(f^\dagger\otimes I_4)\).
Take frames \(L^{(j)}=D(\xi_j,l_j)\) and \(R^{(j)}=D(\xi_j,r_j)\) for the axes of \(E_L,E_R\) on \(q_j\), with \((\xi_2,\xi_3)=(\xi,\eta)\). Between the couplings the gate on \(q_j\) in branch \(\sigma\) is
\[
 B_{j,\sigma}=(L^{(j)})^\dagger R_Z(\sigma p_{j-1})R^{(j)}
 =R_Y(-l_j)R_Z(\sigma p_{j-1})R_Y(r_j).
\]
The common azimuth has canceled. Since both \(Y\) rotations are real, \(B_{j,-}=\overline{B_{j,+}}\). We can therefore use a single real gate for both branches and let the surrounding \(Z\) rotations change sign. Write the first row of \(B_{j,+}\) as \((z_0,z_1)\), where \(z_k=a_k|z_k|\) and \(|a_k|=1\). Take \(a_k=1\) for \(z_k=0\)~and~put
\[
 Y_j'=\begin{pmatrix}|z_0|&|z_1|\\ -|z_1|&|z_0|\end{pmatrix},\qquad
 e^{2iu_j'}=a_0a_1,\qquad e^{iv_j'}=a_0 e^{-iu_j'} .
\]
The first row of \(R_Z(u_j')Y_j' R_Z(v_j')\) is \((a_0|z_0|,a_1|z_1|)\). A \(2\times2\) special unitary is determined by its first row, so \(B_{j,\sigma}=R_Z(\sigma u_j')Y_j'R_Z(\sigma v_j')\). The sign of each \(R_Z\) rotation is the eigenvalue of \(Z_1\), so these rotations are precisely the couplings to \(q_1\) in the two \(ZZ\) layers. This gives
\begin{equation}\label{czapp:eq:d1center}
 \mathcal M=\big(R_Y(p_0)f\otimes L^{(2)}\otimes L^{(3)}\big)\mathcal A(u_2',u_3',\lambda_L)
 (I\otimes Y_2'\otimes Y_3')\mathcal A(v_2',v_3',\lambda_R)
 \big(f^\dagger\otimes(R^{(2)})^\dagger\otimes(R^{(3)})^\dagger\big).
\end{equation}
\end{proof}

Since coplanarity suffices for the middle layers, we can let the input block determine the plane on \(q_3\) first. We start with the relative matrix of the two input branches, in which the common left factor \(V^\dagger\) cancels. Use Lemma~\ref{czapp:prop:cartan} to write \(M_R=(V^\dagger Q_2)^\dagger(V^\dagger Q_3)=Q_2^\dagger Q_3=(L_a\otimes L_b)D_C(P_a\otimes P_b)\). Set \(e_i'=L_a e_i P_a\), \(f_i=L_b e_i P_b\), \(C_j=\cos\gamma_j\) and \(S_j'=\sin\gamma_j\). Expanding \(D_C\) gives
\begin{equation}\label{czapp:eq:d1cart}
 \begin{aligned}
 M_R&=\sum_{i=0}^3 z_i e_i'\otimes f_i,\qquad
 z_0=C_1C_2C_3+iS_1'S_2'S_3',\\
 z_j&=-C_jS_k'S_l'-iS_j'C_kC_l,\qquad
 \operatorname{Im}(z_i^2)=2\prod_{j=1}^3 C_j S_j'=:\kappa,
 \end{aligned}
\end{equation}
for cyclic \((j,k,l)\). For \(q=q_0I+i[\mathbf q]\), write \(\operatorname{sc}(q)=q_0\), \(\mathbf v(q)=\mathbf q\), and \(x\cdot y=\operatorname{sc}(x^\dagger y)\). Orthonormality of \((e_i')\) gives \(e_i'=s_i I+i[\mathsf N_{i:}^T]\) with \([s\ \mathsf N]\in\mathrm{O}(4)\), \(\mathsf N^T s=0\), and \(\mathsf N\mathsf N^T=I_4-ss^T\).

The first two layers must put four blocks of the relative matrix in a common basis on $q_3$. To choose this basis we will need a nonzero direction and two distinct eigenvalues. The following conditions ensure both. With \(v_i=(\operatorname{Re}z_i,\operatorname{Im}z_i)\), call \(M_R\) \emph{regular} if
\begin{equation}\label{czapp:eq:d1regular}
 s_i\ne 0\quad(0\le i\le 3),\qquad \det(v_i,v_j)\ne 0\quad(i\ne j).
\end{equation}
We need a test that can be applied directly to the matrix \(M_R\), regardless of the Cartan factors we choose. First expand the six determinants in \eqref{czapp:eq:d1regular}. For cyclic \((j,k,l)\) we obtain
\begin{equation}\label{czapp:eq:d2regular}
\begin{aligned}
 2\det(v_0,v_j)&=-\sin(2\gamma_j)\cos(\gamma_k+\gamma_l)\cos(\gamma_k-\gamma_l),\\
 2\det(v_k,v_l)&=\sin(2\gamma_j)\sin(\gamma_l+\gamma_k)\sin(\gamma_l-\gamma_k).
 \end{aligned}
\end{equation}
Multiplication gives \(16\det(v_0,v_j)\det(v_k,v_l)=-(1-m_j)(m_k-m_l)\). To express the condition on the \(s_i\), take \(P_aL_a=q(r)\). By trace cyclicity, \(s=(r_0,-r_1,-r_2,-r_3)^T\).

The factorization of \(F\) tests the second qubit of a pair. To use it on the first qubit here, let \(\Pi\) swap \(q_2,q_3\) and set \(T=\Pi M_R\Pi\). This swaps the local factors and preserves the Cartan generators. Since \(N(T)^\dagger N(T)\) has eigenvalues \(m_1,m_2,m_3\), Lemma~\ref{czapp:lem:factor} gives
\[
 \Delta_R(M_R):=F(T)\det(I_3-N(T)^\dagger N(T))
 =16r_0r_1r_2r_3\prod_{k<l}(m_k-m_l)\prod_{j=1}^3(1-m_j).
\]
Thus \eqref{czapp:eq:d1regular} is equivalent to \(\Delta_R(M_R)\ne0\), independently of the Cartan expansion. Changing the fourth roots in the phase extraction multiplies \(M_R\) by a scalar of unit modulus. This changes \(N(T)\) only by a phase and leaves \(\Delta_R\) unchanged.

This real polynomial is nonzero at \(r=(1,1,1,1)^T/2\), \((\gamma_1,\gamma_2,\gamma_3)=(1,2,3)\pi/16\). Its restriction to the connected group \(\mathrm{SU}(4)\) is real analytic. At any zero, some derivative of least positive order is nonzero. Removing one differentiation gives a function with a regular zero there. The zero set is therefore covered by countably many smooth hypersurfaces in coordinate charts and has Haar measure zero.

\emph{Choosing the first input axis.} Let \(T_+,T_-\) be the two branches of the first layer. Removing this layer from the input changes the relative matrix to \(T_+ M_R T_-^\dagger\). We partition this matrix into four blocks according to \(q_2\). We want the four blocks to share an eigenbasis on \(q_3\). We start with the two diagonal blocks of \(M_R\). Lemma~\ref{czapp:lem:d1two} uses unitarity to handle the other two.

For \(p'\in S^2\), choose unit eigenvectors satisfying \([p']|p',\sigma\rangle=\sigma|p',\sigma\rangle\). Define \(D_\sigma=(\langle p',\sigma|\otimes I)M_R(|p',\sigma\rangle\otimes I)\) and \(\Gamma_\sigma=D_\sigma^\dagger D_\sigma\). Write \(\mathbf b(H)=h\) for the Pauli vector of a Hermitian \(2\times 2\) matrix \(H=h_0 I+[h]\).

Multiplying both blocks by a common phase changes neither Gram matrix. We use this freedom to choose the axis in layer 1. The cubic below determines the phase up to sign.

Here \([a:b]\) denotes the direction of a nonzero real pair \((a,b)\). Two pairs represent the same direction if one is a nonzero scalar multiple of the other.

The next lemma gives a single rotation \(r\) that takes \(D_\sigma^\dagger D_\sigma\) to \(D_\sigma D_\sigma^\dagger\) by conjugation for both signs. It also gives a perpendicularity condition that will let us align the two Pauli vectors with one coupling.

\begin{lemma}[Input cubic]\label{czapp:lem:d1cubic}
If \(M_R\) satisfies \eqref{czapp:eq:d1regular}, the real homogeneous cubic
\begin{equation}\label{czapp:eq:d1cubic}
 c(a,b)=\sum_{i=0}^3\operatorname{sc}(f_i)s_i\prod_{k\ne i}d_k=0,\qquad d_i=b\operatorname{Re}z_i-a\operatorname{Im}z_i,
\end{equation}
is not identically zero, and every real projective root \([a:b]\) determines \(p'\in S^2\) and a unit quaternion \(r\) such that \(\Gamma_\pm\) have distinct eigenvalues and
\begin{equation}\label{czapp:eq:d1gram}
 D_\sigma D_\sigma^\dagger=r\Gamma_\sigma r^\dagger\quad(\sigma=\pm 1),\qquad \mathbf v(r)\cdot\mathbf b(\Gamma_+-\Gamma_-)=0.
\end{equation}
\end{lemma}

\begin{proof}
At \((a,b)=v_i\) only the \(i\)-th term can survive. Its value is
\(c(v_i)=\operatorname{sc}(f_i)s_i\prod_{k\ne i}\det(v_k,v_i)\).
Some \(f_i\) has nonzero scalar part because the four quaternions span the space. For that \(i\), regularity makes \(c(v_i)\ne0\). The cubic changes sign at opposite points of the unit circle, so it has a real zero. To list the directions, take \([1:b]\) for all solutions of \(c(1,b)=0\) and include \([0:1]\) when \(c(0,1)=0\).

We first satisfy the matrix identities in \eqref{czapp:eq:d1gram} for any direction. We will see at the end that the scalar condition selects exactly the roots of the cubic.

Normalize the pair so that \(a^2+b^2=1\). Rotating the four coefficients by the same phase leaves the Gram matrices unchanged. Put \(e^{i\phi}=a+ib\) and \(e^{-i\phi}z_i=u_i-id_i\) with \(u_i=a\operatorname{Re}z_i+b\operatorname{Im}z_i\). Use the basis \((f_i)\) to read vectors in \(\mathbb R^4\) as real quaternions.

Put \(g_i=s_iu_i\), \(h_i=-s_id_i\), \(X_d=\operatorname{diag}(d_i)\mathsf N\) and \(X_u=\operatorname{diag}(u_i)\mathsf N\). For \(w=\mathsf N p'\), the diagonal entries of \(e_i'\) in the \(p'\) basis are \(s_i+\sigma i w_i\). Separating the real and imaginary coefficients of \(e^{-i\phi}D_\sigma=x_\sigma+iy_\sigma\) gives
\begin{equation}\label{czapp:eq:d1cols}
 [x_\sigma\ y_\sigma]=[g+\sigma X_d p'\ \ h+\sigma X_u p'].
\end{equation}
If the real span of \(x_\sigma,y_\sigma\) contains a unit quaternion \(r\), multiplication by \(r^\dagger\) on the left puts \(I\) in the new span. Its dimension is at most two, so it lies in \(\operatorname{span}_{\mathbb R}\{I,i[n]\}\) for some unit \(n\). Then \(r^\dagger D_\sigma\) commutes with its adjoint, which is equivalent to \(D_\sigma D_\sigma^\dagger=r\Gamma_\sigma r^\dagger\).

We need the same \(r\) for both signs. We choose \(p'\) along a vector \(P\) for which \(X_dP\) lies in the span of \(g,h\). We can then eliminate \(h\) from the two columns in~\eqref{czapp:eq:d1cols} and obtain a common vector. The following products avoid division by a possibly zero \(d_i\).
\begin{equation}\label{czapp:eq:d1rho}
 \delta=\prod_i d_i,\quad \rho_i=s_i\prod_{k\ne i}d_k,\quad \beta_0=g\cdot\rho,\quad P=X_u^T\rho,\quad \ell=\|P\|.
\end{equation}
The vector \(P\) will set the axis, so we check that it cannot vanish. The projection \(\mathsf N\mathsf N^T=I-ss^T\) gives \(\mathsf N P=\operatorname{diag}(u_i)\rho-\beta_0s\). If all \(d_i\ne0\) and \(P=0\), then \(\delta u_i/d_i=\beta_0\) for every \(i\). This would put all the \(v_i\) on one line, because the same orthogonal transformation sends each \(v_i\) to \((u_i,d_i)\).

If \(d_i=0\), regularity implies every other \(d_k\) is nonzero. Only one term survives in \(P\). Thus \(P=u_i\rho_i\mathsf N_{i:}^T\ne0\) by \(u_i\rho_i\ne0\) and \(\|\mathsf N_{i:}\|^2=1-s_i^2>0\).

Set \(p'=P/\ell\). From \(d_i\rho_i=\delta s_i\) we obtain \(X_d P=\delta g+\beta_0 h\). Put \(\omega_q=X_uP+\delta h\). Then
\[
 \ell x_\sigma=(\ell+\sigma\delta)g+\sigma\beta_0 h,\qquad
 \ell y_\sigma=(\ell-\sigma\delta)h+\sigma\omega_q.
\]
Eliminating \(h\) gives the same combination for both signs,
\begin{equation}\label{czapp:eq:d1Q}
 Q=\ell\big((\ell-\sigma\delta)x_\sigma-\sigma\beta_0 y_\sigma\big)=(\ell^2-\delta^2)g-\beta_0\omega_q.
\end{equation}
We have found a common vector \(Q\). To normalize it we must rule out \(Q=0\). For real quaternions \(x,y\) we have
\[
 \begin{aligned}
 (x+iy)^\dagger(x+iy)&=(\|x\|^2+\|y\|^2)I-2[\mathbf v(x^\dagger y)],\\
 \|\mathbf v(x^\dagger y)\|^2&=\|x\|^2\|y\|^2-(x\cdot y)^2 .
 \end{aligned}
\]
The two eigenvalues of \(\Gamma_\sigma\) thus coincide precisely when the quaternion columns \(x_\sigma,y_\sigma\) are dependent. Unitarity ties the two signs together. If \(B\) is the upper-right block of \(M_R\), then \(D_+D_+^\dagger=I-BB^\dagger\) and \(D_-^\dagger D_-=I-B^\dagger B\). These matrices have the same eigenvalues, as do \(D_+D_+^\dagger\) and \(\Gamma_+\). Hence dependence for either sign implies dependence for both.

In that case every two-row minor would vanish. Averaging the minors over the two signs gives
\[
 \tfrac12\sum_{\sigma=\pm1}
 (x_{\sigma,i}y_{\sigma,j}-x_{\sigma,j}y_{\sigma,i})
 =\det(v_i,v_j)(s_is_j+w_iw_j).
\]
Regularity would force \(ss^T+ww^T\) to be diagonal. Its four diagonal entries are positive since every \(s_i\ne0\), yet its rank is at most two. This contradiction proves independence for both signs and distinct eigenvalues for both \(\Gamma_\pm\).

Choose a sign with \(\ell-\sigma\delta\ne0\). The coefficient of \(x_\sigma\) in \eqref{czapp:eq:d1Q} is then nonzero, so independence gives \(Q\ne0\). Hence \(r=Q/\|Q\|\) satisfies both matrix identities in \eqref{czapp:eq:d1gram}.

The remaining condition is orthogonality. To relate it to the cubic we will express the dot product using the scalar part of \(\rho\). First subtract the two Pauli vectors.
\[
 \begin{aligned}
 \Delta:=\ell\,\mathbf b(\Gamma_+-\Gamma_-)
 &=-4\mathbf v\big(g^\dagger X_u P+(X_d P)^\dagger h\big)
 =-4\mathbf v(g^\dagger\omega_q).
 \end{aligned}
\]
Since \((\omega_q)_i=(u_i^2-d_i^2)\rho_i-\beta_0g_i\), taking the imaginary part of \(z_i^2=e^{2i\phi}(u_i-id_i)^2\) gives
\[
 \kappa\rho=\sin(2\phi)(\omega_q+\beta_0 g)-2\delta\cos(2\phi)g .
\]
When \(\sin(2\phi)\ne0\), this puts \(\omega_q\) in the span of \(g,\rho\). All three-row minors therefore vanish. They are continuous in \(\phi\), so \(\operatorname{rank}[g\ \omega_q\ \rho]\le2\) even when \(\sin(2\phi)=0\).

Set \(A=g^\dagger\omega_q-(g\cdot\omega_q)I=(g\cdot\omega_q)I-\omega_q^\dagger g\). Then \(A=-i[\Delta]/4\). Multiplying the first expression by \(-g\) and the second by \(-\omega_q\) gives
\[
 -zA=(\omega_q\cdot z)g-(g\cdot z)\omega_q,\qquad z=g,\omega_q .
\]
This identity extends to \(z=\rho\) by the rank bound when \(g,\omega_q\) are independent. If they are dependent, both sides vanish for every \(z\).

Now \(h\cdot\rho=-\delta\), so \(\omega_q\cdot\rho=\ell^2-\delta^2\). Substituting \(z=\rho\) gives \(Q\) on the right by \eqref{czapp:eq:d1Q}. Taking the vector part and dotting with \(\Delta\) gives the second identity below.
\[
 4Q=\rho\,i[\Delta],\qquad
 4\mathbf v(Q)\cdot\Delta=\operatorname{sc}(\rho)\|\Delta\|^2 .
\]
The first identity and \(Q\ne0\) imply \(\Delta\ne0\). Since \(r=Q/\|Q\|\) and \(\mathbf b(\Gamma_+-\Gamma_-)=\Delta/\ell\), the dot product in \eqref{czapp:eq:d1gram} vanishes exactly when \(\mathbf v(Q)\cdot\Delta=0\). By the second identity, this is equivalent to \(\operatorname{sc}(\rho)=c(a,b)=0\). Thus every real root supplies both required conditions.
\end{proof}

\subsubsection{Constructing the two outer blocks}\label{czapp:sec:d1two}

Choose any real projective root of the cubic. The resulting \(p'\) and \(r\) let us build the first layer so that all four blocks share an eigenbasis on \(q_3\). We can then choose the gates of the second layer in this basis. Let \(Q_\sigma'\) be their product on branch \(\sigma\). Removing these layers from the input leaves \(P_+=V^\dagger Q_2(Q_+')^\dagger\) and \(P_-=V^\dagger Q_3(Q_-')^\dagger\). Their relative matrix is \(P_+^\dagger P_-=Q_+' M_R(Q_-')^\dagger\).

Our aim is to make the branches differ by a rotation on \(q_2\) alone. We will also set \(\tau(P_-^\dagger)=0\) so that, after a local change of basis, at most two Cartan interactions remain. Together these conditions will let us finish the input with Layer 3 and \(E_R\).

\begin{lemma}[First two input layers]\label{czapp:lem:d1two}
Under \eqref{czapp:eq:d1regular}, there exist two layers of the form \eqref{czapp:eq:d1layer} such that
\begin{equation}\label{czapp:eq:d1two}
 P_+^\dagger P_-=i[h_0]\otimes I,\qquad \|h_0\|=1,\qquad \tau(P_-^\dagger)=0.
\end{equation}
\end{lemma}

\begin{proof}
\emph{Layer 1.}
We first make each diagonal block commute with its adjoint. Choose \(p',r\) by Lemma~\ref{czapp:lem:d1cubic}. Both conditions in \eqref{czapp:eq:d1gram} are unchanged by \(r\mapsto-r\). If \(r\) is scalar, take the sign giving \(r=I\), set \(\beta'=0\) and \(J_0=I\), and choose a unit \(q'\perp\mathbf b(\Gamma_+-\Gamma_-)\). Otherwise take \(q'\) along \(\mathbf v(r)\) and \(J_0=R_{q'}(\beta')\) with \(J_0^{-2}=r\). In both cases the matrices \(D_\sigma'=J_0D_\sigma J_0\) satisfy
\[
 (D_\sigma')^\dagger D_\sigma'=J_0^\dagger\Gamma_\sigma J_0
 =J_0 r\Gamma_\sigma r^\dagger J_0^\dagger
 =D_\sigma'(D_\sigma')^\dagger .
\]
We now make the Gram matrices of the two blocks agree. They have the same eigenvalues, so their Pauli vectors \(a,b\) satisfy \(\|a\|=\|b\|>0\). The second condition in \eqref{czapp:eq:d1gram} gives \(q'\cdot a=q'\cdot b\) because \(J_0\) rotates about \(q'\). Thus their perpendicular components \(a_\perp,b_\perp\) have equal length.

Conjugation by \(E=R_{p'q'}(\gamma')\) rotates the vectors about \(q'\) by \(-2\gamma'\) and \(2\gamma'\), respectively. To bring them to the same point take
\[
 e^{4i\gamma'}=
 \frac{a_\perp\cdot b_\perp-iq'\cdot(a_\perp\times b_\perp)}{\|a_\perp\|^2}
\]
when \(a_\perp\ne0\). Otherwise take \(\gamma'=0\).

To see why this suffices, write \(E(I\otimes J_0)M_R(I\otimes J_0)E^\dagger\) in the \(p'\) basis. For each diagonal block \(D\) the products \(D^\dagger D\) and \(DD^\dagger\) equal the same matrix \(\Gamma\). Unitarity then gives \(B^\dagger B=BB^\dagger=I-\Gamma\) for either off-diagonal block \(B\). By \(B(B^\dagger B)=(BB^\dagger)B\) all four blocks commute with \(\Gamma\).

The distinct eigenvalues now matter. With \(m=\mathbf b(\Gamma)/\|\mathbf b(\Gamma)\|\) and \(\Pi_\sigma(m)=(I+\sigma[m])/2\), each block preserves the two one-dimensional eigenspaces of \([m]\). Grouping terms by these eigenspaces gives two blocks acting on \(q_2\). Their determinants multiply to one. Choose \(e^{2i\chi}\) equal to the first determinant, so the blocks are \(e^{i\sigma\chi}U_\sigma\) with \(U_\sigma\in\mathrm{SU}(2)\).

To use the same angle in both blocks in Layer 2, we still need equal traces after removing the phases. The unused angle \(\alpha'\) in Layer 1 controls these traces. Put \(J_1=R_{p'}(\alpha')\otimes J_0\). Since \(R_{p'}(\alpha')\otimes I\) commutes with \(E\), we obtain
\[
 EJ_1 M_R J_1 E^\dagger=\sum_{\sigma=\pm1} e^{i\sigma\chi}V_\sigma\otimes\Pi_\sigma(m),
 \qquad V_\sigma=R_{p'}(\alpha')U_\sigma R_{p'}(\alpha').
\]
By cyclicity of the trace, \(\operatorname{tr}V_+=\operatorname{tr}V_-\) if we solve
\[
 \operatorname{sc}(U_+-U_-)\cos(2\alpha')
 -p'\cdot\mathbf v(U_+-U_-)\sin(2\alpha')=0.
\]

\emph{Layer 2.}
The two matrices \(V_\sigma\) now have the same trace and determinant, hence the same eigenvalues. Order them alike and write \(V_\sigma=B_\sigma R_Z(\psi)B_\sigma^\dagger\), \(B_\sigma\in\mathrm{SU}(2)\). If the matrices are scalar, take \(B_\pm=I\). The eigenbases still allow a phase choice. Every member of the family
\[
 q(\varphi)=B_-R_Z(\varphi)B_+^\dagger=R_n(2\gamma)
\]
satisfies \(q(\varphi)V_+q(\varphi)^\dagger=V_-\). For scalar \(q(\varphi)\) take any unit \(n\). We split this change of basis equally between the two blocks. Indeed, \(D_0=R_{nm}(\gamma)\) acts on the two eigenspaces of \([m]\) by \(R_n(\pm\gamma)\).~Thus
\[
 \begin{aligned}
 V_\varphi&=R_n(\gamma)V_+R_n(-\gamma)=R_n(-\gamma)V_-R_n(\gamma),\\
 D_0(EJ_1 M_R J_1 E^\dagger)D_0^\dagger&=V_\varphi\otimes R_m(\chi).
 \end{aligned}
\]
Put \(J_2=R_n(\alpha)\otimes R_m(-\chi/2)\) and
\begin{equation}\label{czapp:eq:d1products}
 Q_\sigma'(\alpha)=D_0 J_2^\sigma E J_1^\sigma=T_\sigma(n,m;\alpha,-\chi/2,\gamma)\,T_\sigma(p',q';\alpha',\beta',\gamma').
\end{equation}
The two free angles have different roles. We choose \(\varphi\) to remove one Cartan interaction and \(\alpha\) to set the trace of the relative rotation. Let \(C_{\mathrm{in}}=EJ_1^\dagger Q_3^\dagger\). Then \(P_-^\dagger=D_0J_2^\dagger C_{\mathrm{in}}V\). Spin transpose reverses products, fixes \(D_0,V\), and sends \(J_2^\dagger\) to \(J_2\). Since \(J_2\) commutes with \(D_0\), cyclicity gives
\[
 \begin{aligned}
 \tau(P_-^\dagger)&=\operatorname{Im}\operatorname{tr}(D_0^2 C_{\mathrm{in}}V^2 C_{\mathrm{in}}^\natural),\\
 D_0^2&=\operatorname{sc}(q(\varphi))I_4+i[\mathbf v(q(\varphi))]\otimes[m].
 \end{aligned}
\]
Since \(q(\varphi)=q(0)\cos\varphi+q(\pi/2)\sin\varphi\), \(\tau(P_-^\dagger)=0\) is a linear homogeneous equation in \((\cos\varphi,\sin\varphi)\). It is independent of \(\alpha\), so we may solve it first to fix \(\gamma,n\).

The two factors \(R_m(-\chi/2)\) cancel \(R_m(\chi)\). Thus \(P_+^\dagger P_-\) is \(R_n(\alpha)V_\varphi R_n(\alpha)\otimes I\). Solving
\(\operatorname{sc}(V_\varphi)\cos(2\alpha)-(n\cdot\mathbf v(V_\varphi))\sin(2\alpha)=0\)
makes the first factor traceless, hence equal to \(i[h_0]\) for a unit \(h_0\).
\end{proof}

\emph{Fixing the plane on \(q_3\).} After the first two layers the branches differ by a rotation on \(q_2\) alone. Moving it through \(P_-\) can introduce two-qubit terms in its generator. We will adjust one angle in the second layer so that at most one such term remains, allowing us to choose the axis of \(E_R\) on \(q_3\). By \eqref{czapp:eq:d1trace}, one Cartan angle of \(P_-^\dagger\) is a multiple of \(\pi/2\). Its gate is a local Pauli product times a scalar. After a signed permutation of the axes, write
\[
 P_-^\dagger=\lambda(L_a\otimes L_b)R_{XX}(a_1)R_{YY}(a_2)(F_a\otimes F_b),
 \qquad |\lambda|=1.
\]
The scalar cancels in conjugation. Put \(r_\perp=O_{L_a}\hat z\). For \(b\perp r_\perp\), write \(O_{L_a}^T b=b_x\hat x+b_y\hat y\). Pauli multiplication gives
\begin{equation}\label{czapp:eq:d1transport}
 P_-([b]\otimes I)P_-^\dagger=[v]\otimes I+[d]\otimes[w_0],\qquad d=O_{F_a}^T\hat z,\quad d\cdot v=0,
\end{equation}
where
\[
 \begin{aligned}
 v&=O_{F_a}^T(b_x\cos(2a_2)\hat x+b_y\cos(2a_1)\hat y),\\
 w_0&=O_{F_b}^T(b_y\sin(2a_1)\hat x-b_x\sin(2a_2)\hat y).
 \end{aligned}
\]
Choosing the rotation axis perpendicular to \(r_\perp\) leaves at most one two-qubit term in~\eqref{czapp:eq:d1transport}. To reach that plane, replace \(\alpha\) by \(\alpha-t\) in \eqref{czapp:eq:d1products}. This multiplies \(Q_\sigma'\) on the left by \(R_n(-\sigma t)\otimes I\), leaving \(P_+'=P_+(R_n(t)\otimes I)\) and \(P_-'=P_-(R_n(-t)\otimes I)\). From \eqref{czapp:eq:d1two},
\[
 \begin{aligned}
 (P_+')^\dagger P_-'&=(h_c I+i[v_t])\otimes I,\qquad h_c=\sin(2t)(n\cdot h_0),\\
 v_t&=h_0+(\cos(2t)-1)(n\cdot h_0)n,\\
 O_{R_n(-t)}v_t&=\cos(2t)h_0+\sin(2t)(n\times h_0).
 \end{aligned}
\]
Taking the dot product of the last line with \(r_\perp\) and setting it to zero gives one equation in \(\cos(2t),\sin(2t)\). If \(v_t\ne0\), take \(b_0=v_t/\|v_t\|\) and \(b=O_{R_n(-t)}b_0\). If \(v_t=0\), the relative matrix is scalar, so we may choose any unit \(b\perp r_\perp\) and put \(b_0=O_{R_n(t)}b\). In both cases \(b\perp r_\perp\). With \((\cos 2\omega,\sin 2\omega)=(h_c,-\|v_t\|)\), \eqref{czapp:eq:d1transport} gives
\begin{equation}\label{czapp:eq:d1partial}
 P_+'=P_-'(R_{b_0}(2\omega)\otimes I),\qquad P_-'([b_0]\otimes I)(P_-')^\dagger=[v]\otimes I+[d]\otimes[w_0],\quad \|d\|=1,\ v\perp d.
\end{equation}
Set \(m_R=w_0/\|w_0\|\) if \(w_0\ne0\), and \(m_R=\hat z\) otherwise. Choose \(\eta,w\) with \([m_R]=D(\eta,w)ZD(\eta,w)^\dagger\), taking \(\eta=0\) at a pole. This fixes \(\mathcal P(\eta)\) on \(q_3\). We next choose the output gate \(E_L\) with its \(q_3\) axis in this plane. Its \(q_2\) axis will determine \(\mathcal P(\xi)\).

We want the output branches left after extracting \(E_L\) to be complex conjugates up to single-qubit gates. For this we turn \(\Omega_*\) into a tensor product of two Pauli matrices along unit axes. We can recognize this form directly from its coefficients.

For \(B\in\mathbb R^{3\times 3}\), write \(\mathcal T(B)=\sum_{j,k=1}^3 B_{jk}\sigma_j\otimes\sigma_k\). Direct Pauli multiplication yields
\begin{equation}\label{czapp:eq:d2cof}
 \mathcal T(B)^2=\|B\|_F^2 I_4-2\mathcal T(\operatorname{cof}B),
\end{equation}
where \(\operatorname{cof}B\) is the cofactor matrix. Hence any unitary \(\mathcal T(B)\) with real \(B\) satisfies \(\|B\|_F=1\) and \(\operatorname{cof}B=0\), so \(B=uv^T\) with \(u,v\in S^2\) and \(\mathcal T(B)=[u]\otimes[v]\).

\begin{lemma}[Output boundary in \(\mathcal P(\eta)\)]\label{czapp:lem:d2boundary}
For \(\Omega_*\) from Corollary~\ref{czapp:cor:V} and any \(\mathcal P(\eta)\), there exist \(m_L\in\mathcal P(\eta)\cap S^2\), \(n_L,u_a,u_b\in S^2\), and \(\lambda_L\in\mathbb R\) such that \(E_L=R_{n_Lm_L}(\lambda_L)\) satisfies \(E_L^\dagger\Omega_* E_L^\dagger=[u_a]\otimes[u_b]\).
\end{lemma}

\begin{proof}
By \eqref{czapp:eq:d2cof}, it suffices to remove the scalar term and all imaginary coefficients of the two-qubit terms. Spin transpose negates each one-body Pauli term and fixes each two-body term. Thus
\(\Omega_*=i\tau I_4+\mathcal T(B+iD)\) for real \(\tau,B,D\), extending \(\mathcal T\) by complex linearity. Lemma~\ref{czapp:prop:cartan} writes \(\Omega_*\) as a local conjugate of a Cartan gate. Since \(\operatorname{Re}\operatorname{tr}\Omega_*=0\), one angle has zero cosine. Call its sine \(\epsilon=\pm1\) and the other two angles \(b,c\). After relabeling the axes, the gate in these coordinates is
\[
 i\epsilon S_1 e^{ibS_2}e^{icS_3}
 =\epsilon\big(i\sin b\sin c\,I_4+i\cos b\cos c\,S_1
       +\cos b\sin c\,S_2+\sin b\cos c\,S_3\big).
\]
In this expansion only \(S_1\) can have an imaginary coefficient. Local conjugation rotates both coefficient matrices by the same left and right rotations. Thus either \(D=d\,pq^T\) with \(d>0\), \(p,q\in S^2\) and \(Bq=B^Tp=0\), or \(D=0\). In the latter case \(\cos b\cos c=0\), so at most one real two-qubit term survives and \(\operatorname{rank}B\le1\).

First take \(D=d\,pq^T\). Pick a unit \(m\in\mathcal P(\eta)\cap q^\perp\), and take a unit \(n\in p^\perp\) to be fixed below. Put \(P=[n]\otimes[m]\), \(E=e^{i\lambda P}\), and \((C,S)=(\cos 2\lambda,\sin 2\lambda)\). We have
\[
 \begin{aligned}
 E^\dagger\Omega_*E^\dagger
 &=\cos^2\lambda\,\Omega_*-\sin^2\lambda\,P\Omega_*P
       -\tfrac{iS}{2}\{P,\Omega_*\},\\
 \tfrac12\{P,\mathcal T(B)\}
 &=(n^TBm)I_4-\mathcal T([n]_\times B[m]_\times^T).
 \end{aligned}
\]
Here \(P\) commutes with \(\mathcal T(D)\) and \(n^TDm=0\). The product is fixed by spin transpose and has zero real scalar part. Its imaginary scalar and two-body coefficients are
\[
 C\tau-Sn^TBm,\qquad CD+S[n]_\times B[m]_\times^T.
\]
To cancel both expressions with one angle, we first reduce the matrix condition to a scalar one. The columns of \(B\) are in \(p^\perp\) and its rows are in \(q^\perp\). Crossing them with \(n\) and \(m\) therefore gives \([n]_\times B[m]_\times^T=k\,pq^T\), where \(k=n\cdot(B(q\times m)\times p)\).

The two equations for \(C,S\) now have a common unit solution if \(d\,n^TBm+\tau k=0\). This is one more linear constraint on \(n\). Choose it perpendicular to \(p\) and \(dBm+\tau(B(q\times m)\times p)\), which span at most a plane. Then \((C,S)=(-k,d)/\sqrt{k^2+d^2}\) cancels both expressions.

If \(D=0\), write \(B=nv_{\mathrm c}^T\) with \(\|n\|=1\), allowing \(v_{\mathrm c}=0\). Take \(m=\hat z\in\mathcal P(\eta)\). Since \([n]_\times B=0\), it suffices to solve \(C\tau-S(v_{\mathrm c}\cdot m)=0\).

In either case set \((n_L,m_L,\lambda_L)=(n,m,\lambda)\). The result \(E_L^\dagger\Omega_* E_L^\dagger\) is unitary of the form \(\mathcal T(B')\) with real \(B'\), hence equals \([u_a]\otimes[u_b]\) by \eqref{czapp:eq:d2cof}.
\end{proof}

\begin{proof}[Proof of Lemma~\ref{lem:real_cubic}]
We have left Layer 3 open so that the output block can choose the plane on \(q_2\). We now construct Layers 6--8, then use that plane to complete the input. Use the gate \(V\) from Corollary~\ref{czapp:cor:V}. Since \(M_R\) is regular, Lemma~\ref{czapp:lem:d1two} gives the first two layers. Choosing \(m_R\) from~\eqref{czapp:eq:d1partial} fixes the plane \(\mathcal P(\eta)\) on \(q_3\). Apply Lemma~\ref{czapp:lem:d2boundary} in that plane. Its \(n_L\) determines a plane \(\mathcal P(\xi)\) through \(\hat z\), with \(\xi=0\) allowed at a pole. We keep this plane for Layer 3.

\emph{The two output branches.}
Put \(W_+=Q_0VE_L^\dagger\) and \(W_-=Q_1VE_L^\dagger\). Spin transpose fixes \(E_L^\dagger\) and \(V\), so
\[
 \mathcal J W_+^T G^\dagger W_-=E_L^\dagger\Omega_* E_L^\dagger=[u_a]\otimes[u_b].
\]
Multiplication by \(G\bar W_+\mathcal J\) on the left gives
\[
 W_-=G\bar W_+(H_a\otimes H_b),\qquad H_a=Y[u_a],\qquad H_b=Y[u_b].
\]
We want the same single-qubit gates on both branches, leaving the complex conjugation in the middle. This requires splitting the factors on either side of \(\bar W_+\). Both \(H_j\) are symmetric special unitaries since \(Y[u_j]=(u_j)_y I+i((u_j)_z X-(u_j)_x Z)\). A symmetric special unitary of size two has a symmetric square root by halving its angle about an axis in the \(XZ\) plane. For \(I\) or \(-I\) use angle \(0\) or \(\pi/2\) about any permitted axis. Write \(G_b=C_bC_b^T\) and \(H_j=D_j^TD_j\) this way.

Only \(G_a\) may have a skew-symmetric part. We isolate it in one \(Y\) rotation. Write \(G_a=g_0 I+i[g]\). Choose \(\sin\delta=g_y\), \(\cos\delta=c=\sqrt{1-g_y^2}\). If \(c>0\), let \(C_a\) be a symmetric square root of \((g_0I+ig_xX+ig_zZ)/c\). If \(c=0\), set \(C_a=I\). Then \(C_aYC_a^T=Y\) gives \(C_a R_Y(\delta)C_a^T=G_a\). Substitution yields
\begin{equation}\label{czapp:eq:d2paired}
\begin{aligned}
 \mathcal L&=\operatorname{diag}(W_+,W_-)=(I\otimes C_{\mathrm o})\mathcal D_A(I\otimes C_{\mathrm i}),\\
 \mathcal D_A&=\operatorname{diag}\big(A,(R_Y(\delta)\otimes I)\bar A\big),
 \end{aligned}
\end{equation}
where \(C_{\mathrm o}=C_a\otimes C_b\), \(C_{\mathrm i}=D_a\otimes D_b\), and \(A=C_{\mathrm o}^\dagger W_+ C_{\mathrm i}^\dagger\).

\emph{Layer 6.}
We want both branches of \(\mathcal D_A\) to reduce to single-qubit gates on \(q_3\) controlled by \(q_2\). To find the required change of basis, we ask which input observable becomes \(Y\otimes I\) after applying \(A\). We write \(m_j\) for the axis on \(q_3\) in layers \(j=6,7,8\). Expand the traceless Hermitian matrix \(O_A\), whose square is the identity, as
\[
 O_A=A^\dagger(Y\otimes I)A=[a]\otimes I+I\otimes[b]+\mathcal T(B).
\]
Using \eqref{czapp:eq:d2cof}, the one-body and two-body terms of \(O_A^2=I_4\) give
\[
 Bb=B^Ta=0,\qquad \operatorname{cof}B=ab^T .
\]
If we eliminate the term \(I\otimes[b]\), all cofactors of the new \(B\) vanish. The two-qubit part then reduces to a single product. Pick a unit \(m_6\in\operatorname{span}\{\hat x,\hat z\}\cap b^\perp\) and put \(E=e^{i\omega_6 Y\otimes[m_6]}\). Taking half the partial trace over \(q_2\) in \(E^\dagger O_AE\) gives the Pauli vector
\[
 b\cos(2\omega_6)+(m_6\times B^T\hat y)\sin(2\omega_6).
\]
Only the \(Y\) row of \(B\) contributes to the commutator. For \(b=0\) take \(\omega_6=0\). Otherwise \(Bb=0\) and the choice of \(m_6\) give \(m_6,B^T\hat y\in b^\perp\). Hence their cross product is parallel to \(b\). We can cancel the entire vector by solving one scalar equation for \(\cos(2\omega_6),\sin(2\omega_6)\).

The new correlation matrix has zero cofactor matrix and thus rank at most one. Squaring the transformed involution gives
\[
 \begin{aligned}
 E^\dagger O_A E&=[a']\otimes I+[c]\otimes[d_0],\\
 \|d_0\|&=1,\qquad a'\cdot c=0,\qquad \|a'\|^2+\|c\|^2=1 .
 \end{aligned}
\]
To leave only \(Y\) rotations between the last three layers on \(q_3\), we need both axes \(m_6,m_7\) in the \(XZ\) plane. We have already chosen \(m_6\) there. If the correlation matrix is zero take \(c=0\) and any unit \(d_0\). Put \(R=R_{m_6}(\rho)\) and \([m_7]=R^\dagger[d_0]R\). Since \((m_6)_y=0\), the equation
\[
 (d_0)_y\cos(2\rho)+(m_6\times d_0)_y\sin(2\rho)=0
\]
puts \(m_7\) in the \(XZ\) plane. Choose \(L\in\mathrm{SU}(2)\) sending \(Z,X\) to the directions of \(a',c\), respectively. If either vector vanishes, complete the other to an oriented orthonormal frame. Choose \((\cos 2\kappa,-\sin 2\kappa)=(\|a'\|,\|c\|)\) and put \(S_\kappa=e^{i\kappa Y\otimes[m_7]}\). Then
\[
 \begin{aligned}
 S_\kappa(Z\otimes I)S_\kappa^\dagger
 &=\cos(2\kappa)Z\otimes I-\sin(2\kappa)X\otimes[m_7]\\
 &=(L\otimes R)^\dagger E^\dagger O_AE(L\otimes R).
 \end{aligned}
\]
Set \(T_+=E(L\otimes R)S_\kappa\) and \(T_-=\bar T_+(iY\otimes I)\). By \(T_+^\dagger O_AT_+=Z\otimes I\) and \(fZf^\dagger=Y\), the first branch \((f^\dagger\otimes I)AT_+\) commutes with \(Z\otimes I\), so it is block diagonal. The second follows by complex conjugation. The factor \(iY\) exchanges its two columns of blocks. Since \(f^\dagger\bar f=-iX\),
\[
 \begin{aligned}
 (f^\dagger\otimes I)AT_+&=\operatorname{diag}(B_0',B_1'),\\
 (f^\dagger\otimes I)\bar A T_-&=(-iX\otimes I)\operatorname{diag}(\bar B_0',\bar B_1')(iY\otimes I)\\
 &=\operatorname{diag}(i\bar B_1',-i\bar B_0').
 \end{aligned}
\]
Write \(B_j'=e^{i\phi_j}U_j\), with \(e^{2i\phi_j}=\det B_j'\) and \(U_j\in\mathrm{SU}(2)\). Using \(f^\dagger R_Y(\delta)f=R_Z(\delta)\) gives, in the order \(00,01,10,11\) on \(q_1,q_2\),
\[
 \begin{aligned}
 \mathcal B&:=(f^\dagger)_2\mathcal D_A\operatorname{diag}(T_+,T_-)\\
 &=\operatorname{diag}(\zeta_0 U_0,\zeta_1 U_1,\zeta_2\bar U_1,\zeta_3\bar U_0),\\
 (\zeta_0,\zeta_1,\zeta_2,\zeta_3)
 &=\big(e^{i\phi_0},e^{i\phi_1},ie^{i(\delta-\phi_1)},-ie^{-i(\delta+\phi_0)}\big).
 \end{aligned}
\]
In particular \(\prod_j\zeta_j=1\).

We must still implement the inverse basis change. The factor \(iY\) in \(T_-\) lets us use the fixed \(\pi/4\) coupling in Layer 6. With \([n_0]=L^\dagger YL\) we claim
\[
 \operatorname{diag}(T_+^\dagger,T_-^\dagger)
 =S_\kappa^\dagger(R_{n_0}(-\pi/4))_2
   T(n_0,m_6;\pi/4,-\rho,-\omega_6)(L^\dagger)_2.
\]
On branch \(\sigma\) the right side is
\[
 S_\kappa^\dagger
 \big(R_{n_0}((\sigma-1)\pi/4)L^\dagger\otimes R_{m_6}(-\sigma\rho)\big)E^\dagger.
\]
For \(\sigma=1\) this is \(T_+^\dagger\). For \(\sigma=-1\), use \([n_0]L^\dagger=L^\dagger Y=YL^T\). Both \(E,S_\kappa\) are real, \(S_\kappa\) commutes with \(Y\otimes I\), and \(R^T=R\). The product becomes \((-iY\otimes I)T_+^T=T_-^\dagger\). The remaining \(S_\kappa^\dagger\) will enter Layer 7.

\emph{Common axis for Layer 8.}
Layer 8 can couple \(q_3\) to both controls about one axis. We therefore use two angles of Layer 7 to make the four blocks of \(\mathcal B\) differ only by rotations about that axis and by phases. Write \(R_{j,7}(t)=\exp(it Z_j[m_7]_3)\). Multiply \(\mathcal B\) on the right by \(R_{1,7}(\beta_7)R_{2,7}(t_7)\). The block on \(jk\) is \(\zeta_{2j+k} N_{jk}\). Since \([m_7]\) is real, the special unitary parts are
\[
 \begin{aligned}
 \widetilde U_0&=U_0 R_{m_7}(\beta_7),\qquad \widetilde U_1=U_1 R_{m_7}(\beta_7),\qquad D_t=R_{m_7}(t_7),\\
 (N_{00},N_{01},N_{10},N_{11})
   &=(\widetilde U_0D_t,\widetilde U_1D_t^\dagger,\overline{\widetilde U}_1 D_t,\overline{\widetilde U}_0 D_t^\dagger).
 \end{aligned}
\]
We choose \(\beta_7\) so that \(p=\widetilde U_0^\dagger\widetilde U_1\) is symmetric. This will determine \(N_{11}\) from the other three blocks. Let \(z=\mathbf v(U_0^\dagger U_1)\). Conjugating by \(R_{m_7}(-\beta_7)\) rotates \(z\) about \(m_7\) through \(2\beta_7\). Its new \(Y\) component is zero if
\[
 z_y\cos(2\beta_7)+(m_7\times z)_y\sin(2\beta_7)=0,
\]
since \((m_7)_y=0\). Now \(\bar p p=I\), and for every \(t_7\) we have
\[
 N_{10}N_{00}^\dagger N_{01}
 =\overline{\widetilde U}_1 \widetilde U_0^\dagger \widetilde U_1 D_t^\dagger
 =\overline{\widetilde U}_0\bar p p D_t^\dagger=N_{11}.
\]

It remains to make the two changes from \(N_{00}\) to \(N_{01}\) and \(N_{10}\) commute. Let \(s=\widetilde U_0^\dagger\overline{\widetilde U}_0\). It is symmetric, as is \(D_t\). Put
\[
 P=N_{00}^\dagger N_{01}=D_t^\dagger pD_t^\dagger,\qquad
 Q=N_{00}^\dagger N_{10}=D_t^\dagger s\bar p D_t .
\]
The first matrix is already symmetric for every \(t_7\). Make the second symmetric by the same equation with \(z=\mathbf v(s\bar p)\) and \(t_7\) in place of \(\beta_7\). We can now prove that \(P,Q\) commute by taking the transpose of their product. Indeed,
\[
 QP=D_t^\dagger s\bar p pD_t^\dagger=D_t^\dagger sD_t^\dagger .
\]
Thus \(QP=(QP)^T=PQ\). By \eqref{czapp:eq:pauli}, \(\mathbf v(P)\times\mathbf v(Q)=0\). Both vectors lie in the \(XZ\) plane, so either nonzero vector gives a common unit axis \(m_8\) after normalization. If both vanish take \(m_8=\hat z\).

To make the two control bits select opposite angles, split each rotation into two equal parts. Choose \(H_B=R_{m_8}(\chi_B)\), \(H_C=R_{m_8}(\chi_C)\) with \(H_B^2=P\), \(H_C^2=Q\). For a scalar block take the square root along this same axis. Then
\[
 N_{jk}=N_{00}H_B^{2k}H_C^{2j}
     =(N_{00}H_BH_C)H_C^{-(-1)^j}H_B^{-(-1)^k}.
\]
Choose the phases by
\[
 e^{2i\alpha_8}=\zeta_0\zeta_1,\qquad
 e^{2i\sigma_8}=\zeta_0\zeta_2,\qquad
 e^{i\gamma_8}=\zeta_0 e^{-i(\alpha_8+\sigma_8)} .
\]
The phase on \(jk\) is \(e^{i((-1)^j\alpha_8+(-1)^k\sigma_8+(-1)^{j+k}\gamma_8)}=\zeta_{2j+k}\). Substitution gives the first three phases, and their product fixes the fourth. Therefore
\[
 \begin{aligned}
 K_{\mathrm{out}}&=R_Z(\alpha_8)\otimes R_Z(\sigma_8)\otimes(N_{00}H_BH_C),\\
 \mathcal B R_{1,7}(\beta_7)R_{2,7}(t_7)
   &=K_{\mathrm{out}}T(\hat z,m_8;\gamma_8,-\chi_C,-\chi_B).
 \end{aligned}
\]

\emph{Layer 7.}
Undo the two right multiplications. On the \(\sigma\) eigenspace of \([m_7]_3\), the product \(R_{2,7}(-t_7)S_\kappa^\dagger\) acts on \(q_2\) as
\[
 J_\sigma=R_Z(-\sigma t_7)R_Y(-\sigma\kappa),\qquad \sigma=\pm1.
\]
We need a common gate on the right, with inverse rotations on the left. Taking a square root of the relative gate gives exactly this form. Choose \(J_7=R_{a_7}(\psi)\) with \(J_7^2=J_+J_-^\dagger\) and set \(C_m=J_7^\dagger J_+\). Then \(J_7 C_m=J_+\) and \(J_7^\dagger C_m=(J_+J_-^\dagger)^\dagger J_+=J_-\). The \(13\) rotation commutes with the other factors. Hence
\[
 R_{1,7}(-\beta_7)R_{2,7}(-t_7)S_\kappa^\dagger
 =T(a_7,m_7;0,-\beta_7,\psi)(C_m)_2.
\]
Substitution into \eqref{czapp:eq:d2paired} gives
\begin{equation}\label{czapp:eq:d2output}
 \begin{aligned}
\mathcal L&=(I\otimes C_{\mathrm o})(f)_2 K_{\mathrm{out}}T(\hat z,m_8;\gamma_8,-\chi_C,-\chi_B)\\
 &\quad\times T(a_7,m_7;0,-\beta_7,\psi)\big(C_m R_{n_0}(-\pi/4)\big)_2\\
 &\quad\times T(n_0,m_6;\pi/4,-\rho,-\omega_6)(L^\dagger)_2(I\otimes C_{\mathrm i}).
 \end{aligned}
\end{equation}
The axes \(m_6,m_7,m_8\) lie in the \(XZ\) plane. Choose a frame \(F_j=R_Y(\theta_j)\) for each \(m_j\). The gates on \(q_3\) between adjacent layers are \(F_{j+1}^\dagger F_j=R_Y(\theta_j-\theta_{j+1})\) for \(j=6,7\), as in Fig.~\ref{fig:arch}.

\emph{Layer 3.}
The output axis \(n_L\) has now fixed the plane \(\mathcal P(\xi)\) on \(q_2\). On the input side, \eqref{czapp:eq:d1partial} left just one two-qubit term, \([d]\otimes[w_0]\). We will cancel it with \(E_R=R_{n_Rm_R}(\lambda_R)\), keeping the axis \(m_R\) already chosen on \(q_3\) and choosing \(n_R\) in \(\mathcal P(\xi)\).

Choose a unit \(n_R\in\mathcal P(\xi)\cap d^\perp\). Two planes through the origin in three dimensions share at least one line. Put \(\rho_0=\|w_0\|\) so that \(w_0=\rho_0m_R\). Split \(v=v_\parallel+v_\perp\) along \(n_R\) and write \(C=\cos(2\lambda_R)\) and \(S=\sin(2\lambda_R)\). The parallel term commutes with the generator of \(E_R\), whereas the other two terms anticommute with it. Thus
\[
 \begin{aligned}
 E_R^\dagger\big([v]\otimes I+[d]\otimes[w_0]\big)E_R
 &=[v_\parallel+Cv_\perp+\rho_0 S(n_R\times d)]\otimes I\\
 &\quad+[\rho_0 Cd+S(n_R\times v)]\otimes[m_R].
 \end{aligned}
\]
Since \(n_R,v\) lie in \(d^\perp\), \(n_R\times v\) is parallel to \(d\). Hence a single scalar equation cancels the entire two-qubit term, namely
\(\rho_0 C+(d\cdot(n_R\times v))S=0\).
Call the result \([a]\otimes I\). Its square is \(I_4\), so \(\|a\|=1\).

Put \(W'=E_R^\dagger P_-'\) and \(W_c=(R_a(\omega)\otimes I)W'\). By \eqref{czapp:eq:d1partial}, \(W'\) carries \([b_0]\otimes I\) to \([a]\otimes I\) by conjugation. Hence
\[
 E_R^\dagger P_+'=(R_a(\omega)\otimes I)W_c,\qquad
 E_R^\dagger P_-'=(R_a(-\omega)\otimes I)W_c.
\]
The only remaining task is to fit the common gate \(W_c\) in the same layer as these opposite rotations. The conjugation identity still holds for \(W_c\). Using frames \(B_a,B_{b_0}\), the matrix \((B_a^\dagger\otimes I)W_c(B_{b_0}\otimes I)\) commutes with \(Z\otimes I\) and has determinant one. Write it as \(\operatorname{diag}(e^{i\zeta}L_+,e^{-i\zeta}L_-)\) with \(e^{2i\zeta}\) the first block determinant and \(L_\pm\in\mathrm{SU}(2)\).

Apply the square-root construction from Layer 7. Choose \(J_b=R_b(\delta_b)\) with \(J_b^2=L_+L_-^\dagger\) and put \(L_0=J_b^\dagger L_+\). Then \(L_\pm=J_b^{\pm1}L_0\). Restoring the frames gives
\[
 W_c=R_{ab}(\delta_b)k,\qquad k=(R_a(\zeta)B_aB_{b_0}^\dagger)\otimes L_0.
\]
Combining the two branches with \eqref{czapp:eq:d1products} gives
\begin{equation}\label{czapp:eq:d2input}
\begin{aligned}
 \mathcal R&=(I\otimes E_R^\dagger V^\dagger)\mathcal D_R\\
 &=T(a,b;\omega,0,\delta_b)(I\otimes k)\,T(n,m;\alpha-t,-\chi/2,\gamma)\,T(p',q';\alpha',\beta',\gamma').
 \end{aligned}
\end{equation}
Both three-layer products therefore use the same pair of planes. The input construction fixed \(\eta\), the output gate \(E_L\) supplied \(\xi\), and the last step chose \(E_R\) for this \(\xi\). Lemma~\ref{czapp:lem:d1center} now applies to \(\mathcal M\).
\end{proof}

\begin{proof}[Proof of Theorem~\ref{thm:surjectivity}]
We have built the three blocks. To prove that the circuit in Fig.~\ref{fig:arch} realizes every target, we must check its single-qubit gates and its three fixed coupling angles, then remove the regularity condition.

Apply Lemma~\ref{lem:compatible_axes} with the output circle in the \(XZ\) plane. We can take \(S_y=R_Y(y_0)\), since changing the output frame by a diagonal phase preserves \(F(X_L)=0\). First assume the chosen \(M_R\) is regular. Lemma~\ref{lem:real_cubic} gives three layers at each end. The axes satisfy the coplanarity conditions of Lemma~\ref{czapp:lem:d1center}, which gives the middle two layers. In~\eqref{eq:3_2_3_split}, restoring the phases and the two bases on \(q_1\) gives
\[
 U=(S_yR_Z(\alpha_L))_1\,\mathcal L\,\mathcal M\,\mathcal R\,
       (R_Z(\alpha_R)S_x^\dagger)_1 .
\]
On \(q_1\) we must obtain the same fixed gate at both ends of the middle block. The outer modules preserve \(Z_1\). Move the two control phases to the center in \eqref{czapp:eq:d1center} and use
\[
 \begin{aligned}
 f^\dagger R_Z(\alpha_R)&=G_\circ R_Z(\alpha_R-\pi/4),\\
 R_Z(\alpha_L)R_Y(-\pi/4)f&=R_Z(\alpha_L-\pi/2)G_\circ .
 \end{aligned}
\]
Move the residual phases back to the ends. Including the phase \(\alpha_8\) of \(K_{\mathrm{out}}\) gives
\[
 \begin{aligned}
 K_{0,1}&=R_Z(\alpha_R-\pi/4)S_x^\dagger,\qquad K_{3,1}=K_{5,1}=G_\circ,\\
 K_{8,1}&=R_Y(y_0)R_Z(\alpha_L-\pi/2+\alpha_8),\qquad
 K_{j,1}=I\quad(j=1,2,4,6,7).
 \end{aligned}
\]
Conjugating each \(T\) into the computational basis places its two frames in the adjacent local gates. Reading \eqref{czapp:eq:d2input}, \eqref{czapp:eq:d1center}, and \eqref{czapp:eq:d2output} in execution order gives the couplings
\begin{equation}\label{czapp:eq:d2layers}
 \begin{array}{c|cccccccc}
 j & 1 & 2 & 3 & 4 & 5 & 6 & 7 & 8 \\ \hline
 12 & \alpha' & \alpha-t & \omega & v_2' & u_2' & +\pi/4 & 0 & \gamma_8 \\
 13 & \beta' & -\chi/2 & 0 & v_3' & u_3' & -\rho & -\beta_7 & -\chi_C \\
 23 & \gamma' & \gamma & \delta_b & \lambda_R & \lambda_L & -\omega_6 & \psi & -\chi_B
 \end{array}
\end{equation}
\emph{Reducing the single-qubit parameters.} For a single-qubit gate \(K\) take \(e^{i\chi}=K_{00}/|K_{00}|\) if \(K_{00}\ne0\), and \(1\) otherwise. Then \(K=R_Z(\chi)K'\), where \(K'\) has real diagonal and hence zero \(Z\) coordinate. Its first three coordinates in \eqref{eq:quat_su2} lie on \(S^2\).

Each extracted \(R_Z\) commutes with the next parallel-\(ZZ\) layer. Move it forward into the next local gate. On \(q_2\) do this at \(j=0,\ldots,7\), ending at \(K_{8,2}\). On \(q_3\) stop after \(j=4\) and absorb the phase in \(K_{5,3}\). This preserves the two \(R_Y\) rotations at \(K_{6,3},K_{7,3}\).

The unrestricted slots are \(K_{0,1},K_{8,2},K_{5,3},K_{8,3}\). The two sweeps give \(8+5=13\) slots on \(S^2\). There are \(21\) free couplings, two angles at \(K_{8,1}\), and two \(Y\) rotations on \(q_3\). This is exactly \(\mathcal X=(S^3)^4\times(S^2)^{13}\times(S^1)^{25}\) in \eqref{eq:param_manifold}. Hence \(U=\Phi(q)\) for some \(q\in\mathcal X\).

\emph{Removing the regularity condition.} If \(M_R\) fails \eqref{czapp:eq:d1regular}, we vary one input branch to approach the target by circuits already covered by our construction.

Fix a compatible CSD of an arbitrary target. Keep both frames, the output blocks, \(\Theta\) and the scalar phases fixed. In a Cartan expansion of \(M_R\) write \(P_aL_a=q(r)\) and put
\[
 \gamma(h)=\gamma+h(1,2,4),\qquad
 P_a(h)=q\!\left(\frac{r+h\mathbf 1}{\|r+h\mathbf 1\|}\right)L_a^\dagger,
 \qquad \mathbf 1=(1,1,1,1)^T.
\]
Keep the other local factors fixed to define \(M_R(h)\). Each coordinate of \(r+h\mathbf 1\) has at most one zero. The remaining exceptional cases are \(\gamma_j(h)\in(\pi/2)\mathbb Z\) or \(\gamma_k(h)\pm\gamma_l(h)\in(\pi/2)\mathbb Z\) with \(k\ne l\), by the formula for \(\Delta_R\). All these affine functions have nonzero slope. On any bounded interval they take values in \((\pi/2)\mathbb Z\) only finitely often. The denominator in \(P_a(h)\) tends to \(1\). Thus we can take \(h_j\downarrow0\) with \(M_R(h_j)\) regular.

In the fixed CSD replace only \(Q_2\) by \(Q_2(h_j)=Q_3M_R(h_j)^\dagger\). The balance and output symmetry conditions are unchanged. This defines targets \(U(h_j)\in\mathrm{SU}(8)\) covered by the regular construction. Unitary invariance gives
\[
 \|U(h_j)-U\|_F=\|Q_2(h_j)-Q_2\|_F
   =\|M_R(h_j)-M_R\|_F\longrightarrow0 .
\]

We can also retain the factorization of Lemma~\ref{main:ends} in the limit. For each $h_j$, Lemma~\ref{lem:real_cubic} supplies $V,E_R,E_L$, the four unit axes and the three layers at each end. Take all angles modulo $2\pi$. The angles, axes and single-qubit gates range over circles, spheres and $\mathrm{SU}(2)$. Their finite product is compact, so a single subsequence makes all of them converge. Each coplanarity condition is the vanishing of a $3\times3$ determinant and persists in the limit. Taking limits in Eq.~\eqref{eq:3_2_3_split} and in the two outer circuit products gives $V,E_R,E_L,\mathcal R,\mathcal L$ for the original decomposition. This proves Lemma~\ref{main:ends}.

Write \(U(h_j)=\Phi(q_j)\). Since \(\mathcal X\) is compact, a subsequence of \(q_j\) converges to a parameter \(q_*\) of the same circuit. Continuity gives \(\Phi(q_*)=U\). The limiting circuit therefore realizes the original target exactly.

Finally, each gate has entries polynomial in the sphere coordinates, so \(\Phi\) is smooth. Both \(\mathcal X\) and \(\mathrm{SU}(8)\) have dimension \(63\). By Sard's theorem the image of a smooth map from a lower-dimensional manifold has measure zero in \(\mathrm{SU}(8)\). The circuit therefore attains the dimension~bound.
\end{proof}

Two steps in the proof rely on existence arguments. We used a common zero theorem to choose the bases and a limit to handle inputs that fail the regularity test. Appendix~\ref{czapp:B} chooses a nearby unitary for which we can find the bases by bisection and construct both ends of the circuit directly.


\section{Proof of the deterministic compilation bound}\label{czapp:B}

We prove Theorem~\ref{thm:compiler} by following Algorithm~\ref{czapp:alg:compiler} from its finite input to the encoded gates. We keep a rounded input \(\widehat R\) for the final check. When the local bases pass the three tests below, we use the diagonal phases in those bases. Otherwise we choose a nearby unitary \(U_*\) for which the equations for the bases have simple solutions.

We prove that each interval update keeps a solution, bound the number of updates and recover the gates. Both constructions use the same encoding and error check. The last step counts the bit operations and compares the length of the encoding with the lower bound.

For a tolerance \(0<\varepsilon<1\), set \(p=\lceil\log_2(1/\varepsilon)\rceil\). For \(\varepsilon\ge1\), take \(p=1\). We measure each error relative to \(\varepsilon_p=2^{-p}\). Equation~\eqref{czapp:eq:e1input} specifies the input accuracy.

A Gaussian rational has rational real and imaginary parts. We use \(\|\cdot\|_F\) for the Frobenius norm and \(\widetilde O\) to suppress logarithmic factors.

\subsection{Preparing the input}\label{czapp:B1}

For a given \(p\ge1\) the compiler receives \(R_0\in\mathbb Q[i]^{8\times 8}\) of total bit length \(L\) satisfying
\begin{equation}\label{czapp:eq:e1input}
 \|R_0-U\|\le\varepsilon_0\le 2^{-p-37},\qquad U\in\mathrm{SU}(8).
\end{equation}
Such inputs exist with \(L=O(p)\). For example, rounding each real and imaginary part of \(U\) to the nearest multiple of \(2^{-p-40}\) gives \(\|R_0-U\|\le\|R_0-U\|_F\le\sqrt{128}\,2^{-p-41}<2^{-p-37}\).
Rounding the \(128\) real coordinates of \(R_0\) to the nearest multiples of \(1/S_0\) with \(S_0=2^{p+44}\) (ties to even) produces the matrix \(\widehat R\) satisfying
\begin{equation}\label{czapp:eq:e1grid}
 \|\widehat R-R_0\|_F\le\frac{\sqrt{128}}{2S_0}<\frac{6}{S_0},\qquad \|\widehat R-U\|<\frac{134}{S_0}.
\end{equation}

\subsubsection{A direct construction from diagonal phases}\label{sec:diagtest}
\begingroup
A diagonal unitary preserves all three bit values. After a change of local bases this means that measuring the output bit in a suitable basis gives the same probabilities as measuring the corresponding input bit in its own basis. We test this condition on the rounded matrix before looking for the bases of a CSD.

\begin{lemma}[Direct synthesis]\label{lem:diagonal}
Suppose for each wire \(i\) there are unit vectors \(w_i,v_i\) such that
\begin{equation}\label{eq:axisres}
 \|[w_i]_i\widehat R-\widehat R[v_i]_i\|_F\le\varepsilon_p/16 .
\end{equation}
Here \([w_i]_i\) acts on wire \(i\) alone. We can then construct a circuit of the form in Fig.~\ref{fig:arch} at Frobenius distance less than \(0.059\,\varepsilon_p\) from \(U\), before rounding its gates.
\end{lemma}

\begin{proof}
Let \(L,R\) be products of single-qubit special unitaries carrying \(Z\) to the output and input axes. Put \(U'=L^\dagger U R\), \(\widehat R'=L^\dagger\widehat R R\) and \(\Delta=140/S_0\). For every off-diagonal entry the row and column labels differ in at least one bit. The corresponding commutator \([Z_i,U']\) multiplies that entry by \(2\) or \(-2\). Summing the three squared norms gives
\[
 h=\|\operatorname{offdiag}U'\|_F
 \le \tfrac{\sqrt3}{2}(\varepsilon_p/16+2\sqrt8\,\Delta)<0.0542\,\varepsilon_p .
\]
Each diagonal entry has modulus at least \(\sqrt{1-h^2}\). Normalize the diagonal entries of \(\widehat R'\) to get a diagonal unitary \(D\). Replacing \(U'_{jj}\) by its phase costs at most \(\sum_{k\ne j}|U'_{jk}|^2\), and using the measured phase instead costs at most \(2\Delta/|U'_{jj}|<3\Delta\). Hence
\[
 a=\|D^\dagger U'-I\|_F\le h+h^2+3\sqrt8\,\Delta<0.0557\,\varepsilon_p .
\]

To restore determinant one, replace the last entry of \(D\) by the conjugate product of the first seven. Write \(D_*\) for the result and \(\phi_j\) for the principal eigenphases of \(D^\dagger U'\). The trace of \(D^\dagger\widehat R'\) is real, so \(|\sum_j\sin\phi_j|\le8\Delta\). Integrating \(1-\cos t\) on \([0,|\phi_j|]\) gives \(|\phi_j-\sin\phi_j|\le\pi(1-\cos\phi_j)\). Therefore
\[
 \|D_*-D\|_F=|1-\det D|\le\big|\textstyle\sum_j\phi_j\big|
 \le8\Delta+\pi a^2/2 .
\]
Adding \(a\) and using \(\varepsilon_p\le1/2\) proves the claimed error for \(LD_*R^\dagger\).

We now fit this product into the specified layers. Choose eighth roots \(q_j\) of the first seven diagonal entries of \(D_*\), starting at \(j=0\), and set \(q_7=\prod_{j<7}\bar q_j\). For nonzero three-bit masks \(m\), set
\[
 e^{i\beta_m}=\prod_{j=0}^7 q_j^{(-1)^{m\cdot j}},\qquad
 Z_m=\prod_{i:m_i=1}Z_i .
\]
On basis state \(x\), the exponent of \(q_j\) in \(\prod_{m\ne0}R_{Z_m}(\beta_m)\) is \(8\mathbf1_{\{x=j\}}-1\). Since \(\prod q_j=1\), the product equals \(D_*\).

Only \(Z_1Z_2Z_3\) needs more than a pair. Put \(F=\exp(i\pi(I-Z_1)X_2/4)\). Conjugating \(Z_2\) by \(F\) or \(F^\dagger\) gives \(Z_1Z_2\). We implement \(F\) in layer 1 and \(F^\dagger\) in layer 3, each by rotating the second wire to change \(Z_2\) into \(X_2\). Between them we apply \(R_{Z_2}(\beta_{110})R_{Z_2Z_3}(\beta_{111})\). This supplies both masks \(110,111\). Mask \(101\) commutes with \(F\) and fits in layer 1. Mask \(011\) uses layer 4. The single-wire rotations follow \(R^\dagger\) at the input. Layer 8 cancels the fixed coupling in layer 6.

There are two fixed gates on the first wire. We account for them by choosing \(L\). Indeed, \(G_\circ^2\) carries \(Z\) to \(-X\). For \(w_1=(x,y,z)\), take \((\cos2\beta,\sin2\beta)=(\sqrt{x^2+z^2},y)\) and let \((\cos2\alpha,\sin2\alpha)\) point along \((-x,-z)\), using \((1,0)\) if both entries vanish. Then \(R_Y(\alpha)R_Z(\beta)G_\circ^2\) carries \(Z\) to \([w_1]\) and uses precisely the two available output angles. Move the other local \(Z\) rotations forward as in Appendix~\ref{czapp:A2}.
\end{proof}

To find axes, fix one wire and let \(\Pi\) project onto the operators on that wire in the Frobenius inner product. Set
\[
 Q(x)=(I-\Pi)(\widehat R^\dagger[x]\widehat R),\qquad
 G_{jk}=\operatorname{Re}\operatorname{tr}(Q(e_j)^\dagger Q(e_k)).
\]
If the target is diagonal in local bases, the desired output axis gives zero residual for the exact matrix. In the transverse plane the four pairs of diagonal phases act as four rotations. Their average acts as multiplication by a complex scalar, so projection shortens every transverse direction by the same factor. Thus the exact Gram matrix in the output basis has the form \(\operatorname{diag}(t^2,t^2,0)\). Its trace times \(I\) minus twice the matrix picks out the desired axis when \(t\ne0\). When \(t=0\) every direction works.

Accordingly, let \(w\) be the longest column of \(\operatorname{tr}(G)I-2G\), taking the first on a tie and \(e_3\) for the zero matrix. Put \(M=S_0\widehat R\), \(\sigma=(X,Y,Z)\) and \(v_j=\operatorname{Re}\operatorname{tr}(M^\dagger[w]M\sigma_j)\). For \(v\ne0\), its direction minimizes the residual for the chosen output axis, by expanding the square. With both vectors normalized, \eqref{eq:axisres} is equivalent to
\[
 2\|M\|_F^2-2^{80}\le 2\|v\|/\|w\| .
\]
Test the sign of the left side before squaring. Clearing denominators makes this an integer comparison. We use the direct formula only if all three vectors \(v\) are nonzero and all three inequalities hold.

One inexpensive test can skip these calculations. A diagonal unitary in local bases has at most two independent blocks across the first wire, since it is a sum of two tensor products across that cut. Stack the four vectorized blocks as rows. A fixed \(3\times3\) minor vanishes in this case and changes by at most \(72\Delta\) under input rounding, by expanding the six products. If either component exceeds \(2\varepsilon_p\) in modulus, we proceed directly to the general construction.
\par\endgroup

\subsubsection{Choosing a nearby unitary}\label{sec:proxc}

For the general construction we choose \(U_*\) so that the cubic has distinct roots at every point where we test a sign. We also need the two equations to be independent where they vanish together. We can guarantee these properties for all inputs with one calculation modulo a prime. To do so, we prescribe the residues of \(U_*\) when we round its entries.

Finding the bases requires a test for a common direction of two homogeneous equations. Ruling out repeated roots requires a test for a common root of a polynomial and its derivative. Both tests can use a determinant called the resultant. We fix its sign convention and give a smaller determinant for use when the leading coefficient is nonzero.

\begin{lemma}[Sylvester resultant and multiplication determinant]\label{czapp:fact:res}
Let \(f,g\) be homogeneous forms of degrees \(d,m\ge1\) in \(a,b\) over a field. Write \(c=b/a\) and \(f(1,c)=\sum_{j=0}^d f_jc^j\), and do the same for \(g\). Keep zero leading coefficients throughout. This retains the direction \([0:1]\) even when the affine degree drops. Form a matrix by listing the coefficients of the following polynomials in increasing powers of \(c\), one row per polynomial.
\[
 f,cf,\ldots,c^{m-1}f,\quad g,cg,\ldots,c^{d-1}g.
\]
Their determinant \(\operatorname{Res}_{a,b}(f,g)=\operatorname{Res}_c(f,g)\) vanishes exactly when the forms have a common projective root over the algebraic closure. If \(f_d\ne0\), let \(M_g\) denote multiplication by \(g(1,c)\) modulo \(f(1,c)\), with images of \(1,c,\ldots,c^{d-1}\) as columns. Counting roots with multiplicity gives
\begin{equation}\label{czapp:eq:e1mul}
 \operatorname{Res}_c(f,g)=(-1)^{dm}f_d^m\det M_g=(-1)^{dm}f_d^m\prod_{f(1,\alpha)=0}g(1,\alpha).
\end{equation}
\end{lemma}
\begin{proof}
We first characterize a zero determinant. A dependence gives \(Af+Bg=0\) for homogeneous multipliers of degrees \(m-1,d-1\), not both zero. If \(f,g\) are coprime, \(f\mid B\) forces \(B=0\) by degree and then \(A=0\). Conversely, over the algebraic closure a common projective root gives a common linear factor. Dividing both forms by it gives a row dependence. A zero form already gives zero rows.

For \(f_d\ne0\), reduce the last \(d\) rows modulo \(f\) and move them above the first \(m\). The interchange gives the sign \((-1)^{dm}\). The diagonal blocks are \(M_g^T\) and a triangular matrix with diagonal \(f_d\). By the Chinese remainder theorem the multiplication map splits into one block for each distinct root. At a root \(\alpha\) of multiplicity \(k\), multiplication by \(g\) modulo \((c-\alpha)^k\) is triangular in powers of \(c-\alpha\), with diagonal \(g(1,\alpha)\). Multiplying these determinants proves~\eqref{czapp:eq:e1mul}.
\end{proof}

If the denominators are coprime to a prime \(\ell\), we can reduce the coefficients modulo \(\ell\) before taking the determinant. A nonzero result proves that the original determinant is nonzero. We can therefore use the same prescribed residues of \(U_*\) for several tests in Appendix~\ref{czapp:B2}. Take \(\ell=1009\) and set \(\mathbb Z_{(\ell)}=\{a/b\in\mathbb Q:\ell\nmid b\}\), \(\mathcal O=\mathbb Z_{(\ell)}[i]\). To handle complex conjugation we keep both choices of \(i\) modulo \(\ell\). Since \(469^2+1=218\ell\), they are \(469\) and \(-469\). This gives the isomorphism
\begin{equation}\label{czapp:eq:e1reduction}
 \mathcal O/\ell\mathcal O\simeq\mathbb F_\ell\times\mathbb F_\ell,\qquad a+ib\longmapsto(a+469b,\,a-469b),
\end{equation}
where conjugation exchanges the components. We construct the prescribed pair using four reflections \(R_j=I_8-v_jv_j^\dagger/4\). Each \(v_j^\dagger v_j=8\), so each reflection has determinant \(-1\) and \(V_\circ=R_4R_3R_2R_1\in\mathrm{SU}(8)\). The vectors are
\[
 \begin{aligned}
 v_1^T&=(-i,-i,1,i,-i,-i,i,-i), & v_2^T&=(i,-1,-1,i,-1,1,i,-1),\\
 v_3^T&=(i,1,1,i,-i,1,i,-i),   & v_4^T&=(i,-1,-i,-i,i,1,1,1).
 \end{aligned}
\]
Let \((V_+,V_-)\) be the image of \(V_\circ\) under \eqref{czapp:eq:e1reduction}, and fix the target residue pair
\begin{equation}\label{czapp:eq:e1anchor}
 G_+=192V_+,\qquad G_-=247V_-,\qquad G_+G_-^T=I_8,\qquad \det G_\pm=1\quad\text{in }\mathbb F_\ell.
\end{equation}
The scalars in~\eqref{czapp:eq:e1anchor} are inverses modulo \(\ell\) and their eighth powers are one. To restore unitarity we will choose a sign for each of the eight rows before taking an inverse. We check that this inverse exists modulo \(\ell\) for all \(256\) choices. For \(j=0,\ldots,255\), put \(D_j=\operatorname{diag}((-1)^{\lfloor j/2^k\rfloor})_{k=0}^7\) and \(d_j^+=\det(I_8+D_jG_+)\in\mathbb F_\ell\). Gaussian elimination modulo \(\ell\) gives
\begin{equation}\label{czapp:eq:e1charts}
 \prod_{j=0}^{255}d_j^+\equiv 553\not\equiv 0\pmod\ell,\qquad \det(I_8+D_j G_-)=\det(D_j)d_j^+\not\equiv 0\pmod\ell.
\end{equation}

Since the inverse exists modulo \(\ell\) for every choice of signs, we can choose them to limit the amplification of input errors. We must also preserve the residues when restoring unitarity and correcting the determinant.

\begin{proposition}[Rational approximation in \(\mathrm{SU}(8)\)]\label{czapp:prop:e1proxy}
From \(\widehat R\) and \(p\), a fixed number of \(O(p)\)-bit integer operations constructs
\begin{equation}\label{czapp:eq:e1proxy}
 U_*=N_*/d_*\in\mathrm{SU}(8)\cap\mathcal O^{8\times 8},\quad N_*\in\mathbb Z[i]^{8\times 8},\quad 0<d_*<2^{32p+1792},\quad \|U_*-U\|_F<\varepsilon_p/4096,
\end{equation}
such that \(\ell\nmid d_*\) and \(U_*\) reduces to \((G_+,G_-)\) modulo \(\ell\).
\end{proposition}

\begin{proof}
We first adjust the entries to give the prescribed residues. Then we restore unitarity without changing those residues. Let \(S_1=2^{p+54}=1024S_0\). For each integer coordinate \(y\) of \(S_1\widehat R\), the required residue \(g\) is the corresponding entry of \(S_1(G_++G_-)/2\) for the real part and \(S_1(G_+-G_-)/(2\cdot469)\) for the imaginary part. Add the unique integer in \([-504,504]\) congruent to \(g-y\). Dividing by \(S_1\) gives \(C\) with the desired residue pair. Since \(\|C-\widehat R\|_F\le504\sqrt{128}/S_1<6/S_0\), we have \(\|C-U\|<140/S_0<\delta:=2^{-p-36}\).

The next step uses the inverse of \(I_8+D_\sigma C\). To keep it from amplifying the rounding error too much, we choose \(D_\sigma=\operatorname{diag}(\sigma_1,\ldots,\sigma_8)\) one sign at a time. Having chosen the first \(k-1\) signs, let \(b_k^\pm\) be the leading \(k\times k\) minors for \(\sigma_k=\pm1\). Linearity in row \(k\) gives \((b_k^++b_k^-)/2=b_{k-1}\), with \(b_0=1\). Choose the larger modulus, taking \(+1\) on ties. The modulus never decreases, so \(|\det(I_8+D_\sigma C)|\ge1\).

Each singular value is at most \(2+\delta\). Their product is at least one, so the smallest is at least \((2+\delta)^{-7}\). Thus \(\|(I_8+D_\sigma C)^{-1}\|\le(2+\delta)^7<256\). Replacing \(C\) by \(U\) changes the smallest singular value by at most \(\delta\), so \(\|(I_8+D_\sigma U)^{-1}\|\le(1/256-\delta)^{-1}<512\).

The Cayley transform \(\mathcal K_\sigma(B)=I_8-2(I_8+D_\sigma B)^{-1}\) sends \(U\) to a skew-Hermitian matrix. We keep the skew-Hermitian part of the transform of \(C\) and invert the transform.
\[
 \Omega_{\mathrm c}=\tfrac12(\mathcal K_\sigma(C)-\mathcal K_\sigma(C)^\dagger),
 \qquad P'=D_\sigma\big(2(I_8-\Omega_{\mathrm c})^{-1}-I_8\big).
\]
For skew-Hermitian \(B\), \((I_8-B)^\dagger(I_8-B)=I_8+B^\dagger B\). Thus \(\|(I_8-B)^{-1}\|\le1\), and \((I_8+B)(I_8-B)^{-1}=2(I_8-B)^{-1}-I_8\) is unitary. In particular \(P'\) is unitary. Put \(A=\mathcal K_\sigma(U)\), so \(U=D_\sigma(2(I_8-A)^{-1}-I_8)\). Applying the identity for a difference of inverses to the forward and inverse transforms gives \(\|\Omega_{\mathrm c}-A\|\le2\cdot256\cdot512\,\delta\) and \(\|P'-U\|\le2^{19}\delta\).

Set the determinant to one by taking \(U_*=P'\operatorname{diag}(1,\ldots,1,\overline{\det P'})\). Replacing columns one at a time and applying Hadamard's inequality gives \(|\det P'-1|\le8\|P'-U\|\). Hence \(U_*\in\mathrm{SU}(8)\) and \(\|U_*-U\|_F\le(8+\sqrt8)2^{19}\delta<\varepsilon_p/4096\).

These operations preserve the prescribed residues. Indeed, modulo \(\ell\), Eqs.~\eqref{czapp:eq:e1anchor} and~\eqref{czapp:eq:e1charts} give \((D_\sigma C)^\dagger=(D_\sigma C)^{-1}\) and an invertible \(I_8+D_\sigma C\). Thus \(\Omega_{\mathrm c}\equiv\mathcal K_\sigma(C)\), \(P'\equiv C\) and \(\det P'\equiv1\).

It remains to bound the integer sizes. Set \(M_{\mathrm c}=S_1(I_8+D_\sigma C)\) and \(\Xi=M_{\mathrm c}^\dagger M_{\mathrm c}+S_1(M_{\mathrm c}^\dagger-M_{\mathrm c})=M_{\mathrm c}^\dagger(I_8-\Omega_{\mathrm c})M_{\mathrm c}\). Write \(\zeta=\det\Xi\) and \(\Upsilon=D_\sigma(2M_{\mathrm c}\operatorname{adj}(\Xi)M_{\mathrm c}^\dagger-\zeta I_8)\). Then \(P'=\Upsilon/\zeta\) and \(\det P'=\det(D_\sigma)\bar\zeta/\zeta\), since \(\Xi^\dagger=M_{\mathrm c}^\dagger(I_8+\Omega_{\mathrm c})M_{\mathrm c}\). The corrected columns therefore have a common denominator,
\begin{equation}\label{czapp:eq:e1integer}
 d_*=|\zeta|^2,\qquad (N_*)_j=\begin{cases}\bar\zeta\,\Upsilon_j,&1\le j<8,\\ \det(D_\sigma)\zeta\,\Upsilon_8,&j=8,\end{cases}
\end{equation}
where \(\ell\nmid d_*\) and \(d_*\le\|\Xi\|^{16}<(12S_1^2)^{16}<2^{32p+1792}\).
Here \(j\) indexes columns. In both components modulo \(\ell\), \(I_8-\Omega_{\mathrm c}\equiv2S_1 M_{\mathrm c}^{-1}\), so \(\Xi\equiv2S_1 M_{\mathrm c}^\dagger\) is invertible by~\eqref{czapp:eq:e1charts}. The size bound follows from \(\|M_{\mathrm c}\|\le(2+\delta)S_1\) and \(\|\Xi\|\le\|M_{\mathrm c}\|^2+2S_1\|M_{\mathrm c}\|\). All matrices have fixed order and \(O(p)\)-bit entries, so the construction takes a fixed number of operations on integers of that size.
\end{proof}

We can evaluate the same matrix by solving \(\Xi X=M_{\mathrm c}^\dagger\) and forming \(P'=D_\sigma(2M_{\mathrm c}X-I_8)\). Every leading principal block of \(\Xi\) has positive definite Hermitian part, since \(M_{\mathrm c}^\dagger M_{\mathrm c}\) is positive definite. Hence the pivots are nonzero and their product is \(\zeta\). The compiler encloses the solution and determinant by interval elimination, increasing precision if a pivot interval contains zero.

\subsection{From the basis conditions to the gates}\label{czapp:B2}

We now solve the three basis conditions in~\eqref{eq:balanced_traces} for the unitary \(U_*\) with the prescribed residues. The first fixes a plane for the input axis once the output axis is known. On this plane the second condition becomes a cubic. At each real root we test output symmetry with the positive square root in the polar decomposition.

\begingroup
We first show that the product of the signs locates a solution. To refine that solution we need the two equations to meet with independent gradients. We prove this by eliminating the input direction and showing that the resulting polynomial has simple roots after removing factors with no real zeros. The compiler works directly with the cubic.
\par\endgroup

\subsubsection{Writing the basis conditions as polynomials}\label{czapp:sec:e1balanced}

Use a nonzero real pair \((u,v)\) for the output basis on \(q_1\). With \(n_y=u^2+v^2\), put \(S_y^\dagger=n_y^{-1/2}\begin{pmatrix}u&v\\ -v&u\end{pmatrix}\). Then \([y]=(2uvX+(u^2-v^2)Z)/n_y\) runs over the \(XZ\) circle. To find the input plane, record how \(U_*\) maps each input Pauli matrix onto the three output Pauli matrices on this qubit. Define \(T=(T_X,T_Y,T_Z)\in\mathbb R^{3\times3}\) by
\begin{equation}\label{czapp:eq:e1chart}
 \begin{aligned}
 T_{ij}&=\tfrac18\operatorname{tr}\!\left[(\sigma_j\otimes I_4)U_*(\sigma_i\otimes I_4)U_*^\dagger\right],\qquad
 \Delta_T=T_{XX}T_{ZZ}-T_{XZ}T_{ZX},\\
 \tau&=2uvT_X+(u^2-v^2)T_Z,\qquad
 e=T_X\times T_Z,
 \end{aligned}
\end{equation}
where \(j\) indexes the output. For unnormalized \(x\), the trace in~\eqref{czapp:eq:partial} is \(4x^T\tau/n_y\). Thus the input plane is \(\tau^\perp\). We will verify \(\Delta_T\ne0\) in Lemma~\ref{czapp:lem:e1chart}. This makes the \(XZ\) projections of \(T_X,T_Z\) independent, so \(\tau\) has a nonzero projection for every real output basis.
Take \(h=(\tau_Z,0,-\tau_X)^T\). Both \(e,h\) lie in \(\tau^\perp\). They are independent since \(h\ne0\) and \(e_Y=-\Delta_T\ne0=h_Y\). We therefore write \(x=ae+bh\), with direction \([a:b]\in\mathbb{RP}^1\). Reversing \(x\) preserves the three zero conditions, so the line suffices. This solves \(\mu_1=0\) and leaves \(\mu_3=0\) and the symmetry test.

Some roots encountered in the division are complex. We need a polynomial convention for conjugation that also applies at those roots. For polynomial matrices, \(\bar A\) conjugates the coefficients and fixes all variables. Write \(A^\#=(\bar A)^T\) and \(\operatorname{Re}A=(A+\bar A)/2\). Apply these operations before substituting any complex parameters. In particular, use \(\#\) for the adjoints in the polynomial extensions of \(N,F\). With \(R_y=\begin{pmatrix}u&v\\ -v&u\end{pmatrix}\) and \(O^\circ=U_*([x]\otimes I_4)U_*^\dagger\), set
\[
 \mathsf O=(R_y\otimes I_4)O^\circ(R_y^T\otimes I_4)
   =\begin{pmatrix}\mathsf H&\mathsf K^\#\\ \mathsf K&\mathsf J\end{pmatrix}.
\]
Its square is \(n_y^2(x^Tx)I_8\). The cubic \(B\) below vanishes exactly when the second trace does. We also need \(D\) to express the relative output matrix \(X_L\) in the symmetry test.
\begin{equation}\label{czapp:eq:e1data}
 B=\operatorname{tr}(\mathsf H^3),\quad
 D=\mathsf K^\#\mathsf K=n_y^2(x^Tx)I_4-\mathsf H^2,\quad
 s=\tfrac12\operatorname{tr}D,\quad
 q=\tfrac12 s^2-\tfrac14\operatorname{tr}(D^2),\quad
 d=s^2-4q.
\end{equation}
For real axes the lower-left block \(\mathsf K\) equals \(n_y\|x\|K\), with \(K\) as in~\eqref{czapp:eq:blocks} for the normalized axes. Whenever \(D\) is positive definite, the CSD gives \(\mathsf K D^{-1/2}=A_1A_0^\dagger=X_L\).
The two trace conditions make the inverse square root particularly simple. At a real zero of \(B\), Lemma~\ref{czapp:lem:balance} pairs the eigenvalues of \(\mathsf H\) with their negatives. Thus \(D\) has spectrum \((m,m,n,n)\), with \(s=m+n\), \(q=mn\), \(d=(m-n)^2\). For \(q>0\) put \(r=\sqrt q>0\). Since \(\sqrt{s+2r}=\sqrt m+\sqrt n\), at \(\lambda=m,n\) we have \(\lambda^{-1/2}=(s+r-\lambda)/(r\sqrt{s+2r})\), including \(m=n\). Hence
\begin{equation}\label{czapp:eq:e1polar}
 L_r=\mathsf K\big((s+r)I_4-D\big),\qquad X_L=\frac{L_r}{r\sqrt{s+2r}}.
\end{equation}
Since \(F\) is homogeneous, testing \(F(X_L)=0\) only requires \(F(L_r)\). Replacing \(r^2\) by \(q\) reduces this polynomial to \(P_0+rP_1\). Squaring \(P_0=-\sqrt q\,P_1\) and retaining the sign condition gives the equivalent system
\begin{equation}\label{czapp:eq:e1sign}
 B=0,\qquad q>0,\qquad Z_*:=P_0^2-qP_1^2=0,\qquad P_0P_1\le 0.
\end{equation}
Indeed, \(Z_*=0\) equates the magnitudes of \(P_0\) and \(\sqrt q\,P_1\). The last inequality ensures their sum is zero, even when both terms vanish.

The division in~\eqref{czapp:eq:e1polar} requires \(q>0\). If \(q=0\) for a balanced pair, one angle is \(0\) or \(\pi/2\), so its partner is the other endpoint. Both CSD diagonal matrices \(C,S\) would be singular, and so would all four blocks of the rotated unitary. We can rule this out by examining their determinants. For an input column \(\xi=(\xi_0,\xi_1)^T\) and output row \((1,t)\), set \(f(t,\xi)=\det[((1,t)\otimes I_4)U_*(\xi\otimes I_4)]=\sum_{j=0}^4 f_j(\xi)t^j\).

For \(uv\ne0\), put \(t=v/u\). The output rows are proportional to \((1,t)\) and \((1,-1/t)\). We combine their determinants using the variable \(z\), which is unchanged by exchanging the rows.
\begin{equation}\label{czapp:eq:e1quartic}
 z=t-t^{-1},\qquad S_z=(f_0+f_4)(z^2+2)+(f_3-f_1)z+2f_2,\qquad D_z=(f_4-f_0)z+f_1+f_3.
\end{equation}
Both \(S_z,D_z\) are homogeneous quartics in \(\xi\). For \(t\ne0\), expansion gives
\[
 \begin{aligned}
 t^{-2}f(t,\xi)+t^2 f(-1/t,\xi)&=S_z(\xi),\\
 t^{-2}f(t,\xi)-t^2 f(-1/t,\xi)&=(t+t^{-1})D_z(\xi).
 \end{aligned}
\]
Two common directions \(\xi\) would give the quartics a common quadratic factor. This would make the six rows below dependent. In increasing powers of \(\chi=\xi_1/\xi_0\), form the \(6\times7\) coefficient matrix of \(S_z,\chi S_z,\chi^2 S_z,D_z,\chi D_z,\chi^2 D_z\). Delete its first or last column to obtain minors \(M_0,M_6\), each of declared \(z\)-degree \(3\cdot2+3=9\).

The next determinants rule out three difficulties. A nonzero \(\Delta_K\) prevents both minors from vanishing together. A nonzero \(\Delta_B\) keeps the extreme coefficients of the cubic from vanishing together. Finally \(\Pi\) eliminates the input from \(B=Z_*=0\). Its value \(\Delta_P\) at \([1:0]\) will also test the output \([0:1]\), where we cannot use the slope \(t\).
\[
 \begin{aligned}
 \Delta_K&=\operatorname{Res}_z(M_0,M_6),&
 \Delta_B&=\operatorname{Res}_{u,v}(B(1,0;u,v),B(0,1;u,v)),\\
 \Pi(u,v)&=\operatorname{Res}_{a,b}(B,Z_*),&
 \Delta_P&=\Pi(1,0).
 \end{aligned}
\]
The two arguments of \(\Delta_B\) have degrees \(6,12\) since \(h\) is quadratic in \(u,v\). The input degrees for \(\Pi\) are \(3,72\). Indeed \(\mathsf H,\mathsf K\) are linear in \(a,b\), \(r\) has degree two under \(r^2=q\), and \(F\) is homogeneous of degree twelve.

The substitution \((a,b;u,v)\mapsto(a,-b;-v,u)\) fixes \(x\) and sends \((\mathsf H,\mathsf K,\mathsf J)\) to \((\mathsf J,-\mathsf K^\#,\mathsf H)\). Put \(\Lambda=n_y^2 x^Tx\). Since \(\operatorname{tr}\mathsf O=0\) and \(\mathsf O^2=\Lambda I_8\),
\[
 \operatorname{tr}(\mathsf H^3+\mathsf J^3)
 =-\operatorname{tr}\big((\mathsf K\mathsf H+\mathsf J\mathsf K)\mathsf K^\#\big)=0 .
\]
Thus \(B\) changes sign. The interchange fixes \(s,q\) and sends \(L_r\) to \(-L_r^\#\). By~\eqref{czapp:eq:signF}, both \(P_0,P_1\) change sign and \(Z_*\) is fixed. The resultant acquires factors \((-1)^{72}\) from \(B\) and \((-1)^{3\cdot72}\) from negating \(b\). Hence \(\Pi(-v,u)=\Pi(u,v)\).

Thus a single test of \(\Delta_P\) covers both coordinate directions. We can check all four quantities \(\Delta_T,\Delta_K,\Delta_B,\Delta_P\) using the residues in~\eqref{czapp:eq:e1anchor}.

\begin{lemma}[When the basis formulas are defined]\label{czapp:lem:e1chart}
For every \(U_*\) from Proposition~\ref{czapp:prop:e1proxy}, the component \(i\mapsto469\) of~\eqref{czapp:eq:e1reduction} gives
\[
 (\Delta_T,\Delta_K,\Delta_B,\Delta_P)\equiv(278,26,994,649)\pmod{1009}.
\]
Thus every real balanced pair satisfies \(q>0\). For every real output direction \([u:v]\), \(B\) is a nonzero cubic in \((a,b)\). Neither \([1:0]\) nor \([0:1]\) admits a compatible input axis.
\end{lemma}

\begin{proof}
We verify the four nonzero residues first and then explain what they rule out. Use \(G_+\) for \(U_*\), \(G_-^T\) for \(U_*^\dagger\), and exchange components for conjugation. Equation~\eqref{czapp:eq:e1chart} gives
\[
 T=\begin{pmatrix}418&265&199\\607&281&798\\820&410&0\end{pmatrix}.
\]
Recover \(f(t,(1,\chi)^T)\) by interpolation on \(\{0,\ldots,4\}^2\), then the two minors on \(z=0,\ldots,9\). The order-18 Sylvester determinant gives \(\Delta_K=26\) in this component and \(983\) in the other. Interpolate the two endpoint values of the cubic as polynomials in the output slope at \(0,\ldots,6\) and \(0,\ldots,12\), respectively, to compute \(\Delta_B\).

For \(\Delta_P\) take \(x=\lambda e+h(1,0)\). Reversing the input coordinates has sign \((-1)^{3\cdot72}=1\). For \(\lambda=0,\ldots,72\), interpolate \(F(L_r)\) at \(r=0,\ldots,12\), using the mean of the two components for each real part. Reduce modulo \(r^2-q\) and form \(Z_*\). This gives
\[
 B=676+956\lambda+979\lambda^2+349\lambda^3,\qquad
 Z_*\bmod B=924+465\lambda+968\lambda^2 .
\]
The resultant of the displayed cubic and quadratic is \(247\). Replacing a polynomial of declared degree \(72\) by its remainder of degree \(2\) removes a factor \(349^{72-2}\) in~\eqref{czapp:eq:e1mul}. Restoring it gives \(\Delta_P=349^{70}\cdot247=649\) in \(\mathbb F_\ell\). All four values are therefore nonzero before reduction. In particular \(\Delta_B\ne0\) keeps the cubic from vanishing identically at any output.

At either coordinate output \(\Pi=\Delta_P\ne0\). If a real balanced pair there had \(q=0\), then \(D\) would have spectrum \(0,0,s,s\) and \(\ker D=\ker\mathsf K\). Thus \(\mathsf K(sI_4-D)=0\), so \(P_0=F(L_0)=0\) and \(Z_*=0\), a contradiction. A compatible pair with \(q>0\) also gives \(Z_*=0\) by~\eqref{czapp:eq:e1sign}. This excludes the two coordinate outputs.

At any other real output, \(t=v/u\) is finite and nonzero. If \(q=0\), the normalized compression has both eigenvalues \(1,-1\) by balance. The CSD therefore includes both endpoint angles \(0,\pi/2\), and all four rotated blocks are singular. The two columns of \(S_x\) give distinct complex lines \(\xi\) for which \(f(t,\xi)=f(-1/t,\xi)=0\).

Since \(t+t^{-1}\ne0\), the quartics have two common projective roots. If both quartics are nonzero, a common quadratic divisor \(g\) yields a dependence \((D_z/g)S_z-(S_z/g)D_z=0\) among the six rows. If one quartic is zero its three rows already vanish. Thus \(M_0=M_6=0\), contradicting \(\Delta_K\ne0\).
\end{proof}

\subsubsection{Choosing the interval by a sign test}\label{sec:cut}
\begingroup
We can now test any output direction without squaring the symmetry equation. Set
\[
 u=1-\eta,\qquad v=1+\eta,\qquad -1\le\eta\le1 .
\]
The output axis runs from \(Z\) through \(X\) to \(-Z\). To describe the input plane, choose a coordinate vector \(a_0\) with \(2|e\cdot a_0|>\max_j|e_j|\) and put
\[
 h_{a_0}=a_0\times\tau,\qquad x=n_y e+\xi h_{a_0}.
\]
The missing line \(\xi=\infty\) is \(h_{a_0}\). Since \(e\times h_{a_0}=-(e\cdot a_0)\tau\), the sine of the angle between these two spanning vectors is at least \(|e\cdot a_0|/\|e\|>1/3\). We may scale them separately by fixed positive powers of two to keep their sizes comparable. This only changes the unit of \(\xi\) and the length of \(x\).

Write \(B(\eta,\xi)\) for the cubic in~\eqref{czapp:eq:e1data} in these coordinates. Wherever \(q>0\), set \(r=\sqrt q\) and \(f(\eta,\xi)=F(L_r)\). At a real root of the cubic, \(q>0\) by Lemma~\ref{czapp:lem:e1chart} and \(f\) has the sign of \(F(X_L)\) by~\eqref{czapp:eq:e1polar}. At a point where all three roots are finite and simple and \(f\) is nonzero on every real root, compute
\begin{equation}\label{eq:signproduct}
 \chi(\eta)=\prod_{\xi\in\mathbb R:\,B(\eta,\xi)=0}\operatorname{sgn} f(\eta,\xi).
\end{equation}

To make sure that we can evaluate this product, take dyadic test points \(\eta\equiv-1\pmod{1009}\). For a proposed point \(s\) and denominator \(2^j\), choose the integer \(m\) nearest to \(\lfloor 2^js\rfloor\) in the class \(-2^j\bmod1009\). Then
\begin{equation}\label{eq:cutgrid}
 |\eta-s|<505\,2^{-j},\qquad \eta=m/2^j .
\end{equation}
Every such test reduces to the same calculation at the left endpoint. The residue of \(e\) is \((481,731,881)\). For the table below use the equivalent scale \(u=1,v=0\) and \(x=e+\xi(a_0\times T_Z)\). The entries after the leading coefficient are resultants with \(B\), at respective degrees \(2,4,72\).
\[
\begin{array}{c|r|rrr}
 a_0 & [\xi^3]B & \partial_\xi B & q & Z_*\\ \hline
 e_X&475&28&396&467\\
 e_Y&676&83&119&649\\
 e_Z&211&241&275&542
\end{array}
\]
These residues follow by the calculation in Lemma~\ref{czapp:lem:e1chart} with the three choices of \(h_{a_0}\). Powers of two are units modulo \(1009\). Thus the leading coefficient and all three resultants are nonzero at every test point. This also ensures \(q\ne0\) and \(F(L_{\pm r})\ne0\) at the nonreal roots, which we will need for differentiation.

\begin{proof}[Proof of Lemma~\ref{main:candidates}]
Exchanging the two output branches takes \(\eta=-1\) to \(1\) and \(\xi\) to \(-\xi\). It sends \(L_r\) to \(-L_r^\dagger\), as in the calculation preceding Lemma~\ref{czapp:lem:e1chart}. Equation~\eqref{czapp:eq:signF} reverses each sign. The cubic has one or three real roots, so \(\chi(1)=-\chi(-1)\).

Suppose there is no compatible pair between two test points. Then \(f\) stays nonzero at every real root there. Count the signs with multiplicity, including the line at infinity. Surround the distinct roots at any one position by disjoint small disks in the complex projective line. Under a small change in \(\eta\), a disk around a real root of multiplicity \(m\) still contains \(m\) roots counted with multiplicity. Nonreal roots in that disk come in conjugate pairs. All real roots in it have the same sign by continuity, so their contribution is that sign raised to the power \(m\). Disks around nonreal roots stay off the real line.

At infinity use \(1/\xi\) as coordinate. Rescaling \(x\) by a real factor \(d\ne0\) multiplies \(L_r\) by \(d^3\) and \(F(L_r)\) by \(d^{36}\), preserving the sign. The product is therefore locally constant throughout the interval and has equal values at its ends. This proves the claim.
\end{proof}

For an interval of width \(w_0\), set \(k=\lceil-\log_2 w_0\rceil\). Apply~\eqref{eq:cutgrid} at the midpoint with \(j=k+25\). Keeping the part with opposite signs gives width at most \(0.501w_0\). To refine both directions together, we next need to know how the two equations meet at their common zero.
\par\endgroup

\subsubsection{Why the solutions are simple}\label{czapp:sec:e2multiplicity}

To refine a solution by Newton's method, we need a simple root of the cubic and a nonzero slope of the symmetry test along that root. We prove both facts by eliminating one variable (Lemma~\ref{lem:proj_294}). The compiler evaluates the cubic directly.

Lemma~\ref{czapp:lem:e1chart} allows us to take \((u,v)=(1,t)\) with \(t\ne0\). Exchanging the output rows replaces \(t\) by \(-1/t\). We now choose coordinates that give the same equations in either order. The variable \(z\) stays fixed and \(w\) changes sign. Only \(z\) will remain in the equations for the output.
\begin{equation}\label{czapp:eq:e2chart}
 \begin{aligned}
 z&=t-t^{-1},& w&=t+t^{-1},& W&=w^2=z^2+4,\\
 \nu&=2T_X-zT_Z,& c&=tb/a,& \rho&=r/t^2.
 \end{aligned}
\end{equation}
Since \(\tau=t\nu\), we have \(x=ae+tb(\nu_Z,0,-\nu_X)^T\). Thus \(c\) specifies the input line when \(a\ne0\). To retain \(a=0\) we use the pair \([a:C]=[a:tb]\). All polynomials below are homogeneous in \((a,C)\) to their declared degrees. We display their values at \((a,b;u,v)=(1,c/t;1,t)\).
\begin{equation}\label{czapp:eq:e2scaled}
 \begin{aligned}
 \widehat B&=B/t^3,& \widehat q&=q/t^4,& \widehat d&=d/t^4,\\
 \widehat P_0&=P_0/(t^{36}w^3),&
 \widehat P_1&=P_1/(t^{34}w^3),&
 \widehat Z&=\widehat P_0^2-\widehat q\widehat P_1^2.
 \end{aligned}
\end{equation}

For real \(t\ne0\) we may divide by \(w^3\). To obtain polynomials in \(z,c\), we must show that this factor cancels. Bounds on the powers of \(z\) will tell us how many interpolation points suffice.

\begin{lemma}[Polynomial coordinates]\label{czapp:lem:e2scaled}
The expressions \((\widehat B,\widehat q,\widehat d,\widehat P_0,\widehat P_1,\widehat Z)\) belong to \(\mathbb Q[z,c]\). Their declared input degrees are \((3,4,4,36,34,72)\), and \(\deg_z[c^i]g\le k+i\) for the respective offsets \(k=(3,4,4,33,31,66)\).
\end{lemma}

\begin{proof}
With \(\mathsf H_t=\mathsf H/t\), \(\mathsf K_t=\mathsf K/t\), \(\mathsf J_t=\mathsf J/t\), \(D_t=D/t^2\), \(s_t=s/t^2\), and \(L_t=L_r/t^3\), we have
\begin{equation}\label{czapp:eq:e2blocks}
 \begin{aligned}
 \mathsf H_t&=O^\circ_{01}+O^\circ_{10}+\tfrac z2(O^\circ_{11}-O^\circ_{00})+\tfrac w2(O^\circ_{11}+O^\circ_{00}),\\
 \mathsf K_t&=O^\circ_{11}-O^\circ_{00}-\tfrac z2(O^\circ_{01}+O^\circ_{10})+\tfrac w2(O^\circ_{10}-O^\circ_{01}).
 \end{aligned}
\end{equation}
Sending \(w\mapsto-w\) takes \(t\) to \(-1/t\) and maps \((\mathsf H_t,\mathsf K_t,L_t)\) to \((-\mathsf J_t,\mathsf K_t^\#,L_t^\#)\). This fixes \(\widehat B,s_t,\widehat q,\widehat d\) by the trace identity above. They are polynomials in \(z,c\) since even powers of \(w\) reduce using \(w^2=W\).

The factor \(w^3\) in the two remaining denominators comes from a determinant of size three. Write \(N(L_t)=U_0+wU_1\) modulo \(w^2-W\). Equation~\eqref{czapp:eq:Nrules} gives \(U_0^\#=U_0\) and \(U_1^\#=-U_1\). Thus \(N(L_t)N(L_t)^\#-N(L_t)^\#N(L_t)=2wD_0\), where \(D_0=U_1U_0-U_0U_1=D_0^\#\). Its coefficientwise real part is \(w(D_0+D_0^T)\). Taking determinants and reducing by \(\rho^2-\widehat q\) gives
\begin{equation}\label{czapp:eq:e2marker}
 \begin{aligned}
 F(L_t)&=t^{-36}(P_0+t^2\rho P_1)=w^3(\widehat P_0+\rho\widehat P_1),\\
 \widehat P_0+\rho\widehat P_1&=\det(D_0+D_0^T)\in\mathbb Q[z,c][\rho]/(\rho^2-\widehat q).
 \end{aligned}
\end{equation}
The second line defines the coefficients even at \(W=0\). Homogeneity in \((a,C)\) gives their input~degrees.

To bound the degree in \(z\), each power of \(c\) can offset one power of \(z\). Accordingly assign \(z,w,c,\rho\) the weights \(1,1,-1,2\). Then \(x\) has weight at most zero, so \(\mathsf H_t,\mathsf K_t\) have weight at most one. This gives bounds \(3,4,4,3\) for \(\widehat B,\widehat q,\widehat d,L_t\). Neither reduction increases weight.

Since \(N\) is quadratic, \(U_0,U_1\) have weights at most \(6,5\). The determinant has weight at most \(3(6+5)=33\). The coefficient of \(\rho\) therefore has weight at most \(31\), and \(\widehat Z\) has weight at most \(66\). A weight bound \(k\) allows degree at most \(k+i\) in \(z\) for the coefficient of \(c^i\), as claimed.
\end{proof}

Eliminating \(c\) from \(\widehat B=\widehat Z=0\) gives a polynomial \(\widehat\Pi\) of degree \(630\) in \(z\). On the cubic, the spectrum of \(D_t\) has the form \(m,m,n,n\). We will remove factors coming from \(mn=0\) or \(m=n\). They have no real zeros, so every real solution survives.

We use seven resultants. The first three give the elimination polynomial and the factors to be removed. The other four check that the input direction can be normalized, detect repeated roots of the cubic and allow us to recover the sign lost on squaring.

Write \(\widehat B=\sum_{j=0}^3\lambda_j c^j\) with \(b_*=\lambda_0\), and let \(\mathcal R(g)=\operatorname{Res}_c(\widehat B,g)\). Define
\begin{equation}\label{czapp:eq:e2res}
 \begin{aligned}
 \widehat\Pi&=\mathcal R(\widehat Z),& \widehat Q&=\mathcal R(\widehat q),& \widehat E&=\mathcal R(\widehat d),\\
 X_*&=\mathcal R(x^Tx),& J_*&=\mathcal R(\partial_c\widehat B),& T_j^*&=\mathcal R(\widehat P_j)\quad(j=0,1),
 \end{aligned}
\end{equation}
at declared \(c\)-degrees \((72,4,4,2,2,36,34)\).

On the cubic, \(\widehat Q\) detects \(\widehat q=mn=0\) and \(\widehat E\) detects \(\widehat d=(m-n)^2=0\). We want to divide by \(\widehat Q^8\widehat E^2\). At a zero \(z_0\) of \(\widehat Q\) where both off-diagonal blocks are singular, the rank estimate gives a multiplicity of at least six for \(\widehat\Pi\). To reach eight, we need two additional factors of \(z-z_0\). The two quartics in~\eqref{czapp:eq:e1quartic} share a root there. Their resultant and its coefficientwise conjugate each supply at least one more zero. This leads to the quotient
\begin{equation}\label{czapp:eq:e2quot}
 \widehat A=\tfrac1{16}\operatorname{Res}_\xi(S_z,D_z),\qquad R_*=\widehat Q\widehat E,\qquad
 S_{\rm rat}=\frac{\widehat\Pi\,\widehat A\,\overline{\widehat A}}{\widehat Q^{\,8}\widehat E^{\,2}}.
\end{equation}
We first use Lemma~\ref{czapp:lem:e2scaled} to bound the degrees of the numerator and denominator, then verify modulo \(1009\) that both attain their bounds. To prove exact division we will also need to compare multiplicities at each complex zero of the denominator.

Suppose \(g\) has declared input degree \(m\) and \(\deg_z[c^i]g\le k+i\). Each term of the Sylvester determinant uses \(m\) coefficients of \(\widehat B\) and three of \(g\). Subtracting the row shifts from the column indices gives the sum of their input indices,
\[
 \sum_{i=0}^{m+2}i-\sum_{i=0}^{m-1}i-\sum_{i=0}^{2}i=3m .
\]
Hence \(\deg_z\mathcal R(g)\le3m+3k+3m=6m+3k\). In particular \(\deg\widehat\Pi\le630\) and \(\deg\widehat Q,\deg\widehat E\le36\).

For \(x^Tx,\partial_c\widehat B\) the offsets are \(0,4\). The two quartics in~\eqref{czapp:eq:e2quot} have \(z\)-degrees at most \(2,1\), so \(\deg\widehat A\le 4\cdot2+4\cdot1=12\). This proves all the upper bounds in Table~\ref{czapp:tab:modular}.

When \(\lambda_3(z)\ne0\), each resultant in~\eqref{czapp:eq:e2res} uses the same cubic, so Lemma~\ref{czapp:fact:res} reduces it to a \(3\times3\) determinant. We compute the quartic resultant in~\eqref{czapp:eq:e2quot} separately.

Let \(a=(a_0,a_1,a_2)^T\) be the coefficient column of \(g\bmod\widehat B\). Multiplication by \(c\) sends \(a\) to \(C(a)=(0,a_0,a_1)^T-(a_2/\lambda_3)(\lambda_0,\lambda_1,\lambda_2)^T\). Thus \(M_g=[a,C(a),C^2(a)]\) and \(\mathcal R(g)=\lambda_3^m\det M_g\) for the even values of \(m\) in~\eqref{czapp:eq:e2res}.

\begin{table}[!htbp]
\centering
\caption{Exact degrees and leading coefficients modulo \(1009\) on the residue class \((G_+,G_-)\).}
\label{czapp:tab:modular}
\small
\begin{tabular}{lrrlrrlrr}
\toprule
Polynomial & Degree & \(\operatorname{lc}\) & Polynomial & Degree & \(\operatorname{lc}\) & Polynomial & Degree & \(\operatorname{lc}\)\\
\midrule
\(\widehat\Pi\) & 630 & 649 & \(X_*\) & 12 & 648 & \(J_*\) & 24 & 83 \\
\(\widehat Q\)  & 36  & 119 & \(\widehat A\overline{\widehat A}\) & 24 & 753 & \(T_1^*\) & 297 & 190 \\
\(\widehat E\)  & 36  & 650 & \(b_*\) & 3 & 660 & \(T_0^*\) & 315 & 950 \\
\(\lambda_3\)   & 6   & 676 & & & & & & \\
\bottomrule
\end{tabular}
\end{table}

The nonzero leading coefficients in Table~\ref{czapp:tab:modular} show that each polynomial attains its degree bound. Coprimality tests using the same residues will show that each zero of \(R_*\) comes from just one branch of the cubic.

\begin{lemma}[The factors removed in the division]\label{czapp:lem:e2exception}
For every \(U_*\) constructed in Proposition~\ref{czapp:prop:e1proxy}, the polynomials in Table~\ref{czapp:tab:modular} attain the listed degrees over \(\mathbb Q\). We have \(\gcd(R_*,R_*'\lambda_3 J_* X_* W)=1\) and \(R_*\) has no real roots.
\end{lemma}

\begin{proof}
We first check the degrees. Every coefficient has denominator prime to \(\ell=1009\). All targets give the same residues, so it suffices to perform the following calculation once. At \(z=0,\ldots,654\), work modulo \(\ell\) using \(w^2=W\). For each \(z\), interpolate the cubic \(\widehat B\) from \(c=0,1,2,3\) using~\eqref{czapp:eq:e2blocks}.

At each node \(\lambda_3\ne0\). Compute the resultants of the cubic by the three-column formula above, using \(\rho^2=\widehat q\) in~\eqref{czapp:eq:e2marker}. For \(\widehat A\overline{\widehat A}\), compute the quartic resultant in each component of~\eqref{czapp:eq:e1reduction}, divide each by \(16\) and multiply. Interpolation at the distinct nodes gives Table~\ref{czapp:tab:modular}. In each case the coefficient at the degree bound is nonzero modulo \(\ell\), so the degree over \(\mathbb Q\) attains the bound.

The zero sets of \(\lambda_3,\widehat Q,\widehat E\) among these nodes are \(\varnothing,\{476,537\},\varnothing\), respectively. Euclidean division of \(R_*\) against each of \(R_*',\lambda_3,J_*,X_*,W\) gives five gcds of degree zero. This proves the same coprimality over \(\mathbb Q\). Indeed \(R_*\) has unit leading coefficient in \(\mathbb Z_{(\ell)}\). By Gauss's lemma a common factor of positive degree could be made monic over that ring and would retain its degree on reduction.

Let \(z_0\) be a complex zero of \(R_*\). Since \(\lambda_3J_*W\ne0\) there, the cubic has three distinct finite analytic root branches \(c_i(z)\) near \(z_0\), and \(w\) has a nonzero analytic choice. By~\eqref{czapp:eq:e1mul}, for the even degrees in~\eqref{czapp:eq:e2res},
\begin{equation}\label{czapp:eq:e2local}
 \mathcal R(g)=\lambda_3^m\prod_{i=1}^3 g(z,c_i(z)).
\end{equation}
Apply this product formula to \(\widehat q\) and \(\widehat d\). The zero \(z_0\) of \(R_*\) is simple. Of the six factors exactly one vanishes, to order one. Since \(X_*(z_0)\ne0\), we have \(x^Tx\ne0\) on that branch.

If \(z_0\) were real, conjugation would fix this unique branch. On a real interval around \(z_0\) we would have \(\widehat q>0\) by Lemma~\ref{czapp:lem:e1chart} and \(\widehat d\ge0\) by~\eqref{czapp:eq:e1data}. A real function changes sign at a simple zero, which is impossible for either factor here.
\end{proof}

Removing factors of \(\widehat Q\) and \(\widehat E\) preserves all real roots. The multiplicity of each complex zero in \(\widehat\Pi\) determines how many factors we can remove. By~\eqref{czapp:eq:e2local} we need only consider the branch where \(\widehat q\) or \(\widehat d\) vanishes. There we use the rank of \(L_t\) to bound the order of vanishing of \(F(L_t)\).

\begin{lemma}[Counting zeros when the rank drops]\label{czapp:lem:e2reverse}
Along an analytic branch of \(\widehat B(z,c)=0\) with \(\mu^2=W x^Tx\ne 0\), \(D_t\) satisfies
\begin{equation}\label{czapp:eq:e2quad}
 D_t^2-s_t D_t+\widehat q I_4=0,\qquad \det(\alpha I_4-D_t)=(\alpha^2-s_t\alpha+\widehat q)^2.
\end{equation}
For \(\rho^2=\widehat q\) and invertible \(\mathsf K_t\), \(N_t=N(L_t)\) satisfies \(N(L_t^\#)=(\widehat q/\det\mathsf K_t)N_t^T\) and
\begin{equation}\label{czapp:eq:e2inverse}
 F(L_t)=\left(\frac{\widehat q}{\det\mathsf K_t}\right)^3 G(N_t),\qquad G(N)=\det(NN^T-N^TN).
\end{equation}
Moreover, if \(\operatorname{rank}L_t\le 2\) at a point of an analytic curve, \(G(N(L_t))\) vanishes there to order at least \(2\).
\end{lemma}

\begin{proof}
The first and third power traces of \(\mathsf H_t\) vanish. Newton's identities give an even characteristic polynomial, say \((\lambda^2-a)(\lambda^2-b)\) at a point of the branch. The eigenvalues of \(D_t=\mu^2I_4-\mathsf H_t^2\) are \(m=\mu^2-a\) and \(n=\mu^2-b\), each counted twice. Thus \(s_t=m+n\) and \(\widehat q=mn\). Substitution in the Cayley--Hamilton identity gives~\eqref{czapp:eq:e2quad} even when \(\mathsf H_t\) is not diagonalizable. The same proof with \(\mathsf J_t\) gives both identities for \(\mathsf K_t\mathsf K_t^\#\).

To factor \(F(L_t)\), we need a formula for \(N(L_t^\#)\) in terms of \(N(L_t)^T\). We first relate transposition of \(N(X)\) to inversion of \(X\).

For a skew-symmetric \(4\times4\) matrix \(A\), define
\[
 \operatorname{Pf}(A)=A_{12}A_{34}-A_{13}A_{24}+A_{14}A_{23},\qquad
 \beta(A,B)=\tfrac12\big(\operatorname{Pf}(A+B)-\operatorname{Pf}(A)-\operatorname{Pf}(B)\big).
\]
For \(\omega_A=\sum_{i<j}A_{ij}\,dx_i\wedge dx_j\), the coefficient of the volume form in \(\omega_A\wedge\omega_A\) is \(2\operatorname{Pf}(A)\). A change of variables by \(X\) therefore gives
\(\beta(X^TAX,X^TBX)=\det(X)\beta(A,B)\). Direct substitution gives \(\beta(E_j,B)=-\tfrac14\operatorname{tr}(E_j^\dagger B)\). Moving one congruence to the other argument in~\eqref{czapp:eq:N} yields
\[
 \det(X)N(X^{-1})_{ij}=-\beta(X^TE_jX,E_i)=N(X)_{ji}.
\]
We need this identity at \(X=L_t\), which can be singular. To avoid inverting it at that point, replace \(s_t+\rho\) temporarily by an indeterminate \(\alpha\). Set \(X=\mathsf K_t(\alpha I_4-D_t)\) and \(\delta=\alpha^2-s_t\alpha+\widehat q\). By~\eqref{czapp:eq:e2quad},
\[
 \det X=\det(\mathsf K_t)\delta^2,\qquad
 X^{-1}=\delta^{-1}\big((\alpha-s_t)I_4+D_t\big)\mathsf K_t^{-1}.
\]
Quadraticity of \(N\) cancels \(\delta^2\) from the reversal identity. The resulting polynomial identity holds at \(\alpha=s_t+\rho\) even when \(\delta=0\). Since
\[
 L_t^\#=((s_t+\rho)I_4-D_t)D_t\mathsf K_t^{-1}
       =\rho(\rho I_4+D_t)\mathsf K_t^{-1},
\]
we obtain \(N(L_t^\#)=\rho^2N_t^T/\det\mathsf K_t\). The commutator in~\eqref{czapp:eq:F} is then a scalar times the symmetric matrix \(N_tN_t^T-N_t^TN_t\). Its formal real part is its symmetric part because it is formally self-adjoint. This proves~\eqref{czapp:eq:e2inverse}.

To prove a double zero of \(G\) we check the determinant and its first derivative. Let \(\eta=0\) be the point where \(\operatorname{rank}L_t\le2\). Then the map \(A\mapsto L_t(0)^T A L_t(0)\) on skew matrices has rank at most \(\binom22=1\), since it only uses \(A\) restricted to the image of \(L_t(0)\). Thus \(N_t(0)=ab^T\) for some \(a,b\). Put \(C=N_tN_t^T-N_t^TN_t\). Then \(C(0)=(b^Tb)aa^T-(a^Ta)bb^T\) has rank at most two, so its determinant vanishes.

For rank below two, \(\operatorname{adj}C(0)=0\). For rank two, the image is \(\operatorname{span}\{a,b\}\), so \(\operatorname{adj}C(0)=\alpha vv^T\) with \(a^Tv=b^Tv=0\). Then \(N_t(0)v=N_t(0)^Tv=0\). Each term of \(v^TC'(0)v\) contains one of these zero vectors. In either case \((\det C)'(0)=\operatorname{tr}(\operatorname{adj}C(0)\,C'(0))=0\).
\end{proof}

We now count how many factors cancel at each exceptional point. The resulting degree and the residue checks will show that every real zero left after the division is simple.

\begin{proposition}[Simple roots after exact division]\label{czapp:prop:e2division}
In \(\mathbb Q[z]\),
\[
 \widehat Q^{\,6}\widehat E^{\,2}\mid\widehat\Pi,\qquad
 \widehat Q^{\,8}\widehat E^{\,2}\mid\widehat\Pi\widehat A\overline{\widehat A}.
\]
Thus \(S_{\rm rat}\) in~\eqref{czapp:eq:e2quot} is a polynomial. It has degree \(294\).
Clear the denominators of \(S_{\rm rat}\), divide out the gcd of the integer coefficients and choose the sign giving positive leading coefficient. The resulting \(S\in\mathbb Z[z]\) satisfies
\begin{equation}\label{czapp:eq:e2coprime}
 \gcd(S,S' W R_* X_* b_*\lambda_3 J_* T_0^*T_1^*\widehat A\overline{\widehat A})=1 .
\end{equation}
In particular, \(S\) has no repeated roots. Each real root \(z_*\) determines a unique input line solving the squared equations. Its coordinate \(c_*\) and the signed square root \(\rho_*\) satisfy
\begin{equation}\label{czapp:eq:e2test}
 \widehat B(z_*,c_*)=\widehat Z(z_*,c_*)=0,\qquad
 \rho_*=-\frac{\widehat P_0(z_*,c_*)}{\widehat P_1(z_*,c_*)},
\end{equation}
The denominator is nonzero. The pair satisfies the original symmetry equation exactly when \(\rho_*>0\).
\end{proposition}

\begin{proof}
We prove the two divisibilities by counting zeros over \(\mathbb C\). We then check that the quotient has simple roots and relate them to the real solutions of the two equations.

Follow the unique vanishing branch \(c_1(z)\) at a zero \(z_0\) of \(R_*\) from Lemma~\ref{czapp:lem:e2exception}. Here \(W x^Tx\ne0\). Write \(\Psi(\rho)=F(L_t)\) on this branch. By~\eqref{czapp:eq:e2marker},
\[
 \Psi(\rho)\Psi(-\rho)=w^6\widehat Z(z,c_1(z)),\qquad w(z_0)\ne0 .
\]
Since \(w(z_0)\ne0\), the product on the left and \(\widehat Z(z,c_1(z))\) vanish to the same order in \(z\). The other factors of \(\widehat\Pi\) in~\eqref{czapp:eq:e2local} are analytic, so this order gives a lower bound on the multiplicity for \(\widehat\Pi\).

If \(\widehat E(z_0)=0\), then \(\widehat d=0\) and \(\widehat q\ne0\) at \(z_0\). Since \(\det D_t=\widehat q^2\), the block \(\mathsf K_t\) is invertible. Choose the analytic square root with \(\rho(z_0)=-s_t(z_0)/2\). Equation~\eqref{czapp:eq:e2quad} gives
\[
 ((s_t+\rho)I_4-D_t)^2=(D_t-\tfrac12s_t I_4)^2=0\qquad\text{at }z_0.
\]
The image of a square-zero map lies in its kernel. In dimension four its rank is at most two, and the same holds for \(L_t\). Lemma~\ref{czapp:lem:e2reverse} gives \(\Psi(\rho)=O((z-z_0)^2)\). Thus \(\widehat\Pi\) has a zero of multiplicity at least two at each zero of \(\widehat E\).

If \(\widehat Q(z_0)=0\), then \(\widehat q=0\) and \(s_t^2=\widehat d\ne0\) at \(z_0\). Equation~\eqref{czapp:eq:e2quad} has distinct roots \(0,s_t\), so \(D_t\) is diagonalizable there, \(\dim\ker D_t=2\) and \(\operatorname{im}(s_tI_4-D_t)=\ker D_t\).

Here the square root vanishes. We count powers of \(\rho\) first. Since \(\widehat q(z,c_1(z))=\rho^2\) has a simple zero in \(z\), its local inverse is analytic and \(z-z_0\) has order two in \(\rho\). Thus \(\Psi(\rho)=O(\rho^j)\) gives \(\Psi(\rho)\Psi(-\rho)=O(\rho^{2j})\) and hence \(\widehat Z(z,c_1(z))=O((z-z_0)^j)\).

If \(\mathsf K_t\) is invertible at \(z_0\), the rank of \(L_t\) is at most two at \(\rho=0\). The prefactor in~\eqref{czapp:eq:e2inverse} is \(O(\rho^6)\), and \(G(N_t)=O(\rho^2)\) by the rank bound. Hence \(\Psi(\rho)=O(\rho^8)\) and \(\widehat\Pi\) has a zero of multiplicity at least eight at \(z_0\). If \(\mathsf K_t^\#\) is invertible, replacing \(w\) by \(-w\) exchanges the blocks and negates \(\Psi\), giving the same order.

If both blocks are singular, \(\ker\mathsf K_t\subseteq\ker D_t\) gives
\[
 \operatorname{rank}L_t=\dim\ker D_t-\dim\ker\mathsf K_t\le1
 \qquad(\rho=0).
\]
The same argument for \(\mathsf K_t\mathsf K_t^\#\) gives \(\operatorname{rank}L_t^\#\le1\). All \(2\times2\) minors of both matrices vanish there. Each entry of \(N(X)\) is a linear combination of such minors by~\eqref{czapp:eq:N}, so \(N(L_t),N(L_t^\#)=O(\rho)\). Their commutator and its symmetric part are \(O(\rho^2)\). The determinant thus gives \(\Psi(\rho)=O(\rho^6)\), proving multiplicity at least six for \(\widehat\Pi\).

For the second divisibility we need the product \(\widehat\Pi\widehat A\overline{\widehat A}\) to vanish to order at least eight at \(z_0\). Since \(\widehat\Pi\) vanishes to order at least six, it suffices to show that the other two factors both vanish there. For the first it suffices to find a single direction \(\xi\) that makes both quartics vanish. Choose \(\kappa^2=x^Tx\ne0\). Take the columns of \(V_x\) to be eigenvectors of \([x]\) for \(\kappa,-\kappa\), and set
\[
 t=(z_0+w)/2,\quad \mu=w\kappa,\quad
 R_t=\begin{pmatrix}1&t\\-t&1\end{pmatrix},\qquad
 P=(R_t\otimes I_4)U_*(V_x\otimes I_4).
\]
Since \(1+t^2=tw\ne0\), \(R_t^T=tw R_t^{-1}\) and \(P\) is invertible. Thus
\[
 \begin{pmatrix}\mathsf H_t&\mathsf K_t^\#\\ \mathsf K_t&\mathsf J_t\end{pmatrix}
 =\mu P\operatorname{diag}(I_4,-I_4)P^{-1}.
\]
Write \(P'_{ij}\) for the blocks of \(P^{-1}\) with indices \(1,2\). Adding and subtracting \(\mu I_8\) gives
\[
 \begin{aligned}
 \mathsf H_t+\mu I_4&=2\mu P_{11}P'_{11},&
 \mathsf H_t-\mu I_4&=-2\mu P_{12}P'_{21},\\
 \mathsf K_t&=2\mu P_{21}P'_{11},&
 \mathsf K_t^\#&=2\mu P_{11}P'_{12}.
 \end{aligned}
\]
Singularity of \(D_t=\mu^2 I_4-\mathsf H_t^2\) and evenness of the characteristic polynomial of \(\mathsf H_t\) give both eigenvalues \(\pm\mu\). Hence all four products are singular. The complementary minor formula gives \(\det P'_{ij}=\det P_{3-j,3-i}/\det P\) for these even block sizes. At least one block in each pair
\[
 (11,22),\quad (12,21),\quad(21,22),\quad (11,12)
\]
is singular. If \(P_{11}\) is invertible, pairs one and four force \(P_{22},P_{12}\) to be singular. If \(P_{21}\) is invertible, pairs two and three give the same conclusion. Otherwise \(P_{11},P_{21}\) are both singular. In all cases one block column consists of two singular matrices.

The corresponding column \(\xi\) of \(V_x\) gives \(f(t,\xi)=f(-1/t,\xi)=0\). Since \(w\ne0\), the identities after~\eqref{czapp:eq:e1quartic} give \(S_z(\xi)=D_z(\xi)=0\). Hence \(\widehat A(z_0)=0\).

At the conjugate parameters \((\overline{z_0},\overline{c_1(z_0)},\overline{w(z_0)})\), the off-diagonal blocks are the conjugate transposes of the opposite blocks at the original point. Both remain singular. Repeating the argument gives \(\widehat A(\bar z_0)=0\), or \(\overline{\widehat A}(z_0)=0\).

Since \(\widehat Q\) and \(\widehat E\) have only simple zeros and share none, these multiplicities prove both divisibilities over \(\mathbb Q\). Table~\ref{czapp:tab:modular} now gives
\[
 \deg S_{\rm rat}=630+24-8\cdot36-2\cdot36=294 .
\]
The first quotient \(S_{342}=\widehat\Pi/(\widehat Q^6\widehat E^2)\) has degree \(342\). The divisors \(\widehat Q^6\widehat E^2\) and \(\widehat Q^2\) have unit leading coefficients at \(1009\), so long division commutes with reduction. Dividing \(S_{342}\widehat A\overline{\widehat A}\) by \(\widehat Q^2\) in the residue field gives constant coefficient \(328\) and leading coefficient \(450\) for \(S_{\rm rat}\). These residues refer to the rational normalization in~\eqref{czapp:eq:e2quot}.

We next rule out repeated roots and zero denominators in the recovery formulas. For each factor \(S_{\rm rat}',W,\widehat Q,\widehat E,\allowbreak X_*,b_*,\lambda_3,J_*,\allowbreak T_0^*,T_1^*,\widehat A\overline{\widehat A}\), the Euclidean algorithm against \(S_{\rm rat}\) gives terminal degree zero modulo \(1009\). The monic-factor argument of Lemma~\ref{czapp:lem:e2exception} proves~\eqref{czapp:eq:e2coprime}, since rescaling by a nonzero rational preserves coprimality over \(\mathbb Q\).

The \(655\) evaluations modulo \(1009\) depend only on the prescribed residues. The script \texttt{tests/anchor.py} reproduces the calculation.

To see which real roots survive the division, recall that \(R_*\ne0\) on the real axis. A real zero of \(\widehat A\overline{\widehat A}\) would therefore also be a zero of \(S\), contrary to~\eqref{czapp:eq:e2coprime}. Thus \(S\) and \(\widehat\Pi\) have the same real zeros with the same multiplicities.

At any such zero \(z_*\), \(\lambda_3 J_*\ne0\) gives three distinct finite branches of the cubic. Simplicity of the product in~\eqref{czapp:eq:e2local} for \(\widehat Z\) leaves a unique common root \(c_*\). Conjugation fixes it, so it is real.

Since \(T_0^*T_1^*\ne0\), both \(\widehat P_j(z_*,c_*)\) are nonzero. The equation \(\widehat Z=0\) gives \(\rho_*^2=\widehat q>0\). With \(t=(z_*+\sqrt{z_*^2+4})/2\) the polar factor uses \(r=t^2\sqrt{\widehat q}\). Thus the symmetry test in~\eqref{czapp:eq:e2marker} vanishes on this branch exactly when \(\rho_*>0\).

Conversely, at any compatible pair in the open arc, \(t>0\) and~\eqref{czapp:eq:e2scaled} gives a common projective root. Hence \(z=t-t^{-1}\) is a zero of \(\widehat\Pi\) and of \(S\). The condition \(\lambda_3(z)\ne0\) makes the input coordinate finite.
\end{proof}

\begingroup
We return to the coordinates \((\eta,\xi)\) used for bisection. A simple zero lets us refine a pair of directions by solving two linear equations at a time.

\begin{lemma}[Independence of the two equations]\label{lem:proj_294}
At each solution in the open arc, all roots of \(B\) are finite and simple in any of the three coordinates used in Appendix~\ref{sec:cut}. Exactly one real root satisfies \(f=0\). On that branch
\begin{equation}\label{eq:crossing}
 B_\xi\ne0,\qquad \frac{d}{d\eta}f(\eta,\xi(\eta))
       =f_\eta-f_\xi B_\eta/B_\xi\ne0 .
\end{equation}
\end{lemma}

\begin{proof}
For \(a_0=e_Y\), the change to~\eqref{czapp:eq:e2chart} is \(t=(1+\eta)/(1-\eta)\), \(z=4\eta/(1-\eta^2)\), \(c=\xi/(t+1/t)\) before constant rescalings. Here \(dz/d\eta>0\). By~\eqref{czapp:eq:e2coprime}, \(\lambda_3J_*\widehat Q\ne0\) at a solution. Thus the three cubic roots are distinct analytic functions locally and \(q\ne0\) on each. By~\eqref{czapp:eq:e2local} the product of the two factors \(F(L_{\pm r})\) over those roots differs from \(S\) by an analytic factor that is nonzero there. Indeed all the factors in~\eqref{czapp:eq:e2quot} used to pass from \(\widehat\Pi\) to \(S\) are nonzero. Since \(S\) has a simple root, only one factor vanishes and its derivative is nonzero. On the compatible branch that factor uses the positive square root.

A change of spanning vectors is an invertible linear change in the homogeneous input coordinates. It preserves simplicity. To check finiteness, substitute \(a_0\times\nu\) for \((\nu_Z,0,-\nu_X)^T\) in~\eqref{czapp:eq:e2chart} and call the cubic leading coefficient \(\lambda_{3,a_0}\). Its degree in \(z\) is at most six by Lemma~\ref{czapp:lem:e2scaled}. Interpolation at \(0,\ldots,6\) modulo \(1009\) gives
\[
 \deg\gcd(S_{\rm rat},\lambda_{3,a_0})=0\qquad(a_0=e_X,e_Y,e_Z).
\]
The leading coefficient of \(S_{\rm rat}\) is a unit at \(1009\), so the same coprimality holds over \(\mathbb Q\). The change of coordinates is therefore smooth near each root, with nonzero derivative in the input coordinate. Rescaling \(f\) by a nonvanishing factor preserves a simple zero. Implicit differentiation gives~\eqref{eq:crossing}.
\end{proof}
\par\endgroup

\subsubsection{Shortening the interval and isolating a solution}\label{sec:steps}
\begingroup
Bisection alone can take many steps when two solutions are close. To pass several bisection points at once, we estimate the location of a group of nearby roots. The same sign test decides whether to keep the shorter interval.

For this analysis put \(P(\eta)=\operatorname{Res}_{\xi}(B,Z_*)\) in the coordinates of Appendix~\ref{sec:cut}. Every solution projects to a zero of \(P\). Each entry of \(\mathsf H,\mathsf K\) has degree at most four in \(\eta\) and one in \(\xi\). The corresponding degree bounds for \(B,Z_*\) are \((12,3)\) and \((288,72)\). Hence \(P\) has degree \(d\le12\cdot72+288\cdot3=1728\) and the endpoint calculation gives \(P(-1)\ne0\).

A root near a sample point contributes more than a distant root to the logarithmic derivative \(P'/P=\sum_{\beta}1/(\eta-\beta)\), counting multiplicity. To evaluate it we need only the cubic. If \(b_3=[\xi^3]B\), the product formula~\eqref{czapp:eq:e1mul} gives
\begin{equation}\label{eq:logP}
 \frac{P'}P=72\frac{b_3'}{b_3}
 +\sum_{B(\eta,\xi)=0}\ \sum_{\sigma=\pm1}
 \frac{(\partial_\eta+\xi'\partial_\xi) F(L_{\sigma r})}{F(L_{\sigma r})},
 \qquad \xi'=-B_\eta/B_\xi .
\end{equation}
Here \(r^2=q\) is differentiated as well. We use all three roots of the cubic, including a nonreal conjugate pair when present. Conjugation acts on the coefficients before substitution. Either local choice of square root gives the same sum. The tests in Appendix~\ref{sec:cut} exclude every zero denominator.

Let the current interval be \([l,l+w_0]\). Choose \(x,y\) near \(l-w_0,l-2w_0\) by~\eqref{eq:cutgrid} with \(j=2k+30\). Enclose \(A=w_0P'(x)/P(x)\), \(D=w_0P'(y)/P(y)\) to absolute error below \(2^{-k-8}\). If \(m\) roots are close to a solution \(\eta_*\) and all others are far away, their contributions are approximately \(mw_0/(x-\eta_*)\) and \(mw_0/(y-\eta_*)\). Solving these two equations suggests
\begin{equation}\label{eq:estimate}
 \widehat\eta=x-\frac{(y-x)D}{A-D},\qquad
 \widehat m=\frac{(y-x)AD}{w_0(A-D)}.
\end{equation}
Round the center to the nearest multiple of \(2^{-2k-16}\). Try radii \(2^{-k-j}\), starting at \(j=k\) or a smaller index as specified below. Replace \(j\) by \(\lceil j/2\rceil\) until \(j<3\). Move the endpoints to test points using denominator \(2^{k+j+24}\), then intersect with the current interval. Accept the first interval of at most half the width with opposite signs. If \(A-D\) cannot be separated from zero, the center is outside \((-4,4)\), or no trial succeeds, bisect. We start these estimates at \(k\ge32\) and after a failed estimate bisect until \(k\) has increased by at least six.

To avoid trying very small radii when \(\widehat m\) is far from an integer, subtract the nearest integer to its midpoint. If the resulting absolute error bound is in \([2^{a-1},2^a]\) and at least \(2^{-k}\), start at \(j=\min(k,\max(4,2-a))\). Otherwise start at \(k\). We also start at \(k\) if the estimate of \(m\) is unbounded or its bound reaches \(4096\). Starting at a smaller index skips the smallest radii. The sign and width tests are the same for every trial.

\begin{lemma}[Number of interval updates]\label{lem:updates}
To reach width \(2^{-K}\) or isolate a solution earlier takes \(O((d+1)\log(K+2))\) updates. Each update tests at most \(O(\log(K+2))\) pairs of endpoints.
\end{lemma}

\begin{proof}
Fix a solution \(\eta_*\) in the last retained interval. It lies in all the preceding intervals. For each distinct complex root \(\beta\ne\eta_*\) of \(P\), mark \(-\log_2|\beta-\eta_*|\) on the depth axis. Also mark \(0\). Let \(h\) be the distance from \(k>0\) to the nearest mark, so \(h\le k\).

For large \(h\) every root lies either within \(2^{-h}w_0\) of \(\eta_*\) or at distance at least \(2^{h-1}w_0\). Both sample points have distance between \(0.99w_0\) and \(3.01w_0\) from \(\eta_*\). In the sum for \(A\), replacing a near root by \(\eta_*\) changes its term by at most \(3\cdot2^{-h}\), by subtracting the two fractions. A far root contributes at most \(4\cdot2^{-h}\) for \(h\ge4\). The same holds for \(D\). Thus for the total multiplicity \(m\ge1\) of near roots,
\[
 A=\frac{mw_0}{x-\eta_*}+O(d2^{-h}),\qquad
 D=\frac{mw_0}{y-\eta_*}+O(d2^{-h}).
\]
The leading terms differ by more than \(m/7\). For sufficiently large \(h\), substitution in~\eqref{eq:estimate} gives errors \(O(d2^{-h}w_0)\) in the center and \(O(d2^{-h})\) in the multiplicity, including interval and rounding errors. Indeed both partial derivatives of \(AD/(A-D)\) are bounded here, and those of \(D/(A-D)\) are \(O(1/m)\).

The starting index is at least \(h-O(\log(d+1))\). The trials therefore include one with \(h/4\le j\le h/2+1\), unless a smaller interval already succeeded. For sufficiently large \(h\) that radius covers all near real roots, even after the displacement in~\eqref{eq:cutgrid}. All far roots are outside the current interval. The two discarded pieces contain no root of \(P\), so neither endpoint sign changes. The gain in \(k\) is at least \(h/4-O(1)\).

Within a fixed distance of a mark we spend only a bounded number of steps, since the width decreases by a factor at most \(0.501\). Between successive marks the distance from the left mark grows geometrically up to the midpoint. Thereafter the distance to the right mark decreases geometrically. We may insert \(K\) as a last mark, which only weakens the progress bound. This gives \(O(\log(K+2))\) updates per gap, including the bounded waits between estimates. Halving \(j\) gives the second assertion.
\end{proof}

The signs now tell us where to look for a solution. To verify both coordinates, set \(G=(B,f)^T\). When the endpoints have the same number of real roots, order them and try the pairs with opposite signs. For each such pair, linearly interpolate the normalized values \(F(X_L)\) to zero and interpolate \(\xi\) with the same weights. Correct this estimate by one Newton step on \(G\). For small test values we may instead recompute the corresponding cubic root and correct \(\eta\) along that branch using~\eqref{eq:crossing}. These steps propose a center. The next test verifies it even if the endpoint roots came from different branches.

For a trial rectangle \(X\) with center \(a\), use its half-widths as units in the maximum norm. Take an approximate inverse \(Y\) of \(G'(a)\) and enclose the derivative on all of \(X\). Require \(q>0\) throughout and check
\begin{equation}\label{eq:box}
 a-YG(a)+(I-YG'(X))(X-a)\subset\operatorname{int}X,\qquad
 \|I-YG'(X)\|_\infty<1/2 .
\end{equation}
By the mean value bound, \(v\mapsto v-YG(v)\) maps \(X\) into itself and is a contraction. The norm test also implies \(Y\) is invertible. Thus the unique fixed point \(v_*\) is the unique zero of \(G\) in \(X\). The first enclosure in~\eqref{eq:box} contains it. If this enclosure overlaps an endpoint, we verify the signs again about one interval width farther out, staying inside the original arc.

For any subsequent Newton estimate \(v\in X\), the same contraction gives
\[
 \|v-v_*\|_\infty\le\|YG(v)\|_\infty+\tfrac12\|v-v_*\|_\infty .
\]
Thus twice the residual norm on the right bounds the new error. Intersect that enclosure with the preceding one. If the rectangle test fails or a correction gives too few additional bits, keep narrowing the interval with opposite signs. Appendix~\ref{czapp:sec:fcomplexity} proves that the tests succeed after \(k=O(p)\) and specifies the precision at each step.
\par\endgroup

\subsubsection{Recovering the gates from the two directions}\label{sec:getgates}
\begingroup
We now have a solution of the basis equations. Recovering the four CSD blocks requires four distinct eigenvalues. For the first layer we need a simple real root of the cubic in Lemma~\ref{czapp:lem:d1cubic}. The next lemma shows that every solution supplies both.

\begin{lemma}[The CSD and the input branches]\label{czapp:lem:fregular}
At a compatible pair for \(U_*\), the normalized \(H\) has spectrum \(a,b,-b,-a\) with \(1>a>b>0\). The relative matrix \(M_R=Q_2^\dagger Q_3\) satisfies~\eqref{czapp:eq:d1regular}. The cubic in~\eqref{czapp:eq:d1cubic} has three distinct projective roots over \(\mathbb C\).
\end{lemma}

\begin{proof}
We use the coordinates \(z,c\) of~\eqref{czapp:eq:e2chart}. To check all possible solutions at once, reduce polynomials modulo the monic form of \(S_{\rm rat}\). Its leading coefficient before normalization is \(450\bmod1009\). Hence this reduction preserves denominators prime to \(1009\). If an element is invertible after reduction modulo \(1009\), the determinant of its multiplication matrix is nonzero over \(\mathbb Q\). The element is then nonzero at every complex root of \(S\). Over \(\mathbb F_{1009}\), invertibility in the quotient ring is equivalent to having greatest common divisor one with \(S_{\rm rat}\).

First recover the input coordinate in this ring. Let \(d_0+d_1 c+d_2 c^2\) be the remainder of \(\widehat Z\) upon division by \(\widehat B=\sum\lambda_i c^i\). Reduction of \(d_2^2\widehat B\) using \(d_2 c^2=-d_0-d_1c\) gives \(U_c+V_c c=0\), where
\[
 \begin{aligned}
 U_c&=\lambda_0d_2^2-\lambda_2d_0d_2+\lambda_3d_0d_1,\\
 V_c&=\lambda_1d_2^2-\lambda_2d_1d_2+\lambda_3(d_1^2-d_0d_2).
 \end{aligned}
\]
We check \(V_c\) is invertible and use \(c=-U_c/V_c\), \(\rho=-\widehat P_0/\widehat P_1\). Equation~\eqref{czapp:eq:e2coprime} covers the division by \(\lambda_3\) and \(\widehat P_1\). At a compatible solution \(\rho\) is positive. Put \(x=e+c(\nu_Z,0,-\nu_X)^T\) and \(\Lambda=W x^Tx\). The two squared singular values of \(\mathsf K_t\) are the roots of \(X^2-s_t X+\widehat q\). They are positive and distinct since \(\widehat Q\widehat E\ne0\). As \(\mathsf H_t^2=\Lambda I-D_t\), it remains to exclude \(\Lambda^2-s_t\Lambda+\widehat q=0\) to prove the spectral assertion.

To test \(M_R\) directly, look at the CSD from the input. Block multiplication gives
\[
 -[\widetilde U_*^\dagger(Z\otimes I_4)\widetilde U_*]_{01}
       = B_0^\dagger(2CS)B_1 .
\]
Its unitary polar factor agrees with \(M_R\) up to a scalar phase. We remove the normalizations to evaluate this factor modulo \(1009\). Adjoin \(n\) with \(n^2=x^Tx\), set \(h=n+x_3\), and take \(a_+=(h,x_1+ix_2)^T\), \(a_-=(-x_1+ix_2,h)^T\). They have squared length \(2nh\). Put
\[
\begin{aligned}
 K_R&=-(a_+^\dagger\otimes I_4)U_*^\dagger
       \big((2X-zZ)\otimes I_4\big)U_*(a_-\otimes I_4),\\
 L_R&=K_R\big(4h^2(s_t+\rho)I_4-K_R^\dagger K_R\big).
\end{aligned}
\]
For \(n>0\) and \(t>0\), \(K_R=2nhw B_0^\dagger(2CS)B_1\) in these frames. Its squared singular values are \(4h^2\) times those of \(\mathsf K_t\). By~\eqref{czapp:eq:e1polar}, \(L_R^\dagger L_R=\alpha I_4\) and \(L_R\) is a nonzero scalar multiple of \(M_R\) when \(h\ne0\). The opposite sign of \(n\) represents the reversed input direction. Frame phases also only rescale the relative matrix.

For regularity set \(T=\Pi L_R\Pi\), with \(\Pi\) the swap in Appendix~\ref{czapp:A2}. For the input cubic form the real matrices \(A,B'\) given by
\begin{equation}\label{eq:directcubic}
 A_{jk}+iB'_{jk}=-\tfrac i4\operatorname{tr}((\sigma_k\otimes\sigma_j)L_R),
 \qquad D_3(a,b)=\det(aA+bB').
\end{equation}
Multiplying \(L_R\) by a nonzero complex scalar makes an invertible real change of the pair \((a,b)\). We show below that for \(M_R\) this determinant is the cubic~\eqref{czapp:eq:d1cubic} up to sign.

The script \texttt{tests/regular.py} checks that each of the following seven quantities is coprime to \(S_{\rm rat}\) modulo \(1009\).
\[
 V_c,\quad \Lambda^2-s_t\Lambda+\widehat q,\quad h,\quad \alpha,\quad
 F(T),\quad \det(\alpha^2 I_3-N(T)^\dagger N(T)),\quad
 \operatorname{disc}D_3 .
\]
For \(u+nv\) the test uses \(u^2-(x^Tx)v^2\), covering both signs. Conjugation fixes \(z,c,n\) and interchanges the two residues of \(i\). To reproduce the remainders by interpolation, clear the powers of \(\lambda_3\) during division. For \(\widehat Z\), at most \(70\) reductions lower the input degree from \(72\) to two. Each raises the offset of Lemma~\ref{czapp:lem:e2scaled} by at most six, since \(\deg_z\lambda_j\le3+j\). Thus \(66+6\cdot70+2=488\) bounds the final degree in \(z\). The other remainders have smaller bounds. Interpolate at \(0,\ldots,488\) and undo the powers of \(\lambda_3\) in the quotient ring.

The second test gives the claimed spectrum after normalization. The fifth and sixth tests give \(\Delta_R(M_R)\ne0\) by the quadratic homogeneity of \(N\). This proves regularity. To identify the last test, expand
\[
 M_R=I\otimes H_0+\sum_{j=1}^3\sigma_j\otimes H_j,\qquad
 H_j=\sum_{\ell=0}^3(A_{j,\ell}^\circ+iB_{j,\ell}^\circ)e_\ell
\]
in the quaternion basis \((I,iX,iY,iZ)\). Write the coefficient vectors as columns \(A_j^\circ,B_j^\circ\) and let \(X_j=aA_j^\circ+bB_j^\circ\) for \(j=1,2,3\). By~\eqref{czapp:eq:d1cart}, \(H_j=\sum_i iz_i\mathsf N_{ij} f_i\) for these three indices. With \(O_f\) the orthogonal matrix of columns \(f_i\), we obtain
\[
 X=[X_1\ X_2\ X_3]=O_f\operatorname{diag}(d_i')\mathsf N,\qquad
 d_i'=b\operatorname{Re}z_i-a\operatorname{Im}z_i .
\]
The vector \(\rho'\) of signed three-row minors of \(X\) is
\(\pm O_f(s_i\prod_{k\ne i}d_k')_{i=0}^3\), by expansion along the first column of the orthogonal matrix \([s\ \mathsf N]\). Its scalar coordinate is \(D_3\) evaluated for \(M_R\), by Pauli orthogonality. This is exactly~\eqref{czapp:eq:d1cubic} up to sign. The nonzero discriminant proves simplicity.
\end{proof}
\par\endgroup
{For the isolated solution take \(t=(1+\eta)/(1-\eta)\). Normalize the input vector of Appendix~\ref{sec:cut} and call the result \(x\). Normalize a longer column of \(I+[x]\) to \((\alpha,\beta)^T\).} Use the frames
\[
 S_x=\begin{pmatrix}\alpha&-\bar\beta\\ \beta&\bar\alpha\end{pmatrix},\qquad
 S_y=(1+t^2)^{-1/2}\begin{pmatrix}1&-t\\ t&1\end{pmatrix}
\]
in~\eqref{czapp:eq:rotated}. We now use the normalized \(H,K\) of~\eqref{czapp:eq:blocks}. Since \(K^\dagger K=I_4-H^2\succ0\), diagonalize \(H=A_0\operatorname{diag}(\lambda_j)A_0^\dagger\), with \(-1<\lambda_j<1\) in decreasing order. Lemma~\ref{czapp:lem:fiber} gives
\begin{equation}\label{czapp:eq:fcsd}
 \begin{aligned}
 C_{jj}&=\sqrt{\tfrac{1+\lambda_j}{2}},\qquad S_{jj}=\sqrt{\tfrac{1-\lambda_j}{2}},\qquad
 A_1=KA_0\operatorname{diag}\big((1-\lambda_j^2)^{-1/2}\big),\\
 \operatorname{diag}(B_0,B_1)&=\begin{pmatrix}C&S\\ -S&C\end{pmatrix}\operatorname{diag}(A_0^\dagger,A_1^\dagger)\widetilde U_*,
 \end{aligned}
\end{equation}
where \(C,S\) are diagonal. Indeed \(2C_{jj}S_{jj}=\sqrt{1-\lambda_j^2}\).

\begingroup
To compute these eigenvectors, put \(M=(\widetilde U_*)_{00}\) and \(H'=2M^\dagger M-I\). Since \(M=A_0CB_0\), \(H'\) has the same eigenvalues as \(H\), with eigenvectors given by the columns of \(B_0^\dagger\). The two roots \(a^2,b^2\) have sum \(\operatorname{tr}((H')^2)/2\) and product \(\det H'\). For each eigenvalue \(\lambda\) take the other squared eigenvalue \(\mu^2\ne\lambda^2\). The matrix
\[
                 (H'+\lambda I)((H')^2-\mu^2 I)
\]
kills the other three eigenspaces and is nonzero on this one. Normalize a longest column. Multiplying these four unit vectors by the upper and lower blocks of the first block column of \(\widetilde U_*\) gives the columns of \(A_0C,A_1S\). Their lengths give the positive cosines and sines. This computes~\eqref{czapp:eq:fcsd} using a quadratic and square roots.
\par\endgroup

As in Appendix~\ref{czapp:A2}, take fourth roots \(u_0,u_1,v_0\) of \(\det A_0,\det A_1,\det B_0\) and set \(v_1=(u_0u_1v_0)^{-1}\). Since the four determinants multiply to one, \(v_1^4=\det B_1\). Removing these phases gives \(Q_0,\ldots,Q_3\in\mathrm{SU}(4)\).

\begingroup
The next step is to find the gates \(G_a,G_b\) that give output symmetry. We can do this with a kernel in three dimensions and a linear system in the four real coordinates of \(G_a\).

\begin{lemma}[Recovering the two output gates]\label{lem:normal}
Let \(T=Q_1Q_0^\dagger\), \(N=N(T)\) and \(D_N=NN^T-N^TN\). The kernel of \(D_N\) is a line. For a unit vector \(k\) on that line, at least one of
\[
 (N-N^T)k,\qquad k\times(N+N^T)k
\]
is nonzero. Normalize either nonzero vector to \(n\) and set \(G_b=[n]Y\). The requirement that \((G_a\otimes G_b)^\dagger T\) be symmetric then determines the real quaternion of \(G_a\) up to normalization and sign.
\end{lemma}

\begin{proof}
Along the compatible cubic branch the polar factor is smooth. We can divide out a smooth fourth root of its determinant locally. The resulting curve in \(\mathrm{SU}(4)\) can be chosen to pass through \(T\). By~\eqref{eq:crossing} and phase invariance, \(F\) has nonzero derivative along it. By Lemma~\ref{czapp:lem:factor}, \(N\) is real. Thus \(\det D_N=0\) with nonzero derivative. The adjugate cannot vanish, so \(D_N\) has rank two.

Proposition~\ref{czapp:prop:test} supplies at least one pair of gates. Write its symmetric second gate as \([n]Y\) for a unit vector \(n\). Then \(A=O_{G_b}D_y=I-2nn^T\) is a reflection. Equations~\eqref{czapp:eq:cov} and~\eqref{czapp:eq:Nrules} give \(AN=N^TA\) and \(AD_NA=-D_N\). Thus \(D_N\) takes the reflection plane into its normal line and vice versa. Its rank is two, so the kernel lies in that plane. In particular \(Ak=k\) and \(ANk=N^Tk\).

It follows that \((N-N^T)k\) is parallel to \(n\) and \((N+N^T)k\) lies in the plane. If both vectors in the lemma vanished, we would have \(Nk=N^Tk=\lambda k\). Differentiating with \(k\) fixed would give
\[
 k^T D_N' k=2\lambda\big(k^T(N')^T k-k^TN'k\big)=0 .
\]
Since \(\operatorname{adj}D_N\) is a nonzero multiple of \(kk^T\), this contradicts the nonzero derivative of \(F\). Either sign of \(n\) gives the required symmetry.

With \(G_b\) fixed, set the antisymmetric part of \((G_a\otimes G_b)^\dagger T\) to zero. These are real linear equations in four unknowns. If two independent solutions existed, normalize them and write \(S_0\) for the symmetric matrix from the first. The second would give a nonscalar \(H_0\in\mathrm{SU}(2)\) with
\[
 (H_0\otimes I)S_0=S_0(H_0^T\otimes I).
\]
Write \(H_0=V\Lambda V^\dagger\). Then \((V^\dagger\otimes I)S_0(\bar V\otimes I)\) commutes with \(\Lambda\otimes I\). The eigenvalues of \(H_0\) are distinct, so this gate is block diagonal. Removing the first block as a common local gate and diagonalizing the relative second block leaves a diagonal gate. Factoring out local phases leaves one \(ZZ\) rotation.

For such a gate the spectra of \(NN^T\) and \(N^TN\) are both \(1,1,\cos^2(2\gamma)\). If all three eigenvalues equal one then \(D_N=0\). Otherwise the two unit eigenspaces meet in the kernel line of \(D_N\). Both \(k^TNN^Tk\) and \(k^TN^TNk\) attain their maximum one there, since the singular values of \(N\) are at most one. Both derivatives vanish, again contradicting \(F'\ne0\). The linear system has rank three, so the signed minors of three independent rows give the required quaternion.
\end{proof}

With \(G_a,G_b\) fixed, Corollary~\ref{czapp:cor:V} gives the diagonal gate \(V\). For the first layer evaluate \(D_3\) in~\eqref{eq:directcubic} with \(M_R\). Choose the largest absolute value on \((0,1),(1,0),(1,1),(1,-1)\), breaking ties in the listed order. At least one value is nonzero because the cubic has only three projective roots. Use that direction \((a,b)\) as the point at infinity, so the finite directions are \((b,-a)+t(a,b)\). Take the smallest real root in \(t\).

To compute the first axis \(p'\), use the columns of Lemma~\ref{czapp:lem:fregular} at this root and form
\[
 p_j=\det[A_0^\circ,B_0^\circ,X_k,X_l],
 \qquad (j,k,l)\ \text{cyclic}.
\]
Indeed, \(A_0^\circ,B_0^\circ\) span the plane of \(g,h\) in~\eqref{czapp:eq:d1cols}, expressed in the basis \(O_f\). They are independent by regularity. At most one \(d_i'\) is zero, so \(X\) has rank three by its signed minors. The plane is not contained in the image of \(X\). In the notation of~\eqref{czapp:eq:d1rho}, the normal \(\rho\) satisfies \(h\cdot\rho=-\delta\ne0\) if all \(d_i'\ne0\), and \(g\cdot\rho\ne0\) if one vanishes. Projecting \(X\) onto the orthogonal complement of the plane therefore gives rank two. The three determinants give a nonzero kernel vector, parallel to \(P\) since \(X_dP=\delta g+\beta_0 h\). Use \(p'=p/\|p\|\). The identity \(4Q=\rho\,i[\Delta]\) at the end of Lemma~\ref{czapp:lem:d1cubic} now gives \(r\) by normalizing \(\rho'\,i[\mathbf b(\Gamma_+-\Gamma_-)]\), up to a free sign.

After the first two layers we need the normal \(r_\perp\) in~\eqref{czapp:eq:d1transport}. It can be found without choosing all the Cartan factors. For \(J=P_-^\dagger\), form
\[
 C_{ij}'=\tfrac14\operatorname{Im}\operatorname{tr}(E_j^\dagger J^T E_i' J).
\]
The same calculation as for~\eqref{czapp:eq:cov}, using \(D_C^TE_i'D_C=\cos(2\gamma_i)E_i'+i\sin(2\gamma_i)E_i\), gives \(C'=O_{L_a}\operatorname{diag}(\sin 2\gamma_i)O_{F_b}\). By~\eqref{czapp:eq:d1trace} one sine vanishes. Absorb any multiple of \(\pi/2\) into the right local gates and a scalar. If two angles are now zero, simultaneous rotations around the remaining axis preserve the Cartan gate. If all are zero, the frame is free. Thus any unit vector in \(\ker (C')^T\) serves as \(r_\perp\).

This fixes the plane on \(q_3\). Appendix~\ref{czapp:sec:d1two} gives layers 6 to 8 and the remaining input layer. Lemma~\ref{czapp:lem:d1center} supplies the middle two. All the choices use small linear systems, normalizations and roots of fixed degree. For a free perpendicular direction, cross with the least aligned coordinate axis. For a rank-one matrix normalize a longest column. Ties may use the first index.
\par\endgroup
{Represent each angle by its phase. To halve the angle of \(z\) on the unit circle, normalize the longer of \(1+z\) and \(i(1-z)\). Both square to \(z\) after normalization when defined. Carry the selected sign through linked phase equations. Use phase \(1\) for a free angle.} The frame \(D(\xi,t)\) sends \(Z\) to \([a]\) when
\[
 a_z=\cos(2t),\qquad a_x+ia_y=-\sin(2t)e^{-2i\xi}.
\]
For a free meridian take \(\sin(2t)\ge0\) and take \(e^{i\xi}=1\) at a pole. For a prescribed meridian the second equation gives the signed sine.

The output frame above is \(S_y=R_Y(y_0)\) with \(e^{iy_0}=(1-it)/\sqrt{1+t^2}\). For the central layers in Lemma~\ref{czapp:lem:d1center}, take \(h_j\) to be the square root of \(C_{jj}+iS_{jj}\) in the closed first quadrant, \(j=1,2\). Then \(e^{ip_1}=(1+i)\overline{h_1h_2}/\sqrt2\) and \(e^{ip_2}=h_2\bar h_1\).

This gives a circuit for \(U_*\) with real algebraic gate coordinates. We next specify how precisely these coordinates must be computed.

\subsection{Encoding, error bounds and proof of Theorem~\ref{thm:compiler}}\label{czapp:B3}

The two constructions give circuits with possibly irrational gate coordinates. We encode \(63\) rounded coordinates and one sign bit. Decoding gives an exactly unitary matrix \(W\) whose error we can check using integers.

\subsubsection{Rounding the gates and verifying the error}\label{czapp:sec:fencode}

The check will use a circuit whose entries have rational real and imaginary parts. First consider the fixed gates. Only the coupling on \((1,2)\) in layer 6 has irrational entries. We can move the factor containing \(1/\sqrt2\) into a variable rotation on \(q_1\). Evaluating the coupling on the eight basis states gives
\begin{equation}\label{czapp:eq:ffixed}
 R_{Z_1Z_2}(\pi/4)=R_{Z_1}(\pi/4)C_0,\qquad C_0=\operatorname{diag}(1,1,-i,-i,1,1,i,i).
\end{equation}
The diagonal gate \(C_0\) has determinant one and entries in \(\mathbb Z[i]\). Since \(K_{6,1}=K_{7,1}=I\), the \(Z\) rotation commutes through layers 7 and 8. It changes the last gate \(K_{8,1}=R_Y(\alpha)R_Z(\beta)\) by replacing \(e^{i\beta}\) with \(e^{i\beta'}=e^{i\beta}(1+i)/\sqrt2\).

We need the two circle points that encode the last gate. We can extract them directly from its entries. Before the phase change write \(K_{8,1}=wI+i(xX+yY+zZ)\). Multiplying the two rotations gives
\[
 \begin{pmatrix}w&z\\y&-x\end{pmatrix}
 =\begin{pmatrix}\cos\alpha\\ \sin\alpha\end{pmatrix}
  \begin{pmatrix}\cos\beta&\sin\beta\end{pmatrix}.
\]
At least one row has length at least \(1/\sqrt2\). Normalize the longer row to \((a,b)\), using the first row on a tie. The two points \((a+ib)(1+i)/\sqrt2\) and \((wa+zb)+i(ya-xb)\) are \(e^{i\beta'}\) and \(e^{i\alpha}\) up to a common sign. The two signs cancel in the product.

\begingroup
Before projecting the gate coordinates onto the encoding grid, we record each quaternion or circle point on a finer grid. Let \(U_{\rm c}\) denote \(U_*\) for the general construction and \(LD_*R^\dagger\) for Lemma~\ref{lem:diagonal}. We will bound the difference between \(U_{\rm c}\) and the circuit \(W_*\) obtained from these intermediate coordinates.

Round the computed coordinates to multiples of \(2^{-p-28}\). At sufficient working precision each coordinate then differs from its exact value by less than \(\delta_1=2^{-p-27}\). We prove below that this precision is reached. Store the resulting integer direction. For \(\langle v\rangle=v/\|v\|\) and \(v,v+e\ne0\), the triangle inequality gives
\[
 \|\langle v+e\rangle-\langle v\rangle\|\le 2\|e\|/\|v\|.
\]
Each original point has at most four coordinates and unit length, so its normalized direction changes by less than \(4\delta_1\).

On \(q_2,q_3\) we move the \(Z\) rotations as in Appendix~\ref{czapp:A2}. For a recorded quaternion \((w,x,y,z)\) factor out on the left the \(Z\) rotation with direction \((w,z)\), using the identity if both entries vanish. Multiplication by its adjoint cancels the \(Z\) component exactly. Move this rotation past the next coupling layer and into the next gate on that wire. These products of integer directions are exact up to positive scale. Even a very short \((w,z)\) introduces no further circuit error.

For the last gate on \(q_1\), apply the row rule above to the rounded matrix. The corresponding exact row has length at least \(1/\sqrt2-2\sqrt2\,\delta_1>1/2\). The unit row thus changes by less than \(6\delta_1\). Multiplying it by the rounded matrix costs at most another \(2\delta_1\), so normalization changes the second direction by less than \(16\delta_1\) in total. The first direction, including the phase shift, is represented by \((a-b,a+b)\).

The Frobenius error in an embedded gate is \(\sqrt8\) times the error in its direction. Replacing the factors one at a time and using unitary invariance gives
\begin{equation}\label{czapp:eq:fapprox}
 \|W_*-U_{\rm c}\|_F<42\sqrt8\cdot16\delta_1<2048\delta_1,\qquad
 \|U_{\rm c}-U\|_F<
 \begin{cases}
 \varepsilon_p/4096&\text{for the CSD},\\
 0.059\,\varepsilon_p&\text{for the diagonal construction}.
 \end{cases}
\end{equation}
The second inequality uses Proposition~\ref{czapp:prop:e1proxy} and Lemma~\ref{lem:diagonal}.
\par\endgroup

\begin{table}[!htbp]
\centering
\caption{Field layout \(t_0,\ldots,t_{62}\) of \(\mathrm{CZZD}(p)\). Intervals denote \(S^3\) triples \((X,Y,Z)\) or \(S^2\) pairs \((X,Y)\), single indices denote \(S^1\) angles, and \(d_j\) counts fields in row \(j\).}
\label{czapp:tab:fields}
\small
\begin{tabular}{c c c c c c c c}
\toprule
 &\multicolumn{3}{c}{Local factors}&\multicolumn{3}{c}{Couplings}&\\
\cmidrule(lr){2-4}\cmidrule(lr){5-7}
\(j\)&\(K_{j,1}\)&\(K_{j,2}\)&\(K_{j,3}\)&\(12\)&\(13\)&\(23\)&\(d_j\)\\
\midrule
0&0--2&5--6&24--25&--&--&--&7\\
1&--&7--8&26--27&42&43&44&7\\
2&--&9--10&28--29&45&46&47&7\\
3&\(G_\circ\)&11--12&30--31&48&--&49&6\\
4&--&13--14&32--33&50&51&52&7\\
5&\(G_\circ\)&15--16&34--36&53&54&55&8\\
6&--&17--18&37&\(C_0\)&56&57&5\\
7&--&19--20&38&--&58&59&5\\
8&3, 4&21--23&39--41&60&61&62&11\\
\bottomrule
\end{tabular}
\end{table}

The \(4+13+25=42\) variable factors use \(4\cdot3+13\cdot2+25=63\) real coordinates. Each factor is specified by a point \(x=(x_0,\mathbf x)\in S^r\), where \(r=1,2\) or \(3\). The gate depends linearly on \(x\), so changing \(x\) to \(-x\) changes only its overall sign.

We choose the sign to make the first coordinate nonnegative. For factor \(j\) let \(e_j=1\) if \(x_0<0\), and \(0\) otherwise. Replace \(x\) by \((-1)^{e_j}x\). One bit \(\sigma=(\sum_j e_j)\bmod 2\) records the combined sign. On decoding, multiply \(K_{0,1}\) by \((-1)^\sigma\) to restore it.

With this sign, the projected coordinates \(u=\mathbf x/(1+x_0)\) satisfy \(\|u\|^2=(1-x_0)/(1+x_0)\le1\). Thus one grid works for every gate. Put \(N=2^{p+8}-1\). Round \(Nu\) to the nearest integer in each coordinate, breaking ties away from zero. The rounded vector and the point obtained by projecting back are
\let\CZZDalias\label 
\begin{equation}\label{eq:stereographic}\CZZDalias{czapp:eq:fdecode}
 \mathbf t=\left\lfloor\frac{N\mathbf x}{1+x_0}\right\rceil\in[-N,N]^r,\qquad
 \widehat x=\frac{(N^2-\|\mathbf t\|^2,\,2N\mathbf t)}{N^2+\|\mathbf t\|^2}.
\end{equation}
Write \(\phi(u)=(1-\|u\|^2,2u)/(1+\|u\|^2)\). Then \(x=\phi(u)\) and \(\widehat x=\phi(\mathbf t/N)\).
The equality \((N^2-\|\mathbf t\|^2)^2+4N^2\|\mathbf t\|^2=(N^2+\|\mathbf t\|^2)^2\) shows that the decoded point has unit length.

\begingroup
The intermediate integer directions let us round exactly even on a tie. For such a direction \((m,v)\), take \(m\ge0\) and \(d=m^2+\|v\|^2\). The magnitude to round in field \(j\) is \(u/(\sqrt d+m)\), where \(u=N|v_j|\). For \(u=0\) write zero. Otherwise \(d-m^2>0\), and rationalizing gives its integer part
\[
 k=\left\lfloor\frac{\lfloor\sqrt{u^2d}\rfloor-um}{d-m^2}\right\rfloor .
\]
Increase \(k\) by one if \(2u-(2k+1)m\ge(2k+1)\sqrt d\), testing the sign on the left before squaring. Restore the sign of \(v_j\).
\par\endgroup

Putting the coordinates together gives the word \(\mathrm{CZZD}(p)=(\sigma;t_0,\ldots,t_{62})\). Table~\ref{czapp:tab:fields} locates each field in the circuit. In particular, fields \(3,4\) specify \(R_Z(\widehat\beta')\) followed by \(R_Y(\widehat\alpha)\). Fields \(37,38\) specify \(R_Y\) gates.

Each decoded single-qubit gate lies in \(\mathrm{SU}(2)\cap\mathbb Q[i]^{2\times2}\). On a basis state with \(Z_a,Z_b\) eigenvalues \(s_a,s_b\in\{1,-1\}\), a variable coupling on \((a,b)\) contributes the phase \((N^2-t_{ab}^2+2i\,s_as_bNt_{ab})/(N^2+t_{ab}^2)\), where \(t_{ab}\) is its field. The fixed gates \(G_\circ,C_0\) also have Gaussian-rational entries. Hence \(W\in\mathrm{SU}(8)\cap\mathbb Q[i]^{8\times8}\).

To encode \(p\), prepend \(\lfloor\log_2p\rfloor\) zeros to its binary digits. Their number tells the decoder how many bits to read after the first \(1\). Append \(\sigma\), then the 63 fields in order, each in \(p+9\) bits using two's complement. The gate description therefore uses \(2\lfloor\log_2p\rfloor+1+1+63(p+9)=63p+569+2\lfloor\log_2p\rfloor\) bits.

To implement the decoded circuit in Fig.~\ref{fig:arch}, replace \(C_0\) by \(R_{Z_1Z_2}(\pi/4)\) in Layer~6 and use \(\widehat\beta^{\prime}-\pi/4\) as the \(Z\) rotation angle in \(K_{8,1}\). By~\eqref{czapp:eq:ffixed}, the two phase changes cancel and the circuit still implements \(W\).

Within each row of Table~\ref{czapp:tab:fields}, the infinitesimal changes from distinct gates are orthogonal. We can therefore add their squared sizes within each row and then add the row bounds.

\begin{lemma}[Simultaneous rounding error]\label{czapp:lem:fround}
The decoded rational circuit \(W\) satisfies \(\|W-W_*\|_F<0.26181\,\varepsilon_p\).
\end{lemma}

\begin{proof}
Join the exact and rounded coordinates by \(u(s)=(1-s)u+s\mathbf t/N\), \(0\le s\le1\). Along this segment each coordinate moves at speed at most \(1/(2N)\). Differentiating the inverse projection gives
\(\|\tfrac{d}{ds}\phi(u(s))\|=2\|\dot u(s)\|/(1+\|u(s)\|^2)\le\sqrt r/N\). For row \(j\), put \(\mathcal B_j=K_j\mathcal A_j\), with \(\mathcal A_0=I_8\). Multiply the derivative on the left by \(K_j^\dagger\) and on the right by \(\mathcal A_j^\dagger\). This preserves its Frobenius norm and separates the two contributions,
\[
 \|\dot{\mathcal B}_j\|_F^2
 =\|K_j^\dagger\dot K_j+\dot{\mathcal A}_j\mathcal A_j^\dagger\|_F^2 .
\]
The first term is a sum of traceless single-qubit generators. The second is a sum of multiples of \(iZ_aZ_b\). Distinct wires and distinct pairs give orthogonal terms by the Pauli trace identities. At \(K_{8,1}\) the two rotations share a wire, but \(R_Z(\beta')^\dagger iY R_Z(\beta')\) is orthogonal to \(iZ\).

A unit tangent on any of the spheres has squared Frobenius norm \(8\) when embedded in the three-qubit space. A factor with \(r\) fields thus contributes at most \(8r/N^2\) to the squared speed. Summing gives \(8d_j/N^2\) for row \(j\).

Differentiate \(\mathcal W(s)=\mathcal B_8(s)\cdots\mathcal B_0(s)\). The other rows in each term of the product rule are unitary, so its norm is the speed of the differentiated row. Add these bounds and integrate from 0 to 1. Since \(N\varepsilon_p=256-2^{-p}\ge255.5\), we obtain
\[
 \begin{aligned}
 \|W-W_*\|_F&\le\frac{\sqrt 8}{N}\sum_{j=0}^8\sqrt{d_j}
 =\frac{\sqrt 8}{N}\big(4\sqrt 7+\sqrt 6+\sqrt 8+2\sqrt 5+\sqrt{11}\big)\\
 &<\frac{66.892}{255.5}\varepsilon_p<0.26181\,\varepsilon_p .
 \end{aligned}
\]
\end{proof}

\begingroup
For Lemma~\ref{lem:diagonal} we can use a smaller sum. Before the two fixed \(G_\circ\) gates only \(q_2\) needs intermediate changes of basis. Moving \(Z\) rotations through identity gates leaves their \(XY\) coordinates zero and carries the phase to row 5 on \(q_3\) and row 8 on \(q_2\). The numbers of possibly nonzero local fields are \(7,2,2,2,0,3,0,0,8\). The adjustable couplings contribute \(0,2,1,1,1,0,0,0,1\). A zero field stays zero. Substituting these row totals gives
\[
 \|W-W_*\|_F\le\frac{\sqrt8}{N}(\sqrt7+2+2\sqrt3+1+\sqrt3+3)
             <0.154\,\varepsilon_p .
\]
\par\endgroup

The preceding estimate compares \(W\) with the intermediate circuit \(W_*\). A verifier only has the input \(R_0\), the precision \(p\) and the word. It can compare \(W\) with the rounded input \(\widehat R\) and account for the known input error separately.

\begin{lemma}[Checking a decoded circuit using integers]
\label{lem:stereographic_quant}
Including the precision header, the word $\mathrm{CZZD}(p)$ uses $63p+O(\log(p+1))$ bits. At sufficient working precision, decoding gives $W\in\mathrm{SU}(8)\cap\mathbb Q[i]^{8\times8}$ with $\|W-W_*\|_F<0.26181\,\varepsilon_p$. The integer check in~\eqref{czapp:eq:fb} gives the rational bound \(b\) in~\eqref{eq:total_budget} and meets the acceptance condition
\begin{equation}\label{eq:accept}
 b<0.263\,\varepsilon_p .
\end{equation}
\end{lemma}

\begin{proof}[Proof of Lemma~\ref{lem:stereographic_quant}]
From the word and \(R_0\) the verifier reconstructs \(W=B/D\) and \(\widehat R=A/S_0\), with \(A,B\in\mathbb Z[i]^{8\times8}\). Each of the 42 points contributes a denominator \(N^2+\|\mathbf t\|^2\le4N^2\). Each \(G_\circ\) contributes a factor of two and \(C_0\) needs no denominator. Hence \(0<D\le4(4N^2)^{42}\).

The verifier rounds the exact distance upwards on a grid of spacing \(1/s_0\), with \(s_0=2^{p+17}\). The last term below allows for the input error.
\begin{equation}\label{czapp:eq:fb}
 E=\|W-\widehat R\|_F^2=\frac{\sum_{j,k}|S_0 B_{jk}-D A_{jk}|^2}{D^2 S_0^2},\qquad b=\frac{\lceil s_0\sqrt E\rceil}{s_0}+\frac{140}{S_0}.
\end{equation}
An integer square root suffices. Write \(s_0^2 E=a/d\) with \(d>0\) and compute the integer \(k=\lfloor\sqrt{\lfloor a/d\rfloor}\rfloor\). The ceiling in \eqref{czapp:eq:fb} is \(k\) if \(dk^2=a\) and \(k+1\) otherwise.

\begingroup
We can often determine this same integer with shorter products. Truncate each decoded factor and each matrix product toward zero at \(s\) fractional bits. The truncated factors have norm at most one, since truncation shortens a quaternion or circle point. The operator error of each factor is at most \(2\cdot2^{-s}\). Each matrix truncation adds at most \(\sqrt{128}\,2^{-s}\) in Frobenius norm. For the 42 variable and three fixed factors the total is at most
\[
 45(2\sqrt8+\sqrt{128})\,2^{-s}<1024\,2^{-s}.
\]
Enlarge the computed distance interval by this amount at both ends. If the two endpoints give the same ceiling in~\eqref{czapp:eq:fb}, that value is exact. Otherwise increase \(s\) once and use the full integer product if the ceilings still differ.
\par\endgroup

By \eqref{czapp:eq:e1input} and \eqref{czapp:eq:e1grid}, \(\|\widehat R-U\|<140/S_0\). Since the operator norm is at most the Frobenius norm, \(\|W-U\|\le\sqrt E+140/S_0\le b\).

This implication holds for any word that passes the integer test, independently of how the gates were computed.

We now check that sufficiently precise gates pass~\eqref{eq:accept}. Split the distance at \(W_*\) and \(U\), use \(\|U-\widehat R\|_F\le\sqrt8\,\|U-\widehat R\|\), and allow \(1/s_0\) for rounding upwards. Lemma~\ref{czapp:lem:fround} and \eqref{czapp:eq:fapprox} give
\[
 \begin{aligned}
 b&\le\|W-W_*\|_F+\|W_*-U\|_F+\sqrt 8\,\|U-\widehat R\|+\frac{1}{s_0}+\frac{140}{S_0}\\
  &<\big(C+2048\cdot 2^{-27}+2^{-17}+140(1+\sqrt8)2^{-44}\big)\varepsilon_p
    <0.263\,\varepsilon_p ,
 \end{aligned}
\]
where \(C=0.26181+1/4096\) for the CSD and \(C=0.154+0.059\) for the diagonal construction.
\end{proof}

\subsubsection{Cost of the computation and minimum number of bits}\label{czapp:sec:fcomplexity}

We must bound both the number of interval updates and the number of bits used at each update. The next lemma controls the size of a nonzero algebraic quantity, such as the distance between two roots or a pivot in the gate construction.

\begin{lemma}[Sizes and separations of algebraic numbers]\label{czapp:fact:alg}
Start with a fixed number of \(B\)-bit rationals. Apply a bounded number of arithmetic operations and selections of roots of bounded-degree polynomials in previously computed numbers. Each resulting algebraic number satisfies an integer polynomial of bounded degree with \(O(B)\)-bit coefficients. Its magnitude is at most \(2^{O(B)}\), and at least \(2^{-O(B)}\) if nonzero. The same lower bound holds for the distance between distinct results.
\end{lemma}

\begin{proof}
For \(a/b\) start with \(bT-a\). We only need a polynomial that vanishes at the chosen value, so additional roots do not matter.

To construct the polynomial, start with the numbers \(\alpha_i\) already computed. Divide each defining polynomial by its leading coefficient to obtain a monic polynomial \(f_i\). To compute with the \(\alpha_i\), use variables \(X_i\) and reduce powers of \(X_i\) by \(f_i(X_i)=0\). This gives the rational vector~space
\[
 \mathcal D=\mathbb Q[X_1,\ldots,X_h]/(f_1(X_1),\ldots,f_h(X_h)),\qquad
 m=\dim_{\mathbb Q}\mathcal D=\prod_i\deg f_i .
\]
In the basis of monomials with each exponent below \(\deg f_i\), multiplication by \(g\) is a matrix \(M_g\). Evaluation at \(X_i=\alpha_i\) is a nonzero row \(v\). Evaluating after multiplication gives \(vM_g=g(\alpha)v\). Thus \(g(\alpha)\) is an eigenvalue of \(M_g\), and \(\det(TI_m-M_g)\) supplies the candidate polynomial for sums, differences and products.

For a nonzero number we can also take its reciprocal. Remove all powers of \(T\) from its polynomial to get \(f\). Then \(T^{\deg f}f(1/T)\) has the reciprocal as a root.

To handle a polynomial with algebraic coefficients, divide it by its leading coefficient. For the resulting \(g_\alpha(T)=T^d+\sum_{j=0}^{d-1}\alpha_{j+1}T^j\), take \(h=d\) and form
\[
 P(T)=\det\Big(T^dI_m+\sum_{j=0}^{d-1}T^j M_{X_{j+1}}\Big).
\]
The polynomial \(P\) is monic of degree \(dm\). At a root of \(g_\alpha\), multiplying the matrix on the left by \(v\) gives zero. Thus every root we need is a root of \(P\), even if the \(\alpha_i\) satisfy additional relations.

The dimensions are bounded, so each determinant and the clearing of denominators take a bounded number of rational operations. If the numerators and denominators of two inputs use at most \(b_1,b_2\) bits respectively, those of their sum or product use at most \(b_1+b_2+1\) bits before cancellation. Induction over the fixed number of operations gives bounded degrees and \(O(B)\)-bit integer coefficients.

Let \(H\) be the largest absolute coefficient of the resulting integer polynomial. Every nonzero root \(\gamma\)~satisfies
\[
 (1+H)^{-1}\le|\gamma|\le1+H.
\]
The leading term dominates all lower terms together when \(|\gamma|>1+H\). Removing all zero roots and applying this upper bound to the reversed polynomial gives the lower bound.

Apply the same construction to the difference of two distinct values to obtain the separation bound.
\end{proof}

\begingroup
At depth \(k\) each test point has \(O(k+1)\) bits. Together with~\eqref{czapp:eq:e1proxy}, Lemma~\ref{czapp:fact:alg} bounds the magnitudes of the cubic roots and their reciprocals when nonzero by \(2^{O(p+k)}\). The same estimate applies to inverse root separations, to the reciprocals of the nonzero denominators in~\eqref{eq:logP} and to the inverse of each nonzero test value. In particular, isolating the roots of a fixed-degree integer polynomial with coefficients of this bit size to \(O(p+k)\) bits costs \(\widetilde O(p+k)\) by Mehlhorn, Sagraloff and Wang~\cite[Theorem~5]{Mehlhorn2015}.

We give the cost for the cubic calculation actually used. Write its coefficients in descending order as \(A,B_2,C,D\), rescaling all four by a signed power of two so that \(A>0\) and their magnitudes are at most \(1/8\). Put \(z=3A\xi+B_2\). Then
\[
 z^3-3Qz-2V=0,\quad Q=B_2^2-3AC,\quad
 2V=9AB_2 C-2B_2^3-27A^2D.
\]
For \(J=V^2-Q^3>0\), set \(t=\sqrt[3]{V\pm\sqrt J}\) using the larger magnitude. Then \(z=t+Q/t=2V/(t^2-Q+(Q/t)^2)\) is the real root. For \(J<0\), choose \(\sigma=\pm1\) so that \(h=\sigma V/(Q\sqrt Q)\ge0\). The outer root is \(z=\sigma\sqrt Q\,t\), where \(t^3-3t=2h\) and \(t\in[\sqrt3,2]\). In both cases division by the known linear factor leaves a quadratic. Its roots can be separated using the discriminant \(\Delta\) of the original cubic. Their center in \(\xi\) is \((-z/2-B_2)/(3A)\) and their distance from it is \(3\sqrt{|\Delta|}/(2(z^2-Q))\), by the product of the three root differences. The displacement is real for \(J<0\) and imaginary for \(J>0\).

For three real roots the iteration from \(t=2\) is \(t\gets 2(t^3+h)/(3(t^2-1))\). At a root \(t_*\) the new error equals \((t-t_*)^2(2t+t_*)/(3(t^2-1))\) and is at most \((t-t_*)^2\) for \(t_*\le t\le2\). At \(n\) working bits, use \(\lceil\log_2 n\rceil\) iterations with the midpoint of \(h\) clipped to \([0,1]\). For a sign chosen from a midpoint close to zero it suffices to verify \(h>-1/4\). The true outer root then lies in \((3/2,2]\). The derivative there exceeds three, so the full interval residual at a computed point above \(3/2\), divided by three in absolute value, bounds its error. Roundoff amplification over these iterations is at most polynomial in \(n\) because each step has bounded derivatives on this interval. The new precision needed to absorb it is \(O(\log n)\) bits.

All other operations at a test point have fixed count. Divisions and square roots at nonzero arguments amplify errors by at most \(2^{O(p+k)}\), by the same size bounds. We increase precision whenever the intervals fail to establish a required sign, root ordering or accuracy. Thus \(O(p+k)\) working bits suffice even for the absolute accuracy required in~\eqref{eq:estimate}. Multiplication~\cite{Harvey2021}, division and fixed-order roots by precision doubling give \(\widetilde O(p+k)\) bit operations per point.

For a quick sign check the implementation can first use binary64 intervals. It keeps a sign only if its interval excludes zero. For midpoints \(m_i\) and radii \(r_i\), an addition starts with radius \(r_1+r_2\), a product with \(|m_1|r_2+(|m_2|+r_2)r_1\), and a square root with \(r/\sqrt m\) when \(m>r\) and \(m>2^{-400}\). The last bound follows by rationalizing. With separate multiply and add instructions we include the rounding of the intermediate product. For a result with midpoint \(m'\), enlarge the provisional radius \(r_0\) to
\[
 (r_0+2^{-52}|m'|+2^{-400})(1+2^{-46}).
\]
The second and third terms cover midpoint rounding and underflow. All radius terms are nonnegative. In round-to-nearest arithmetic at most twelve roundings on any path contribute a relative factor bounded by \((1-2^{-53})^{-12}<1+2^{-48}\) in the normal range. The absolute term also covers subnormal errors. Nonfinite or inconclusive results are recomputed at higher precision. The cubic roots always use variable precision.

\begin{lemma}[Precision sufficient for isolation]\label{lem:refinement}
At depth \(k=O(p)\) the test~\eqref{eq:box} succeeds. Refining both directions to any prescribed \(O(p)\) bits takes \(\widetilde O(p)\) bit operations including the search.
\end{lemma}

\begin{proof}
The simple solutions are algebraic of bounded degree by~\eqref{czapp:eq:e2test}. Their coordinates, the inverse Jacobians and the nonzero denominators satisfy the bounds of Lemma~\ref{czapp:fact:alg} with \(B=O(p)\). The fixed powers of two used to scale the plane vectors have \(O(p)\) bits as well, by~\eqref{czapp:eq:e1integer} and the nonzero component of \(e\).

Around each solution there is a neighborhood of radius at least \(2^{-O(p)}\) where the real roots keep their order and only the compatible branch changes sign. To see this, surround each cubic root by a circle of radius one quarter of the minimum separation. The product of the linear factors bounds \(|B(\eta,\xi)|\) below by \(2^{-O(p)}\) on the circles. Varying \(\eta\) by a sufficiently small \(2^{-O(p)}\) changes the cubic by less than this bound. The number of roots inside each circle therefore stays one. The implicit derivative formula, \(q>0\) on the real branches and~\eqref{eq:crossing} bound the first two derivatives and the reciprocal of the crossing slope by \(2^{O(p)}\) on a possibly smaller neighborhood. The same argument separates the nonzero values on the other branches. These bounds are uniform because all the expressions have fixed size.

At both ends of the interval we evaluate \(F(X_L)\) with error \(O(2^{-2k})\). Each cubic root has error \(O(2^{-2k}\max(1,|\xi|))\). The difference of the endpoint test values on the crossing branch has magnitude at least \(2^{-O(p)}w_0\). Linear interpolation thus gives both coordinates with error at most \(2^{O(p)}w_0^2\), by the second derivative bound. One Newton step reduces this to
\[
             2^{O(p)}(w_0^4+2^{-n})
\]
at \(n\) working bits. Correcting along the cubic branch gives the same bound by one-variable Taylor expansion and reevaluation of the cubic root. Any additional corrections, at most \(O(\log(n+2))\), stay within this bound for sufficiently large \(k\).

During isolation take \(n\ge5k+48\), increasing it when the endpoint tests require more. In the two-variable step each trial half-width is at least \(4\cdot2^{-3k}\), enlarged to cover twice \(2^{-k}\) times the magnitude of the corresponding first correction. The input half-width may also be scaled by a power of two comparable to \(\max(1,|\xi|)\). When correcting along the branch we use the residual correction to set the widths, with the same lower allowance once \(3k-2\) exceeds the precision used at \(\eta=-1\) before the first subdivision by more than \(128\) bits. In both cases, for \(k\) greater than a sufficiently large multiple of \(p+1\), the half-widths lie between a constant times \(w_0^3\) and \(2^{O(p)}w_0^3\). The error of the center divided by the smaller half-width tends to zero. Over the rectangle the variation of the derivative and the interval evaluation errors are bounded by \(2^{O(p)}(w_0^3+2^{-n})\), since all denominators stay separated. The norm in~\eqref{eq:box} is then less than \(1/2\) and the image lies strictly inside. Moving the endpoints out by one width if needed cannot reach another zero at this depth.

Suppose both current radii are below \(2^{-m}\). Target \(m'=\max(8,m+\max(1,\lfloor m/4\rfloor))\) bits, capped at the requested precision. Use at least \(m'+\max(64,k)\) working bits, where \(k\) is the depth at isolation. A Newton step from the midpoint followed by the residual test gives radii at most
\[
                  2^{O(p)}(2^{-2m}+2^{-n}).
\]
The factor includes the ratio of the original half-widths and the norm of \(Y\). Once \(k\) is sufficiently large, the first enclosure gives \(m\ge3k-O(p)\). The differences \(2m-m'\) and \(n-m'\) then absorb this factor, and the corrected point stays within the original rectangle. For an earlier enclosure we keep a correction only if it attains the requested gain. We allow one repeat with up to \(m'+\max(2n_0,\lfloor m'/2\rfloor,n_0+96)\) bits, where \(n_0\) is the precision at isolation. If that fails, we resume the interval updates. There are at most \(O(\log(p+2))\) successful corrections per attempt.

We try isolation at bounded intervals in \(k\). A step starting at depth \(k\) produces endpoints with at most \(2k+O(1)\) fractional bits, so it cannot take the depth past \(O(p)\) before the tests succeed. Lemma~\ref{lem:updates} bounds the total number of test points by \(O(\log^2(p+2))\) for fixed \(d\). Precision increases add at most logarithmic factors. This proves the stated cost.
\end{proof}

For gate recovery let \(n\) be the working precision and refine the two basis coordinates to radius below \(2^{-n-8}\). Start with \(n=O(p)\) and double it when necessary. Some choices in Appendix~\ref{czapp:A2} depend on whether a vector vanishes. If a scalar test interval contains zero, the compiler may try the zero case when the interval lies in \((-2^{-a},2^{-a})\), with \(a=\max(2p+44,\lfloor n/64\rfloor)\). A wider overlap or an unresolved division requires more precision. The final check~\eqref{eq:accept} applies to every such choice.

For an exact choice, the nonzero quantities in the formulas are at least \(2^{-O(p)}\) in magnitude by Lemma~\ref{czapp:fact:alg}. Given valid preceding choices, the errors in their evaluation are at most \(2^{O(p)-n}\). Each denominator used is nonzero, the cubic roots are simple, and each normalized vector can be selected from a finite list with a nonzero candidate. When several candidates are tied, either choice works. At a zero argument we use the stated zero case before taking a root or dividing. Taking common bounds over these finitely many choices shows inductively that at \(n\) a sufficiently large multiple of \(p+1\) the tests select valid formulas and all coordinate errors are below \(2^{-p-28}\). For the direct construction the axes come from integers and the same argument applies to the nonzero phases and their square roots. The intermediate rounding therefore satisfies~\eqref{czapp:eq:fapprox}. The integer test must then succeed by Lemma~\ref{lem:stereographic_quant}.
\par\endgroup

For the output, the encoder uses about \(63\) additional bits each time we halve the tolerance. To see why this leading coefficient is necessary, we bound the fraction of targets a single word can approximate.

\begin{proposition}[Information-theoretic lower bound on encoding length]
\label{prop:info_lb}
Fix a decoder from binary strings to $8\times8$ matrices. If every $U\in\mathrm{SU}(8)$ lies within $\varepsilon$ of a decoded matrix from a string of length at most $L$, then
\begin{equation}
  L \ge 63\log_2(1/\varepsilon) - O(1).
  \label{eq:info_lb}
\end{equation}
\end{proposition}

\begin{proof}[Proof of Proposition~\ref{prop:info_lb}]
A decoded matrix \(W\) need not belong to the group. If its operator-norm \(\varepsilon\)-ball meets \(\mathrm{SU}(8)\), choose one covered point \(U_0\). Every other covered point \(U\) satisfies \(\|U_0^\dagger U-I_8\|=\|U-U_0\|\le2\varepsilon\). Left translation preserves Haar volume, so it suffices to measure this neighborhood of the identity.

Let \(V=U_0^\dagger U\) and take \(\varepsilon<1/4\). Each eigenvalue \(e^{i\theta}\) of \(V\), with \(-\pi<\theta\le\pi\), satisfies \(2|\sin(\theta/2)|=|e^{i\theta}-1|\le\|V-I_8\|\le2\varepsilon\). Hence \(|\theta|\le2\arcsin\varepsilon\). Since \(\det V=1\), the eight angles sum to a multiple of \(2\pi\). Its absolute value is at most \(16\arcsin(1/4)<2\pi\), so the sum is zero. Thus the principal logarithm of \(V\) is traceless and skew-Hermitian. Set \(A=V-I_8\). Since \(\|A\|<1\), the series for \(\log(I_8+A)\) gives
\[
 \|\log(U_0^\dagger U)\|_F\le\sqrt 8\sum_{k\ge 1}\|A\|^k\le\frac{2\sqrt 8\,\varepsilon}{1-2\varepsilon}\le 4\sqrt 8\,\varepsilon.
\]
We have put all these logarithms in a ball of radius \(4\sqrt8\,\varepsilon\) in the 63-dimensional real space \(\mathfrak{su}(8)\). The derivative of the exponential map at zero is the identity, so the logarithm gives local coordinates in which Haar volume has smooth bounded density. One word therefore covers normalized volume at most \(C\varepsilon^{63}\), uniformly in the decoder. Increasing \(C\) extends this bound from small \(\varepsilon\) to \(0<\varepsilon<1\).

There are \(2^{L+1}-1\) binary strings of length at most \(L\). To cover volume one they must satisfy \(C\varepsilon^{63}2^{L+1}>1\). Taking logarithms gives \(L\ge63\log_2(1/\varepsilon)-1-\log_2 C\).
\end{proof}

Each coordinate takes $p+O(1)$ bits. To compare the full encoding with the lower bound, we must include the precision and sign. Theorem~\ref{thm:compiler} also requires the cost of the entire computation, from reading the matrix to checking the circuit.

\begin{proof}[Proof of Theorem~\ref{thm:compiler}]
Lemma~\ref{lem:refinement} and the gate recovery argument give the precision required by Lemma~\ref{lem:stereographic_quant}. Algorithm~\ref{czapp:alg:compiler} therefore returns \(W\in\mathrm{SU}(8)\) with \(\|W-U\|\le b<2^{-p}\le\varepsilon\). Including the precision header, the code has length \(63p+O(\log(p+1))\). Since \(p=\lceil\log_2(1/\varepsilon)\rceil\), Proposition~\ref{prop:info_lb} proves that the leading coefficient \(63\) is optimal.

We now count bit operations in Algorithm~\ref{czapp:alg:compiler}. Only the initial rounding reads the full \(L\)-bit input. It computes \(\widehat R\) by a fixed number of integer divisions and comparisons on \(O(L+p)\)-bit operands, at cost \(\widetilde O(L+p)\).

After rounding, the three axis tests take a fixed number of operations on \(O(p)\)-bit integers. The same holds for preparing the linear system for \(U_*\). Lemma~\ref{lem:refinement} gives \(\widetilde O(p)\) for the search. At each recovery precision the gate formulas use matrices of bounded order and roots of degree at most three, with fourth and eighth roots taken by repeated square roots. The working precision doubles up to \(O(p)\), so gate recovery and encoding together take \(\widetilde O(p)\) bit operations.

Finally, the denominator bound before \eqref{czapp:eq:fb} keeps all verification integers to \(O(p)\) bits. The integer square root uses precision doubling and a final comparison. Verification therefore costs \(\widetilde O(p)\) as well. Adding the input cost gives \(\widetilde O(L+p)\), which is \(\widetilde O(p)\) for \(L=O(p)\).
\end{proof}


\section[Gate counts, noise models and experiments]{Gate counts, noise models and experiments}\label{czapp:C}

We derive the serial gate lower bounds and the time and fidelity criteria of Section~\ref{sec:hardware}. We then count the calls in the recursive synthesis of Section~\ref{sec:multiqubit}. The final two parts specify the noise channels, simulation methods and error checks used for Section~\ref{sec:experiments}.

\subsection{Serial gate count, execution time and fidelity}\label{czapp:C1}

How much longer or noisier can a parallel layer be than a serial gate while the full circuit still gains in time or fidelity? Both worst-case comparisons use a lower bound on the serial gate count. The bound depends on which gates a single interaction can implement.

\begin{proposition}[Serial two-qubit controlled gates and adjustable $ZZ$ rotations]\label{prop:serial_zz}
Consider three qubits with arbitrary single-qubit gates and no ancillas. Each interaction applies \(e^{i\theta Z_j Z_k}\) to one pair, with the angle and pair chosen freely. Exact synthesis of all of \(\mathrm{SU}(8)\) requires at least \(11\) interactions in the worst case. The same lower bound holds when each interaction may be any two-qubit controlled gate. With CZ and CNOT as the only two-qubit gates, at least \(14\) are needed in the worst case.
\end{proposition}

\begin{proof}
We count the independent parameters that \(m\) interactions can supply. Fix their pairs in order. To collect all single-qubit gates at the input, move each product \(K\) of these gates to the right using \(KE=(KEK^\dagger)K\). This changes the two axes of the interaction \(E\). On its pair the new gate is
\[
 \cos\theta\,I_4+i\sin\theta\,[x]\otimes[y],\qquad
 [x]=x_1X+x_2Y+x_3Z,\quad x,y\in S^2,
\]
where \(x\) and \(y\) specify the images of the two \(Z\) axes. Take the single-qubit gates in \(\mathrm{SU}(2)\) and collect their scalar phases. All remaining factors have determinant one on the register, so the total phase for a target in \(\mathrm{SU}(8)\) is an eighth root of unity.

The input layer has nine parameters. Each interaction adds at most five, two for each axis and one for its angle. For each choice of overall phase the circuits therefore lie in the image of a smooth map
\[
 \mathrm{SU}(2)^3\times(S^2\times S^2\times S^1)^m
 \longrightarrow \mathrm{SU}(8).
\]
For \(m\le10\) the dimension is at most \(9+5m\le59\). The target space has dimension 63. By the theorem of Sard the image has Haar measure zero. Varying the \(3^m\) pair sequences, the phase and the length up to ten still gives a finite union of measure-zero sets. Hence some targets need at least eleven interactions.

Allowing general controlled gates leaves the count unchanged. A \(ZZ\) rotation already has the two branches \(R_Z(\theta)\) and \(R_Z(-\theta)\). In the other direction, factor out the first branch of a controlled gate to get \(\operatorname{diag}(A,B)=(I\otimes A)\operatorname{diag}(I,V)\), with \(V=A^\dagger B\). Diagonalize the relative gate as \(D^\dagger V D=e^{i\alpha}R_Z(\beta)\). The full controlled operation uses at most one \(ZZ\) rotation because
\[
 \operatorname{diag}(I,V)
 =\bigl(\operatorname{diag}(1,e^{i\alpha})\otimes D R_Z(\beta/2)\bigr)
    e^{-i(\beta/2)Z\otimes Z}
    (I\otimes D^\dagger).
\]
The rotations cancel on the first branch and add to \(R_Z(\beta)\) on the second. Changing the control basis takes only single-qubit gates. A scalar \(V\) needs no interaction. Otherwise choose a unit vector \(v\) that is not an eigenvector of \(V\). The two output components on input \((|0\rangle+|1\rangle)\otimes v/\sqrt2\) have linearly independent target vectors \(Av\) and \(AVv\), so the gate entangles this input.

For the fixed CZ gate in Fig.~\ref{fig:hardware}(a), take \(V=Z=e^{i\pi/2}R_Z(-\pi/2)\) in this decomposition. The interaction angle is fixed at \(\pi/4\), so each gate adds at most four parameters. Since \(9+4\cdot13=61<63\), the same argument gives a worst-case lower bound of 14 CZ gates. Conjugating by a Hadamard on the target gives the identical bound for CNOT.
\end{proof}

Fix a serial compiler \(\mathsf C\) that uses no ancillas. To bound its worst-case time from below, it suffices to find one target \(U_0\) whose circuit contains at least \(m\ge1\) serial two-qubit gates. If \(\mathsf C\) synthesizes every target exactly with adjustable \(ZZ\) rotations or two-qubit controlled gates, Proposition~\ref{prop:serial_zz} lets us take \(m=11\). Select \(m\) such gates and compare their total time with an upper bound for CZZD (\(\mathsf A\)) valid for all targets.

Each of the eight CZZD interactions takes at most \(t_A\), and each of its nine single-qubit layers takes at most \(t_K\). Each selected serial gate takes at least \(t_C\). Any two pairs among three qubits share a qubit, so the serial gates occupy disjoint intervals. Hence
\begin{equation}\label{czapp:eq:gtime}
 \sup_{U\in\mathrm{SU}(8)}T_{\mathsf A}(U)\le 8t_A+9t_K,\qquad
 \sup_{U\in\mathrm{SU}(8)}T_{\mathsf C}(U)\ge T_{\mathsf C}(U_0)\ge m t_C.
\end{equation}
Hence \(8t_A+9t_K<mt_C\) suffices for a strict worst-case time advantage.

For state fidelity we need a lower bound for CZZD and an upper bound for the serial circuit. To compare each output with its ideal state, undo the target \(U\) after the channel \(\mathcal E_{\mathsf B,U}\) implemented by compiler \(\mathsf B\). For a pure input \(\psi\), write
\[
 \Lambda_{\mathsf B,U}(X)=U^\dagger\mathcal E_{\mathsf B,U}(X)U,\qquad
 F_{\mathsf B}(U,\psi)=\operatorname{tr}\big(\rho_\psi\Lambda_{\mathsf B,U}(\rho_\psi)\big),
 \quad \rho_\psi=|\psi\rangle\langle\psi|.
\]
Over all targets and pure inputs, the worst-case CZZD fidelity is \(F_-=\inf_{U,\|\psi\|=1}F_{\mathsf A}(U,\psi)\). For the serial circuit, fix \(U_0\) and average over pure inputs with Haar measure, giving \(\bar F_m=\int F_{\mathsf C}(U_0,\psi)\,d\psi\). This average bounds the worst serial fidelity from above.

We first account for the error already present before noise acts. If every noiseless CZZD circuit \(W\) satisfies \(\|W-U\|\le\delta<1\), its fidelity is at least \(h\), where

\[
 2-2\operatorname{Re}\langle U\psi,W\psi\rangle
 =\|(W-U)\psi\|^2\le\delta^2,\qquad
 |\langle U\psi,W\psi\rangle|^2\ge(1-\delta^2/2)^2=:h.
\]

To bound \(\bar F_m\), we will express the average as a trace and bound that trace using only the selected gates. For a completely positive trace-preserving (CPTP) map \(\Lambda\) on \(\mathbb C^d\), let \(S_\Lambda\) be its matrix in a Hilbert--Schmidt orthonormal operator basis. With matrix units \(E_{ij}=|i\rangle\langle j|\), we have \(\operatorname{Tr}S_\Lambda=\sum_{i,j}\operatorname{tr}(E_{ji}\Lambda(E_{ij}))\).

\begin{lemma}[Average state fidelity~\cite{Nielsen2002} and singular-value trace bound]\label{czapp:lem:ghaar}
For any CPTP channel \(\Lambda\) on \(\mathbb C^d\), the Haar-average pure-state fidelity is
\begin{equation}\label{czapp:eq:ghaar}
 F_{\mathrm{av}}(\Lambda)=\int\operatorname{tr}\big(\rho_\psi\Lambda(\rho_\psi)\big)\,d\psi=\frac{d+\operatorname{Tr}S_\Lambda}{d(d+1)}.
\end{equation}
In particular, a two-qubit error channel of infidelity \(r_C\) tensored with an ideal third qubit has register infidelity \(\bar r_C=\frac{10}{9}r_C\). Every unital CPTP map \(\Gamma\) satisfies \(\|S_\Gamma\|\le1\). For \(S=C_m M_m C_{m-1}\cdots C_1 M_1 C_0\) on operator space at \(d=8\), with \(\|C_j\|\le1\) and singular values \(s_i(M_j)\), we have
\begin{equation}\label{czapp:eq:gproduct}
 |\operatorname{Tr}S|\le\prod_{j=1}^m\left(\sum_{i=1}^{64}s_i(M_j)^m\right)^{1/m}.
\end{equation}
\end{lemma}

\begin{proof}
The identity \(\operatorname{tr}(AB)=\operatorname{tr}[(A\otimes B)\mathrm{SWAP}]\) lets us average two copies of the same input. Their Haar average is \(\int\rho_\psi^{\otimes2}\,d\psi=(I+\mathrm{SWAP})/[d(d+1)]\). Apply \(\Lambda\otimes\operatorname{id}\) and take the trace against \(\mathrm{SWAP}=\sum_{ij}E_{ij}\otimes E_{ji}\). The identity term contributes \(\operatorname{tr}\Lambda(I)=d\), and the swap term contributes \(\operatorname{Tr}S_\Lambda\). This gives \eqref{czapp:eq:ghaar}.

To compare a pair with a full layer, first set \(d=4\). The pair channel has trace \(20(1-r_C)-4\). The idle qubit multiplies this trace by four. Taking \(d=8\) now gives \(\bar r_C=1-(8+4[20(1-r_C)-4])/72=10r_C/9\).

It remains to control the channels between the selected gates. For a unital map \(\Gamma\), we have \(\Gamma(I)=I\). Apply \(\Gamma\) to each block of \((X,I)^\dagger(X,I)\). Complete positivity makes the result positive semidefinite, with lower-right block \(I\). The Schur complement gives \(\Gamma(X)^\dagger\Gamma(X)\preceq\Gamma(X^\dagger X)\). Taking traces gives \(\|\Gamma(X)\|_F\le\|X\|_F\), hence \(\|S_\Gamma\|\le1\).

Use \(|\operatorname{Tr}S|\le\|S\|_1\) and the Schatten H\"older inequality. Give each \(M_j\) exponent \(m\) and each \(C_j\) exponent \(\infty\). The reciprocals sum to one. Each \(C_j\) contributes at most one, leaving exactly \eqref{czapp:eq:gproduct}.
\end{proof}

For the channel \(\Lambda\) after undoing the target, the process fidelity is \(F_{\rm proc}=\operatorname{Tr} S_\Lambda/d^2\). Equation~\eqref{czapp:eq:ghaar} gives \(1-F_{\rm av}=d(1-F_{\rm proc})/(d+1)\). At fixed \(d\) this common factor cancels in the ratio of median infidelities.

To bound \(\bar F_m\) using \eqref{czapp:eq:gproduct}, we separate the error channels following the selected gates from the rest of the circuit. In both models the channels compose without memory, and the error rate of each channel is its average gate infidelity on the qubits it acts on. In the serial circuit, \(M_j\) represents the error on the \(j\)-th selected pair tensored with the identity on the spectator. The other factors, including unselected gates and the final target inverse, are unital CPTP maps. Their products give the contractions \(C_j\) in \eqref{czapp:eq:gproduct}.

To bound the serial fidelity from above, it now suffices to estimate the sum of the \(m\)-th powers of the singular values of each \(M_j\). A depolarizing channel replaces the state by the maximally mixed state with a specified probability. That probability determines all its singular values.

\begin{lemma}[Fidelity bounds under depolarizing noise]
\label{lem:noisy_bounds}
Apply three-qubit depolarization after each interaction and each local layer of CZZD, with rates at most $r_A,r_K\in[0,7/8]$, respectively. Apply two-qubit depolarization of rate $r_C\in[0,3/4]$ after each selected serial gate. Put $a=1-8r_A/7$, $k=1-8r_K/7$ and $c=1-4r_C/3$. Then
\begin{equation}
  F_-\ge L_{\mathrm{dep}}:=\tfrac18+a^8 k^9\big(h-\tfrac18\big),\qquad \bar F_m\le B_m^{\mathrm{dep}}:=\frac{12+60c^m}{72}.
  \label{eq:dep_bounds}
\end{equation}
\end{lemma}

A Pauli channel applies a random tensor product of Pauli matrices and identities. Channels with the same error rate can assign different probabilities to these products. We seek fidelity bounds that hold for every such distribution within a layer.

\begin{lemma}[Fidelity bounds under correlated Pauli noise]\label{czapp:lem:pauli_bounds}
Suppose each of the \(8\) parallel-\(ZZ\) layers and each of the \(27\) single-qubit positions in CZZD is followed by a three-qubit or single-qubit Pauli channel, respectively. Their average infidelities are bounded above by \(r_A\in[0,8/9]\) and \(r_1\in[0,2/3]\). Draws are independent across layers and positions. The joint Pauli distribution within each interaction layer is arbitrary. Suppose each of the \(m\) selected serial gates on \(U_0\) is followed by a two-qubit Pauli channel of infidelity \(r_C\in[0,4/5]\). Then
\begin{equation}\label{czapp:eq:gpaulibounds}
 F_-\ge L_{\mathrm P}:=h\left(1-\tfrac98 r_A\right)^8\left(1-\tfrac32 r_1\right)^{27},\qquad
 \bar F_m\le B_m^{\mathrm P}:=\frac{40+32\bigl|1-\frac52 r_C\bigr|^m}{72}.
\end{equation}
\end{lemma}

\begin{proof}[Proof of Lemmas~\ref{lem:noisy_bounds} and~\ref{czapp:lem:pauli_bounds}]
For depolarization we track the factor by which a channel shrinks traceless operators. Write \(\mathcal D_{\lambda,d}(X)=\lambda X+(1-\lambda)\operatorname{tr}(X)I_d/d\). It fixes \(I_d\) and multiplies each traceless operator by \(\lambda\). Substituting its trace \(1+(d^2-1)\lambda\) into \eqref{czapp:eq:ghaar} gives \(\lambda=1-dr/(d-1)\). The rates in Lemma~\ref{lem:noisy_bounds} give \(a,k,c\in[0,1]\). In CZZD the noise acts on the full register and commutes with each unitary operation. Its factors multiply to \(\lambda_{\mathrm{tot}}\ge a^8k^9\). The fidelity is \(1/8+\lambda_{\mathrm{tot}}(|\langle U\psi,W\psi\rangle|^2-1/8)\). Since \(h>1/8\), the smallest allowed factor gives a lower bound.

Each selected serial error acts on a pair. The pair contributes one singular value of 1 and 15 of \(c\). The idle qubit repeats each four times. The sum of the \(m\)-th powers is thus the same for each \(M_j\). By \eqref{czapp:eq:gproduct},
\begin{equation}\label{czapp:eq:gdepol}
 \big|\operatorname{Tr}S_{\Lambda_{\mathsf C,U_0}}\big|\le\prod_{j=1}^m(4+60c^m)^{1/m}=4+60c^m.
\end{equation}
Substitution in \eqref{czapp:eq:ghaar} with \(d=8\) gives \(B_m^{\mathrm{dep}}\) in \eqref{eq:dep_bounds}.

For Pauli noise, first consider the event that every error acts as the identity. Write \(\mathcal P(X)=\sum_Pp_P PXP^\dagger\), with \(P\in\{I,X,Y,Z\}^{\otimes q}\) and \(d=2^q\). Conjugation \(X\mapsto PXP^\dagger\) has operator-space trace \(|\operatorname{tr}P|^2=d^2\mathbf1_{\{P=I\}}\). Hence only the identity contributes to the channel trace. Equation~\eqref{czapp:eq:ghaar} gives \(p_I=1-(d+1)r/d\).

Independence across the 8 layers and 27 one-qubit positions gives this event probability at least \((1-\frac98 r_A)^8(1-\frac32 r_1)^{27}\). Its fidelity is at least \(h\). The remaining events make nonnegative contributions. This proves the CZZD bound for any distribution within a layer.

To bound the serial circuit, hold the total probability \(\alpha=5r_C/4\) of a nonidentity error fixed. We first place all of it on one \(P\ne I\), then average. Indeed \(\mathcal P=\sum_{P\ne I}w_P\mathcal P_P\), where \(w_P=p_P/\alpha\) for \(\alpha>0\) and any probability weights work for \(\alpha=0\). The channel for each choice is
\[
 \mathcal P_P(X)=(1-\alpha)X+\alpha PXP^\dagger.
\]
In the Pauli basis a direction commuting with \(P\) has eigenvalue 1, and an anticommuting one has eigenvalue \(1-2\alpha\). Multiplying by a fixed Pauli that anticommutes with \(P\) pairs these directions up to phase. Including the idle qubit, each value occurs 32 times. All \(\mathcal P_P\) are diagonal in this basis. Write their diagonal entries as \(d_i(P)\) and apply convexity of \(|x|^m\) to each entry.
\[
 \sum_i s_i(M_j)^m
 =\sum_i\left|\sum_{P\ne I} w_P d_i(P)\right|^m
 \le\sum_{P\ne I}w_P\sum_i|d_i(P)|^m
 =32+32|1-2\alpha|^m.
\]
Equations~\eqref{czapp:eq:ghaar} and~\eqref{czapp:eq:gproduct} now give the upper bound in \eqref{czapp:eq:gpaulibounds}.
\end{proof}

To compare worst-case fidelities, take both bounds \(L,B_m\) from the same model, either \eqref{eq:dep_bounds} or \eqref{czapp:eq:gpaulibounds}. If \(L>B_m\), then
\[
 \inf_{U,\|\psi\|=1}F_{\mathsf A}(U,\psi)
 \ge L>B_m\ge\int F_{\mathsf C}(U_0,\psi)\,d\psi
 \ge\inf_{U,\|\psi\|=1}F_{\mathsf C}(U,\psi).
\]
For positive denominators, solving the strict sufficient condition gives \(0\le r_A<\tau\), where
\begin{equation}\label{czapp:eq:gthresholds}
 \tau_{\mathrm{dep}}=\frac78\left[1-\left(\frac{B_m^{\mathrm{dep}}-1/8}{k^9(h-1/8)}\right)^{1/8}\right],\qquad
 \tau_{\mathrm P}=\frac89\left[1-\left(\frac{B_m^{\mathrm P}}{h(1-3r_1/2)^{27}}\right)^{1/8}\right].
\end{equation}
A zero denominator or a nonpositive threshold leaves the corresponding sufficient region empty.

To compare the error per layer with the error per serial gate, put \(\bar r_C=10r_C/9>0\) and \(\kappa=r_A/\bar r_C\). Keep \(m,\kappa\) fixed and assume \(r_K,r_1,\delta^2=o(\bar r_C)\) as \(\bar r_C\downarrow0\). Both serial bounds expand to \(1-m\bar r_C+O(\bar r_C^2)\). The CZZD bounds expand to \(1-8r_A+o(\bar r_C)\) for depolarization and \(1-9r_A+o(\bar r_C)\) for Pauli noise.

Comparing the linear terms gives the sufficient conditions \(\kappa<m/8\) and \(\kappa<m/9\), respectively, for all sufficiently small positive \(\bar r_C\).

How does the coupling strength determine the time bound $t_A$ for a layer in \eqref{czapp:eq:gtime}? When all three couplings have the same fixed strength, single-qubit flips control their signs. We first find the shortest evolution that produces a specified triple of angles using these flips.

\begin{lemma}[Minimum constant-coupling echo duration~\cite{Bassler2023}]\label{czapp:fact:echo}
Under \(H_0=-\sigma J(Z_1Z_2+Z_1Z_3+Z_2Z_3)\), with \(\sigma\in\{\pm1\}\), \(J>0\), and instantaneous single-qubit \(X\) pulses, let \(T^*_\sigma(\theta)\) be the minimum time to accumulate the specified real angle vector \(\theta\) before any reduction modulo a period. At most three free-evolution intervals suffice. We have \(T^*_\sigma(\theta)=T^*_+(\sigma\theta)\), where
\begin{equation}\label{eq:echo_duration}
 \begin{aligned}
 JT^*_+(x)&=\max\{-x_1-x_2-x_3,\ x_1+x_2-x_3,\ x_1-x_2+x_3,\ -x_1+x_2+x_3\}\\
 &=\begin{cases}\sum_i|x_i|,&x_1x_2x_3\le 0,\\ \sum_i|x_i|-2\min_i|x_i|,&x_1x_2x_3>0.\end{cases}
 \end{aligned}
\end{equation}
\end{lemma}

\begin{proof}
An \(X\) pulse reverses the two couplings incident on its qubit. In the order \(12,13,23\) the possible sign vectors are \(v\in\{(+,+,+),(-,-,+),(-,+,-),(+,-,-)\}\). The couplings commute. We can therefore group intervals with the same signs and assign each vector a total duration \(t_v\).

At fixed total time \(T=\sum_v t_v\), the desired angles determine all four durations. Take the dot product of \(\theta=\sigma J\sum_v t_v v\) with each sign vector. Since \(v\cdot w=4\mathbf1_{\{v=w\}}-1\), we obtain
\[
 t_v=\tfrac14\big(T+\sigma v\cdot\theta/J\big).
\]
These durations also suffice, since \(\sum_v v=0\) and \(\sum_v vv^T=4I_3\). Thus feasibility is exactly \(t_v\ge0\) for every \(v\), or \(JT\ge\max_v(-\sigma v\cdot\theta)\). At the minimum at least one \(t_v\) vanishes, so three intervals suffice.

Set \(x=\sigma\theta\). The signs in \(-v\) have product \(-1\). When \(x_1x_2x_3\le0\) they can align with all nonzero coordinates. For a positive product we must reverse at least one sign. Reversing the smallest magnitude loses just \(2\min_i|x_i|\), giving \eqref{eq:echo_duration}.
\end{proof}

We can sometimes shorten the echo in \eqref{eq:echo_duration} for the same gate by changing the angles and compensating with single-qubit gates and a scalar phase. Shifting each angle by an integer multiple of \(q=\pi/2\) gives
\[
 \mathcal A(\theta+qk)=\mathcal A(\theta)\,i^{\sum_{a<b}k_{ab}}\prod_{a<b}(Z_a Z_b)^{k_{ab}},
 \qquad k\in\mathbb Z^3.
\]
The inverse Pauli product merges into adjacent local gates. Replacing a local \(Z\) by \(iZ\in\mathrm{SU}(2)\) contributes a further compensating scalar \(-i\). We retain all scalar corrections for matrix identities and operator-norm errors. They cancel under unitary conjugation in the fidelity calculation.

We can therefore minimize the duration over all shifts. Even after moving each angle as close to zero as possible, shifting one angle again can shorten the echo.

\begin{proposition}[Shortest echo with single-qubit Pauli corrections]\label{czapp:prop:gecholattice}
Fold \(x=\sigma\theta\) coordinatewise modulo \(q=\pi/2\) into \([-q/2,q/2]\) to obtain \(x'\), and sort \(|x'_1|,|x'_2|,|x'_3|\) as \(u\le v\le w\). Then
\begin{equation}\label{czapp:eq:gechofold}
 J\min_{k\in\mathbb Z^3}T^*_\sigma(\theta+qk)=
 \begin{cases}
 w+v-u, & x'_1 x'_2 x'_3\ge 0,\\
 v+\min\{w+u,\,q-w-u\}, & x'_1 x'_2 x'_3<0.
 \end{cases}
\end{equation}
\end{proposition}

\begin{proof}
Two choices will suffice. For the folded angles, \eqref{eq:echo_duration} gives \(w+v-u\) for nonnegative product and \(v+w+u\) for negative product. In the latter case we can also reverse the largest coordinate and change its magnitude from \(w\) to \(q-w\). The cost becomes \(q-w+v-u\).

The better candidate always costs at most \(q\), since \(w+v\le q\) and \(\min(w+u,q-w-u)\le q/2\). This bound lets us restrict the search to finitely many shifts.

By \eqref{eq:echo_duration}, \(JT^*_+(y)\ge\max_i|y_i|\). To improve strictly on the candidates, all coordinates must have magnitude less than \(q\). A zero must stay zero, and a nonzero coordinate of magnitude \(s\) can only stay fixed or switch sign and take magnitude \(q-s\ge s\). If \(u=0\), the cost is the sum of magnitudes and folding is optimal.

Now take \(u>0\). Each replacement changes the sign of the product. If the original product is positive, an odd number of replacements costs at least \(w+v+u\). With two replacements the unchanged magnitude is smallest, so the cost is \(2q-u-v-w\ge w+v-u\).

If the original product is negative, an even number of replacements costs at least \(w+v+u\). For an odd number, replacing just \(u\), just \(v\), just \(w\) or all three gives the respective costs
\[
 q-u+w-v,\qquad q-v+w-u,\qquad q-w+v-u,\qquad q-u-v+w.
\]
The first, second and fourth costs each equal the third plus \(2(w-v)\ge0\). Among the choices with an odd number of replacements, changing \(w\) alone is optimal. Taking the smaller of this cost and \(w+v+u\) for no changes gives the second line of \eqref{czapp:eq:gechofold}.
\end{proof}

The proof gives a uniform bound on the duration that we can use for \(t_A\) in the worst-case comparison \eqref{czapp:eq:gtime}. In the neutral-atom simulations of Appendix~\ref{czapp:C3}, we use \eqref{czapp:eq:gechofold} to find the shortest duration for each layer.

\subsection{Counting the calls in Theorem~\ref{thm:multiqubit}}\label{czapp:C2}

Theorem~\ref{thm:multiqubit} uses eight calls for each three-qubit subproblem. To count the remaining calls, we need the cost of a rotation whose angle depends on the other qubits. We then count the returns saved at the smaller splits and the calls needed to restore the overall phase. One parallel-\(ZZ\) operation on a triple counts as one call. Two disjoint calls still count twice when executed together.

Write the selected qubit \(t\) first. Let \(b=n-1\), \(d=2^b\) and \(H=\mathrm{Had}_t\otimes I_d\), where \(\mathrm{Had}_t\) is the Hadamard gate on \(t\). The Block-ZXZ decomposition~\cite{Krol2024} has the form
\begin{equation}
 U=\operatorname{diag}(A_0,A_1)\,H\,\operatorname{diag}(B_0,B_1)\,H\,\operatorname{diag}(C_0,C_1),
 \label{eq:block_zxz_rec}
\end{equation}
where \(A_j,B_j,C_j\in\mathrm U(d)\) for \(j=0,1\). Below we reduce this product to four gates on the other \(b\) qubits and three multiplexed \(Z\) rotations. Each rotation applies \(R_Z(f_x)\) to \(t\) when the \(b\) controls are in state \(|x\rangle\). We use controlled flips of \(t\) to change the signs of the angles. A sequence is closed if it undoes all these flips. Let \(c_b\) count its calls, including the final return.

\begin{lemma}[Three-qubit gate counts for multiplexed $Z$ rotations]
\label{lem:mux_cost}
There are closed sequences with $c_3=6$, $c_4=11$, $c_5=20$, $c_6=39$ and $c_7=76$. For $b=2^r-1$ with $r\ge4$ the construction uses
\begin{equation}
  c_b = \left(\frac{1}{2} + \frac{1}{b + 1}\right)2^b,
  \label{eq:hamming_cb}
\end{equation}
and $c_b \le \frac{5}{8}2^b$ holds uniformly for all $b \ge 5$.
\end{lemma}

\Needspace{26\baselineskip}
\begin{proof}
\begingroup
With three controls we have a table of eight angles, one for each input \(x\). Write \(A,B,C\) for the signs of the three bits, with \(0\) giving \(+1\) and \(1\) giving \(-1\). We write each entry as a sum of eight fixed angles with signs
\[
  1,\qquad A,\qquad B,\qquad C,\qquad AB,\qquad AC,\qquad BC,\qquad ABC.
\]
For example, the \(AC\) term adds its angle when the first and third bits agree and subtracts it when they differ.

We change signs by flipping the target. Since \(XZX=-Z\), a flip controlled by the first bit multiplies the angle of a subsequent \(Z\) rotation by \(A\). Two controls can flip the target in one call, so multiplying by \(AB\) also costs one call.

Let \(S\) be the sign produced by the flips so far. A single-qubit rotation of angle \(u\) contributes \(Su\). The first two controls have \(Z\) eigenvalues \(A,B\), so coupling both to the target with angles \(v,w\) contributes \(S(Av+Bw)\) in one layer. This gives two independent terms with signs \(SA,SB\). At \(S=ABC\), for instance, these signs are \(BC\) and \(AC\) because \(A^2=B^2=1\).

\begin{figure}[!htbp]
  \centering
  \color{black}
  \includegraphics[width=0.88\linewidth]{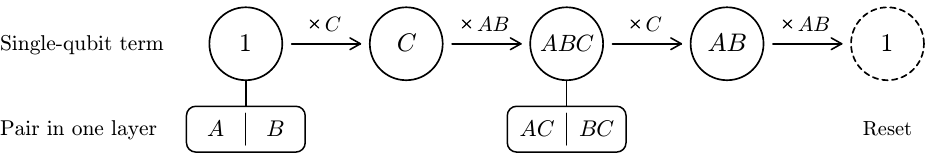}
  \caption{Closed six-call sequence ($c_3=6$) for a three-control multiplexed $Z$ rotation. Solid circles show the four sign states supplied by single-qubit rotations on the target. Arrows show controlled flips using at most two controls (one call each), with the dashed circle returning the sign to $1$. Rounded boxes show pairs of terms supplied in one parallel-$ZZ$ call.}
  \label{czapp:fig:mux3}
\end{figure}

In Fig.~\ref{czapp:fig:mux3}, the four solid circles supply $1, C, ABC, AB$ by single-qubit rotations, and the two boxes supply the remaining four terms in pairs. The last arrow brings the sign back to $1$, so all the flips cancel. We have used four calls to change signs and two for the pairs, giving $c_3 = 6$.

To find the angle for \(AC\), multiply each table entry by \(AC\) and take the mean. The \(AC\) term then has sign \(+1\) in every row. Every other sign is now positive in half the rows and negative in the other half. The same argument works for any number \(b\) of controls. Write \(a\) for the binary vector selecting the letters in a product, and \(\chi_a(x)=(-1)^{a\cdot x}\) for its sign. These \(2^b\) columns of signs are mutually orthogonal, so they form a basis and
\begin{equation}\label{czapp:eq:hwalsh}
 f_x=\sum_{a\in\mathbb F_2^b}\beta_a\chi_a(x),\qquad
 \beta_a=2^{-b}\sum_{x\in\mathbb F_2^b}f_x\chi_a(x).
\end{equation}

To check the construction on every input, let \(X_a\) act on the target as \(X_t^{a\cdot x}\) on branch \(x\). The exponent is the parity of the selected bits. For a new angle \(g(x)\),
\begin{equation}\label{czapp:eq:hinvariant}
 R_{Z_t}(g(x))X_t^{a\cdot x}
   =X_t^{a\cdot x}R_{Z_t}\!\big(\chi_a(x)g(x)\big).
\end{equation}
A local rotation gives a constant \(g\). A coupling to control \(j\) gives \(g(x)=\beta(-1)^{x_j}\), which adds or cancels the letter for bit \(j\) in the sign product. Moving all flips to the left in this way adds the signed angles. Once each term in~\eqref{czapp:eq:hwalsh} has been used and the sign returns to \(1\), the circuit applies \(D(f)=\sum_x R_{Z_t}(f_x)\otimes|x\rangle\langle x|\).

To see why two flips fit in one call, let \(J\) contain the one or two controls used in a switch. A change of basis on the target gives
\par\endgroup
\[
 \begin{aligned}
 \prod_{j\in J}\mathrm{CNOT}_{j\to t}
 &=(i\,\mathrm{Had}_t)\left(\prod_{j\in J}\mathrm{CZ}_{jt}\right)(-i\,\mathrm{Had}_t),\\
 \prod_{j\in J}\mathrm{CZ}_{jt}
 &=e^{i|J|\pi/4}R_{Z_t}(-|J|\pi/4)
   \left(\prod_{j\in J}R_{Z_j}(-\pi/4)\right)
   \exp\!\left(\frac{i\pi}{4}\sum_{j\in J}Z_jZ_t\right).
 \end{aligned}
\]
\begingroup
The two Hadamards turn each controlled \(Z\) into a controlled flip. The phase in the second line follows by evaluating \(\exp[i\pi(1-Z_j)(1-Z_t)/4]\) for each pair. On returning to \(1\), each letter has occurred an even number of times in the switches. The accumulated scalar is therefore a power of \(i\). We can supply this phase by adjusting a coupling and two local angles in an existing call, since
\[
 R_{Z_jZ_t}(\pi/2)R_{Z_j}(\pi/2)R_{Z_t}(\pi/2)=-iI.
\]

For more controls, suppose we visit \(k\) distinct signs, starting at \(1\). We make \(k-1\) switches to visit them and one to return. The \(k\) local rotations leave \(2^b-k\) terms to pair. If each pair can share a layer, the count is
\begin{equation}\label{czapp:eq:hshort}
 c_b=k+\frac{2^b-k}{2}=2^{b-1}+\frac{k}{2}.
\end{equation}

The following sequences give the counts for four to seven controls. Start at \(1\) and multiply by each entry in order. For six controls the first three switches give \(1\to A\to ABE\to BCE\). For each new round, rename the letters of the preceding round as shown and continue from the current sign. The qubits stay in place. 
\par\endgroup
\begin{center}
\small
\setlength{\tabcolsep}{3.5pt}
\begin{tabular*}{\linewidth}{@{\extracolsep{\fill}}cllcrrr@{}}
\toprule
\(b\) & First round & Letter changes & Rounds & Switches & Pairs & \(c_b\) \\
\midrule
4 & \(A,AB,A,CD,AB,CD\) & --- & 1 & 6 & 5 & 11 \\
5 & \(AE,BC,E,BD\) & None & 2 & 8 & 12 & 20 \\
6 & \(A,BE,AC,AF,B,DF,BE\) & \(E\leftrightarrow F\) & 2 & 14 & 25 & 39 \\
7 & \(AF,B,CD\) & \(\begin{gathered} A\to E\to B\to C\to A\\[-2pt] F\leftrightarrow G\end{gathered}\) & 8 & 24 & 52 & 76 \\
\bottomrule
\end{tabular*}
\end{center}
\begingroup
For seven controls the second round uses \(EG,C,AD\). Each row first returns to \(1\) on the last switch and visits no other sign twice. To check the pair counts, cross out the visited signs. Order the remaining products first by length and then alphabetically. Take the first product and pair it with the first later product that can share a layer with it. This means that both products can be obtained from the same visited sign by multiplying it by one letter each. Remove the pair and repeat.

For example, with four controls we visit \(1,A,B,AB,ABCD,CD\). At the first five of these signs the pairs are \((C,D)\), \((AC,AD)\), \((BC,BD)\), \((ABC,ABD)\) and \((ACD,BCD)\), respectively. The same rule exhausts the \(24,50,104\) remaining terms for five, six and seven controls, giving the pair counts in the table.

For larger \(b\) we can arrange the pairs without a list. First take \(h=2^r-1\) controls with \(r\ge4\). We group each chosen sign with all \(h\) products that differ from it by one letter. Label the \(h\) letters by the distinct nonzero \(r\)-bit vectors. Add the labels in each product modulo two, bit by bit. Use the products with sum zero as group centers. For example, the labels ending in \(001,010,011\), with all other bits zero, add to zero.

A product with nonzero sum \(v\) reaches a center by multiplying by the letter labelled \(v\). No other letter brings the sum to zero. Thus the groups partition the \(2^h\) products. Each contains its center and \(h\) neighbors, so there are \(2^h/(h+1)\) centers.

To go from one center to the next we arrange to change just three letters. For each label \(v\) with at least two ones, take a unit vector \(e\) at one of its nonzero bits. The three letters labelled \(v,e,v+e\) have sum zero. In order of increasing number of ones in \(v\), each triple introduces a new letter \(v\). In any nonempty selection of triples, the new letter of the last triple cannot cancel. The \(h-r\) triples are therefore independent. Their products give \(2^{h-r}=2^h/(h+1)\) distinct centers, hence all of them.

Visit the subsets of triples in cyclic Gray order, starting with the empty subset. This order changes one triple at a time, including on the return. To construct it, copy the order for one fewer triple in reverse and add the new triple to every subset in the copy. Append the copy to the original list. Starting from the empty subset alone, each such step preserves the one-change rule.

At a center, supply its own term locally and reserve the neighbor obtained by changing the first letter of the next triple. Supply the other \(h-1\) neighbors in pairs. Change the first letter, supply the reserved term locally, and change the other two letters together to reach the next center. Each group takes two switches and \((h-1)/2\) calls for pairs. This proves~\eqref{eq:hamming_cb} since
\[
 c_h=\frac{2^h}{h+1}\left(2+\frac{h-1}{2}\right)
     =\left(\frac12+\frac{1}{h+1}\right)2^h.
\]

For \(b\ge8\), let \(h\) be the largest number of the form \(2^r-1\) at most \(b\). Use the seven-control sequence if \(h=7\) and the group construction otherwise. If \(b>h\), visit the products of the extra \(b-h\) letters in cyclic Gray order. For each such product, multiply every sign of the \(h\)-control sequence by that product. These copies cover disjoint sets of terms.

Omit the return in each copy and traverse alternate copies backwards. Successive copies now meet at the same sign on the first \(h\) controls. One switch of an extra letter replaces each omitted return, including the last because the number of copies is even. Thus \(c_b=2^{b-h}c_h\). The ratios \(c_b/2^b\) are \(5/8\) and \(39/64\) for \(b=5,6\), \(76/128\) for \(7\le b\le14\), and at most \(1/2+1/16\) thereafter.
\par\endgroup
\end{proof}

The last switch in Lemma~\ref{lem:mux_cost} restores the sign to \(1\). In~\eqref{eq:block_zxz_rec}, the adjacent Hadamard gates let us absorb two such switches into the middle block.

\begin{proof}[Proof of Theorem~\ref{thm:multiqubit}]
We now fit three such rotations between four smaller gates. The CSD already gives the middle rotation. We need to split it again only when we omit the two outer returns. We will keep the scalar phases so the circuit realizes the target matrix exactly.

First derive \eqref{eq:block_zxz_rec} from the cosine--sine decomposition~\cite{Shende2006} with block size \(d\). Let \(\Theta\) be its real diagonal matrix of angles. For \(P=\operatorname{diag}(1,i)\), \(PXP^\dagger=Y\). The central factor therefore satisfies
\[
 e^{-iY\otimes\Theta}=(P\otimes I_d)H
 \operatorname{diag}(e^{-i\Theta},e^{i\Theta})H(P^\dagger\otimes I_d).
\]
The two \(P\) factors merge into the outer controlled blocks. Thus the middle blocks can be taken to be \(B_0=e^{-i\Theta}\) and \(B_1=e^{i\Theta}\).

To remove the control from most of each outer block, isolate the difference between its branches. Diagonalize \(C_0C_1^\dagger=V\Lambda^2V^\dagger\) and take a diagonal unitary square root \(\Lambda\). With \(W=\Lambda V^\dagger C_1\), we have \(V\Lambda W=C_0\) and \(V\Lambda^\dagger W=C_1\). The two branches therefore share \(V,W\) in the factorization
\[
 \operatorname{diag}(C_0,C_1)
 =(I_2\otimes V)\operatorname{diag}(\Lambda,\Lambda^\dagger)(I_2\otimes W).
\]
Only the middle factor of this split depends on \(t\). Its entries \(\Lambda_{xx}=e^{if_x}\) give the angles of \(D(f)\). Apply the split on both sides. Call the two inner gates \(W_L,W_R\). Moving them through \(H\) gives the middle block
\[
 U=(I_2\otimes V_0)D_L H B H D_R(I_2\otimes V_3),
 \qquad B=\operatorname{diag}(B_0',B_1').
\]

Here \(B=(I_2\otimes W_L)D(-\Theta)(I_2\otimes W_R)\). With \(b\ge6\) we keep this factorization and close all three paths. Together with \(V_0,V_3\) we already have the four smaller gates. With \(3\le b\le5\) we absorb two returns as follows.
Suppose the last sign before the return in \(D_R\) is \(\chi_c\). Omitting the return leaves the controlled flip \(X_c\) at the output, giving \(X_cD_R\). We need the flip on the input side of \(D_L\). Omit the return in \(D_L^\dagger\) and take the adjoint. If its last sign was \(\chi_a\), this gives \(D_LX_a\).

Conjugating a flip by \(H\) turns it into a diagonal sign. Define \(\Pi_a|x\rangle=\chi_a(x)|x\rangle\) and \(\mathcal Z_a=HX_aH=\operatorname{diag}(I_d,\Pi_a)\). Since \(X_aH\mathcal Z_a=H=\mathcal Z_cH X_c\), we can absorb both flips into \(B\) by~the~identity
\begin{equation}\label{czapp:eq:hreset}
 \begin{aligned}
 D_L H B H D_R&=(D_L X_a)H(\mathcal Z_a B\mathcal Z_c)H(X_c D_R),\\
 \mathcal Z_a B\mathcal Z_c&=\operatorname{diag}(B_0',\Pi_a B_1'\Pi_c).
 \end{aligned}
\end{equation}
Only \(B_1^\prime\) changes. The middle block is still controlled, so we can split it just as before. This supplies two more gates \(V_1,V_2\) on the other \(b\) qubits and one closed rotation. The two outer rotations have each saved one call.

Write \(V_1=W_L,V_2=W_R\) for a closed split. For a target on at most eight qubits, adjust the phases of the four \(V_j\) at every split so that each has determinant one. A closed rotation has determinant one. Each \(X_a\) with \(a\ne0\) is a product of \(d/2\) transpositions, an even number for \(b\ge2\). Implement the two Hadamards by \(i\,\mathrm{Had}\) and \(-i\,\mathrm{Had}\). Since \(\det(I_2\otimes V_j)=(\det V_j)^2\), taking determinants gives \(1=(\prod_{j=0}^3\det V_j)^2\).

If the product is \(-1\), add \(\pi\) to the first angle of the middle rotation and negate the first row of \(V_2\). The two sign changes cancel in the circuit and reverse the sign of \(\det V_2\). Now take \(z_j^d=\det V_j\) for \(j=0,1,2\) and set \(z_3=(z_0z_1z_2)^{-1}\). Then \(z_3^d=\det V_3\). Replacing \(V_j\) by \(z_j^{-1}V_j\) gives four special unitaries. Their phase factors cancel.

Use the same path for \(D_R\) and \(D_L^\dagger\). Taking the adjoint on the left cancels the two scalar phases of the open paths. Closed paths absorb their phases by the identity for \(-iI\) above.

\begingroup
For \(n\ge9\) we can avoid computing determinants of large matrices. Leave the four children at each split unitary. At the \(4^{n-3}\) leaves write \(W_j=e^{i\theta_j}V_j\), where \(\theta_j=\arg(\det W_j)/8\) and \(V_j\in\mathrm{SU}(8)\). Each leaf acts unconditionally, so replacing the \(W_j\) by \(V_j\) leaves a single phase \(\zeta=e^{i\sum_j\theta_j}\) to restore. Both the target and the circuit of special unitaries have determinant one. Hence \(\zeta^M=1\) for \(M=2^n\).

We can apply this phase to every basis state with the same circuit. Set \(\omega=e^{2\pi i/M}\), write \(\zeta=\omega^j\) and define \(D|x\rangle=\omega^x|x\rangle\) and \(S|x\rangle=|x+1\bmod M\rangle\). Then
\[
 D^j S D^{-j}S^\dagger |x\rangle=\omega^{jx-j(x-1)}|x\rangle=\zeta|x\rangle .
\]
The binary expansion of \(x\) gives \(D\) up to a phase using local \(Z\) rotations. For the Fourier matrix \(F_{yx}=\omega^{yx}/\sqrt M\), multiplication by \(D\) sends column \(x\) of \(F\) to column \(x+1\). Thus \(S=F^\dagger D F\). The scalar phases of the gates cancel against those of their adjoints.

It remains to count four Fourier transforms. Apply Hadamards from the high bit to the low bit. For \(i<k\), place a controlled phase of angle \(\pi/2^{k-i}\) between the Hadamards on \(i\) and \(k\). The resulting phase on input \(x\) and output \(y\) is \(\sum_{i\le k}\pi y_i x_k/2^{k-i}=2\pi x\,\mathrm{rev}(y)/M\bmod 2\pi\), where \(\mathrm{rev}\) reverses the bits. Reverse the weights in the intervening \(D\) to account for this order.

Two controlled phases sharing a qubit fit in one call by the CZ formula above with \(\pi\) replaced by the desired angles. Group the wires in fours. Within a group place the pairs \((12,13)\), \((23,24)\), \((14,34)\) just after its first, second and third Hadamards, respectively. After its fourth Hadamard, use \((1k,2k)\) and \((3k,4k)\) for each later wire \(k\). A final group of three uses \((12,13)\) and \(23\), and a group of two uses \(12\). At most one controlled phase per transform uses a call on its own. We therefore reserve
\[
 g_n=4\left\lceil n(n-1)/4\right\rceil\mathbf1_{\{n\ge9\}}
 \qquad\text{calls for the phase, giving}\qquad L_n=T_n+g_n .
\]

Each split contributes \(3c_b-s_b\) calls in addition to its four children, proving~\eqref{eq:Ln_recurrence}. It gives \(T_4=48\), \(T_5=223\), \(T_6=950\) and \(T_7=3917\). To check the bound, set \(a_n=4^{n-1}-2^n-T_n\). Then \(a_3=a_4=0\), \(a_5=1\) and \(a_6=10\). For \(n\ge6\), Lemma~\ref{lem:mux_cost} gives \(3c_n<2^{n+1}\), so \(a_{n+1}\ge4a_n\). In particular \(a_9\ge640>g_9=72\). Since \(g_{n+1}\le n(n+1)+3\le4g_n\) for \(n\ge9\), the available calls cover the entire phase correction.

To compare the constructions, divide by the number of leaves. The phase term vanishes in the limit. For \(B\ge5\), the bound \(c_b/2^b\le5/8\) for \(b>B\) gives
\[
 \frac{L_n}{4^{n-3}}=8+\sum_{b=3}^{n-1}\frac{3c_b-s_b}{4^{b-2}}
       +\frac{g_n}{4^{n-3}},\qquad
 0<\sum_{b>B}\frac{3c_b-s_b}{4^{b-2}}\le30\cdot2^{-B}.
\]
Taking \(B=50\) gives the limit \(15.74600219587\) to the digits shown. For the Gray paths we can normalize the four children at each split. The closed Gray paths use \(2^b\) moves per rotation, giving \(8+48\sum_{b=3}^\infty 2^{-b}=20\). Omitting two returns at every split by~\eqref{czapp:eq:hreset} lowers this to \(20-2\sum_{j=1}^\infty4^{-j}=58/3\). The respective reductions are \(21.27\%\) and \(18.56\%\).
\par\endgroup
\end{proof}

Continuing the recursion one step further requires counting the calls at each two-qubit leaf. The constructions in Table~\ref{tab:multiqubit_table} with two-qubit leaves can all move a diagonal rotation out of \(W\in\mathrm{SU}(4)\) and into a neighboring operation. We choose the angle so that only two tunable interactions remain. Put \(S=Z\otimes Z\) and \(W^{\prime}=R_S(-\theta)W\). Since \(S^\natural=S\), cyclicity of the trace in \eqref{czapp:eq:d1trace} gives
\[
 \tau(W')=\cos(2\theta)\operatorname{Im}\operatorname{tr}(WW^\natural)
          -\sin(2\theta)\operatorname{Re}\operatorname{tr}(SWW^\natural).
\]
Choose the unit vector \((\cos2\theta,\sin2\theta)\) perpendicular to the two coefficients on the right. If both coefficients vanish, any angle works. By Lemma~\ref{czapp:prop:cartan} and \eqref{czapp:eq:d1trace}, vanishing of the imaginary part forces at least one Cartan angle of \(W^{\prime}\) to be a multiple of \(\pi/2\). That factor is a local Pauli product times a scalar. The other two each need one tunable \(ZZ\) rotation in a suitable local basis. Applying the argument to \(W^\dagger\) and taking adjoints extracts the diagonal at the other end. We record the scalar phases separately.

For two controls with signs \(A,B\), follow \(1\to AB\to1\). At \(1\), a single call supplies the pair \(A,B\). Local rotations supply \(1\) and \(AB\). The two switches bring the total to three calls. The middle rotation uses all three calls. The right rotation omits the last call. The left rotation runs in reverse and omits the first, giving \(2+3+2\) calls in all.

At each outer leaf, combine the extracted diagonal with the adjacent pair of rotations. At the two inner leaves, use the first and last calls of the middle rotation. Each of these four calls couples controls to the target, leaving the coupling between the controls free. The extracted diagonal acts on this pair and commutes with both the basis changes on the target and the diagonal gates on the controls. The four leaves now cost two calls each. Each three-qubit subproblem costs seven calls more than CZZD, giving
\[
 \widehat L_3=4\cdot2+(2+3+2)=15,\qquad
 \widehat L_4=76,\qquad \widehat L_n=L_n+7\cdot4^{n-3}.
\]

For the serial circuits, write \(k=1\) for optimized QSD and \(k=2\) for Block-ZXZ~\cite{Shende2006,Krol2024}. Let \(q=4^{n-2}\). The tree has \(q\) two-qubit leaves and \((q-1)/3\) internal nodes. With a fixed qubit order all leaves use the same pair. Between consecutive leaves these wires act only as controls. The extracted diagonal therefore commutes through to the next leaf, which absorbs it.

The two remaining interactions can be put in local bases with generators \(X\otimes X\) and \(Z\otimes Z\). A CNOT conjugates \(X\otimes I\) and \(I\otimes Z\) to those generators, respectively. Two CNOTs surrounding the local rotations thus implement both interactions. The last leaf uses the general three-CNOT circuit~\cite{Vatan2004}, giving \(2(q-1)+3=2q+1\) calls at the leaves.

The number \(k\) counts the calls saved at each internal node. A closed Gray path visits every sign product once and uses \(2^b\) CNOTs, with one local rotation at each mask. In QSD the middle rotation is about \(Y\). Since \(ZYZ=-Y\), we may use controlled \(Z\) gates for its path. The final controlled \(Z\) is diagonal in the target basis, so it merges into the next controlled block before that block is split. This saves one call. Block-ZXZ saves two by \eqref{czapp:eq:hreset}.

At level \(j\) each of the \(4^j\) nodes has three Gray paths of length \(2^{n-1-j}\) before \(k\) boundary omissions per node. Thus
\[
 \begin{aligned}
 N_n(k)&=2q+1+3\sum_{j=0}^{n-3}4^j2^{n-1-j}-k(q-1)/3\\
       &=\left(8-\frac{k}{3}\right)4^{n-2}-3\cdot2^{n-1}+1+\frac{k}{3}.
 \end{aligned}
\]
Dividing \(N_n(2)\) by \(4^{n-3}\) gives the limit \(88/3\) for serial Block-ZXZ. Replacing its serial calls by the CZZD construction with parallel rotations reduces the asymptotic count by \(46.32\%\). The time and fidelity comparisons use the hardware assumptions in Appendix~\ref{czapp:C1}.

To test the effect of combining two couplings in one layer~\cite{Nemirovsky2025}, we modify only the last two-qubit leaf of Block-ZXZ~\cite{Krol2024}. Split the last three-gate leaf into two tunable rotations and the extracted diagonal. In the same three-qubit subtree, the adjacent controlled flip leaves the control--control edge free. Combining it with the diagonal gives \(N_n(2)-1\) calls.

Both parallel constructions with two-qubit leaves can retain the global phase. At each split use the same open path for \(D_R\) and \(D_L^\dagger\). Taking the adjoint of the latter cancels the scalar phases from the two sets of controlled flips. Closed paths and the two-qubit Cartan factors leave only powers of \(i\), which fit in an existing call by the identity for \(-iI\) above.

\begin{table}[!htbp]
  \centering
  \caption{Entangling operations used by each construction. Serial counts allow an overall phase. CZ denotes a controlled $Z$ gate. The last column gives the limit after division by $4^{n-3}$. Each open path omits one return. Above three qubits the two constructions with parallel rotations omit returns at splits with three to five controls. Their counts include the phase correction. The boundary merge places one diagonal rotation in a neighboring call.}
  \label{tab:multiqubit_table}
  \small
  \setlength{\tabcolsep}{3pt}
  \begin{tabular*}{\linewidth}{@{\extracolsep{\fill}}lccccccc@{}}
    \toprule
    Construction & Gate & $n=3$ & $4$ & $5$ & $6$ & $7$ & Limit \\
    \midrule
    Optimized QSD~\cite{Shende2006} & Serial CNOT & $20$ & $100$ & $444$ & $1868$ & $7660$ & $92/3 \approx 30.67$ \\
    Block-ZXZ decomposition~\cite{Krol2024} & Serial CNOT / CZ & $19$ & $95$ & $423$ & $1783$ & $7319$ & $88/3 \approx 29.33$ \\
    Block-ZXZ + one boundary merge & 3-qubit parallel $ZZ$ & $18$ & $94$ & $422$ & $1782$ & $7318$ & $88/3 \approx 29.33$ \\
    Two-qubit leaves + parallel rotations & 3-qubit parallel $ZZ$ & $15$ & $76$ & $335$ & $1398$ & $5709$ & $\approx 22.75$ \\
    CZZD + standard Gray code & 3-qubit parallel $ZZ$ & $8$ & $56$ & $272$ & $1184$ & $4928$ & $20.00$ \\
    CZZD + Gray code, two open paths & 3-qubit parallel $ZZ$ & $8$ & $54$ & $262$ & $1142$ & $4758$ & $58/3$ \\
    Closed-form bound $4^{n-1} - 2^n$ & 3-qubit parallel $ZZ$ & $8$ & $48$ & $224$ & $960$ & $3968$ & $16.00$ \\
    CZZD + parallel rotations & 3-qubit parallel $ZZ$ & $8$ & $48$ & $223$ & $950$ & $3917$ & $\approx \mathbf{15.75}$ \\
    \bottomrule
  \end{tabular*}
\end{table}

\begingroup
The gate count and the cost of finding the gates depend on different parts of the split. To estimate the dense matrix work at fixed precision, we use the operation counts of Goubault de Brugi\`ere \textit{et al.}~\cite[p.~5 and Table~3]{Goubault2020}. For a \(k\)-qubit node, put \(N=2^k\) and \(d=N/2\). A CSD costs about \(2N^3\) operations. Each outer split uses two \(d\times d\) products and one eigendecomposition, at \(2d^3\) per product and \(26d^3\) per eigendecomposition. Together these cost \(19N^3/2\). At \(4\le k\le6\), forming and splitting the modified middle block adds four products and one eigendecomposition, or \(17N^3/4\).

For \(n\ge9\) the determinants cost about \(2\cdot8^3/3\) operations per leaf by triangular factorization. The estimate for all these matrix operations is
\[
 \frac{19}{2}\sum_{k=4}^n4^{n-k}8^k+
 \frac{17}{4}\sum_{k=4}^6 4^{n-k}8^k+
 \frac{2\cdot8^3}{3}4^{n-3}
 =19\cdot8^n+\frac{988}{3}\,4^n .
\]
The leading term is the same as for QSD in this model. This estimate counts the dense factorizations and products. The Walsh transforms take \(O(b2^b)\) additions per rotation and \(O(4^n)\) in total. The \(4^{n-3}\) three-qubit calls to Algorithm~\ref{czapp:alg:compiler} have the separate bit cost of Theorem~\ref{thm:compiler}.
\par\endgroup

\subsection[Simulating the noise channels]{Simulating the noise channels}\label{czapp:C3}

We simulate the same circuits for trapped ions and neutral atoms. In both models we set the noise rates by fixing \(p_2\), the average gate infidelity of an isolated two-qubit rotation through \(\pi/4\). The noise on each ion depends on the drive it receives. For each atom it depends on the time spent under drive.

Because the couplings can act simultaneously, we calculate the total angle and the echo duration separately. Let \(a=\pi/4\). Fold each angle modulo \(2a\) into \([-a,a]\) and absorb the single-qubit Pauli corrections into adjacent gates. For the resulting triples \(\theta_\ell\), define
\[
 \Sigma_\theta=\frac1a\sum_\ell\sum_{i<j}|\theta_{\ell,ij}|,\qquad
 \mathcal T=\frac{J}{a}\sum_\ell\min_{k\in\mathbb Z^3}T^*_{+}(\theta_\ell+2ak).
\]
An isolated positive rotation of angle \(a\) has unit cost in each measure. The second expression assumes equal positive couplings of strength \(J\). Proposition~\ref{czapp:prop:gecholattice} gives the minimum over representatives.

For trapped ions we compute the drive in each layer from a real symmetric matrix \(M\) with \(M_{ii}=0\) and \(M_{ij}=|\theta_{ij}|/2\) for \(i\ne j\). Write \(N_\ell=\sum_{k=1}^3|\lambda_k(M)|\), the sum of the absolute eigenvalues. We use \(\sum_\ell N_\ell/(2a)\) as the drive cost~\cite{Nemirovsky2025}. An isolated reference gate contributes \(1/2\).

To divide the drive among the ions, use the row sums \(w_i=\sum_j M_{ij}\). Ion \(i\) receives \(q_i=N_\ell w_i/\sum_jw_j\), or zero if the denominator vanishes. Before the ideal layer, each ion undergoes scattering with probability \(s_i\) followed by a phase flip with probability \(z_i\). We set
\[
 \begin{aligned}
 \mathcal S_s(\rho)&=(1-s)\rho+\tfrac{s}{3}(X\rho X+Y\rho Y+Z\rho Z),&
 s_i&=\frac{q_i}{q_i+a(1-\lambda)/(2\lambda)},\\
 \mathcal Z_z(\rho)&=(1-z)\rho+zZ\rho Z,& z_i&=\lambda\mathbf1_{\{w_i>0\}} .
 \end{aligned}
\]
To calibrate \(\lambda\), apply the model to the reference pair. Each ion receives \(q_i=a/2\), so \(s_i=z_i=\lambda\). The net error is the identity if both errors are absent or if a scattering \(Z\) cancels the phase flip. This has probability \(u=(1-\lambda)^2+\lambda^2/3\) on each ion. Equation~\eqref{czapp:eq:ghaar} gives \(p_2=4(1-u^2)/5\). Taking the root continuous at zero and setting both probabilities to zero there gives
\begin{equation}\label{czapp:eq:ical}
 \Delta=1-\sqrt{1-5p_2/4},\qquad \lambda=\frac{\Delta}{1+\sqrt{1-4\Delta/3}}.
\end{equation}

Rydberg decay and dephasing contribute to gate errors in neutral-atom experiments~\cite{Evered2023}. We model these two effects during an echo sequence with fixed couplings~\cite{Bassler2024}. During each interval of duration \(t\), every driven atom undergoes Markovian excited-state decay at rate \(\Gamma_1\) and dephasing at rate \(\Gamma_\phi\). The channel is
\[
 \mathcal D_t\begin{pmatrix}a_0&b\\ \bar b&a_1\end{pmatrix}
 =\begin{pmatrix}a_0+(1-d_t)a_1 & c_t b\\ c_t\bar b & d_t a_1\end{pmatrix},\qquad
 d_t=e^{-\Gamma_1 t},\quad c_t=e^{-(\Gamma_1/2+\Gamma_\phi)t}.
\]
One reference period lasts \(t_0=a/J\). Set \(\Gamma_\phi=\kappa_{\rm at}\Gamma_1\), with both rates zero at \(p_2=0\). The single-atom channel has matrix trace \(1+2c_t+d_t\). For two atoms this trace is squared. Undoing the ideal gate acts by a similarity transformation and preserves the trace. Equation~\eqref{czapp:eq:ghaar} with \(d=4\) then requires \((1+2c_{t_0}+d_{t_0})^2=16-20p_2\), or
\[
 2d_{t_0}^{1/2+\kappa_{\rm at}}+d_{t_0}=\sqrt{16-20p_2}-1.
\]
For the simulated rates the right side lies in \((0,3]\). The left side increases strictly from zero to three as \(d_{t_0}\) increases from zero to one, giving a unique solution.

Let \(A_j\) be the atoms exposed in segment \(j\), \(V_j\) its positive-coupling evolution and \(\tau_j\) its duration. Between the initial flips and the restoring flips the segment sends \(\rho\) to
\[
 \left(\bigotimes_{i\in A_j}\mathcal D_{\tau_j}^{(i)}
 \otimes\bigotimes_{i\notin A_j}\operatorname{id}^{(i)}\right)(V_j\rho V_j^\dagger).
\]
Segment \(j\) lasts \(\tau_j\), but the time summed over the driven atoms is \(|A_j|\tau_j\). The number of atom-periods in Section~\ref{sec:exp_noisy} is thus \(\sum_j|A_j|\tau_j/t_0\).

We set $\kappa_{\rm at}=1/2$, so decay and pure dephasing contribute equally to the transverse decay rate. With this ratio, $d_{t_0}=(\sqrt{16-20p_2}-1)/3$. The isolated positive $\pi/4$ gate exposes two atoms for one period $t_0$. A single negative coupling uses an $X$ pulse on the lower-index endpoint before and after the segment.

With three active atoms we minimize the time as in Proposition~\ref{czapp:prop:gecholattice}. Order the edges as \(12,13,23\) and measure time in units of \(t_0\). Set \(\theta^{\prime}=\theta-2a\,\mathrm{round}(\theta/(2a))\), rounding componentwise to nearest with ties to even. For each \(q=\theta^{\prime}/a+2k\), test \(k\) in product order with entries from \((0,1,-1)\). Use sign rows \(r=(+++),(--+),(-+-),(+--)\) in that order. The duration is \(T=-\min_r r\cdot q\).

The choice among equal durations matters because noise acts between pulses. Take the first representative within \(10^{-13}\) of the minimum. Absorb the diagonal Pauli correction into the next local layer. Retain segments of length \((T+r\cdot q)/4>10^{-13}\) in the order of no flip, then a flip on atom 1, 2 or 3. In each segment apply \(\mathcal D_t\) in the laboratory frame after native evolution and before restoring the flip.

To separate the two sources of noise in Fig.~\ref{fig:hardware}(c), we switch each source on and off without changing their joint calibration. Write \(v_0,v_a,v_b,v_{ab}\) for median infidelities with neither source, only \(a\), only \(b\), or both. Average the effect of adding \(a\) first and adding it last. Its contribution is \([(v_a-v_0)+(v_{ab}-v_b)]/2\). Interchanging \(a,b\) gives the other contribution. Their sum is \(v_{ab}-v_0\), with \(v_0\) below plotting resolution.

Table~\ref{tab:exposure} separates two further costs for atoms. For local errors we add single-qubit depolarization of average infidelity \(0.06p_2\) after each nonscalar factor of a corrected local layer and after each refocusing or restoring \(X\).

In a reconfigurable neutral-atom array, changing the interacting pair can require moving atoms between gates~\cite{Bluvstein2022}. The number of moves depends on atom placement and gate scheduling~\cite{HuangZAP}. Relaying interactions through a second atomic species can also reduce the need to move data atoms~\cite{HuangBRIDGE}.

In our simulation, whenever the serial circuit switches pairs, each entering or leaving atom independently undergoes a \(Z\) flip with probability \(10^{-4}\). The three CZZD atoms stay in place.

When the serial gate drives three atoms, we flip the third atom halfway through the evolution and restore it at the end. We retain the rates calibrated on an isolated pair. With single-qubit errors included, the paired \(95\%\) interval for the reduction in the last row of Table~\ref{tab:exposure} is \(40.17\%\) to \(42.31\%\).

\begin{table}[!htbp]
\centering\small
\caption{Neutral-atom schedules at $p_2=0.5\%$ for the same 100 targets. Both fidelity columns give median percentages. The last column gives the relative reduction in median infidelity against Block-ZXZ.}
\label{tab:exposure}

\begin{tabular}{@{}llrrr@{}}
\toprule
Serial exposure & Added errors & CZZD & Block-ZXZ & Reduction \\
\midrule
Selected pair & None & 92.050 & 90.031 & $20.26\%$ \\
Selected pair & Local & 89.915 & 88.419 & $12.91\%$ \\
Selected pair & Local and transport & 89.915 & 88.220 & $14.39\%$ \\
Three atoms & None & 92.050 & 85.482 & $45.24\%$ \\
Three atoms & Local & 89.915 & 82.738 & $41.58\%$ \\
\bottomrule
\end{tabular}
\end{table}

To test the effect of pure dephasing, we drove only the selected pair and used ideal single-qubit gates. We recalibrated to \(p_2=0.5\%\) for \(\kappa_{\rm at}=0\) and \(2\). CZZD reduced median average gate infidelity relative to Block-ZXZ by \(20.23\%\) and \(20.28\%\), respectively.

We use the same channel matrix for the average and minimum state fidelities. Let \(d=2^n\) and let \(P_\alpha\) denote the \(n\)-qubit Pauli products. The matrix of a channel \(\mathcal E\) in the orthonormal basis \(P_\alpha/\sqrt d\) has entries
\[
 S(\mathcal E)_{\alpha\beta}=\tfrac1d\operatorname{tr}\big(P_\alpha\mathcal E(P_\beta)\big).
\]
Undo the target to obtain \(\Lambda(\rho)=U^\dagger\mathcal E(\rho)U\). For the average, Lemma~\ref{czapp:lem:ghaar} gives \(F_{\rm av}=(d+\operatorname{Tr}S(\Lambda))/(d(d+1))\). For the minimum we need a bound that holds for every pure input.

Stack the columns of the density matrix into one vector, so \(\operatorname{col}(|i\rangle\langle j|)=|j\rangle\otimes|i\rangle\). Let \(B\) have columns \(\operatorname{col}(P_\alpha)/\sqrt d\). In these coordinates the channel matrix is \(T=B S(\Lambda) B^\dagger\) and a pure state becomes \(w=\bar\psi\otimes\psi\). Since the fidelity is real, \(F(\rho_\psi)=w^\dagger H w\) with \(H=(T+T^\dagger)/2\).

Every trial state gives an upper bound. For a lower bound we can use the smallest eigenvalue of \(H\), or transpose the first factor to exploit the symmetry of \(\psi\otimes\psi\). We split \(H\) into \(Y_0\) and \(H-Y_0\) to combine the two estimates. Let \(T_1\) denote transpose on the first factor. Form \(P\) from the orthonormal columns \(|ii\rangle\) and \((|ij\rangle+|ji\rangle)/\sqrt2\), \(i<j\), spanning the symmetric subspace. For any Hermitian \(Y_0\) and unit vector \(\phi\),
\begin{equation}\label{czapp:eq:iworst}
 \lambda_{\min}\!\left(P^\dagger(H-Y_0)^{T_1}P\right)+\lambda_{\min}(Y_0)\le F_{\min}\le F(\rho_\phi).
\end{equation}

Split \(H\) into \(Y_0\) and \(H-Y_0\). The first term contributes at least \(\lambda_{\min}(Y_0)\). For the second, use \((ww^\dagger)^{T_1}=\rho_\psi\otimes\rho_\psi\). Transposing the first factor of both matrices leaves their trace pairing unchanged. The remaining expectation is thus that of \((H-Y_0)^{T_1}\) on \(\psi\otimes\psi\), a unit vector in the range of \(P\). Its minimum over that subspace gives the first term of the lower bound. We evaluate the endpoints in double precision.

For three qubits at \(p_2=0.5\%\) we begin with \(Y_0=0\). In the ion model we can strengthen the lower estimate in two ways. The probability of no net Pauli error on every ion in every layer is \(p_I=\prod_{\ell,i}[(1-s_{\ell i})(1-z_{\ell i})+s_{\ell i}z_{\ell i}/3]\). All noiseless circuits in these simulations \(W\) have \(\|W-U\|<1\). The overlap estimate in Appendix~\ref{czapp:C1} therefore gives \(F_{\min}\ge p_I(1-\|W-U\|^2/2)^2\).

The ion channel also preserves the identity, so \(S(\Lambda)=1\oplus A\) in the Pauli basis. The identity component of a pure state has squared norm \(1/8\), leaving \(7/8\) on traceless directions. Bounding the latter by the smallest eigenvalue gives \(F_{\min}\ge [1+7\lambda_{\min}((A+A^{\mathsf T})/2)]/8\).

For each model we search from 12 initial pure states and use the lowest fidelity found as the upper bound \(u\). We use seed \(61393+5i\) for target \(i\) and at most 180 conjugate-gradient steps per start. If the gap to the best lower bound is at least \(10^{-6}\), we seek a positive semidefinite \(Y_0\) that brings the first term in \eqref{czapp:eq:iworst} close to \(u\). The second term is then nonnegative.

Write \([D]_+\) and \([D]_-\) for the parts of \(D\) that retain only its positive or negative eigenvalues, respectively, without changing their signs. At \(Y_0=Z_j\), \(R_j\) records how far each eigenvalue in the first term falls below \(u\). Taking the positive part in the update keeps \(D_{j+1}\) positive semidefinite. Starting from \(D_0=Z_0=0\), we perform at most 256 steps.
\[
 \begin{aligned}
 R_j&=\big[P^\dagger(H-Z_j)^{T_1}P-uI\big]_-,\\
 D_{j+1}&=\big[Z_j+(P R_j P^\dagger)^{T_1}\big]_+,\qquad
 Z_{j+1}=D_{j+1}+\frac{j}{j+3}(D_{j+1}-D_j).
 \end{aligned}
\]
Stop early if \(R_j=0\). We substitute the last \(D_j\) for \(Y_0\) in \eqref{czapp:eq:iworst} and retain the larger of the new and previous lower bounds. This inequality holds for any Hermitian \(Y_0\), even if we stop early. If the gap is still at least \(10^{-4}\), restart with up to 1024 steps. The largest gap across the three-qubit comparisons was below \(0.065\) percentage points.

We checked the averages in the Pauli and matrix-unit bases. For the percentile intervals we resampled the 100 target indices with replacement 10,000 times. All results for one target stayed together in every resample.

\subsection[Experimental methods and additional results]{Experimental methods and additional results}\label{czapp:C4}

For the Haar targets in Section~\ref{sec:exp_compiler}, we generated Gaussian matrices with NumPy PCG64 and seed vector \((8327019,i)\). We orthogonalized their columns by arbitrary-precision Gram--Schmidt and adjusted the phase of the last column to give determinant one. To test repeated eigenvalues near the identity, we used
\[
 U_v=\exp\!\left(\frac{i}{128}[v]\otimes\operatorname{diag}(3,-1,-1,-1)\right),\qquad v\in S^2.
\]
Since \([v]\) has eigenvalues \(\pm1\), the eigenvalues of \(U_v\) are \(e^{\pm i/128}\) with multiplicity three each and \(e^{\pm3i/128}\) with multiplicity one each. Thus \(\|U_v-I\|=2\sin(3/256)\).

The precision sweep uses \(i=0,1,2\) at \(p=10,20,\ldots,250\) and \(p=12,27\). For \(U_v\) we normalized the three Gaussian components at index 504 and used \(p=10,27,70,130,190,250\). All 81 Haar requests used the cubic and the sign test. At all six precisions, \(U_v\) passed the test for direct synthesis in Lemma~\ref{lem:diagonal}.

For each request we timed four runs and took their median. The inset in Fig.~\ref{fig:compiler_bench}(a) shows the median and range over the three Haar targets. At \(p=27\), the three encodings agreed bit for bit with those used in the 100-target fidelity comparison.

To check the error bound \(b_p\) independently, we enclose the scaled error \(2^p\|W-U\|\) in an interval. The decoded \(W\) has entries in \(\mathbb Q[i]\). For \(W\) we round each real and imaginary component to a multiple of \(2^{-p-100}\). For \(U\) we use the input on the same grid, with an independently verified error bound \(e\). Treating the Gaussian samples as exact binary fractions, we orthogonalize with integers and enclose the square roots used for normalization. For \(U_v\) we also enclose the sine and cosine by Taylor polynomials of degree 128. Their arguments have modulus below one, so each remainder is at most \(1/129!\).

Let \(A+iB\) be the resulting approximation to \(2^p(W-U)\) and put \(D=\left(\begin{smallmatrix}A&-B\\B&A\end{smallmatrix}\right)\). Separating real and imaginary parts preserves vector norms, so \(\|D\|=\|A+iB\|\). Rounding the 128 real components of \(W\) and including the error in \(U\) gives \(\big|\|D\|-2^p\|W-U\|\big|\le\sqrt{32}\,2^{-100}+2^p e<10^{-24}\) for all the inputs tested.

For \(t>0\), \(\|D\|<t\) exactly when \(t^2I-D^{\mathsf T}D\) is positive definite. We clear denominators and test positive definiteness by integer elimination. In units of \(10^{-24}\), we find consecutive integers \(m,m+1\) for which the test fails and passes, respectively. Allowing one more unit on either side gives an interval of width at most \(3\times10^{-24}\) for the scaled error.

At each of the 87 points we checked \(W_p^\dagger W_p=I\), \(\det W_p=1\) and \(\|W_p-U\|\le b_p<0.263\,2^{-p}\). For the three Haar targets at \(p=10\), the median bound was \(3.9726\times10^{-5}\) and the median error was \(2.2932\times10^{-5}\). At \(p=27\) the median error over 100 targets was \(1.7455\times10^{-10}\). The 2269-bit payload and nine-bit prefix in Appendix~\ref{czapp:B3} give 2278 bits per circuit.

For the timing comparison in Fig.~\ref{fig:compiler_bench}(b), we used the same circuit layout for both solvers and the first 64 of the 100 targets. We used one numerical thread per solver on an Apple M1 Max. After a warm-up, we alternated which solver ran first. CZZD time includes input transfer, basis selection, gate construction, encoding, decoding and the integer error check. For \texttt{L-BFGS-B} in SciPy 1.15.3~\cite{Virtanen2020} we timed 16 starts per target, each with a limit of 8000 iterations. We summed the times through the first start with operator error below \(2^{-27}\). Both timings exclude input generation and independent checks.

All 64 targets met the tolerance within 13 starts of \texttt{L-BFGS-B}. Running all 16 starts took a median of \(2.015\) s per target. We independently checked all 64 encoded circuits by integer arithmetic. For all 1,024 optimization runs, we reconstructed the circuit from its returned angles using interval arithmetic and checked the success decision against the same target, including the global phase.

For each noise model and each positive \(p_2\), we take the median fidelity over the 100 Haar targets separately for each synthesis method. The relative reduction in median infidelity against Block-ZXZ is
\[
  1-\frac{1-\operatorname{med}_i F_{{\rm av},i}^{\rm CZZD}}{1-\operatorname{med}_i F_{{\rm av},i}^{\rm ZXZ}}.
\]

Across the 22 positive error rates, the reductions ranged from \(39.84\%\) to \(42.74\%\) for ions and from \(19.28\%\) to \(21.22\%\) for atoms.

At \(p_2=0.5\%\), the paired \(95\%\) confidence intervals for the reductions were \(40.95\%\) to \(41.56\%\) for ions and \(18.04\%\) to \(21.32\%\) for atoms.

The comparison in Section~\ref{sec:exp_noisy} also uses a separate estimate for each target at \(p_2=0.5\%\). We take the largest lower bound on the minimum CZZD fidelity from~\eqref{czapp:eq:iworst} and the other applicable bounds in Appendix~\ref{czapp:C3}. We count the targets for which this bound exceeds the average Block-ZXZ fidelity for the same target.

The three-qubit noise tests include five targets in addition to the random unitaries. For the Fourier transform we use \((Q_F)_{jk}=8^{-1/2}e^{2\pi ijk/8}\), with indices starting at zero. Its target is \(e^{-i\arg(\det Q_F)/8}Q_F\). Let \(P_{jk}\) swap basis states \(j\) and \(k\). The Toffoli and Fredkin targets are \(e^{-i\pi/8}P_{67}\) and \(e^{-i\pi/8}P_{56}\), respectively.

For the spin chain write \(H_{ab}=X_aX_b+Y_aY_b+Z_aZ_b\) and take \(t=1/5\). Simultaneous evolution gives \(e^{-it(H_{12}+H_{23})}\). The first-order Trotter step applies the interactions successively, giving \(e^{-itH_{23}}e^{-itH_{12}}\).

For Tables~\ref{tab:noisy_benchmark} and~\ref{czapp:tab:controlled_gates} we assume ideal idle qubits and single-qubit gates. Only the participating qubits are driven.

\begin{table}[!htbp]
\centering\small
\caption{Average gate fidelity (\%) for five three-qubit operations at \(p_2=0.5\%\). The first column of each group counts active layers for CZZD and CNOTs for the serial circuits. The Qiskit count \(m\) is used in Proposition~\ref{prop:five_fidelity}.}
\label{tab:noisy_benchmark}
\setlength{\tabcolsep}{2.0pt}
\begin{tabular*}{\linewidth}{@{\extracolsep{\fill}}lcrrcrrcrrcrr@{}}
\toprule
 & \multicolumn{3}{c}{CZZD} & \multicolumn{3}{c}{Block-ZXZ} & \multicolumn{3}{c}{QSD} & \multicolumn{3}{c}{Qiskit}\\
\cmidrule(lr){2-4}\cmidrule(lr){5-7}\cmidrule(lr){8-10}\cmidrule(l){11-13}
Target & Layers & Ions & Atoms & Gates & Ions & Atoms & Gates & Ions & Atoms & \(m\) & Ions & Atoms \\
\midrule
$\mathrm{QFT}_3$ & 5 & 97.378 & 97.461 & 18 & 90.532 & 90.525 & 19 & 90.037 & 90.031 & 9 & 95.132 & 95.131 \\
Heisenberg chain & 8 & 94.892 & 94.458 & 19 & 90.044 & 90.035 & 20 & 89.544 & 89.541 & 19 & 90.040 & 90.035 \\
One Trotter step & 6 & 97.429 & 98.195 & 19 & 90.050 & 90.036 & 19 & 90.039 & 90.036 & 6 & 96.721 & 96.721 \\
Toffoli & 4 & 97.880 & 97.799 & --- & --- & --- & 17 & 91.038 & 91.030 & 6 & 96.722 & 96.722 \\
Fredkin & 5 & 96.756 & 96.989 & --- & --- & --- & 15 & 92.041 & 92.036 & 7 & 96.188 & 96.188 \\
\bottomrule
\end{tabular*}
\end{table}

\begin{table}[!htbp]
\centering\small
\caption{Interaction costs and numerical intervals for the minimum pure-state fidelity (\%) for the 100 Haar targets and the five operations in Table~\ref{tab:noisy_benchmark} at \(p_2=0.5\%\). For the 100 Haar targets we take a separate median for each column and each endpoint. We round all lower endpoints down and upper endpoints up.}
\label{czapp:tab:controlled_gates}
\setlength{\tabcolsep}{4pt}
\begin{tabular*}{\linewidth}{@{\extracolsep{\fill}}llrrrcc@{}}
\toprule
Target & Circuit & $\Sigma_\theta$ & Drive & $\mathcal T$ & Ion $F_{\min}$ & Atom $F_{\min}$ \\
\midrule
Haar (100) & CZZD & 14.15 & 4.87 & 9.97 & $[93.488,93.492]$ & $[90.713,90.714]$ \\
 & Block-ZXZ & 19.00 & 9.50 & 19.00 & $[89.098,89.106]$ & $[87.998,87.999]$ \\
 & QSD & 20.00 & 10.00 & 20.00 & $[88.564,88.573]$ & $[87.583,87.584]$ \\
\midrule
$\mathrm{QFT}_3$ & CZZD & 4.25 & 2.03 & 4.25 & $[97.053,97.054]$ & $[96.823,96.824]$ \\
 & Block-ZXZ & 18.00 & 9.00 & 18.00 & $[89.611,89.620]$ & $[88.808,88.809]$ \\
 & QSD & 19.00 & 9.50 & 19.00 & $[89.013,89.014]$ & $[88.156,88.158]$ \\
 & Qiskit & 9.00 & 4.50 & 9.00 & $[94.566,94.567]$ & $[93.475,93.477]$ \\
\midrule
Heisenberg chain & CZZD & 9.99 & 3.70 & 7.00 & $[94.275,94.276]$ & $[93.405,93.406]$ \\
 & Block-ZXZ & 19.00 & 9.50 & 19.00 & $[89.027,89.033]$ & $[88.047,88.049]$ \\
 & QSD & 20.00 & 10.00 & 20.00 & $[88.564,88.566]$ & $[87.495,87.496]$ \\
 & Qiskit & 19.00 & 9.50 & 19.00 & $[89.071,89.082]$ & $[88.007,88.009]$ \\
\midrule
One Trotter step & CZZD & 3.02 & 1.43 & 3.02 & $[97.109,97.110]$ & $[97.762,97.763]$ \\
 & Block-ZXZ & 19.00 & 9.50 & 19.00 & $[89.008,89.009]$ & $[88.102,88.103]$ \\
 & QSD & 19.00 & 9.50 & 19.00 & $[89.014,89.015]$ & $[87.972,87.973]$ \\
 & Qiskit & 6.00 & 3.00 & 6.00 & $[96.366,96.367]$ & $[95.633,95.634]$ \\
\midrule
Toffoli & CZZD & 3.50 & 1.60 & 3.50 & $[97.615,97.616]$ & $[97.353,97.357]$ \\
 & QSD & 17.00 & 8.50 & 17.00 & $[90.103,90.104]$ & $[89.215,89.217]$ \\
 & Qiskit & 6.00 & 3.00 & 6.00 & $[96.333,96.342]$ & $[95.466,95.470]$ \\
\midrule
Fredkin & CZZD & 7.50 & 2.93 & 4.50 & $[96.366,96.371]$ & $[96.037,96.039]$ \\
 & QSD & 15.00 & 7.50 & 15.00 & $[91.194,91.195]$ & $[89.979,89.980]$ \\
 & Qiskit & 7.00 & 3.50 & 7.00 & $[95.741,95.757]$ & $[94.900,94.903]$ \\
\bottomrule
\end{tabular*}
\end{table}

The Fourier circuit swaps the first and last qubits at the output. We put them on wires 1 and 2 of Fig.~\ref{fig:arch} so that the fixed coupling in layer 6 supplies one of the three interactions for the swap. For the Trotter step the two \(XX\) rotations share a layer. We used the qubit orders \((1,3,2)\) and \((3,2,1)\), respectively. Toffoli and Fredkin use \((1,2,3)\). We found the Fredkin angles by a discrete search and fixed them for all error rates.

Before encoding these four circuits, we checked each matrix product including its phase by collecting powers of \(e^{it}\) and reducing powers of \(\zeta=e^{i\pi/16}\) with \(\zeta^{16}=-1\). For simultaneous evolution we ran Algorithm~\ref{czapp:alg:compiler} in the order \((2,1,3)\). All 105 CZZD circuits, including those for the Haar targets, use \(p=27\).

We ran Qiskit 2.3.0 at optimization level 3 with basis gates \texttt{u} and \texttt{cx} and seed 8327019. For the Fourier transform, Toffoli and Fredkin we supplied \texttt{QFTGate}, \texttt{ccx} and \texttt{cswap}. For the chain we supplied a single \texttt{HamiltonianGate} with the middle spin first, and for the Trotter step the two successive two-qubit evolutions. Both Fourier circuits restore the prescribed output order. This costs three CNOTs in the serial circuit.

\begingroup
At \(p_2=0.5\%\), the lower endpoint for CZZD in Table~\ref{czapp:tab:controlled_gates} exceeds the upper endpoint for every listed serial circuit on the same target in both models. For average fidelity, we can give a bound that holds for all CNOT orderings at the listed Qiskit counts.

\begin{proposition}\label{prop:five_fidelity}
For each target in Table~\ref{tab:noisy_benchmark}, let \(m\) be its Qiskit CNOT count. Assume ideal single-qubit gates and idle qubits. Use the ion model of Appendix~\ref{czapp:C3} or the atom model with \(\kappa_{\rm at}=1/2\) and no transport errors. Each CNOT uses one isolated \(\pi/4\) coupling.

For \(0.02\%\le p_2\le1\%\), the corresponding CZZD circuit has higher \(F_{\rm av}\) than any three-qubit circuit for the same target built from \(m\) serial CNOTs and single-qubit gates. The gap exceeds \(0.022\) percentage points throughout this interval and \(0.45\) percentage points at \(p_2=0.5\%\).
\end{proposition}

\begin{proof}
We bound the serial fidelity from above using the CNOT count and the CZZD fidelity from below using the couplings. We then show that it suffices to compare these bounds at the two ends of the error interval.

Let \(B\) be the noise matrix of one qubit in the reference pair, with singular values \(\sigma_1,\ldots,\sigma_4\). Up to the order of the qubits, each CNOT has noise matrix \(B\otimes B\otimes I_4\). All ideal gates, including the target inverse, act unitarily on operator space. Equations~\eqref{czapp:eq:ghaar} and~\eqref{czapp:eq:gproduct} therefore give
\[
 F_{\rm av}^{\rm ser}\le \frac{8+4(\sum_{j=1}^4 \sigma_j^m)^2}{72}.
\]
The factor four counts the operator coordinates of the idle qubit.

For ions, scattering multiplies the three Pauli coordinates by \(b=1-4\lambda/3\). Phase noise multiplies the \(X,Y\) coordinates by a further \(1-2\lambda\). Thus the singular values are \(1,b,b(1-2\lambda),b(1-2\lambda)\). For atoms, put \(d=d_{t_0}\). The \(X,Y\) coordinates each contribute \(d\). On \(I,Z\) the matrix is \(\left(\begin{smallmatrix}1&0\\1-d&d\end{smallmatrix}\right)\), with singular values \(\big(\sqrt{2(1+d^2)}\pm\sqrt{2}(1-d)\big)/2\).

We next bound the CZZD fidelity from below. Let \(W\) be the decoded unitary and \(U\) the target. The integer test~\eqref{czapp:eq:fb} gives \(\|W-U\|\le\varepsilon=3\times10^{-10}\) in all five cases. Write the noisy channel as \(\rho\mapsto\sum_j K_j\rho K_j^\dagger\). After undoing \(U\), term \(j\) has matrix \(\overline{U^\dagger K_j}\otimes U^\dagger K_j\) in vectorized coordinates. Taking the trace gives
\[
 F_{\rm proc}=\frac1{64}\sum_j|\operatorname{tr}(U^\dagger K_j)|^2,\qquad
 F_{\rm av}=\frac{1+8F_{\rm proc}}9 .
\]
Each term is nonnegative. Since \(|\operatorname{tr}(U^\dagger W)|\ge8(1-\varepsilon)\), the runs without errors contribute at least their probability times \((1-\varepsilon)^2\).

For ions let \(L\) count the driven ions summed over layers. In layer \(\ell\) we have \(\sum_i q_i=N_\ell\) and \(s_i\le 2q_i\lambda/[a(1-\lambda)]\). The probability of any error is at most the sum of the scattering and phase flip probabilities, so
\[
 F_{\rm proc}^{\rm ion}\ge (1-\varepsilon)^2
 \left(1-C\frac{\lambda}{1-\lambda}\right),
 \qquad C=L+\frac2a\sum_\ell N_\ell .
\]

For atoms with \(\kappa_{\rm at}=1/2\), the noise over \(h\) reference periods is a mixture of the identity and a reset to \(|0\rangle\),
\[
 \mathcal D_{h t_0}(\rho)=d^h\rho+(1-d^h)|0\rangle\langle0|\operatorname{tr}\rho .
\]
Let \(E=\sum_j h_j\) be the total number of atom-periods, with one term per driven atom per segment. The fixed \(\pi/4\) coupling in layer 6 gives \(E\ge2\). Write \(r=E(1-d)\). The probabilities \(P_0,P_1\) of zero and one reset satisfy
\[
 P_0=d^E\ge1-r,\qquad P_1/P_0=\sum_j(d^{-h_j}-1)\ge r,
\]
since the convex functions \(d^E\) and \(d^{-h_j}\) lie above their tangents at \(d=1\).

One Kraus operator of a reset is the rank-four projector \(P\) onto states with that atom in \(|0\rangle\). Split \(W=V_2V_1\) at the reset. Replacing \(U\) by \(W\) in \(\operatorname{tr}(U^\dagger V_2PV_1)\) gives \(\operatorname{tr}P=4\) and changes the trace by at most \(4\varepsilon\), since \(P\) has trace norm four. Squaring and dividing by 64 gives at least \((1-\varepsilon)^2/4\) per run with one reset. Thus, for \(r<1\),
\[
 F_{\rm proc}^{\rm at}\ge (1-\varepsilon)^2(P_0+P_1/4)
 \ge (1-\varepsilon)^2(1-r)(1+r/4).
\]

The two lower bounds decrease as \(C\) and \(E\) increase, respectively. For the five circuits in Table~\ref{tab:noisy_benchmark}, reading from the Fourier transform down to Fredkin, upper bounds on \((C,E)\) are
\[
 (19.50,9.25),\quad (39.53,20.56),\quad (19.04,6.55),\quad (16,8),\quad (24,11).
\]
The atom calibration gives \(1-d=(4-\sqrt{16-20p_2})/3\). Thus \(r\le20.56(4-\sqrt{15.8})/3<0.18\). The three eigenvalues of \(M_\ell\) sum to zero, so \(N_\ell=2\|M_\ell\|\). Its entries are nonnegative, giving \(\|M_\ell\|\le\max_i w_i\). For \(E\), weight each duration in~\eqref{czapp:eq:gechofold} by the number of driven atoms. The script \texttt{resources.py} encloses the angles from the encoded coordinates. It reduces each arctangent to an argument of modulus at most \(1/2\) and bounds the remainder after 26 terms by the next term.

To compare the bounds over the whole interval, use \(\lambda\) for ions and \(1-d\) for atoms. Each increases with \(p_2\). Each CZZD lower bound is concave in its variable. The serial upper bound is convex. For ions the four singular values are nonnegative convex functions of \(\lambda\). For atoms \(B\) is affine in \(1-d\), so its Schatten \(m\)-norm is convex, as is its power \(\|B\|_{S_m}^{2m}=(\sum_j \sigma_j^m)^2\).

The difference of the bounds is concave, so its minimum occurs at an endpoint. We checked both endpoints and the reference rate using rational arithmetic and square roots enclosed between adjacent multiples of \(10^{-12}\) (\texttt{endpoints.py}). The smallest bound at each rate occurs for Fredkin on ions (\(m=7,\ C=24\)). At \(p_2=0.02\%,0.5\%,1\%\) it exceeds \(0.0220\), \(0.4518\) and \(0.7012\) percentage points, respectively.
\end{proof}
\endgroup

To test the four-qubit recursion, we generated 12 Haar targets by phase-corrected complex QR with PCG64 seeds \((8327019,16,i)\), \(0\le i<12\), and adjusted the determinant to one. The separate ring target is \(\exp[-i\sum_{j=1}^4H_{j,j+1}/5]\) with periodic indexing.

Table~\ref{czapp:tab:su16} compares five implementations. Starting from the 95-gate circuit, merging the final boundary gives 94 calls. Two-qubit Cartan leaves with parallel rotations take 76. The 56- and 48-call circuits share the two outer three-qubit gates. The two middle gates differ because the 48-call circuit absorbs the return steps into the middle block before splitting it.

We compiled each outer gate once. For each middle gate we tried all three choices of \(q_1\), preserving the order of the other two qubits. Relabelling both ends costs no swap. Before computing fidelities, we kept the choice with the fewest atom-periods. Each design thus took \(1+3+3+1=8\) calls to the classical compiler.

\Needspace{8\baselineskip}
In the 48-call design we can shorten the echoes of the multiplexed rotations. Consider a layer where the target couples to controls \(u,v\) with nonzero folded angles \(x,y\). Change the angle between the controls from zero to
\[
 z=\operatorname{sgn}(xy)\min\{|x|,|y|\}.
\]
By~\eqref{czapp:eq:gechofold} this shortens the layer from \((|x|+|y|)/a\) to \(\max\{|x|,|y|\}/a\) reference periods. We do this when the same controls flip the target together in another layer, where we can cancel the added phase.

The factor \(e^{izZ_uZ_v}\) commutes with all target rotations and controlled flips. Let \(s\) be the sum of the added angles after rounding. In either outer rotation we put \(-s\) on edge \(uv\) during the joint flip. In the middle rotation we put \(a\) and \(a-s\) on that edge during its two joint flips. Two local \(iZ\) gates and a scalar \(i\) cancel the remaining factor \(e^{2iaZ_uZ_v}=iZ_uZ_v\). With a folded angle \(w\) on edge \(uv\), a joint flip takes \(2-|w|/a\) periods by~\eqref{czapp:eq:gechofold}. Thus the correction never lengthens a flip.

We chose the shortest echo from five orders per outer rotation and three for the middle one (\texttt{mux.py}). Each uses all eight coefficients in~\eqref{czapp:eq:hwalsh} once. Writing \(A,B\) for the signs of the two controls in the omitted return, the outer paths connect \(1\) and \(AB\) in opposite directions. The middle path returns to \(1\). Together they use \(5+6+5\) calls.

At \(p_2=0.08\%\) the 48-call circuit reduced median infidelity relative to the 95-call circuit by \(33.34\%\) for ions and \(18.55\%\) for atoms, using unrounded medians. For the spin ring at \(0.5\%\), the atom model gave \(F_{\rm av}=63.842\%\) for 48 calls and \(62.155\%\) for 56.

We chose the ordering rule on 100 separate Haar targets and tested it on an independent sample of 256. In the neutral-atom model at \(0.08\%\), their median fidelity was \(93.066\%\) for 48 calls and \(92.512\%\) for 56.

\begin{table}[!htbp]
\centering\small
\caption{Medians over 12 four-qubit Haar targets. The last four columns give average gate fidelity (\%) at the indicated \(p_2\) with ideal single-qubit gates. Angles are in units of \(\pi/4\). Appendix~\ref{czapp:C3} defines ion drive cost and echo duration for positive couplings.}
\label{czapp:tab:su16}

\setlength{\tabcolsep}{4pt}
\begin{tabular*}{\linewidth}{@{\extracolsep{\fill}}lrrrrrrrr@{}}
\toprule
 & & & & & \multicolumn{2}{c}{Trapped ions} & \multicolumn{2}{c}{Neutral atoms}\\
\cmidrule(lr){6-7}\cmidrule(l){8-9}
Circuit & Calls & Angle & Drive & Echo & $0.08\%$ & $0.5\%$ & $0.08\%$ & $0.5\%$ \\
\midrule
Serial Block-ZXZ & 95 & 95.00 & 47.50 & 95.00 & 91.471 & 57.876 & 91.470 & 57.857 \\
Block-ZXZ with final merge & 94 & 93.85 & 46.73 & 93.85 & 91.558 & 58.205 & 91.498 & 57.968 \\
Two-qubit gates and parallel rotations & 76 & 91.20 & 36.18 & 83.73 & 92.445 & 61.676 & 89.994 & 52.525 \\
CZZD and Gray code & 56 & 79.21 & 31.28 & 63.35 & 93.876 & 67.695 & 92.502 & 61.899 \\
CZZD and parallel rotations & 48 & 77.54 & 27.80 & 53.12 & 94.315 & 69.636 & 93.052 & 64.148 \\
\bottomrule
\end{tabular*}
\end{table}

The error bound for a recursive circuit includes contributions from the splits, scalar phases, three-qubit leaves and rotation angles. At each split compare the parent unitary with the product of the chosen child unitaries and rotations before rounding. Sum the residual norms to obtain \(b_{\rm split}\). Sum the absolute changes of the scalar phase factors to obtain \(b_{\rm phase}\). Let \(b_j\) bound the error relative to the chosen unitary at leaf \(j\).

Replace one factor of the product at a time. The surrounding unitaries preserve the operator norm of each difference. Let \(\widehat f_x\) be the angle actually applied on branch \(x\). If the coefficients \(\beta_a\) are rounded, substitute their rounded values in \eqref{czapp:eq:hwalsh} to obtain \(\widehat f_x\). The branch error is \(2|\sin((f_x-\widehat f_x)/2)|\le |f_x-\widehat f_x|\). The norm of the block diagonal difference is the largest branch error. The extra unitary \(X_a\) on an open path preserves this norm. There are \(N=4^{n-3}\) leaves and \((N-1)/3\) internal nodes, each contributing three rotations. The total bound is
\[
 \|U-\widehat U\|\le b_{\rm split}+b_{\rm phase}
 +\sum_{j=1}^N b_j+\sum_{k=1}^{N-1}\max_x |f_{k,x}-\widehat f_{k,x}|.
\]
We used floating point for the outer factorization. Numerical reconstruction gave full-circuit operator errors below \(3\times10^{-14}\) for both the 48- and 56-call circuits on the 12 Haar targets, the spin ring and the 256 independent targets.

We checked every candidate three-qubit gate by integer arithmetic at \(p=42\). To apply the compiler bound we need a special unitary close to each rational input \(R\). Integer tests gave \(\|R^\dagger R-I\|_F<\eta\) and \(|\det R-1|<\eta\) with \(\eta=2^{-81}\).

For every singular value \(s\) of \(R\), \(|s-1|\le|s^2-1|<\eta\), so its unitary polar factor \(Q\) satisfies \(\|Q-R\|<\eta\). Since \(\det Q=\det R/|\det R|\), \(|\det Q-1|\le|1-|\det R||+|\det R-1|<2\eta\). Multiplying the last column of \(Q\) by \(\overline{\det Q}\) now gives a special unitary within \(3\eta<2^{-p-37}\) of \(R\). The integer test \eqref{czapp:eq:fb} gave \(b_j<0.062\,2^{-42}\) for every leaf.

\Needspace{29\baselineskip}
For an existing circuit, summing the errors of the replaced blocks bounds the change in the full unitary. Let \(M\) count all occurrences of the selected three-qubit blocks, each with at least eight interaction steps. A repeated block can reuse its compiled word. Its error enters the sum at every occurrence. Write \(B_j=\xi_jU_j\), where \(\xi_j^8=\det B_j\) and \(U_j\in\mathrm{SU}(8)\). Retain \(\xi_j\) in the circuit~phase.

For \(M>0\) and \(0<\varepsilon<1\) choose \(p=\lceil\log_2(M/\varepsilon)\rceil\). For each \(U_j\) supply a rational matrix within \(2^{-p-37}\) in operator norm. Appendix~\ref{czapp:B3} gives \(b_j<0.263\,2^{-p}\) for every such input. Embedding a block with identities on other wires preserves the operator norm. With exact phases and the other blocks unchanged, replacing one block at a time gives
\[
 \|\widehat U-U\|\le B=\sum_{j=1}^M b_j
 <0.263 M\,2^{-p}\le0.263\,\varepsilon.
\]
For \(M=15\) and \(\varepsilon=10^{-8}\), we obtain \(p=31\) and the required input accuracy is \(2^{-68}\) in operator norm. If \(M=0\) the circuit stays unchanged and \(B=0\). Table~\ref{czapp:tab:block_errors} gives the resulting bounds for the fixed schedules in Table~\ref{tab:pass_benchmark} at \(\varepsilon=10^{-8}\). They depend only on \(M\) and \(p\). If forming the blocks, storing their phases or implementing other gates introduces further errors, subtract their bounds from the tolerance before choosing \(p\).

\begin{table}[!ht]
\centering\small
\caption{Guaranteed error from the \(M\) block replacements in each schedule at \(\varepsilon=10^{-8}\). The last column rounds \(0.263 M\,2^{-p}\) upwards. Repeated blocks count at every occurrence.}
\label{czapp:tab:block_errors}

\begin{tabular}{@{}lrrr@{}}
\toprule
Circuit & $M$ & $p$ & Upper bound on $B$ \\
\midrule
Grover search & 8 & 30 & $1.960\times10^{-9}$ \\
Phase estimation & 5 & 29 & $2.450\times10^{-9}$ \\
Fredkin routing & 10 & 30 & $2.450\times10^{-9}$ \\
Ripple-carry adder & 3 & 29 & $1.470\times10^{-9}$ \\
Triangular-lattice spin simulation & 12 & 31 & $1.470\times10^{-9}$ \\
Quantum volume & 15 & 31 & $1.838\times10^{-9}$ \\
\bottomrule
\end{tabular}
\end{table}

For depth we track the last occupied time slot \(d_i\) of each wire, initially zero. An interaction on wires \(S\) must wait until all those wires are free. The earliest slot in the fixed wire order is therefore \(D=1+\max_{j\in S}d_j\). Set \(d_i=D\) for all \(i\in S\). The final depth is \(\max_i d_i\).


\begin{thebibliography}{99}
\fontsize{10pt}{11.8pt}\selectfont
\setlength{\itemsep}{1pt plus .5pt minus .3pt}
\setlength{\parsep}{0pt}
\setlength{\parskip}{0pt}
\interlinepenalty=10000

\bibitem{Vidal2004}
G.~Vidal and C.~M.~Dawson,
``\href{https://doi.org/10.1103/PhysRevA.69.010301}{Universal quantum circuit for two-qubit transformations with three controlled-NOT gates},''
\textit{Phys. Rev. A} \textbf{69}, 010301(R) (2004).

\bibitem{Vatan2004}
F.~Vatan and C.~Williams,
``Optimal quantum circuits for general two-qubit gates,''
\textit{Phys. Rev. A} \textbf{69}, 032315 (2004).

\bibitem{Khaneja2001}
N.~Khaneja, R.~Brockett, and S.~J.~Glaser,
``Time optimal control in spin systems,''
\textit{Phys. Rev. A} \textbf{63}, 032308 (2001).

\bibitem{Kraus2001}
B.~Kraus and J.~I.~Cirac,
``Optimal creation of entanglement using a two-qubit gate,''
\textit{Phys. Rev. A} \textbf{63}, 062309 (2001).

\bibitem{Grzesiak2020}
N.~Grzesiak, R.~Bl\"umel, K.~Wright, \textit{et al.},
``Efficient arbitrary simultaneously entangling gates on a trapped-ion quantum computer,''
\textit{Nat. Commun.} \textbf{11}, 2963 (2020).

\bibitem{Monroe2021}
C.~Monroe, W.~C.~Campbell, L.-M.~Duan, \textit{et al.},
``Programmable quantum simulations of spin systems with trapped ions,''
\textit{Rev. Mod. Phys.} \textbf{93}, 025001 (2021).

\bibitem{Ransford2026}
A.~Ransford, M.~S.~Allman, J.~Arkinstall, \textit{et al.},
``A 98-qubit trapped-ion quantum computer with all-to-all connectivity,''
\textit{Nature} \textbf{655}, 81--86 (2026).

\bibitem{Evered2023}
S.~J.~Evered, D.~Bluvstein, M.~Kalinowski, \textit{et al.},
``High-fidelity parallel entangling gates on a neutral-atom quantum computer,''
\textit{Nature} \textbf{622}, 268--272 (2023).

\bibitem{Krantz2019}
P.~Krantz, M.~Kjaergaard, F.~Yan, T.~P.~Orlando, S.~Gustavsson, and W.~D.~Oliver,
``A quantum engineer's guide to superconducting qubits,''
\textit{Appl. Phys. Rev.} \textbf{6}, 021318 (2019).

\bibitem{Zhan2026}
Z.~Zhan, Z.~Li, F.~Wang, \textit{et al.},
``Scalable fluxonium quantum processors via tunable-coupler architecture,''
arXiv:2604.13363 (2026).

\bibitem{Evered2025}
S.~J.~Evered, M.~Kalinowski, A.~A.~Geim, \textit{et al.},
``Probing the Kitaev honeycomb model on a neutral-atom quantum computer,''
\textit{Nature} \textbf{645}, 341--347 (2025).

\bibitem{Shende2006}
V.~V.~Shende, S.~S.~Bullock, and I.~L.~Markov,
``Synthesis of quantum-logic circuits,''
\textit{IEEE Trans. Comput.-Aided Des. Integr. Circuits Syst.} \textbf{25}, 1000--1010 (2006).

\bibitem{Krol2024}
A.~M.~Krol and Z.~Al-Ars,
``Beyond quantum Shannon decomposition: Circuit construction for $n$-qubit gates based on block-ZXZ decomposition,''
\textit{Phys. Rev. Applied} \textbf{22}, 034019 (2024).

\bibitem{Bravyi2022}
S.~Bravyi, D.~Maslov, and Y.~Nam,
``Constant-cost implementations of Clifford operations and multiply-controlled gates using global interactions,''
\textit{Phys. Rev. Lett.} \textbf{129}, 230501 (2022).

\bibitem{Bassler2023}
P.~Ba\ss ler, M.~Zipper, C.~Cedzich, M.~Heinrich, P.~H.~Huber, M.~Johanning, and M.~Kliesch,
``Synthesis of and compilation with time-optimal multi-qubit gates,''
\textit{Quantum} \textbf{7}, 984 (2023).

\bibitem{Bassler2024}
P.~Ba\ss ler, M.~Heinrich, and M.~Kliesch,
``Time-optimal multi-qubit gates: Complexity, efficient heuristic and gate-time bounds,''
\textit{Quantum} \textbf{8}, 1279 (2024).

\bibitem{Nemirovsky2025}
J.~Nemirovsky, M.~Chuchem, and Y.~Shapira,
``Efficient compilation of quantum circuits using multi-qubit gates,''
\textit{Quantum Sci. Technol.} \textbf{11}, 01LT02 (2026).

\bibitem{HuangMobius2026}
H.~Huang, Y.~Gu, C.~Huang, X.~Zhao, M.-J.~Hu, D.~E.~Liu, and J.~Wang,
``\href{https://arxiv.org/abs/2607.08212}{M\"obius-guided diagonal-gate compilation with native multiqubit controlled-phase gates on neutral-atom processors},''
arXiv:2607.08212 (2026).

\bibitem{Wunder2026}
J.~Wunder, H.~Weimer, and R.~Costa~de~Almeida,
``Comparison of entangling strategies for unitary synthesis,''
arXiv:2610.40642 (2026).

\bibitem{Martinez2016}
E.~A.~Martinez, T.~Monz, D.~Nigg, P.~Schindler, and R.~Blatt,
``Compiling quantum algorithms for architectures with multi-qubit gates,''
\textit{New J. Phys.} \textbf{18}, 063029 (2016).

\bibitem{Lu2019}
Y.~Lu, S.~Zhang, K.~Zhang, \textit{et al.},
``\href{https://doi.org/10.1038/s41586-019-1428-4}{Global entangling gates on arbitrary ion qubits},''
\textit{Nature} \textbf{572}, 363--367 (2019).

\bibitem{Mottonen2004}
M.~M\"ott\"onen, J.~J.~Vartiainen, V.~Bergholm, and M.~M.~Salomaa,
``\href{https://doi.org/10.1103/PhysRevLett.93.130502}{Quantum circuits for general multiqubit gates},''
\textit{Phys. Rev. Lett.} \textbf{93}, 130502 (2004).

\bibitem{Bergholm2005}
V.~Bergholm, J.~J.~Vartiainen, M.~M\"ott\"onen, and M.~M.~Salomaa,
``\href{https://doi.org/10.1103/PhysRevA.71.052330}{Quantum circuits with uniformly controlled one-qubit gates},''
\textit{Phys. Rev. A} \textbf{71}, 052330 (2005).

\bibitem{Byrd1995}
R.~H.~Byrd, P.~Lu, J.~Nocedal, and C.~Zhu,
``\href{https://doi.org/10.1137/0916069}{A limited memory algorithm for bound constrained optimization},''
\textit{SIAM J. Sci. Comput.} \textbf{16}, 1190--1208 (1995).

\bibitem{Cheng2025EPOC}
J.~Cheng, Y.~Zhu, Y.~Zhou, H.~Ren, Z.~Song, and Z.~Liang,
``\href{https://doi.org/10.1109/DAC63849.2025.11133150}{EPOC: An efficient pulse generation framework with advanced synthesis for quantum circuits},''
in \textit{Proc. 62nd ACM/IEEE Design Automation Conference (DAC)}, 1--7 (2025).

\bibitem{Younis2021}
E.~Younis, C.~C.~Iancu, W.~Lavrijsen, M.~Davis, and E.~Smith,
``Berkeley Quantum Synthesis Toolkit (BQSKit) v1,''
Lawrence Berkeley National Laboratory Technical Report (2021).

\bibitem{Smith2023}
E.~Smith, M.~G.~Davis, J.~Larson, E.~Younis, L.~B.~Oftelie, W.~Lavrijsen, and C.~Iancu,
``LEAP: Scaling numerical optimization based synthesis using an incremental approach,''
\textit{ACM Trans. Quantum Comput.} \textbf{4}, 5 (2023).

\bibitem{Chan2020}
Y.~H.~Chan, S.~Chen, F.~Frick, and J.~T.~Hull,
``Borsuk--Ulam theorems for products of spheres and Stiefel manifolds revisited,''
\textit{Topol. Methods Nonlinear Anal.} \textbf{55}, 553--564 (2020).

\bibitem{Mehlhorn2015}
K.~Mehlhorn, M.~Sagraloff, and P.~Wang,
``From approximate factorization to root isolation with application to cylindrical algebraic decomposition,''
\textit{J. Symb. Comput.} \textbf{66}, 34--69 (2015).

\bibitem{Harvey2021}
D.~Harvey and J.~van~der~Hoeven,
``Integer multiplication in time $O(n \log n)$,''
\textit{Ann. of Math.} \textbf{193}, 563--617 (2021).

\bibitem{Nielsen2002}
M.~A.~Nielsen,
``A simple formula for the average gate fidelity of a quantum dynamical operation,''
\textit{Phys. Lett. A} \textbf{303}, 249--252 (2002).

\bibitem{Goubault2020}
T.~Goubault de Brugi\`ere, M.~Baboulin, B.~Valiron, and C.~Allouche,
``\href{https://doi.org/10.1016/j.cpc.2019.107001}{Quantum circuits synthesis using Householder transformations},''
\textit{Comput. Phys. Commun.} \textbf{248}, 107001 (2020).

\bibitem{Bluvstein2022}
D.~Bluvstein, H.~Levine, G.~Semeghini, \textit{et al.},
``\href{https://doi.org/10.1038/s41586-022-04592-6}{A quantum processor based on coherent transport of entangled atom arrays},''
\textit{Nature} \textbf{604}, 451--456 (2022).

\bibitem{HuangZAP}
C.~Huang, X.~Zhao, H.~Xu, W.~Zhuang, M.-J.~Hu, D.~E.~Liu, and J.~Wang,
``\href{https://doi.org/10.1109/TQE.2026.3696707}{ZAP: Zoned architecture and performant compiler for field-programmable atom array},''
\textit{IEEE Trans. Quantum Eng.} \textbf{7}, 3103619 (2026).

\bibitem{HuangBRIDGE}
C.~Huang, J.~Wang, Z.~Zhang, M.~Zhong, Z.~Fu, Z.~Liang, Y.~Sun, and D.~E.~Liu,
``\href{https://arxiv.org/abs/2606.31833}{BRIDGE: Lazy-move compilation for dual-species neutral-atom quantum computers},''
arXiv:2606.31833 (2026), accepted at \textit{IEEE HPCA 2027}.

\bibitem{Virtanen2020}
P.~Virtanen, R.~Gommers, T.~E.~Oliphant, \textit{et al.},
``\href{https://doi.org/10.1038/s41592-019-0686-2}{SciPy 1.0: Fundamental algorithms for scientific computing in Python},''
\textit{Nat. Methods} \textbf{17}, 261--272 (2020).

\bibitem{Berezkin2026}
N.~G.~Berezkin, G.~S.~Mazhorin, A.~S.~Kazmina,
\textit{et al.},
``\href{https://arxiv.org/abs/2612.22109}{Simultaneous CZ
gates on overlapping fluxonium pairs},''
arXiv:2612.22109 (2026).
\end{thebibliography}
\end{document}